\documentclass[aps,prx,10pt,onecolumn,showpacs,citeautoscript,amsmath,amssymb,floatfix,nofootinbib,superscriptaddress,longbibliography]{revtex4-2}

\usepackage{amsfonts,amssymb,amsthm,amsmath}
\usepackage [utf8]{inputenc}
\usepackage{nicefrac}
\usepackage{dsfont}
\usepackage{stmaryrd}
\usepackage[normalem]{ulem}
\usepackage{physics}

\usepackage{wrapfig}
\usepackage{xcolor}
\usepackage{graphicx}
\usepackage{subcaption}
\usepackage{ragged2e}
\definecolor{myred}{RGB}{220, 44, 61}
\definecolor{myyellow}{RGB}{230, 161, 0}
\definecolor{mygreen}{RGB}{0, 173, 107}
\definecolor{mygray}{RGB}{184, 184, 184}
\definecolor{mypurple}{RGB}{71, 0, 99}
\definecolor{color1}{RGB}{160,100,150}
\definecolor{color2}{RGB}{115,56,106}

\definecolor{myblue}{RGB}{12, 75, 190}
\definecolor{navyblue}{RGB}{20,60,120}
\definecolor{myorange}{RGB}{242,185,80}
\definecolor{myred}{RGB}{230,110,90}
\definecolor{mintgreen}{RGB}{90,220,210}
\definecolor{myplum}{RGB}{90,40,90}
\definecolor{terracota}{RGB}{200,110,80}
\definecolor{sienna}{RGB}{180,85,60}

\usepackage[colorlinks=true]{hyperref}

\hypersetup{
    linkcolor   = myblue,
    citecolor   = myred,
    urlcolor    = myblue,
}

\usepackage{cleveref}

\newcommand{\nocontentsline}[3]{}
\newcommand{\hidetoc}[1]{%
  \begingroup%
  \let\addcontentsline\nocontentsline%
  #1%
  \endgroup%
}

\makeatletter
\newcommand{\hidesubsection}[1]{%
  \let\oldaddcontentsline\addcontentsline
  \renewcommand{\addcontentsline}[3]{%
    \let\addcontentsline\oldaddcontentsline
  }%
  \subsection*{#1}
}
\makeatother

\newcommand{\N}{{\mathbb N}}
\newcommand{\R}{{\mathbb R}}
\newcommand{\Z}{{\mathbb Z}}

\newcommand{\cO}{{\mathcal O}}

\newcommand{\SU}{\mathrm{SU}}

\newcommand{\SO}{\mathrm{SO}}

\newcommand{\B}[2]{
    \mathrm{B}^{#1}_{#2}
}

\newcommand{\be}{\begin{equation}}
\newcommand{\ee}{\end{equation}}
\newcommand{\beq}{\begin{eqnarray}}
\newcommand{\eeq}{\end{eqnarray}}
\newcommand{\bes}{\begin{eqnarray}}
\newcommand{\ees}{\end{eqnarray}}

\newcommand{\gives}[1]{\overset{\scriptscriptstyle #1}{\to}}

\newcommand{\pic}[2]{
    
}

\newcommand{\q}{\quad}

\newcommand{\prob}{\operatorname{Prob}}

\def\be{\begin{equation}}
\def\bes{\begin{equation*}}
\def\ee{\end{equation}}
\def\ees{\end{equation*}}
\def\ba{\begin{aligned}}
\def\ea{\end{aligned}}
\def\bea{\be\ba}

\def\eea{\ea\ee}

\def\l{\left}
\def\r{\right}

\def\btj{\l(\begin{array}{ccc}}
\def\etj{\end{array}\r)}

\def\bsj{\l\{\begin{array}{ccc}}
\def\esj{\end{array}\r\}}
\newcommand{\sj}[6]{\bsj #1 & #2 & #3 \\ #4 & #5 & #6 \esj}
\def\bmat{\l(\begin{array}}
\def\emat{\end{array}\r)}

\usepackage{tikz, tikz-cd}

\usetikzlibrary{
                calc, 
                arrows,
                decorations.markings,
                decorations.pathmorphing,
                decorations.pathreplacing,
                shapes.geometric,
                tikzmark,
                positioning,
                intersections,
                through,
                patterns,
                patterns.meta
                }

\newcommand{\unit}[1]{
    \begin{tikzpicture}[baseline={([yshift=-.5ex]current bounding box.center)}, scale=0.4]
        \coordinate (A) at (0,0);
        \coordinate (B) at (0,2);
        \draw[thick] (A) -- (B) node[at end, above] {\scriptsize $#1$};
    \end{tikzpicture} 
}

\newcommand{\vertex}[3]{
    \begin{tikzpicture}[baseline={([yshift=-.5ex]current bounding box.center)}, scale=0.2]
        \coordinate (O) at (0,0);
        \coordinate (A) at (-2,-1);
        \coordinate (B) at (2,-1);
        \coordinate (C) at (0,2);
        \draw[thick] (O) -- (B) node[at end, below] {\scriptsize $#3$};
        \draw[thick] (O) -- (A) node[at end, below] {\scriptsize $#2$};
        \draw[thick] (O) -- (C) node[at end, above] {\scriptsize $#1$};
    \end{tikzpicture} 
}

\newcommand{\thetanet}[3]{
    \begin{tikzpicture}[baseline={([yshift=-10pt]current bounding box.center)}, scale=0.6]
        \draw [thick] (-1,0) -- (1,0) node [midway, above] {\scriptsize $#2$};
        \draw [thick] (-1,0) to[out=90, in=180] (0,1) to[out=0, in=90] (1,0);
        \draw [thick] (-1,0) to[out=270, in=180] (0,-1) to[out=0, in=270] (1,0);
        \node at (0,1) [above] {\scriptsize $#1$}; 
        \node at (0,-1) [above] {\scriptsize $#3$}; 
    \end{tikzpicture}
}

\newcommand{\horscheme}[5]{
    \begin{tikzpicture}[baseline={([yshift=-.5ex]current bounding box.center)}, scale=0.4]
        \coordinate (A)   at (-2,1.5);
        \coordinate (B)   at (-2,-1.5);
        \coordinate (C)   at (2,1.5);
        \coordinate (D)   at (2,-1.5);
        \coordinate (O)   at (0,0);
        \coordinate (OAB) at ($(O)!.333!(A)!.333!(B)$);
        \coordinate (OCD) at ($(O)!.333!(C)!.333!(D)$);
        \draw[thick]   (A) -- (OAB) node[at start, left]  {\scriptsize $#1$};
        \draw[thick]   (B) -- (OAB) node[at start, left]  {\scriptsize $#2$};
        \draw[thick]   (C) -- (OCD) node[at start, right] {\scriptsize $#3$};
        \draw[thick]   (D) -- (OCD) node[at start, right] {\scriptsize $#4$};
        \draw[thick] (OAB) -- (OCD) node[midway, above] {\scriptsize $#5$}; 
    \end{tikzpicture}
}

\newcommand{\verscheme}[5]{
    \begin{tikzpicture}[baseline={([yshift=-.5ex]current bounding box.center)}, scale=0.4]
        \coordinate (A)   at (-1.5,2);
        \coordinate (B)   at (-1.5,-2);
        \coordinate (C)   at (1.5,2);
        \coordinate (D)   at (1.5,-2);
        \coordinate (O)   at (0,0);
        \coordinate (OAC) at ($(O)!.333!(A)!.333!(C)$) {};
        \coordinate (OBD) at ($(O)!.333!(B)!.333!(D)$) {};
        \draw[thick]   (A) -- (OAC) node[at start, left]  {\scriptsize $#1$};
        \draw[thick]   (B) -- (OBD) node[at start, left]  {\scriptsize $#2$};
        \draw[thick]   (C) -- (OAC) node[at start, right] {\scriptsize $#3$};
        \draw[thick]   (D) -- (OBD) node[at start, right] {\scriptsize $#4$};
        \draw[thick] (OAC) -- (OBD) node[midway, right]   {\scriptsize $#5$}; 
    \end{tikzpicture}
}

\newcommand{\tetnet}[6]{
    \begin{tikzpicture}[baseline={([yshift=-.5ex]current bounding box.center)}, scale=0.4]
            \coordinate (DA)   at (0,2);
            \coordinate (AB)   at (2,0);
            \coordinate (BC)   at (0,-2);
            \coordinate (CD)   at (-2,0);
            \coordinate (O)   at (0,0);
            \draw[thick] (DA) -- (AB) node[midway, right]  {\scriptsize $#1$};
            \draw[thick] (AB) -- (BC) node[midway, right]  {\scriptsize $#2$};
            \draw[thick] (BC) -- (CD) node[midway, left]  {\scriptsize $#3$};
            \draw[thick] (CD) -- (DA) node[midway, left]  {\scriptsize $#4$};
            \draw[thick] (DA) -- (BC) node[near start, left]  {\scriptsize $#5$};
            \draw[thick] (CD) -- ($(O)-(0.1,0)$);
            \draw[thick] (AB) -- ($(O)+(0.1,0)$) node[midway, below]  {\scriptsize $#6$};
    \end{tikzpicture}
}

\newcommand{\Hnet}[5]{
    \begin{tikzpicture}[baseline={([yshift=-.5ex]current bounding box.center)}, scale=0.7]
        \coordinate (O)   at (0,0);
        \coordinate (AB)  at ($(O)+(-1,0)$);
        \coordinate (CD)  at ($(O)+(1,0)$);
        \coordinate (A)   at ($(AB)+(0,1)$);
        \coordinate (B)   at ($(AB)+(0,-1)$);
        \coordinate (C)   at ($(CD)+(0,1)$);
        \coordinate (D)   at ($(CD)+(0,-1)$);
        \draw[thick] (AB) -- (CD) node[midway, above]  {\scriptsize $#3$};
        \draw[thick] (AB) -- (A)  node[at end, left]  {\scriptsize $#2$};
        \draw[thick] (AB) -- (B)  node[at end, left]  {\scriptsize $#1$};
        \draw[thick] (CD) -- (C)  node[at end, right]  {\scriptsize $#5$};
        \draw[thick] (CD) -- (D)  node[at end, right]  {\scriptsize $#4$};
    \end{tikzpicture}
}

\newcommand{\XYnet}{
    \begin{tikzpicture}[baseline={([yshift=-.5ex]current bounding box.center)}, scale=.4]
            \coordinate (O)   at (0,0);
            \draw[thick, pattern=north east lines] (O) circle (1);
            \foreach \angle/\label in {70/$Y$, 110/$X$} {
                \coordinate (O\label) at ($(O) + (\angle:1)$);
                \coordinate (\label) at ($(O\label) + (\angle:1.5)$);
                \draw[thick] (O\label) -- (\label) node[at end, above] {\scriptsize \label};
            }
    \end{tikzpicture}
}

\newcommand{\XYnets}[3]{
    \begin{tikzpicture}[baseline={([yshift=-.5ex]current bounding box.center)}, scale=.4]
            \coordinate (O)  at (0,0);
            \coordinate (OX) at ($(O) + (110:1)$);
            \coordinate (X)  at ($(OX) + (110:1.5)$);
            \coordinate (OY) at ($(O) + (70:1)$);
            \coordinate (Y)  at ($(OY) + (70:1.5)$);
            \coordinate (OXX) at ($(OX)!.5!(X)$);
            \coordinate (OYY) at ($(OY)!.5!(Y)$);
            \draw[thick, pattern=north east lines] (O) circle (1);
            \draw[thick] (OX) -- (OXX) node[midway, left] {\scriptsize $X$};
            \draw[thick] (OY) -- (OYY) node[midway, right] {\scriptsize $Y$};
            \draw[thick] (OXX) -- (X) node[at end, above] {\scriptsize $#1$};
            \draw[thick] (OYY) -- (Y) node[at end, above] {\scriptsize $#2$};
            \draw[thick]   (OXX)  -- (OYY)   node[midway, above] {\scriptsize $#3$};
    \end{tikzpicture}
}

\newcommand{\XYnetsspaced}[3]{
    \begin{tikzpicture}[baseline={([yshift=-.5ex]current bounding box.center)}, scale=.4]
            \coordinate (O)  at (0,0);
            \coordinate (OX) at ($(O) + (110:1)$);
            \coordinate (X)  at ($(OX) + (110:1.5)$);
            \coordinate (OY) at ($(O) + (70:1)$);
            \coordinate (Y)  at ($(OY) + (70:1.5)$);
            \coordinate (OXX) at ($(OX)!.5!(X)$);
            \coordinate (OYY) at ($(OY)!.5!(Y)$);
            \draw[thick, pattern=north east lines] (O) circle (1);
            \draw[thick] (OX) -- (OXX) node[midway, left] {\scriptsize $X$};
            \draw[thick] (OY) -- (OYY) node[midway, right] {\scriptsize $Y$};
            \draw[thick] (OXX) -- (X) node[near end, above left] {\scriptsize $#1$};
            \draw[thick] (OYY) -- (Y) node[near end, above right] {\scriptsize $#2$};
            \draw[thick]   (OXX)  -- (OYY)   node[midway, above] {\scriptsize $#3$};
    \end{tikzpicture}
}

\newcommand{\XoYnet}[1][X']{
    \begin{tikzpicture}[baseline={([yshift=-.5ex]current bounding box.center)}, scale=.4]
            \coordinate (O)  at (0,0);
            \coordinate (OX) at ($(O) + (110:1)$);
            \coordinate (X)  at ($(OX) + (110:1.5)$);
            \coordinate (OY) at ($(O) + (70:1)$);
            \coordinate (Y)  at ($(OY) + (70:1.5)$);
            \coordinate (OXX) at ($(OX)!.5!(X)$);
            \coordinate (OYY) at ($(OY)!.5!(Y)$);
            \draw[thick, pattern=north east lines] (O) circle (1);
            \draw[thick] (OX) -- (OXX) node[midway, left] {\scriptsize $X$};
            \draw[thick] (OY) -- (OYY) node[midway, right] {};
            \draw[thick] (OXX) -- (X) node[at end, above] {\scriptsize $#1$};
            \draw[thick] (OYY) -- (Y) node[at end, above] {\scriptsize $Y$};
            \draw[thick]   (OXX)  -- (0,2.4)   node[at end, above] {\scriptsize };
    \end{tikzpicture}
}

\newcommand{\XYnetss}[4]{
    \begin{tikzpicture}[baseline={([yshift=-.5ex]current bounding box.center)}, scale=.4]
            \coordinate (O)  at (0,0);
            \coordinate (OX) at ($(O) + (110:1)$);
            \coordinate (X)  at ($(OX) + (110:2)$);
            \coordinate (OY) at ($(O) + (70:1)$);
            \coordinate (Y)  at ($(OY) + (70:2)$);
            \coordinate (OXX1) at ($(OX)!.3!(X)$);
            \coordinate (OXX2) at ($(OX)!.6!(X)$);
            \coordinate (OYY1) at ($(OY)!.3!(Y)$);
            \coordinate (OYY2) at ($(OY)!.6!(Y)$);
            \draw[thick, pattern=north east lines] (O) circle (1);
            \draw[thick] (OX)   -- (OXX1) node[midway, left] {\scriptsize $X$};
            \draw[thick] (OY)   -- (OYY1) node[midway, right] {\scriptsize $Y$};
            \draw[thick] (OXX1) -- (OXX2) node[midway, left] {\scriptsize $#1$};
            \draw[thick] (OYY1) -- (OYY2) node[midway, right] {\scriptsize $#2$};
            \draw[thick] (OXX2) -- (X) node[at end, above] {\scriptsize $#3$};
            \draw[thick] (OYY2) -- (Y) node[at end, above] {\scriptsize $#4$};
            \draw[thick] (OXX1) -- (OYY1)   node[midway, above] {\scriptsize };
            \draw[thick] (OXX2) -- (OYY2)   node[midway, above] {\scriptsize };
    \end{tikzpicture}
}

\newcommand{\XoYnets}[3]{
    \begin{tikzpicture}[baseline={([yshift=-.5ex]current bounding box.center)}, scale=.4]
            \coordinate (O)  at (0,0);
            \coordinate (OX) at ($(O) + (110:1)$);
            \coordinate (X)  at ($(OX) + (110:2)$);
            \coordinate (OY) at ($(O) + (70:1)$);
            \coordinate (Y)  at ($(OY) + (70:2)$);
            \coordinate (OXX1) at ($(OX)!.3!(X)$);
            \coordinate (OXX2) at ($(OX)!.6!(X)$);
            \coordinate (OYY1) at ($(OY)!.3!(Y)$);
            \coordinate (OYY2) at ($(OY)!.6!(Y)$);
            \draw[thick, pattern=north east lines] (O) circle (1);
            \draw[thick] (OX)   -- (OXX1) node[midway, left] {\scriptsize $X$};
            \draw[thick] (OY)   -- (OYY1) node[midway, right] {\scriptsize $Y$};
            \draw[thick] (OXX1) -- (OXX2) node[midway, left] {\scriptsize $#1$};
            \draw[thick] (OYY1) -- (OYY2) node[midway, right] {};
            \draw[thick] (OXX2) -- (X) node[at end, above] {\scriptsize $#3$};
            \draw[thick] (OYY2) -- (Y) node[at end, above] {\scriptsize $#2$};
            \draw[thick] (OXX1) -- (OYY1)   node[midway, above] {\scriptsize };
            \draw[thick] (OXX2) -- (0,2.9)  node[at end, above] {\scriptsize };
    \end{tikzpicture}
}

\newcommand{\XYnetoneclosed}{
    \begin{tikzpicture}[baseline={([yshift=-.5ex]current bounding box.center)}, scale=.4]
            \coordinate (O)  at (0,0);
            \coordinate (Ou) at (0,4);
            \coordinate (OX) at ($(O) + (120:1)$);
            \coordinate (OY) at ($(O) + (60:1)$);
            \coordinate (OXu) at ($(Ou) - (60:1)$);
            \coordinate (OYu) at ($(Ou) - (120:1)$);
            \coordinate (OXX) at ($(OX)!.5!(OXu)$);
            \coordinate (OYY) at ($(OY)!.5!(OYu)$);
            \draw[thick, pattern=north east lines] (O) circle (1);
            \draw[thick, pattern=north east lines] (Ou) circle (1);
            \draw[thick] (OX)  -- (OXX) node[midway, left]  {\scriptsize $X$};
            \draw[thick] (OXX) -- (OXu) node[midway, left]  {\scriptsize $X$};
            \draw[thick] (OY)  -- (OYY) node[midway, right] {\scriptsize $Y$};
            \draw[thick] (OYY) -- (OYu) node[midway, right] {\scriptsize $Y$};
            \draw[thick] (OXX) -- (OYY) node[midway, above] {\scriptsize $1$};
    \end{tikzpicture}
}

\newcommand{\XYnetclosed}{
    \begin{tikzpicture}[baseline={([yshift=-.5ex]current bounding box.center)}, scale=.4]
            \coordinate (O)  at (0,0);
            \coordinate (Ou) at (0,4);
            \coordinate (OX) at ($(O) + (120:1)$);
            \coordinate (OY) at ($(O) + (60:1)$);
            \coordinate (OXu) at ($(Ou) - (60:1)$);
            \coordinate (OYu) at ($(Ou) - (120:1)$);
            \draw[thick, pattern=north east lines] (O) circle (1);
            \draw[thick, pattern=north east lines] (Ou) circle (1);
            \draw[thick] (OX)  -- (OXu) node[midway, left]  {\scriptsize $X$};
            \draw[thick] (OY)  -- (OYu) node[midway, right] {\scriptsize $Y$};
    \end{tikzpicture}
}

\newcommand{\XYnethalfhalfclosed}[2]{
    \begin{tikzpicture}[baseline={([yshift=-.5ex]current bounding box.center)}, scale=.4]
        \coordinate (O)  at (0,0);
        \coordinate (Ou) at (0,4);
        \coordinate (OX) at ($(O) + (120:1)$);
        \coordinate (OY) at ($(O) + (60:1)$);
        \coordinate (OXu) at ($(Ou) - (60:1)$);
        \coordinate (OYu) at ($(Ou) - (120:1)$);
        \coordinate (OXX1) at ($(OX)!.3!(OXu)$);
        \coordinate (OXX2) at ($(OX)!.6!(OXu)$);
        \coordinate (OYY1) at ($(OY)!.3!(OYu)$);
        \coordinate (OYY2) at ($(OY)!.6!(OYu)$);
        \draw[thick, pattern=north east lines] (O) circle (1);
        \draw[thick, pattern=north east lines] (Ou) circle (1);
        \draw[thick] (OX)  -- (OXX1) node[midway, left]  {\scriptsize $X$};
        \draw[thick] (OXX1) -- (OXX2) node[midway, left]  {\scriptsize $#1$};
        \draw[thick] (OXX2) -- (OXu) node[midway, left]  {\scriptsize $X$};
        \draw[thick] (OY)  -- (OYY1) node[midway, right] {\scriptsize $Y$};
        \draw[thick] (OYY1)  -- (OYY2) node[midway, right] {\scriptsize $#2$};
        \draw[thick] (OYY2) -- (OYu) node[midway, right] {\scriptsize $Y$};
        \draw[thick] (OXX1) -- (OYY1) node[midway, above] {};
        \draw[thick] (OXX2) -- (OYY2) node[midway, above] {};
    \end{tikzpicture}
}

\newsavebox{\Firstpic}
\newsavebox{\Secondpic}
\newsavebox{\Nminusonethpic}
\newsavebox{\Nthpic}

\sbox{\Firstpic}{%
  \begin{tikzpicture}[baseline={([yshift=-.5ex]current bounding box.center)}, scale=.4]
            \coordinate (O)   at (0,0);
            \draw[thick, pattern=north east lines] (O) circle (1);
            \foreach \angle/\label in {70/$Y$, 110/$X$} {
                \coordinate (O\label) at ($(O) + (\angle:1)$);
                \coordinate (\label) at ($(O\label) + (\angle:1.5)$);
                \draw[thick] (O\label) -- (\label) node[at end, above] {\tiny \label};
            }
    \end{tikzpicture}
}

\sbox{\Secondpic}{%
  \begin{tikzpicture}[baseline={([yshift=-.5ex]current bounding box.center)}, scale=.4]
            \coordinate (O)  at (0,0);
            \coordinate (OX) at ($(O) + (110:1)$);
            \coordinate (X)  at ($(OX) + (110:1.5)$);
            \coordinate (OY) at ($(O) + (70:1)$);
            \coordinate (Y)  at ($(OY) + (70:1.5)$);
            \coordinate (OXX) at ($(OX)!.5!(X)$);
            \coordinate (OYY) at ($(OY)!.5!(Y)$);
            \draw[thick, pattern=north east lines] (O) circle (1);
            \draw[thick] (OX) -- (OXX) node[midway, left] {\tiny $X$};
            \draw[thick] (OY) -- (OYY) node[midway, right] {\tiny $Y$};
            \draw[thick] (OXX) -- (X) node[at end, above] {\tiny $X^-$};
            \draw[thick] (OYY) -- (Y) node[at end, above] {\tiny $Y^\pm$};
            \draw[thick] (OXX)  -- (OYY)   node[midway, above] {};
    \end{tikzpicture}
}

\sbox{\Nminusonethpic}{%
   \begin{tikzpicture}[baseline={([yshift=-.5ex]current bounding box.center)}, scale=.4]
            \coordinate (O)  at (0,0);
            \coordinate (OX) at ($(O) + (110:1)$);
            \coordinate (X)  at ($(OX) + (110:2)$);
            \coordinate (OY) at ($(O) + (70:1)$);
            \coordinate (Y)  at ($(OY) + (70:2)$);
            \coordinate (OXX1) at ($(OX)!.3!(X)$);
            \coordinate (OXX2) at ($(OX)!.6!(X)$);
            \coordinate (OYY1) at ($(OY)!.3!(Y)$);
            \coordinate (OYY2) at ($(OY)!.6!(Y)$);
            \draw[thick, pattern=north east lines] (O) circle (1);
            \draw[thick] (OX)   -- (OXX1) node[midway, left] {\tiny $X$};
            \draw[thick] (OY)   -- (OYY1) node[midway, right] {\tiny $Y$};
            \draw[thick] (OXX1) -- (OXX2);
            \draw[thick] (OYY1) -- (OYY2);
            \draw[thick] (OXX2) -- (X) node[midway, above] {\tiny $X-\frac{N-1}{2}$};
            \draw[thick] (OYY2) -- (Y);
            \draw[thick] (OXX1) -- (OYY1);
            \draw[thick] (OXX2) -- (OYY2);
            \node at (0,1.4) [above] {\scriptsize $\ldots$};
            \node at (1.8, 2.7) [above] {\tiny $Y^{(N-1)}$};
    \end{tikzpicture}
}

\sbox{\Nthpic}{%
   \begin{tikzpicture}[baseline={([yshift=-.5ex]current bounding box.center)}, scale=.4]
            \coordinate (O)  at (0,0);
            \coordinate (OX) at ($(O) + (110:1)$);
            \coordinate (X)  at ($(OX) + (110:2)$);
            \coordinate (OY) at ($(O) + (70:1)$);
            \coordinate (Y)  at ($(OY) + (70:2)$);
            \coordinate (OXX1) at ($(OX)!.3!(X)$);
            \coordinate (OXX2) at ($(OX)!.6!(X)$);
            \coordinate (OYY1) at ($(OY)!.3!(Y)$);
            \coordinate (OYY2) at ($(OY)!.6!(Y)$);
            \draw[thick, pattern=north east lines] (O) circle (1);
            \draw[thick] (OX)   -- (OXX1) node[midway, left] {\tiny $X$};
            \draw[thick] (OY)   -- (OYY1) node[midway, right] {\tiny $Y$};
            \draw[thick] (OXX1) -- (OXX2);
            \draw[thick] (OYY1) -- (OYY2);
            \draw[thick] (OXX2) -- (X) node[at end, above] {\tiny $X-\frac{N}{2}$};
            \draw[thick] (OYY2) -- (Y) node[at end, above] {\tiny $Y^{(N)}$};
            \draw[thick] (OXX1) -- (OYY1);
            \draw[thick] (OXX2) -- (OYY2);
            \node at (0,1.4) [above] {\scriptsize $\ldots$};
    \end{tikzpicture}
}

\begin{document}

\theoremstyle{remark}
\newtheorem*{remarks}{Remark}
\newtheorem{remark}{Remark}
\theoremstyle{definition}
\newtheorem{definition}{Definition}
\newtheorem{example}{Example}
\theoremstyle{plain}
\newtheorem{theorem}{Theorem}
\newtheorem{corollary}{Corollary}[theorem]
\newtheorem{proposition}{Proposition}[theorem]
\newtheorem{lemma}[theorem]{Lemma}

\title{The Spin--Geometry Theorem and a possibility for subquantum physics}
\author{Nathan Cohen}
\email{nathan.cohen@univie.ac.at}
\affiliation{University of Vienna, Faculty of Physics, Vienna Doctoral School in Physics, and Vienna Center for Quantum Science and Technology (VCQ), Boltzmanngasse 5, A-1090 Vienna, Austria}
\affiliation{Institut für Quantenoptik und Quanteninformation (IQOQI), Austrian Academy of Sciences, Boltzmanngasse 3, 1090 Vienna, Austria}
\author{Luis C. Barbado}
\affiliation{University of Vienna, Faculty of Physics, Vienna Doctoral School in Physics, and Vienna Center for Quantum Science and Technology (VCQ), Boltzmanngasse 5, A-1090 Vienna, Austria}
\author{Esteban Castro-Ruiz}
\affiliation{Institut für Quantenoptik und Quanteninformation (IQOQI), Austrian Academy of Sciences, Boltzmanngasse 3, 1090 Vienna, Austria}
\author{{{\v{C}}}aslav Brukner}
\affiliation{University of Vienna, Faculty of Physics, Vienna Doctoral School in Physics, and Vienna Center for Quantum Science and Technology (VCQ), Boltzmanngasse 5, A-1090 Vienna, Austria}
\affiliation{Institut für Quantenoptik und Quanteninformation (IQOQI), Austrian Academy of Sciences, Boltzmanngasse 3, 1090 Vienna, Austria}
\date{\small\today}

\begin{abstract}
    In standard quantum mechanics, the Born rule assigns probabilities to outcomes as functions of the parameters specifying the relation between preparation and measurement. These real-valued parameters presuppose classical reference structures of effectively unbounded precision, e.g.\ two sharply defined directions in space. This idealisation, however, loses its operational footing as soon as the physical resources needed to define such structures are genuinely finite, raising the question of how to do physics in such situations. We argue that Penrose's spin-networks provide a natural framework within which to confront this regime. Departing from Penrose's original construction, we build spin-networks from the bare logic of relations, with no assumed specific physical instantiation (such as spin). Following his original thought, no spatiotemporal description, Hilbert spaces, or continua of parameters are presupposed. We prove a theorem that shows that this primitive starting point determines a single, well-defined combinatorial structure carrying an intrinsic rational ``probability'' rule---here called a \emph{proto-probability} rule---which remains well defined where the operational determination of probabilities break down. In practice, the latter relies on limiting relative frequencies obtained by repeating the same operation on identically prepared “systems” under conditions maintained by a ``classical context''. In spin-networks, however, the ``system'' and the ``context'' are not independently defined. Each operation modifies the network and may thereby change the experimental conditions and hence the proto-probability assignment from trial to trial. Following Moussouris and Penrose~\cite{moussouris1984a,Penrose1971AngularMA}, we then introduce the condition of $\delta$-classicality on the open ends of a spin-network. This condition singles out the regime in which the (proto-)probabilities associated with a specific operation are stable under repetition. Only there do a repeated experiment, and the separation between a system and its context, acquire the usual operational meaning.
    Specialising to the simplest operation, we state and prove the Spin--Geometry Theorem: between $\delta$-classical open ends, the resulting (proto-)probabilities are parameterised by angles---generated by the bulk of the network itself---that satisfy every constraint of three-dimensional Euclidean geometry, and the spin-network (proto-)probability rule reduces to the Born rule. Our proof, as opposed to the existing literature, is self-contained and rests on the combinatorics of spin-networks alone.
    The directional structure of Euclidean geometry and the probabilistic structure of quantum mechanics thus emerge together from a common discrete foundation, supporting the view that standard quantum mechanics could be the infinite-resource limit of a more primitive, discrete theory. This primitive theory allows us to investigate the regime we call \textit{subquantum}.
\end{abstract}

\maketitle

\tableofcontents

\section*{Introduction}\label{section:introduction}

In the experimental practice of quantum mechanics one customarily formulates sentences such as ``given it was prepared up along $\vec{u}$, the probability to find the spin up along $\vec{v}$ is given by $\cos^{2}\theta/2$'', where $\theta$ is the relative angle between the preparation ($\vec{u}$) and measurement ($\vec{v}$) axes. Operationally, this statement means the following: the outcome probabilities of such an experiment are real numbers parameterised by the relative angle between two physically implemented reference directions. These directions are provided by the effectively classical components of the apparatuses: the symmetry axis of a Stern--Gerlach magnet, a controlled magnetic field, and the like, whose orientations, within a presupposed classical physical space, are treated as classical parameters. Likewise, the time parameter that governs the change of the probabilities in between measurements is defined relative to a classical clock that serves as the operational standard for temporal ordering and duration.

More generally, these parameters are given by the positions and orientations, i.e.\ the spacetime configuration, of the relevant experimental devices, and constitute what we shall call the \textit{context} of the physical situation at hand. As these parameters describe classical quantities, the context, including the physical space in which the measurement apparatuses are assumed to be embedded, is \textit{classical}. Invoking these parameters allows us to abstract away the particular details of the experimental context, to the point where ``we may even renounce the use of any equipment, and consider purely mental experiments, as long as we are sure that a real experiment is possible \emph{in principle}''~\cite{peres1995quantum}.

The quantum mechanical probabilities, as expressed by the Born rule, are thus functions of classical control parameters expressed in terms of continuous real variables.
Treating these parameters as such is, however, an \textit{idealisation} built into the formalism of textbook quantum mechanics. Indeed, real numbers implicitly presuppose unbounded information resources: specifying, storing, and reading out a real value requires, in principle, arbitrarily many bits of information~\cite{Schrodinger_ScienceHumanism,BruknerZeilinger2005QuantumPhysicsInfo,Gisin_2019,Del_Santo_2019}.

A similar idealisation holds for the notion of probability itself: regardless of how we interpret it, its operational verification requires collecting the outcome statistics of a large number of repetitions of an experiment, each time performed ``identically and independently''. It is thus tacitly assumed that the context in which the experiment is repeated does not change between runs, and that resources for storing the accumulated data are unlimited. We will call these two assumptions together---parameters of unlimited precision, and experiments that can be repeated without limit--- the \textit{infinite-resource idealisation}.

The question of whether and in what sense quantum theory can be formulated \textit{beyond} the ``possible laboratory'' paradigm becomes unavoidable where this idealisation fails. For instance, experiments realised in bounded regions of spacetime are limited by the Bekenstein and holographic bounds~\cite{Bekenstein1981, Bousso2002Holographic}, restricting the resources within that region. On the other hand, experiments done at cosmological scales resist a probabilistic interpretation in which many copies of the ``whole universe'' are prepared within a stable context.
Therefore, the question this work poses is the following: \emph{How should a physical theory be formulated when the available resources cannot constitute the classical context quantum theory requires?}

An example of how to bring a particular kind of resource into the theoretical description, so as to possibly limit its availability, is provided by the literature on quantum reference frames (QRFs)~\cite{aharonov1967charge,aharonov1984quantum, Bartlett_2006, PoulinYard_2007, Miyadera_2016, GiacominiCastroBrukner_2019, vanrietvelde2020change, de2020quantum, de2021perspective, carette2025operational, castro2025relative, spalvieri2026}. Based on the idea that every preparation, transformation and measurement is done relative to a quantum system acting as a reference frame, the QRF programme treats frames explicitly within quantum theory. Relying on group-averaging procedures, one can dispose of external frame information, retaining only those aspects that can in principle be measured relative to the explicit quantum reference frame. Introducing \textit{non-ideal} QRFs \cite{de2021perspective, garmier2025perspectives,troger2026complete, mattei2026quantum}, the programme focuses on a specific type of resource: that of establishing a sharp internal reference frame associated with a specific symmetry group. The more resources are available, the sharper the corresponding frame is, such that the description established relative to it approaches the standard quantum mechanical description in the limit where the frame becomes ideal. 
These approaches as well as background-independent approaches to quantum gravity such as LQG~\cite{Rovelli_1995} (see Appendix~\ref{appendix:A brief history of spin-networks} for a historical disambiguation of the use of the term ``spin-networks'' in this literature) thus dispose of external \textit{reference} (or \textit{background}) structures. By appealing to the standard quantum formalism, however, they implicitly retain both the continuous, real number parametrisation of quantum states and the possibility of repetition under identical experimental conditions.
The relational description thus obtained, although it focuses only on relational quantities, or constructs geometrical operators with discrete spectra~\cite{PietriRovelli1996, thiemann_closed_1998, Freidel_Livine_Rovelli_length, BrunnemannThiemann_2006}, still inherits the infinite-resource idealisation, characteristic of the initial quantum description (with e.g.\ its algebras, Hilbert spaces, etc.). Though this observation does not render these approaches inconsistent, it shows that one cannot rely on them to answer the question posed earlier in full generality.

The programme of reconstructions of quantum mechanics~\cite{Hardy2001FiveAxioms, DakicBrukner2011EntanglementSpecial, MasanesMueller2011Derivation, ChiribellaDArianoPerinotti2011Informational}, aims to derive the quantum formalism from physically plausible or information-theoretic principles, rather than postulating it through abstract mathematical axioms formulated in terms of Hilbert spaces and self-adjoint operators. 
A trait common to the different approaches within this programme is to have singled out as distinctively quantum the fact that pure states are connected by a continuous group of reversible transformations. The admissible preparations of a qubit, as well as the reversible transformations acting on it, form a continuum where a classical bit offers only two discretely separated pure states. 
By doing so, like QRFs or the general relational line of research in quantum theory, these approaches also presuppose the classical context at issue. 
Here, the infinite-resource idealisation is not inherited from the quantum formalism from the outset like in QRFs and LQG, but posited, in the form of this continuum~\cite{Brukner2021QubitsNotObservers, BarbadoBrukner2024FiniteResources}.
The reconstructions remain well motivated but, confined from the outset to this idealisation, they cannot in this sense go ``beyond quantum mechanics''.

A route towards dispensing with continuity is taken in certain general probabilistic theories (GPTs)~\cite{barrett2006informationprocessinggeneralizedprobabilistic, Pl_vala_2023}, in which the set of pure states \textit{is} discrete (and in general not classical), as in ``boxworld''. Specifying a pure state in such theories need not require arbitrarily large informational resources. 
Still, probabilities in these frameworks are given by the pairing of a ``state'' with an ``effect'', which presupposes that a system is clearly distinguished from its experimental context, and that these probabilities can be reconstructed from relative frequencies in repeated trials.
Indeed, in physics, one can understand a system as that which can be reconstructed from the stability and structure we find in the answers to the questions we pose to a physical situation~\cite{Born1953-BORPR, Zeilinger1999-ZEIAFP, summhammer2000, BrukneZeilinger2002inf}. 
To identify a system is thus already to assume a context stable enough for the same experiment to be ran in every trial.

The limitations of the approaches above push us to recognise that a fundamental description of low-resource physics may not involve Hilbert spaces, continua of parameters, reference structures, or well-defined probabilities.
Following this route, notions such as time, distance, angle, duration, energy difference, etc.\ seem to have a well-defined operational meaning only insofar as sufficient resources exist in order to establish the spatiotemporal configuration of the (possible) experimental setup needed to define these quantities. If these resources are fundamentally lacking, we may not be able to define such notions even in principle, thus leaving us with a sparse and abstract description of the physical situation. At low resources, all that remains are thus \textit{abstract relations}. In contrast, in the QRF or LQG programme, a clock always measures time and a ruler always measures distance, even if they are non-ideal, and even if the spectra of the operators associated with these quantities become discrete~\cite{Rovelli_volume}.

We can now make the notion of \textit{context} precise. A context is an arrangement of such abstract relations. A \textit{classical} context is one within which these abstract relations are so arranged as to allow certain operations to be repeated, and their outcomes to follow stable probability assignments across repetitions. Probability assignments of outcomes then become stable and repeatable, and so allow for a definite quantum state assignment: this is what we meant when we said that quantum theory always assumes a classical context. 

These considerations also fix what is meant here by \textit{resources}. A resource is always a resource \textit{to do} something: to define a reference frame, to repeat an experiment, to store results, etc. Here, the resources are the abstract relations themselves, defined \textit{teleologically} by what particular arrangements of them make possible. The resources a context holds are thus measured by the number and articulation of the relations that compose it, and by the extent to which they allow one \textit{to do} what a user asks of them. A low-resource regime is one in which too few relations are available to be so arranged. The only quantities one can draw out of these regimes must hence be built out of the combinatorics of these relations alone. In such regimes, then, the relations are present in finite amounts, and there seems to be no place left for continuous, real numbers.

The difficulty of formulating physics without an underlying notion of continuity is perhaps best captured by Einstein, who emphasised the conceptual tension between discreteness and the continuum background~\cite{EinsteinToDallenbach}:
\begin{quote}
    \textit{The question seems to me to be how one can formulate statements about a discontinuum without resorting to a continuum (space-time); the latter would have to be banished from the theory as an extra construction that is not justified by the essence of the problem and that corresponds to nothing ``real.'' But for this we unfortunately are still lacking the mathematical form.}
\end{quote}
\noindent
The decisive step towards this ``mathematical form'' is provided by Penrose and his spin-network programme~\cite{PenroseChapter31}. As he puts it, physical laws should ultimately find their most natural expression in terms of ``essentially combinatorial principles'', i.e.\ finite processes such as counting, from which ``some form of discrete or combinatorial spacetime'' should emerge~\cite{Penrose1972OnTN}. 
His starting point is the observation that the continua that parameterise states and Hilbert spaces themselves are built, ultimately, on top of a single one, namely the continuum of probabilities supplied by the Born rule. In order to render quantum theory discrete, it is thus a good starting point to consider a theory where probabilities take \textit{rational} values, and hence can be understood as arising from a \textit{counting} procedure.
Penrose summarises his strategy as follows~\cite{Penrose1971AngularMA}:

\begin{quote}
    \textit{One scarcely wants to take every concept in existing theory and try to make it combinatorial: there are too many things which look continuous in existing} [quantum] \textit{theory. And to try to eliminate the continuum by approximating it by some discrete structure would be to change the theory. The idea, instead, is to concentrate only on things which, in fact, are discrete in existing theory and try and use them as primary concepts---then to build up other things using these discrete primary concepts as the basic building blocks. Continuous concepts could emerge in a limit, when we take more and more complicated systems.}
\end{quote}
\noindent
The ``discrete primary concept'' selected by Penrose is \textit{spin}, as it is both intrinsically half-integer-valued and tied to spatial directions through its understanding as angular momentum. From the recoupling rules for spins, his programme reconstructs both Euclidean three-space and the Hilbert-space formalism in a suitable limit.
Within this framework the continuum is understood as an infinitely complicated arrangement of simple \textit{processes}.

A tension nonetheless arises between the above discussions and Penrose's chosen primary concept. Spin is not a resource-free concept: it is a physical quantity of a definite physical quality, angular momentum, and assigning it to any system already requires a classical context.
We therefore retain Penrose's strategy but change its ``discrete primary concept'': neither spin nor any other physical instantiation, but the abstract relations themselves. This consideration marks the conceptual departure of the present work from his original programme.

The construction that follows begins with three ingredients and nothing else: abstract relations, the counting of their arrangements, and change.

Theorem~\ref{theorem:tensor representation} shows that the logic of \textit{abstract relations} admits exactly one consistent graphical representation: spin-networks. \textit{Counting} follows from it. Every closed network maps to a signed integer, and from these integers alone a rational number is constructed: a proto-probability. \textit{Change} enters with operations on open ends, and with them the condition of $\delta$-classicality, following Moussouris and Penrose~\cite{moussouris1984a,Penrose1971AngularMA}: the regime in which the proto-probabilities of a repeatable operation are stable under repetition. Only under this condition does the proto-probability become a probability in the operational sense of limiting relative frequency, and only then does the separation between a system and its context acquire meaning, without assuming resources outside the network.
We keep this difference visible in the wording. We write ``probability'' only for quantum and classical mechanics, where it can be checked against limiting relative frequencies; ``proto-probability'' for spin-networks in general; and ``(proto-)probability'', with the prefix in parentheses, for spin-networks at $\delta$-classicality: the rule is still the same, but its value can now also be read as a probability.

Theorem~\ref{theorem: SGT}, the Spin--Geometry theorem, is what this graphical calculus and the $\delta$-classicality condition yield together. For a spin-network with sufficiently large $\delta$-classical open ends, the (proto-)probability associated with the outcome of the simplest exchange between two open ends $X$ and $Y$ reduces, up to small corrections, to $\frac{1}{2}\l(1 \pm \cos(\theta_{XY})\r)$, where $\theta_{XY}$ is an angle generated by the network itself that satisfies every constraint of three-dimensional Euclidean geometry. In this limit, the combinatorial (proto-)probability rule coincides with the Born rule on a Bloch sphere. In essence: the demand that repeating an experiment inside a spin-network yield stable (proto-)probabilities forces the construction of a ``context'' built from large, well-connected units, which supply both a reference frame for the preparation and measurement axes and the exchanges that tie those axes together---and within that context, quantum mechanics on the Bloch sphere is recovered. This work presents the first complete proof of the Spin--Geometry Theorem.
Penrose hinted at it in his earliest writings; the partial arguments of Moussouris~\cite{moussouris1984a} relied on the Hilbert-space structure the theorem is meant to derive; Szabados~\cite{Szabados:2021uff} proved a different version within standard quantum mechanics (see end of Section~\ref{section:Proof}).
Within this regime we recover qubits, the Bell states, the Tsirelson bound, and a spin-network rendering of the Stern--Gerlach and Mach--Zehnder experiment. 

Section~\ref{section:formalism} constructs the three ingredients in turn and ends with the $\delta$-classicality condition; Section~\ref{section:SGT} proves Theorem~\ref{theorem: SGT}; Section~\ref{section:Quantum Mechanics} identifies the recovered structure as quantum mechanics, shows how a spin-network is assigned to a physical situation, and discusses the regime that lies below $\delta$-classicality, which we call \textit{subquantum}.

\section{The spin-network formalism}\label{section:formalism}

The three ingredients identified above will each be treated in a dedicated subsection. 
The aim of Section~\ref{section: abstract relations} is to build a graphical way to represent the logic of how, in general, objects can relate to each other. Relations are represented by strands, and Theorem~\ref{theorem:tensor representation} shows that the logic of relations uniquely determines the algebraic structure of strands, and from it the recoupling rules at a trivalent vertex. 
Section~\ref{section: Counting} defines counting: every closed network maps to a signed integer, its value, and from this integer a norm is built. 
Section~\ref{section: Probabilities} constructs, entirely from this counting procedure, a rational number, the proto-probability rule, which will be the basis of the remainder of the work. Section~\ref{section: Operations and delta-classicality} discusses the notion of change and introduces spin-network operations as well as the $\delta$-classicality condition. These last discussions will form the conceptual basis for writing and understanding Theorem~\ref{theorem: SGT}.

\subsection{Abstract relations}\label{section: abstract relations}

The construction of spin-networks begins with a single primitive notion: that of an abstract, relata-agnostic \textit{relation}\footnote{
    The words ``abstract relation'' and ``pairing'' will be used interchangeably throughout this work.
}. 
Consider any object, call it $e$, and its relation to another such object (in general non-identical), also called $e$. Their relation can be chosen to be graphically represented by
\be
    \begin{tikzpicture}[baseline={([yshift=-.5ex]current bounding box.center)}, scale=0.6]
        \coordinate (A) at (0,0);
        \coordinate (B) at (0,2);
        \draw[thick] (A) -- (B) node[at end, above] {\scriptsize $e$} node[at start, below] {\scriptsize $e$};
    \end{tikzpicture}
\ee
Consider now a \textit{set} of such undefined objects. Say there are $N$ of them, and suppose that only their \textit{number} matters and not any particular ordering between them.
The relation between two such sets of $N$ objects can then be denoted as
\be
    \begin{tikzpicture}[baseline={([yshift=-.5ex]current bounding box.center)}, scale=0.6]
        \coordinate (A) at (0,0);
        \coordinate (B) at (0,2);
        \draw[thick, dashed] (A) -- (B) node[at end, above] {\scriptsize $[N]$} node[at start, below] {\scriptsize $[N]$};
    \end{tikzpicture} 
    =
    \underbrace{
        \begin{tikzpicture}[baseline={([yshift=-.5ex]current bounding box.center)}, scale=0.6]
            \coordinate (Au) at (-0.6,1);
            \coordinate (Ad) at (-0.6,-1);
            \node at (0,.5) {\scriptsize $\ldots$};
            \coordinate (Du) at (0.6,1);
            \coordinate (Dd) at (0.6,-1);
            \coordinate (s1) at (0.8,0);
            \coordinate (s2) at (-0.8,0);
            \draw[thick] (Ad) -- (Au) node[at end, above] {\scriptsize $e$} node[at start, below] {\scriptsize $e$};
            \draw[thick] (Dd) -- (Du) node[at end, above] {\scriptsize $e$} node[at start, below] {\scriptsize $e$};
            \draw[thick] (s1) -- (s2);
        \end{tikzpicture}
        }_{N\text{ of them}},
\ee
where the horizontal bar indicates that some order-ignoring procedure has been applied---the precise meaning of the bar is fixed by Theorem~\ref{theorem:tensor representation} below.
Moreover, we demand that an object in a set never relates with another object from the same set. This is represented graphically as:
\be\label{eq:no self-pairing}
    \begin{tikzpicture}[baseline={([yshift=-.5ex]current bounding box.center)}, scale=0.6]
            \coordinate (Au) at (-0.6,1);
            \coordinate (Ad) at (-0.6,-1);
            \node at (-.2,.5) {\scriptsize $\ldots$};
            \coordinate (Bu) at (0.2,1);
            \coordinate (Bd) at (0.2,-1);
            \coordinate (Du) at (0.6,1);
            \coordinate (Dd) at (0.6,-1);
            \coordinate (s1) at (0.8,0);
            \coordinate (s2) at (-0.8,0);
            \draw[thick] (Ad) -- (Au);
            \draw[thick] (Bd) -- (Bu);
            \draw[thick] (Dd) -- (Du);
            \draw [thick] (Bu) to [bend left=90] (Du);
            \draw[thick] (s1) -- (s2);
        \end{tikzpicture}
        = 0,
\ee
where from now on we omit the $e$ labels.
Taken on their own, the pairing construction and the order-ignoring procedure it requires do not presuppose any algebraic structure. Strands cannot yet be added or multiplied; they can inherit these properties provided we find a one-to-one mapping to objects who do have such an algebraic structure. As we will see, tensors can be these objects strands map to, and the demand for topological invariance (Theorem~\ref{theorem:tensor representation}) provides the mapping.

To find such a mapping to tensors, we must first assign labels to strands. To this end, fix the ``orientation'' of the graphical notation such that all open strand ends are either at the bottom of the sheet or the top. We can then assign arbitrary contravariant labels to the ends on the top and covariant ones to those at the bottom. At this stage, ``covariant'' and ``contravariant'' only refer to the fact that some strand ends point up and some down, relative to a chosen (arbitrary) orientation. We propose the following mapping from strands to general tensors:
\be
    \begin{tikzpicture}[baseline={([yshift=-.5ex]current bounding box.center)}, scale=0.4]
            \coordinate (Au) at (0,1);
            \coordinate (Ad) at (0,-1);
            \draw[thick] (Ad) -- (Au) node [at start, below] {\scriptsize $a$}  node [at end, above] {\scriptsize $b$};
    \end{tikzpicture}
    = A_a^b \q\q\q
    \begin{tikzpicture}[baseline={([yshift=-.5ex]current bounding box.center)}, scale=0.6]
            \coordinate (Ad) at (-0.5,0);
            \coordinate (Au) at (-0.5,1);
            \coordinate (Bd) at (0.5,0);
            \coordinate (Bu) at (0.5,1);
            \draw[thick, rounded corners=3mm] (Ad) -- (Au) -- (Bu) -- (Bd);
            \node at (Ad) [below] {\scriptsize $a$};
            \node at (Bd) [below] {\scriptsize $b$};
    \end{tikzpicture} = B_{ab} \q\q\q
    \begin{tikzpicture}[baseline={([yshift=-.5ex]current bounding box.center)}, scale=0.6]
            \coordinate (Ad) at (-0.5,0);
            \coordinate (Au) at (-0.5,1);
            \coordinate (Bd) at (0.5,0);
            \coordinate (Bu) at (0.5,1);
            \draw[thick, rounded corners=3mm] (Au) -- (Ad) -- (Bd) -- (Bu);
            \node at (Au) [above] {\scriptsize $a$};
            \node at (Bu) [above] {\scriptsize $b$};
    \end{tikzpicture} = C^{ab}.
\ee

If a relation between two elements arises by composing binary relations through intermediate elements, then all diagrammatic representations of that composite should be considered equivalent (i.e.\ they represent the same composite relation); this is illustrated in Eq.~\eqref{eq:elongation}. More generally, the strand representation should be invariant under any possible continuous deformation and displacement. It is clear that for now this is not the case in our strand system, as we do not have any graphical rule dictating how to bring back a deformed or displaced strand to its original shape and place. Such a structure is given by the following:
\begin{theorem}\label{theorem:tensor representation}
    Given a strand network with a fixed orientation, that is, a choice of vertical direction for the diagram, such that every strand endpoint is designated as either top (contravariant) or bottom (covariant), there exists a unique \textit{positive-dimensional} tensor system isomorphic to this graphical representation, given by the following mapping:
    \be\label{eq:mapping strands to tensors}
        \begin{tikzpicture}[baseline={([yshift=-.5ex]current bounding box.center)}, scale=0.4]
                \coordinate (Au) at (0,1);
                \coordinate (Ad) at (0,-1);
                \draw[thick] (Ad) -- (Au) node [at start, below] {\scriptsize $a$}  node [at end, above] {\scriptsize $b$};
        \end{tikzpicture}
        = \delta_a^b \q\q\q
        \begin{tikzpicture}[baseline={([yshift=-.5ex]current bounding box.center)}, scale=0.6]
                \coordinate (Ad) at (-0.5,0);
                \coordinate (Au) at (-0.5,1);
                \coordinate (Bd) at (0.5,0);
                \coordinate (Bu) at (0.5,1);
                \draw[thick, rounded corners=3mm] (Ad) -- (Au) -- (Bu) -- (Bd);
                \node at (Ad) [below] {\scriptsize $a$};
                \node at (Bd) [below] {\scriptsize $b$};
        \end{tikzpicture} = -\frac{1}{c}\varepsilon_{ab} \q\q\q
        \begin{tikzpicture}[baseline={([yshift=-.5ex]current bounding box.center)}, scale=0.6]
                \coordinate (Ad) at (-0.5,0);
                \coordinate (Au) at (-0.5,1);
                \coordinate (Bd) at (0.5,0);
                \coordinate (Bu) at (0.5,1);
                \draw[thick, rounded corners=3mm] (Au) -- (Ad) -- (Bd) -- (Bu);
                \node at (Au) [above] {\scriptsize $a$};
                \node at (Bu) [above] {\scriptsize $b$};
        \end{tikzpicture} = c\cdot\varepsilon^{ab} \q\q\q
        \begin{tikzpicture}[baseline={([yshift=-.5ex]current bounding box.center)}, scale=.6]
            \draw [thick] (0, 0) -- (1,1);
            \draw [thick] (1, 0) -- (0,1);
            \node at (0,0) [below] {\scriptsize $a$};
            \node at (0,1) [above] {\scriptsize $c$};
            \node at (1,0) [below] {\scriptsize $b$};
            \node at (1,1) [above] {\scriptsize $d$};
        \end{tikzpicture}
        = -\delta_a^d\delta_b^c,
    \ee
    which implies that 
    \be\label{eq:loop value}
        \begin{tikzpicture}[baseline={([yshift=-.5ex]current bounding box.center)}, scale=0.6]
                \draw[thick] (0,0) circle (.5);
        \end{tikzpicture} = -2,
    \ee
    where $\delta_a^b$ is the two-dimensional Kronecker delta, $\varepsilon^{ab}$ the Levi-Civita tensor, and $c$ any non-zero number. Then, the ``order-ignoring procedure'' becomes an antisymmetrisation.
    Moreover, the \textbf{binor identity} holds:
    \be\label{eq:binor identity}
        \begin{tikzpicture}[baseline={([yshift=-.5ex]current bounding box.center)}, scale=0.5]
            \coordinate (Au) at (-0.5,1);
            \coordinate (Ad) at (-0.5,-1);
            \coordinate (Bu) at (0.5,1);
            \coordinate (Bd) at (0.5,-1);
            \draw[thick] (Ad) -- (Au);
            \draw[thick] (Bd) -- (Bu);
        \end{tikzpicture}
        +
        \begin{tikzpicture}[baseline={([yshift=-.5ex]current bounding box.center)}, scale=0.5]
            \coordinate (Au) at (-0.5,1);
            \coordinate (Ad) at (-0.5,-1);
            \coordinate (Bu) at (0.5,1);
            \coordinate (Bd) at (0.5,-1);
            \draw[thick] (Ad) -- (Bu);
            \draw[thick] (Bd) -- (Au);
        \end{tikzpicture}
        +
        \begin{tikzpicture}[baseline={([yshift=-.5ex]current bounding box.center)}, scale=0.5]
            \coordinate (Au) at (-0.5,-0.2);
            \coordinate (Ad) at (-0.5,-1);
            \coordinate (Bu) at (0.5,-0.2);
            \coordinate (Bd) at (0.5,-1);
            \coordinate (Cu) at (-0.5,1);
            \coordinate (Cd) at (-0.5,0.2);
            \coordinate (Du) at (0.5,1);
            \coordinate (Dd) at (0.5,0.2);
            \draw[thick, rounded corners=2mm] (Ad) -- (Au) -- (Bu) -- (Bd);
            \draw[thick, rounded corners=2mm] (Cu) -- (Cd) -- (Dd) -- (Du);
        \end{tikzpicture}
        = 0,
    \ee
    making strand calculus topologically invariant\footnote{
        In particular, the binor identity~\eqref{eq:binor identity} allows one to detangle braids:
        \bea
            \vcenter{\hbox{\includegraphics[width=0.04\textwidth]{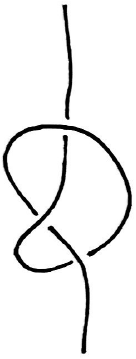}}} \, = \, - \, \vcenter{\hbox{\includegraphics[width=0.04\textwidth]{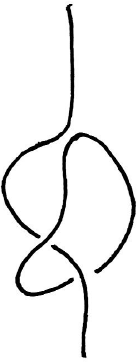}}} \, - \, \vcenter{\hbox{\includegraphics[width=0.04\textwidth]{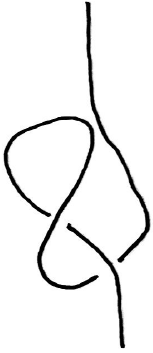}}} \, = \, \vcenter{\hbox{\includegraphics[width=0.04\textwidth]{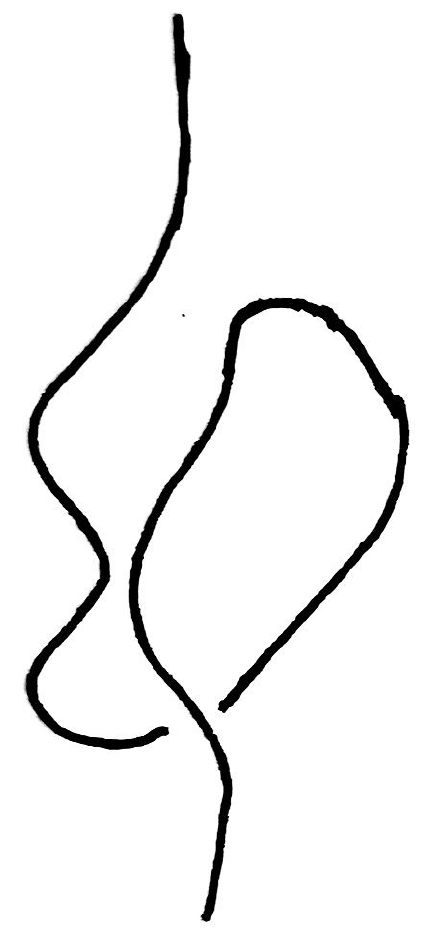}}} \, + \, \vcenter{\hbox{\includegraphics[width=0.04\textwidth]{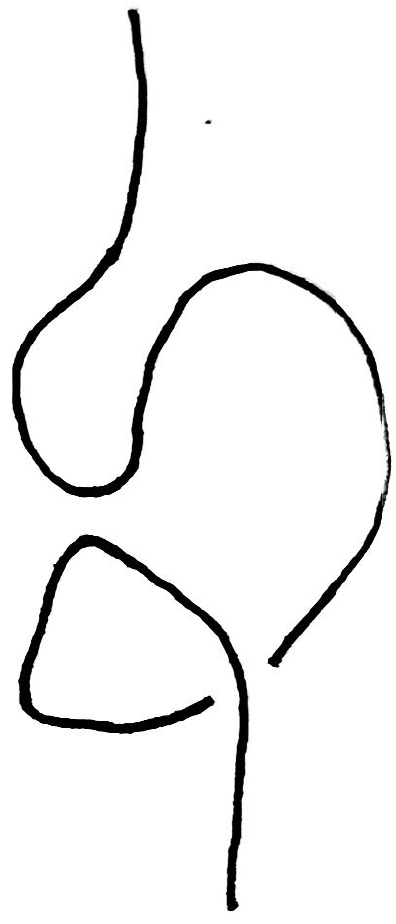}}} \, - \, \vcenter{\hbox{\includegraphics[width=0.04\textwidth]{handdrawn141.pdf}}} \, = \, 
            \begin{tikzpicture}[baseline={([yshift=-.5ex]current bounding box.center)}, scale=0.8]
                \coordinate (A) at (0,0);
                \coordinate (B) at (0,2);
                \draw (A) -- (B);
            \end{tikzpicture}
        \eea
    }, and so representative of the logic of abstract binary relations
\end{theorem}
\begin{proof}
    See Appendix~\ref{appendix:proof tensors}\footnote{
    Kauffman identified the algebraic structure delivered by Theorem~\ref{theorem:tensor representation} as the specialisation of his bracket polynomial at $A = -1$, where the loop value $-A^2 - A^{-2}$ equals $-2$~\cite{KauffmanSpinnet1990}, and the associated recoupling theory at generic $A$ was developed systematically by Kauffman and Lins within the Temperley--Lieb category~\cite{KauffmanLins1994}. What the theorem proves is that these structures are uniquely derivable from the logic of relations.
    }. The general idea is to assign the most general tensors to strands with fixed orientation, and to require that nothing changes when strands are stretched, bent or moved across each other (including the three Reidemeister moves). These conditions are enough to fix all the coefficients needed to determine which tensors strands map to, the value $-2$ of the loop, and the binor identity.
\end{proof}

Theorem~\ref{theorem:tensor representation} thus equips the strand representation of the logic of relations with an algebraic structure inherited from two-dimensional tensor calculus. This diagrammatic route from purely topological demands to an algebraic structure is close in formalism to other diagram calculi related to quantum mechanics~\cite{Yutsis1962,abramsky2007categoricalsemanticsquantumprotocols,Cvitanovic_Birdtracks,Selinger_2010,Coecke_2011,Orus_tensornetworks2014}.

Accordingly, the pairing of two sets of $N$ objects becomes:
\be
    \begin{tikzpicture}[baseline={([yshift=-.5ex]current bounding box.center)}, scale=0.6]
        \coordinate (A) at (0,0);
        \coordinate (B) at (0,2);
        \draw[thick, dashed] (A) -- (B) node[at end, above] {\scriptsize $[N]$} node[at start, below] {\scriptsize $[N]$};
    \end{tikzpicture} 
    \;
    =
    \;
    \underbrace{
        \begin{tikzpicture}[baseline={([yshift=-.5ex]current bounding box.center)}, scale=0.6]
            \coordinate (Au) at (-0.6,1);
            \coordinate (Ad) at (-0.6,-1);
            \node at (0,.5) {\scriptsize $\ldots$};
            \coordinate (Du) at (0.6,1);
            \coordinate (Dd) at (0.6,-1);
            \coordinate (s1) at (0.8,0);
            \coordinate (s2) at (-0.8,0);
            \draw[thick] (Ad) -- (Au);
            \draw[thick] (Dd) -- (Du);
            \draw[thick] (s1) -- (s2);
        \end{tikzpicture}
        }_{N}
    \;
    =
    \;
    \begin{tikzpicture}[baseline={([yshift=-.5ex]current bounding box.center)}, scale=0.6]
            \coordinate (Au) at (-0.6,1);
            \coordinate (Ad) at (-0.6,-1);
            \node at (.2,0) {\scriptsize $\ldots$};
            \coordinate (Bu) at (-0.2,1);
            \coordinate (Bd) at (-0.2,-1);
            \coordinate (Du) at (0.6,1);
            \coordinate (Dd) at (0.6,-1);
            \coordinate (s1) at (0.8,0);
            \coordinate (s2) at (-0.8,0);
            \draw[thick] (Ad) -- (Au);
            \draw[thick] (Bd) -- (Bu);
            \draw[thick] (Dd) -- (Du);
        \end{tikzpicture}
    -
    \begin{tikzpicture}[baseline={([yshift=-.5ex]current bounding box.center)}, scale=0.6]
            \coordinate (Au) at (-0.6,1);
            \coordinate (Ad) at (-0.6,-1);
            \node at (.2,0) {\scriptsize $\ldots$};
            \coordinate (Bu) at (-0.2,1);
            \coordinate (Bd) at (-0.2,-1);
            \coordinate (Du) at (0.6,1);
            \coordinate (Dd) at (0.6,-1);
            \coordinate (s1) at (0.8,0);
            \coordinate (s2) at (-0.8,0);
            \draw[thick] (Ad) -- (Bu);
            \draw[thick] (Bd) -- (Au);
            \draw[thick] (Dd) -- (Du);
        \end{tikzpicture}
    +\ldots
    \;
    =
    \;
    \sum_{\tau\in S_N}\delta_a^{\tau(c)}\cdots\delta_b^{\tau(d)}.
\ee

From now on, we will denote a pairing between two sets of objects as a single solid edge labelled by a half-integer, called the \textit{unit}:
\be
    \begin{tikzpicture}[baseline={([yshift=-.5ex]current bounding box.center)}, scale=0.6]
        \coordinate (A) at (0,0);
        \coordinate (B) at (0,2);
        \draw[thick, dashed] (A) -- (B) node[at end, above] {\scriptsize $[2N]$} node[at start, below] {\scriptsize $[2N]$};
    \end{tikzpicture}
    =
    \begin{tikzpicture}[baseline={([yshift=-1.7ex]current bounding box.center)}, scale=0.6]
        \coordinate (A) at (0,0);
        \coordinate (B) at (0,2);
        \draw[thick] (A) -- (B) node[at end, above] {\scriptsize $N$};
    \end{tikzpicture}. 
\ee
The $N$-unit is called a \textit{spin-network edge of unit $N$}. A $\frac{1}{2}$-unit, or half-unit, is thus equivalent to a single strand and is also drawn as an unlabelled solid line.
The term \emph{unit} (first used by Penrose) is used in place of the more familiar ``spin'' to emphasise that no physical content is presupposed at this stage: the label $N$ is a purely combinatorial bookkeeping device, recording how many strands are bundled into a single edge, labelled by a half-integer to keep the notation analogous to other works on the topic.

Recall that Theorem~\ref{theorem:tensor representation} specifies that the logic of relations maps to a single \textit{positive}-dimensional tensor system. This leads us to write the following:
\begin{corollary}[to Theorem~\ref{theorem:tensor representation}]\label{corollary: binor representation}
    Lifting the requirement to fix an orientation of a strand representation, we can map:
    \be
        \begin{tikzpicture}[baseline={([yshift=-.5ex]current bounding box.center)}, scale=0.4]
            \coordinate (Au) at (0,1);
            \coordinate (Ad) at (0,-1);
            \draw[thick] (Ad) -- (Au) node [at start, below] {\scriptsize $\alpha$}  node [at end, above] {\scriptsize $\beta$};
        \end{tikzpicture}
        = \delta_{\alpha,\beta} 
        = \delta_{\beta,\alpha} 
        = \text{all continuous deformations of }
        \begin{tikzpicture}[baseline={([yshift=-.5ex]current bounding box.center)}, scale=0.4]
            \coordinate (Au) at (0,1);
            \coordinate (Ad) at (0,-1);
            \draw[thick] (Ad) -- (Au) node [at start, below] {\scriptsize $\alpha$}  node [at end, above] {\scriptsize $\beta$};
        \end{tikzpicture}
    \ee
    and
    \be
        \begin{tikzpicture}[baseline={([yshift=-.5ex]current bounding box.center)}, scale=.6]
            \draw [thick] (0, 0) -- (1,1);
            \draw [thick] (1, 0) -- (0,1);
            \node at (0,0) [below] {\scriptsize $\alpha$};
            \node at (0,1) [above] {\scriptsize $\mu$};
            \node at (1,0) [below] {\scriptsize $\beta$};
            \node at (1,1) [above] {\scriptsize $\nu$};
        \end{tikzpicture}
        = \delta_{\alpha,\nu}\delta_{\beta,\mu},
    \ee
    where Eq.~\eqref{eq:loop value} makes $\delta_{\alpha,\beta}$ a tensor of dimension $-2$, called a \textbf{binor}\footnote{
        From now on, deltas with Greek indices will be used to denote binors.
    }.
\end{corollary}

Lifting the choice of orientation implies that a vertical strand, a cup, and a cap all map to the same binor; in particular, the $c$ constant appearing in Eq.~\eqref{eq:mapping strands to tensors} is irrelevant. Moreover, even without passing to binors, every calculation involving the full contraction of indices in a tensor representation of strands has its $c$ constants cancel; we therefore set $c=1$ henceforth, without loss of generality.
Binors are an instance of what Penrose called \textit{abstract tensors}~\cite{Penrose:1956phd,PenroseChapter31,Penrose:AppNegTens}: they generalise the notion of a tensor by abstracting the notion of an index (represented by a natural number) to that of a label, which can be any scalar, including a complex one. In this case, a tensor marked with a specific label is no longer understood as a ``component'' of the tensor, but as an object living in its own space: the whole abstract tensor (which could have many labels) is a tensor product of those spaces. Consequently, the trace of the binor $\delta$ no longer matches the dimension of the ambient vector space, and may in particular take any value.
The $\frac{N}{2}$-unit is represented as:
\be
    \begin{tikzpicture}[baseline={([yshift=-2.2ex]current bounding box.center)}, scale=0.6]
        \coordinate (A) at (0,0);
        \coordinate (B) at (0,2);
        \draw[thick] (A) -- (B) node[at end, above] {\scriptsize $\frac{N}{2}$};
    \end{tikzpicture} = 
    \underbrace{
        \begin{tikzpicture}[baseline={([yshift=-.5ex]current bounding box.center)}, scale=0.6]
            \coordinate (Au) at (-0.6,1);
            \coordinate (Ad) at (-0.6,-1);
            \node at (0,.5) {\scriptsize $\ldots$};
            \coordinate (Du) at (0.6,1);
            \coordinate (Dd) at (0.6,-1);
            \coordinate (s1) at (0.8,0);
            \coordinate (s2) at (-0.8,0);
            \draw[thick] (Ad) -- (Au);
            \draw[thick] (Dd) -- (Du);
            \draw[thick] (s1) -- (s2);
        \end{tikzpicture}
        }_{N}
     = \abs{\begin{array}{ccccc}
        \delta_{\mu,\alpha} & \q & \ldots & \q & \delta_{\mu,\beta} \\
        \q & \q & \q & \q & \q \\
        \ldots & \q & \ldots & \q & \ldots \\
        \q & \q & \q & \q & \q \\
        \delta_{\nu,\alpha} & \q & \ldots & \q & \delta_{\nu,\beta}
     \end{array}} = \sum_{\tau\in S_N}\operatorname{sgn}(\tau)\delta_{\alpha,{\tau(\mu)}}\cdots\delta_{\beta,{\tau(\nu)}}:= \delta_{\mu\ldots\nu,\alpha\ldots\beta},
\ee
where $\abs{T}$ denotes the determinant of a matrix $T$.

Now consider the case when three sets of abstract objects meet, say $[N]$, $[M]$ and $[P]$. What conditions must be satisfied for all objects to be paired? Suppose $[N]$ and $[M]$ are known. The requirement that objects in the sets be \textit{paired} naturally imposes that the total number of objects be even, i.e.
\be\label{eq: spin recoupling rule 1}
    N+M+P=2n, \text{ for some }n\in\mathbb{N}.
\ee
The fact that \textit{all} objects need to be paired imposes that the minimal value of $P$ is obtained, assuming without loss of generality $M\leq N$, when all $M$ objects pair with those in $[N]$; the maximal value of $P$ is obtained when no object from $[M]$ or $[N]$ pairs with an object from the other set, all of them instead pairing with objects of $[P]$. This reads
\be\label{eq: spin recoupling rule 2}
    \abs{N-M}\leq P\leq N+M.
\ee
These two rules, which hold for $M$, $N$, and $P$, turn out to be the recoupling rules for the spins (here $\frac{M}{2}$, $\frac{N}{2}$, and $\frac{P}{2}$) labelling $\SU(2)$ irreducible representations.

When the objects of three such sets are paired, $u_{MN}=(M+N-P)/2$ relations are formed between $[M]$ and $[N]$, $u_{MP}=(M-N+P)/2$ between $[M]$ and $[P]$, and $u_{NP}=(-M+N+P)/2$ between $[N]$ and $[P]$. The specific choice of which objects from $[M]$, $[N]$ and $[P]$ form these subsets is made irrelevant by the absence of ordering in how relations are formed (as manifested in the antisymmetrisation). Selecting a subset of $[M]$, say $[u_{MN}]$, and pairing it with the corresponding subset $[u_{MN}]$ of $[N]$ introduces a redundancy in both the strand and tensorial representations, since the same subset is antisymmetrised twice. Proper normalisation is therefore required, giving
\be\label{eq:strandvertex}
    \begin{tikzpicture}[baseline={([yshift=-.5ex]current bounding box.center)}, scale=0.5]
        \coordinate (O) at (0,0);
        \coordinate (A) at (-2,1);
        \coordinate (B) at (2,1);
        \coordinate (C) at (0,-2);
        \draw[thick, dashed] (O) -- (B) node[at end, above] {\scriptsize $[P]$};
        \draw[thick, dashed] (O) -- (A) node[at end, above] {\scriptsize $[M]$};
        \draw[thick, dashed] (O) -- (C) node[at end, below] {\scriptsize $[N]$};
    \end{tikzpicture} 
    =
    \begin{tikzpicture}[baseline={([yshift=-.5ex]current bounding box.center)}, scale=0.5]
        \coordinate (O) at (0,0);
        \coordinate (A) at (-2,1);
        \coordinate (B) at (2,1);
        \coordinate (C) at (0,-2);
        \draw[thick] (O) -- (B) node[at end, above] {\scriptsize $\frac{P}{2}$};
        \draw[thick] (O) -- (A) node[at end, above] {\scriptsize $\frac{M}{2}$};
        \draw[thick] (O) -- (C) node[at end, below] {\scriptsize $\frac{N}{2}$};
    \end{tikzpicture} 
    =
    A_{v_{\frac{M}{2}\frac{N}{2}\frac{P}{2}}}
    \begin{tikzpicture}[baseline={([yshift=-.5ex]current bounding box.center)}, scale=0.8, thick]
        \draw (-1.486,0.627) -- (-0.7,0.173) arc[start angle=60, end angle=0, radius=1] -- (-0.2,-1.6);
        \draw (-1.586,0.454) -- (-0.8,0) arc[start angle=60, end angle=0, radius=0.8] -- (-0.4,-1.6);
        \draw (-1.686,0.28) -- (-0.9,-0.173) arc[start angle=60, end angle=0, radius=0.6] -- (-0.6,-1.6);
        \draw (-1.286,0.973) -- (-0.5,0.52) arc[start angle=-120, end angle=-60, radius=1] -- (1.286,0.973);
        \draw (-1.186,1.146) -- (-0.4,0.693) arc[start angle=-120, end angle=-60, radius=0.8] -- (1.186,1.146);
        \draw (0.2,-1.6) -- (0.2,-0.693) arc[start angle=180, end angle=120, radius=1] -- (1.486,0.627);
        \draw (-0.73,-1.2) -- (0.33,-1.2);
        \draw (-0.774,1.059) -- (-1.404,-0.032);
        \draw (1.204,0.314) -- (0.774,1.059);
        \fill (-0.1,-1.4) circle[radius=0.022]; \fill (0,-1.4) circle[radius=0.022]; \fill (0.1,-1.4) circle[radius=0.022];
        \fill (-1.162,0.787) circle[radius=0.022]; \fill (-1.212,0.7) circle[radius=0.022]; \fill (-1.262,0.613) circle[radius=0.022];
        \fill (1.262,0.613) circle[radius=0.022]; \fill (1.212,0.7) circle[radius=0.022]; \fill (1.162,0.787) circle[radius=0.022];
        \node[anchor=90, inner sep=1pt] at (-0.2,-1.66) {\scriptsize $N$};
        \node[anchor=330, inner sep=1pt] at (-1.488,0.743) {\scriptsize $M$};
        \node[anchor=210, inner sep=1pt] at (1.388,0.917) {\scriptsize $P$};
    \end{tikzpicture},
\ee
where
\be
    A_{v_{\frac{M}{2}\frac{N}{2}\frac{P}{2}}} := \frac{1}{\frac{M+N-P}{2}!\frac{M-N+P}{2}!\frac{-M+N+P}{2}!}.
\ee
This pairing of three sets is called a \textit{vertex} and is the basis of spin-networks.

Note that changing the orientation (or the chirality) of a vertex only produces a sign. Indeed,
\bea
    \begin{tikzpicture}[baseline={([yshift=-.5ex]current bounding box.center)}, scale=.5]
        \coordinate (O) at (0,0);
        \coordinate (A) at (-2,1);
        \coordinate (B) at (2,1);
        \coordinate (C) at (0,-2);
        \draw[thick] (O) -- (B) node[at end, above] {\scriptsize $P$};
        \draw[thick] (O) -- (A) node[at end, above] {\scriptsize $M$};
        \draw[thick] (O) -- (C) node[at end, below] {\scriptsize $N$};
    \end{tikzpicture} 
    & = 
    A_{v_{MNP}} 
    \begin{tikzpicture}[baseline={([yshift=-.5ex]current bounding box.center)}, scale=0.7, thick]
        \draw (-1.636,0.367) -- (-0.85,-0.087) arc[start angle=60, end angle=0, radius=0.7] -- (-0.5,-1.6);
        \draw (-1.436,0.713) -- (-0.65,0.26) arc[start angle=60, end angle=0, radius=1.1] -- (-0.1,-1.6);
        \draw (0.5,-1.6) -- (0.5,-0.693) arc[start angle=180, end angle=120, radius=0.7] -- (1.636,0.367);
        \draw (0.1,-1.6) -- (0.1,-0.693) arc[start angle=180, end angle=120, radius=1.1] -- (1.436,0.713);
        \draw (-1.136,1.233) -- (-0.35,0.779) arc[start angle=-120, end angle=-60, radius=0.7] -- (1.136,1.233);
        \draw (-1.336,0.887) -- (-0.55,0.433) arc[start angle=-120, end angle=-60, radius=1.1] -- (1.336,0.887);
        \draw (-0.63,-1.2) -- (0.63,-1.2);
        \draw (-1.354,0.054) -- (-0.724,1.146);
        \draw (1.354,0.054) -- (0.724,1.146);
        \fill (-0.4,-1.4) circle[radius=0.022]; \fill (-0.3,-1.4) circle[radius=0.022]; \fill (-0.2,-1.4) circle[radius=0.022];
        \fill (0.2,-1.4) circle[radius=0.022]; \fill (0.3,-1.4) circle[radius=0.022]; \fill (0.4,-1.4) circle[radius=0.022];
        \fill (-1.412,0.354) circle[radius=0.022]; \fill (-1.362,0.44) circle[radius=0.022]; \fill (-1.312,0.527) circle[radius=0.022];
        \fill (-1.112,0.873) circle[radius=0.022]; \fill (-1.062,0.96) circle[radius=0.022]; \fill (-1.012,1.046) circle[radius=0.022];
        \fill (1.412,0.354) circle[radius=0.022]; \fill (1.362,0.44) circle[radius=0.022]; \fill (1.312,0.527) circle[radius=0.022];
        \fill (1.112,0.873) circle[radius=0.022]; \fill (1.062,0.96) circle[radius=0.022]; \fill (1.012,1.046) circle[radius=0.022];
        \node[anchor=north east, inner sep=1pt] at (0,-1.66) {\scriptsize $u_{MN}$};
        \node[anchor=north west, inner sep=1pt] at (0,-1.66) {\scriptsize $u_{NP}$};
        \node[left, inner sep=1pt] at (-1.536,0.54) {\scriptsize $u_{MN}$};
        \node[left, inner sep=1pt] at (-1.236,1.06) {\scriptsize $u_{MP}$};
        \node[right, inner sep=1pt] at (1.536,0.54) {\scriptsize $u_{NP}$};
        \node[right, inner sep=1pt] at (1.236,1.06) {\scriptsize $u_{MP}$};
    \end{tikzpicture}
    \\
    & = (-1)^{u_{MP}u_{NP}+u_{MN}u_{MP}} A_{v_{MNP}} 
    \begin{tikzpicture}[baseline={([yshift=-.5ex]current bounding box.center)}, scale=0.7, thick]
        \draw (-0.5,-1.6) -- (-0.5,0.231) arc[start angle=0, end angle=60, radius=0.3] -- (-1.336,0.887);
        \draw (-0.1,-1.6) -- (-0.1,0.231) arc[start angle=0, end angle=60, radius=0.7] -- (-1.136,1.233);
        \draw (0.5,-1.6) -- (0.5,0.231) arc[start angle=180, end angle=120, radius=0.3] -- (1.336,0.887);
        \draw (0.1,-1.6) -- (0.1,0.231) arc[start angle=180, end angle=120, radius=0.7] -- (1.136,1.233);
        \draw (-1.436,0.713) -- (-0.15,-0.029) arc[start angle=-120, end angle=-60, radius=0.3] -- (1.436,0.713);
        \draw (-1.636,0.367) -- (-0.35,-0.375) arc[start angle=-120, end angle=-60, radius=0.7] -- (1.636,0.367);
        \draw (-0.63,-1.2) -- (0.63,-1.2);
        \draw (-1.354,0.054) -- (-0.724,1.146);
        \draw (1.354,0.054) -- (0.724,1.146);
        \fill (-0.4,-1.4) circle[radius=0.022]; \fill (-0.3,-1.4) circle[radius=0.022]; \fill (-0.2,-1.4) circle[radius=0.022];
        \fill (0.2,-1.4) circle[radius=0.022]; \fill (0.3,-1.4) circle[radius=0.022]; \fill (0.4,-1.4) circle[radius=0.022];
        \fill (-1.412,0.354) circle[radius=0.022]; \fill (-1.362,0.44) circle[radius=0.022]; \fill (-1.312,0.527) circle[radius=0.022];
        \fill (-1.112,0.873) circle[radius=0.022]; \fill (-1.062,0.96) circle[radius=0.022]; \fill (-1.012,1.046) circle[radius=0.022];
        \fill (1.412,0.354) circle[radius=0.022]; \fill (1.362,0.44) circle[radius=0.022]; \fill (1.312,0.527) circle[radius=0.022];
        \fill (1.112,0.873) circle[radius=0.022]; \fill (1.062,0.96) circle[radius=0.022]; \fill (1.012,1.046) circle[radius=0.022];
        \node[anchor=north east, inner sep=1pt] at (0,-1.66) {\scriptsize $u_{MN}$};
        \node[anchor=north west, inner sep=1pt] at (0,-1.66) {\scriptsize $u_{NP}$};
        \node[left, inner sep=1pt] at (-1.536,0.54) {\scriptsize $u_{MP}$};
        \node[left, inner sep=1pt] at (-1.236,1.06) {\scriptsize $u_{MN}$};
        \node[right, inner sep=1pt] at (1.536,0.54) {\scriptsize $u_{MP}$};
        \node[right, inner sep=1pt] at (1.236,1.06) {\scriptsize $u_{NP}$};
    \end{tikzpicture}
    \\
    & = (-1)^{u_{MN}u_{NP}+u_{MP}u_{NP}+u_{MN}u_{MP}} A_{v_{MNP}} 
    \begin{tikzpicture}[baseline={([yshift=-.5ex]current bounding box.center)}, scale=0.7, thick]
        \draw (-1.636,0.367) -- (-0.85,-0.087) arc[start angle=60, end angle=0, radius=0.7] -- (-0.5,-1.6);
        \draw (-1.436,0.713) -- (-0.65,0.26) arc[start angle=60, end angle=0, radius=1.1] -- (-0.1,-1.6);
        \draw (0.5,-1.6) -- (0.5,-0.693) arc[start angle=180, end angle=120, radius=0.7] -- (1.636,0.367);
        \draw (0.1,-1.6) -- (0.1,-0.693) arc[start angle=180, end angle=120, radius=1.1] -- (1.436,0.713);
        \draw (-1.136,1.233) -- (-0.35,0.779) arc[start angle=-120, end angle=-60, radius=0.7] -- (1.136,1.233);
        \draw (-1.336,0.887) -- (-0.55,0.433) arc[start angle=-120, end angle=-60, radius=1.1] -- (1.336,0.887);
        \draw (-0.63,-1.2) -- (0.63,-1.2);
        \draw (-1.354,0.054) -- (-0.724,1.146);
        \draw (1.354,0.054) -- (0.724,1.146);
        \fill (-0.4,-1.4) circle[radius=0.022]; \fill (-0.3,-1.4) circle[radius=0.022]; \fill (-0.2,-1.4) circle[radius=0.022];
        \fill (0.2,-1.4) circle[radius=0.022]; \fill (0.3,-1.4) circle[radius=0.022]; \fill (0.4,-1.4) circle[radius=0.022];
        \fill (-1.412,0.354) circle[radius=0.022]; \fill (-1.362,0.44) circle[radius=0.022]; \fill (-1.312,0.527) circle[radius=0.022];
        \fill (-1.112,0.873) circle[radius=0.022]; \fill (-1.062,0.96) circle[radius=0.022]; \fill (-1.012,1.046) circle[radius=0.022];
        \fill (1.412,0.354) circle[radius=0.022]; \fill (1.362,0.44) circle[radius=0.022]; \fill (1.312,0.527) circle[radius=0.022];
        \fill (1.112,0.873) circle[radius=0.022]; \fill (1.062,0.96) circle[radius=0.022]; \fill (1.012,1.046) circle[radius=0.022];
        \node[anchor=north east, inner sep=1pt] at (0,-1.66) {\scriptsize $u_{NP}$};
        \node[anchor=north west, inner sep=1pt] at (0,-1.66) {\scriptsize $u_{MN}$};
        \node[left, inner sep=1pt] at (-1.536,0.54) {\scriptsize $u_{NP}$};
        \node[left, inner sep=1pt] at (-1.236,1.06) {\scriptsize $u_{MP}$};
        \node[right, inner sep=1pt] at (1.536,0.54) {\scriptsize $u_{MN}$};
        \node[right, inner sep=1pt] at (1.236,1.06) {\scriptsize $u_{MP}$};
    \end{tikzpicture}.
\eea
So, 
\be\label{chiralitychange}
    \begin{tikzpicture}[baseline={([yshift=-.5ex]current bounding box.center)}, scale=0.5]
        \coordinate (O) at (0,0);
        \coordinate (A) at (-2,1);
        \coordinate (B) at (2,1);
        \coordinate (C) at (0,-2);
        \draw[thick] (O) -- (B) node[at end, above] {\scriptsize $P$};
        \draw[thick] (O) -- (A) node[at end, above] {\scriptsize $M$};
        \draw[thick] (O) -- (C) node[at end, below] {\scriptsize $N$};
    \end{tikzpicture}     
    = \lambda^N_{PM}
    \begin{tikzpicture}[baseline={([yshift=-.5ex]current bounding box.center)}, scale=0.5]
        \coordinate (O) at (0,0);
        \coordinate (A) at (-2,1);
        \coordinate (B) at (2,1);
        \coordinate (C) at (0,-2);
        \draw[thick] (O) -- (B) node[at end, above] {\scriptsize $M$};
        \draw[thick] (O) -- (A) node[at end, above] {\scriptsize $P$};
        \draw[thick] (O) -- (C) node[at end, below] {\scriptsize $N$};
    \end{tikzpicture}, \qquad \text{with } \lambda^N_{PM}=(-1)^{-M^2-N^2-P^2+2(MN+MP+NP)}.
\ee

A final notational rule follows from the observation that connecting two vertices $v_{MNP}$ and $v_{PQR}$ as
\be
    \begin{tikzpicture}[baseline={([yshift=-.5ex]current bounding box.center)}, scale=0.5]
        \coordinate (O) at (0,0);
        \coordinate (A) at (-2,1);
        \coordinate (B) at (2,1);
        \coordinate (C) at (0,-2);
        \coordinate (D) at (1.6,1.8);
        \coordinate (E) at (2.7,0.3);
        \draw[thick] (O) -- (B) node[midway, below] {\scriptsize $P$};
        \draw[thick] (O) -- (A) node[at end, above] {\scriptsize $M$};
        \draw[thick] (O) -- (C) node[at end, below] {\scriptsize $N$};
        \draw[thick] (B) -- (E) node[at end, below] {\scriptsize $Q$};
        \draw[thick] (B) -- (D) node[at end, above] {\scriptsize $R$};
    \end{tikzpicture}    
    \q = \q A_{v_{MNP}}A_{v_{PQR}} 
    \begin{tikzpicture}[baseline={([yshift=-.5ex]current bounding box.center)}, scale=0.5]
        \draw[thick] (-1.286,0.973) -- (-0.5,0.52) arc[start angle=-120, end angle=-60, radius=1] -- (1.505,1.1) arc[start angle=-60, end angle=0, radius=1] -- (2.005,2.4);
        \draw[thick] (-1.186,1.146) -- (-0.4,0.693) arc[start angle=-120, end angle=-60, radius=0.8] -- (1.405,1.273) arc[start angle=-60, end angle=0, radius=0.8] -- (1.805,2.4);
        \draw[thick] (-1.486,0.627) -- (-0.7,0.173) arc[start angle=60, end angle=0, radius=1] -- (-0.2,-1.6);
        \draw[thick] (-1.586,0.454) -- (-0.8,0) arc[start angle=60, end angle=0, radius=0.8] -- (-0.4,-1.6);
        \draw[thick] (-1.686,0.28) -- (-0.9,-0.173) arc[start angle=60, end angle=0, radius=0.6] -- (-0.6,-1.6);
        \draw[thick] (0.2,-1.6) -- (0.2,-0.693) arc[start angle=180, end angle=120, radius=1] -- (1.605,0.696) arc[start angle=120, end angle=60, radius=1] -- (3.031,0.45);
        \draw[thick] (-0.774,1.059) -- (-1.404,-0.032);
        \draw[thick] (-0.73,-1.2) -- (0.33,-1.2);
        \draw[thick] (0.858,0.114) -- (0.428,0.859);
        \draw[thick] (1.377,0.414) -- (0.947,1.159);
        \draw[thick] (2.135,2.1) -- (1.675,2.1);
        \fill (-1.162,0.787) circle[radius=0.022]; \fill (-1.212,0.7) circle[radius=0.022]; \fill (-1.262,0.613) circle[radius=0.022];
        \fill (-0.1,-1.4) circle[radius=0.022]; \fill (0,-1.4) circle[radius=0.022]; \fill (0.1,-1.4) circle[radius=0.022];
        \fill (1.003,0.463) circle[radius=0.022]; \fill (0.953,0.55) circle[radius=0.022]; \fill (0.903,0.637) circle[radius=0.022];
        \node[anchor=330, inner sep=1pt] at (-1.488,0.743) {\scriptsize $2M$};
        \node[anchor=90, inner sep=1pt] at (-0.2,-1.66) {\scriptsize $2N$};
        \node[anchor=270, inner sep=1pt] at (1.905,2.46) {\scriptsize $2R$};
        \node[anchor=150, inner sep=1pt] at (3.083,0.42) {\scriptsize $2Q$};
        \node[anchor=120, inner sep=1pt] at (1.113,0.273) {\scriptsize $2P$};
    \end{tikzpicture}
\ee
again introduces redundancy, since the $2P$ strands are antisymmetrised twice. The internal edge must accordingly be normalised as
\be\label{eq:closed edge normalisation}
   \begin{tikzpicture}[baseline={([yshift=-.5ex]current bounding box.center)}, scale=0.5]
        \coordinate (A)   at (-1.5,2);
        \coordinate (B)   at (-1.5,-2);
        \coordinate (C)   at (1.5,2);
        \coordinate (D)   at (1.5,-2);
        \coordinate (O)   at (0,0);
        \coordinate (OAC) at ($(O)!.333!(A)!.333!(C)$) {};
        \coordinate (OBD) at ($(O)!.333!(B)!.333!(D)$) {};
        \draw[thick, dotted]   (A) -- (OAC);
        \draw[thick, dotted]   (B) -- (OBD);
        \draw[thick, dotted]   (C) -- (OAC);
        \draw[thick, dotted]   (D) -- (OBD);
        \draw[thick] (OAC) -- (OBD) node[midway, right] {\scriptsize $N$}; 
    \end{tikzpicture}
    \q = \q
    \frac{1}{(2N)!} \q
    \begin{tikzpicture}[baseline={([yshift=-.5ex]current bounding box.center)}, scale=0.5]
        \draw[thick] (0,1.1) -- (0,-1.1);
        \draw[thick] (0.2,1.1) -- (0.2,-1.1);
        \draw[thick] (0.4,1.1) -- (0.4,-1.1);
        \draw[thick] (0.8,1.1) -- (0.8,-1.1);
        \draw[thick] (-0.13,0.8) -- (0.93,0.8);
        \draw[thick] (-0.13,-0.8) -- (0.93,-0.8);
        \fill (0.5,0.6) circle[radius=0.022]; \fill (0.6,0.6) circle[radius=0.022]; \fill (0.7,0.6) circle[radius=0.022];
        \fill (0.5,-0.6) circle[radius=0.022]; \fill (0.6,-0.6) circle[radius=0.022]; \fill (0.7,-0.6) circle[radius=0.022];
        \node[anchor=180, inner sep=1pt] at (0.96,0) {\scriptsize $2N$};
        \draw[thick, dashed] (0,1.1) arc[start angle=0, end angle=90, radius=0.35] -- (-1.05,1.45);
        \draw[thick, dashed] (0.2,1.1) arc[start angle=0, end angle=90, radius=0.55] -- (-1.05,1.65);
        \draw[thick, dashed] (0.4,1.1) arc[start angle=0, end angle=90, radius=0.75] -- (-1.05,1.85);
        \draw[thick, dashed] (0.8,1.1) arc[start angle=180, end angle=90, radius=0.75] -- (2.15,1.85);
        \draw[thick, dashed] (0,-1.1) arc[start angle=0, end angle=-90, radius=0.35] -- (-1.05,-1.45);
        \draw[thick, dashed] (0.2,-1.1) arc[start angle=0, end angle=-90, radius=0.55] -- (-1.05,-1.65);
        \draw[thick, dashed] (0.4,-1.1) arc[start angle=0, end angle=-90, radius=0.75] -- (-1.05,-1.85);
        \draw[thick, dashed] (0.8,-1.1) arc[start angle=180, end angle=270, radius=0.75] -- (2.15,-1.85);
    \end{tikzpicture},
\ee
where the dotted lines denote that other strands or edges meet the $N$-unit at its ends. Thus, whenever a strand network contains a double antisymmetrisation of the same set of strands, the network must be normalised accordingly. Any edge incident to a non-empty vertex at both ends must be normalised in this way.

\begin{remark}
    One can now build a whole network by contracting these vertices. Note, however, that no matter how complex such a network is, it can still ultimately be understood as a complicated way of relating the objects associated with its open ends to each other. Indeed, if we denote the open ends of such a network as $M, N,\ldots, P$, the network still stands as a pairing between the elements in the set of sets $\{[2M],[2N],\ldots,[2P]\}$.
\end{remark}

\subsection{Counting}\label{section: Counting}
 
Recall that, by Eq.~\eqref{eq:loop value}, a strand loop (i.e.\ an object in relation to other objects that ultimately link back to the original) maps to the signed integer $-2$.
From this, one can construct a general mapping from spin-networks to $\mathbb{Z}$, forming the basis of what will be called \textit{counting}. 
\begin{definition}
    Let $\omega$ denote a closed spin-network, i.e.\ a spin-network with no open ends. Expand each vertex of $\omega$ into its strand decomposition following Eq.~\eqref{eq:strandvertex}, and normalise it properly using Eq.~\eqref{eq:closed edge normalisation}. As $\omega$ is closed, the expansion into strands will result in a graph composed only of loops. The resulting expression is thus a signed sum of products of loops. The \textit{value} of $\omega$ is defined by mapping each loop in this decomposition to $-2$. This reads
    \be
        \textup{value}(\omega) = \prod_vA_v
        \sum_c(-1)^{\#\text{ crossings in }c}(-2)^{\#\text{ loops formed in }c} \;\in\;\mathbb{Z}
    \ee
    where $v$ runs over all vertices and $c$ runs over all strand configurations of $\omega$. This is equivalently expressed as a complete contraction of the binor or tensor indices of the closed spin-network, normalised to avoid over-counting. All representations yield the same value.
\end{definition}
The following definition yields a procedure for closing any spin-network and for mapping its closure to a non-negative integer via the value. 
\begin{definition}
    Let $\omega$ be any spin-network. Let $\omega_\#\omega$ denote the closed spin-network obtained by taking two copies of $\omega$ and gluing them along their open ends.
    The \textit{norm} $\norm{\omega}$ of $\omega$ is defined as
    \be\label{normspin}
        \norm{\omega} = \abs{\textup{value}(\omega_\#\omega)} \;\in\;\mathbb{N}
    \ee
\end{definition}
\begin{example}
    To illustrate these definitions, consider a spin-network composed of a single vertex and three 1-units attached to it. To compute the norm, one first glues a copy of the spin-network along its open ends:
    \be 
        \vertex{1}{1}{1} \overset{\substack{\text{copy}\\ \& \\ \text{glue}}}{\relbar\joinrel\relbar\joinrel\longrightarrow} 
        \begin{tikzpicture}[baseline={([yshift=-.5ex]current bounding box.center)}, scale=0.5, thick]
            \draw (-1,0) -- (-1,0.55) .. controls (-1,0.9) and (-0.6,1.05) .. (0,1.05) .. controls (0.6,1.05) and (1,0.9) .. (1,0.55) -- (1,0);
            \draw (-1,0) .. controls (-1.45,-0.35) and (-1.95,-0.85) .. (-1.4,-1.02) .. controls (-0.8,-1.18) and (0.55,-0.45) .. (1,0);
            \draw (1,0) .. controls (1.45,-0.35) and (1.95,-0.85) .. (1.4,-1.02) .. controls (0.8,-1.18) and (-0.55,-0.45) .. (-1,0);
            \node at (-1.25,0.6) {\scriptsize $1$}; \node at (1.25,0.6) {\scriptsize $1$};
            \node at (-1.65,-0.25) {\scriptsize $1$}; \node at (-0.45,-0.1) {\scriptsize $1$};
            \node at (0.4,-0.1) {\scriptsize $1$}; \node at (1.65,-0.25) {\scriptsize $1$};
        \end{tikzpicture}
        .
    \ee
    One then rewrites it in strand form:
    \be 
        \operatorname{value}\l(
        \begin{tikzpicture}[baseline={([yshift=-.5ex]current bounding box.center)}, scale=0.5, thick]
            \draw (-1,0) -- (-1,0.55) .. controls (-1,0.9) and (-0.6,1.05) .. (0,1.05) .. controls (0.6,1.05) and (1,0.9) .. (1,0.55) -- (1,0);
            \draw (-1,0) .. controls (-1.45,-0.35) and (-1.95,-0.85) .. (-1.4,-1.02) .. controls (-0.8,-1.18) and (0.55,-0.45) .. (1,0);
            \draw (1,0) .. controls (1.45,-0.35) and (1.95,-0.85) .. (1.4,-1.02) .. controls (0.8,-1.18) and (-0.55,-0.45) .. (-1,0);
            \node at (-1.25,0.6) {\scriptsize $1$}; \node at (1.25,0.6) {\scriptsize $1$};
            \node at (-1.65,-0.25) {\scriptsize $1$}; \node at (-0.45,-0.1) {\scriptsize $1$};
            \node at (0.4,-0.1) {\scriptsize $1$}; \node at (1.65,-0.25) {\scriptsize $1$};
        \end{tikzpicture}
        \r) = \lambda^1_{11}\operatorname{value}\l(\thetanet{1}{1}{1}\r).
    \ee
    Using that $A_{v_{111}}=1$ and the following value:
    \bea
        \operatorname{value}\l(
            \begin{tikzpicture}[baseline={([yshift=-.5ex]current bounding box.center)}, scale=.4]
                \draw[thick] (0,0) circle[radius=1.5];
                \draw[thick] (0.779,0.21) arc[start angle=-90, end angle=27.769, radius=0.2] arc[start angle=27.769, end angle=152.231, radius=1.08] arc[start angle=152.231, end angle=270, radius=0.2] -- (0.779,0.21);
                \draw[thick] (0.779,-0.21) arc[start angle=90, end angle=-27.769, radius=0.2] arc[start angle=-27.769, end angle=-152.231, radius=1.08] arc[start angle=-152.231, end angle=-270, radius=0.2] -- (0.779,-0.21);
                \draw[thick] (0,1.67) -- (0,0.91);
                \draw[thick] (0,0.38) -- (0,-0.38);
                \draw[thick] (0,-1.67) -- (0,-0.91);
            \end{tikzpicture}
        \r) & = \operatorname{value}
        \l( 
            \begin{tikzpicture}[baseline={([yshift=-.5ex]current bounding box.center)}, scale=.4]
                \draw[thick] (0,0) circle[radius=1.5];
                \draw[thick] (0.779,0.21) arc[start angle=-90, end angle=27.769, radius=0.2] arc[start angle=27.769, end angle=152.231, radius=1.08] arc[start angle=152.231, end angle=270, radius=0.2] -- (0.779,0.21);
                \draw[thick] (0.779,-0.21) arc[start angle=90, end angle=-27.769, radius=0.2] arc[start angle=-27.769, end angle=-152.231, radius=1.08] arc[start angle=-152.231, end angle=-270, radius=0.2] -- (0.779,-0.21);
            \end{tikzpicture}
            - 
            \begin{tikzpicture}[baseline={([yshift=-.5ex]current bounding box.center)}, scale=.4]
                \draw[thick] (0.839,-1.244) arc[start angle=304, end angle=596, radius=1.5];
                \draw[thick] (0.779,0.21) arc[start angle=-90, end angle=27.769, radius=0.2] arc[start angle=27.769, end angle=152.231, radius=1.08] arc[start angle=152.231, end angle=270, radius=0.2] -- (0.779,0.21);
                \draw[thick] (0.779,-0.21) arc[start angle=90, end angle=-27.769, radius=0.2] arc[start angle=-27.769, end angle=-56, radius=1.08];
                \draw[thick] (-0.604,-0.895) arc[start angle=-124, end angle=-152.231, radius=1.08] arc[start angle=-152.231, end angle=-270, radius=0.2] -- (0.779,-0.21);
                \draw[thick] (-0.839,-1.244) .. controls (-0.408,-1.534) and (0.173,-1.186) .. (0.604,-0.895);
                \draw[thick] (-0.604,-0.895) .. controls (-0.173,-1.186) and (0.408,-1.534) .. (0.839,-1.244);
            \end{tikzpicture}
            - 
            \begin{tikzpicture}[baseline={([yshift=-.5ex]current bounding box.center)}, scale=.4]
                \draw[thick] (0,0) circle[radius=1.5];
                \draw[thick] (0.831,0.21) arc[start angle=-75.815, end angle=27.321, radius=0.2] arc[start angle=27.321, end angle=152.679, radius=1.08] arc[start angle=152.679, end angle=255.815, radius=0.2];
                \draw[thick] (0.831,-0.21) arc[start angle=75.815, end angle=-27.321, radius=0.2] arc[start angle=-27.321, end angle=-152.679, radius=1.08] arc[start angle=-152.679, end angle=-255.815, radius=0.2];
                \draw[thick] (-0.831,0.21) -- (0.831,-0.21);
                \draw[thick] (-0.831,-0.21) -- (0.831,0.21);
            \end{tikzpicture}         
            + 
            \begin{tikzpicture}[baseline={([yshift=-.5ex]current bounding box.center)}, scale=.4]
                \draw[thick] (0.839,-1.244) arc[start angle=304, end angle=596, radius=1.5];
                \draw[thick] (0.831,0.21) arc[start angle=-75.815, end angle=27.321, radius=0.2] arc[start angle=27.321, end angle=152.679, radius=1.08] arc[start angle=152.679, end angle=255.815, radius=0.2];
                \draw[thick] (0.831,-0.21) arc[start angle=75.815, end angle=-27.321, radius=0.2] arc[start angle=-27.321, end angle=-56, radius=1.08];
                \draw[thick] (-0.604,-0.895) arc[start angle=-124, end angle=-152.679, radius=1.08] arc[start angle=-152.679, end angle=-255.815, radius=0.2];
                \draw[thick] (-0.831,0.21) -- (0.831,-0.21);
                \draw[thick] (-0.831,-0.21) -- (0.831,0.21);
                \draw[thick] (-0.839,-1.244) .. controls (-0.408,-1.534) and (0.173,-1.186) .. (0.604,-0.895);
                \draw[thick] (-0.604,-0.895) .. controls (-0.173,-1.186) and (0.408,-1.534) .. (0.839,-1.244);
            \end{tikzpicture}          
            -  
            \begin{tikzpicture}[baseline={([yshift=-.5ex]current bounding box.center)}, scale=.4]
                \draw[thick] (-0.839,1.244) arc[start angle=124, end angle=416, radius=1.5];
                \draw[thick] (0.779,0.21) arc[start angle=-90, end angle=27.769, radius=0.2] arc[start angle=27.769, end angle=56, radius=1.08];
                \draw[thick] (-0.604,0.895) arc[start angle=124, end angle=152.231, radius=1.08] arc[start angle=152.231, end angle=270, radius=0.2] -- (0.779,0.21);
                \draw[thick] (0.779,-0.21) arc[start angle=90, end angle=-27.769, radius=0.2] arc[start angle=-27.769, end angle=-152.231, radius=1.08] arc[start angle=-152.231, end angle=-270, radius=0.2] -- (0.779,-0.21);
                \draw[thick] (-0.604,0.895) .. controls (-0.173,1.186) and (0.408,1.534) .. (0.839,1.244);
                \draw[thick] (-0.839,1.244) .. controls (-0.408,1.534) and (0.173,1.186) .. (0.604,0.895);
            \end{tikzpicture}
            + 
            \begin{tikzpicture}[baseline={([yshift=-.5ex]current bounding box.center)}, scale=.4]
                \draw[thick] (-0.839,1.244) arc[start angle=124, end angle=236, radius=1.5];
                \draw[thick] (0.839,-1.244) arc[start angle=-56, end angle=56, radius=1.5];
                \draw[thick] (0.779,0.21) arc[start angle=-90, end angle=27.769, radius=0.2] arc[start angle=27.769, end angle=56, radius=1.08];
                \draw[thick] (-0.604,0.895) arc[start angle=124, end angle=152.231, radius=1.08] arc[start angle=152.231, end angle=270, radius=0.2] -- (0.779,0.21);
                \draw[thick] (0.779,-0.21) arc[start angle=90, end angle=-27.769, radius=0.2] arc[start angle=-27.769, end angle=-56, radius=1.08];
                \draw[thick] (-0.604,-0.895) arc[start angle=-124, end angle=-152.231, radius=1.08] arc[start angle=-152.231, end angle=-270, radius=0.2] -- (0.779,-0.21);
                \draw[thick] (-0.604,0.895) .. controls (-0.173,1.186) and (0.408,1.534) .. (0.839,1.244);
                \draw[thick] (-0.839,1.244) .. controls (-0.408,1.534) and (0.173,1.186) .. (0.604,0.895);
                \draw[thick] (-0.839,-1.244) .. controls (-0.408,-1.534) and (0.173,-1.186) .. (0.604,-0.895);
                \draw[thick] (-0.604,-0.895) .. controls (-0.173,-1.186) and (0.408,-1.534) .. (0.839,-1.244);
            \end{tikzpicture}           
            + 
            \begin{tikzpicture}[baseline={([yshift=-.5ex]current bounding box.center)}, scale=.4]
                \draw[thick] (-0.839,1.244) arc[start angle=124, end angle=416, radius=1.5];
                \draw[thick] (0.831,0.21) arc[start angle=-75.815, end angle=27.321, radius=0.2] arc[start angle=27.321, end angle=56, radius=1.08];
                \draw[thick] (-0.604,0.895) arc[start angle=124, end angle=152.679, radius=1.08] arc[start angle=152.679, end angle=255.815, radius=0.2];
                \draw[thick] (0.831,-0.21) arc[start angle=75.815, end angle=-27.321, radius=0.2] arc[start angle=-27.321, end angle=-152.679, radius=1.08] arc[start angle=-152.679, end angle=-255.815, radius=0.2];
                \draw[thick] (-0.831,0.21) -- (0.831,-0.21);
                \draw[thick] (-0.831,-0.21) -- (0.831,0.21);
                \draw[thick] (-0.604,0.895) .. controls (-0.173,1.186) and (0.408,1.534) .. (0.839,1.244);
                \draw[thick] (-0.839,1.244) .. controls (-0.408,1.534) and (0.173,1.186) .. (0.604,0.895);
            \end{tikzpicture}      
            - 
            \begin{tikzpicture}[baseline={([yshift=-.5ex]current bounding box.center)}, scale=.4]
                \draw[thick] (-0.839,1.244) arc[start angle=124, end angle=236, radius=1.5];
                \draw[thick] (0.839,-1.244) arc[start angle=-56, end angle=56, radius=1.5];
                \draw[thick] (0.831,0.21) arc[start angle=-75.815, end angle=27.321, radius=0.2] arc[start angle=27.321, end angle=56, radius=1.08];
                \draw[thick] (-0.604,0.895) arc[start angle=124, end angle=152.679, radius=1.08] arc[start angle=152.679, end angle=255.815, radius=0.2];
                \draw[thick] (0.831,-0.21) arc[start angle=75.815, end angle=-27.321, radius=0.2] arc[start angle=-27.321, end angle=-56, radius=1.08];
                \draw[thick] (-0.604,-0.895) arc[start angle=-124, end angle=-152.679, radius=1.08] arc[start angle=-152.679, end angle=-255.815, radius=0.2];
                \draw[thick] (-0.831,0.21) -- (0.831,-0.21);
                \draw[thick] (-0.831,-0.21) -- (0.831,0.21);
                \draw[thick] (-0.604,0.895) .. controls (-0.173,1.186) and (0.408,1.534) .. (0.839,1.244);
                \draw[thick] (-0.839,1.244) .. controls (-0.408,1.534) and (0.173,1.186) .. (0.604,0.895);
                \draw[thick] (-0.839,-1.244) .. controls (-0.408,-1.534) and (0.173,-1.186) .. (0.604,-0.895);
                \draw[thick] (-0.604,-0.895) .. controls (-0.173,-1.186) and (0.408,-1.534) .. (0.839,-1.244);
            \end{tikzpicture}
        \r) \\
        & = (-2)^3 - (-2)^2 - (-2)^2 + (-2) - (-2)^2 + (-2) + (-2) - (-2) \\
        & = -24,
    \eea
    one finds
    \be
        \norm{\vertex{1}{1}{1}} = 24.
    \ee
\end{example}
Appendix~\ref{appendix : Delta and Theta} generalises these results to give, respectively, the value of a $j$-unit loop and the value of a $(j,k,l)$ theta-graph:
\bea
    \Delta_j & = (-1)^{2j}(2j+1) = \operatorname{value}\l(
    \begin{tikzpicture}[baseline={([yshift=-10pt]current bounding box.center)}, scale=0.7, thick]
        \draw (0,0) circle[radius=0.8];
        \draw (0,0) circle[radius=1.2];
        \draw (0,0.67) -- (0,1.33);
        \fill (0.9,0) circle[radius=0.022]; \fill (1,0) circle[radius=0.022]; \fill (1.1,0) circle[radius=0.022];
        \node[anchor=south, inner sep=1pt] at (0,1.39) {\scriptsize $2j$};
    \end{tikzpicture}\r) \\
    \Theta(j,k,l) & = (-1)^{j+k+l}\frac{(j+k+l+1)!}{(j+k-l)!(j-k+l)!(-j+k+l)!} = \operatorname{value}\l(\,\thetanet{j}{k}{l}\,\r).
\eea
We now state a proposition that will be used in the proof of the main theorem (Theorem~\ref{theorem: SGT}):\begin{proposition}\label{prop:sign of the value}
    Let $\omega$ be any spin-network. Then
    \be
        \norm{\omega} = (-1)^r\operatorname{value}(\omega_\#\omega)\geq0,
    \ee
    where $\mathbb{N}\ni r=\sum_ij_i$ is the sum of the units of the open ends of $\omega$, which is 0 when the network is closed.
\end{proposition}
\begin{proof}
    Consider a tensor expression of $\omega$, denoted $\Phi^{a\ldots b}_{c\ldots d}$.
    Naively, the gluing of two copies of $\omega$ cannot be performed directly through a multiplication by another $\Phi$ and a contraction of indices: one must connect the strands by contracting the corresponding open ends with $\delta_a^b$'s, $\varepsilon^{ab}$'s, and $-\varepsilon_{ab}$'s. One way to avoid introducing such additional tensors is to instead ``rotate upside down'' the second copy and invert its orientation, making all covariant indices contravariant and vice versa. Place the inverted copy above $\omega$ so that its open ends face those of $\omega$.
    This inversion is equivalent to reversing the indices of the $\delta$'s and mapping each $\varepsilon^{ab}$ to $-\varepsilon_{ab}$ in the tensor expression. Since the $\delta$'s and $\varepsilon$'s in the bulk are contracted, their sign changes cancel; only the sign changes at the open ends contribute. Hence
    \be
        \Tilde{\Phi}_{a\dots b}^{c\ldots d} = (-1)^r\Phi^{a\ldots b}_{c\ldots d} \q \text{ and } \q \operatorname{sgn}\Tilde{\Phi}_{a\dots b}^{c\ldots d} = (-1)^r\operatorname{sgn}\Phi^{a\ldots b}_{c\ldots d},
    \ee
    where $r$ is half the number of indices in $\Phi$ or, equivalently, the sum of the unit labels of all open ends in $\omega$ (which is necessarily an integer).
    So, since $\operatorname{value}(\omega_\#\omega)=\alpha\,\Tilde{\Phi}_{a\dots b}^{c\ldots d}\Phi^{a\ldots b}_{c\ldots d}$ with $\alpha$ the normalisation (which is positive), we have
    \be
        \operatorname{value}(\omega_\#\omega) = (-1)^r\alpha\sum_{a\ldots bc\ldots d}{\Phi^{a\dots b}_{c\ldots d}}^2,
    \ee
    and the result follows.
\end{proof}
Expressing the spin-network norm in terms of tensors reveals that it equals the square of the Frobenius norm. As such, it comes with a corresponding inner product. Let $\omega_A$ and $\omega_B$ be spin-networks whose binor expressions have the same number $k$ of free indices. Then we can define
\begin{equation}
    \langle \omega_A,\omega_B\rangle \;=\; \operatorname{value}\l({\omega_A}_{\#}\omega_B\r),
\end{equation}
where $(-1)^r\langle\cdot,\cdot\rangle$ is symmetric, bilinear, integer-valued and positive definite, and satisfies
\begin{equation}
    \langle \omega_A,\omega_B\rangle
    =\frac{(-1)^r}{4}\left(\norm{\omega_A+\omega_B}-\norm{\omega_A-\omega_B}\right).
\end{equation}

\subsection{Proto-probabilities}\label{section: Probabilities}

Just as the spin-networks of this work do not involve spin in any fundamental sense, despite the name Penrose gave them, this section introduces quantities Penrose originally called ``probabilities'' that, unlike standard probabilities, cannot be operationally estimated from relative frequencies obtained over many repetitions under identical experimental conditions, since such conditions are fundamentally unavailable. 

The sense in which we nonetheless give them the name ``proto-probabilities'' will be established further in this section. The logic of relations has so far produced two aspects of the spin-network formalism: its counting and its $\SU(2)$-like recoupling structure. This section combines them to define the spin-network proto-probability rule.
Consider a general spin-network with open ends, two of which are denoted $X$ and $Y$. Contract this spin-network with a copy of itself, and apply the following projector, defined in Appendix~\ref{proj} (which essentially comes from regarding the two separate edges as linked by a $0$-unit, and rewriting this coupling using a $6j$-symbol):
\be\label{eq:projector sum to 1}
    \begin{tikzpicture}[baseline={([yshift=-1.5ex]current bounding box.center)}, scale=1.4]
        \coordinate (Ad) at (0,0);
        \coordinate (Au) at (0,1);
        \coordinate (Bd) at (.5,0);
        \coordinate (Bu) at (.5,1);
        \draw[thick] (Ad) -- (Au) node [above] {\scriptsize $a$};
        \draw[thick] (Bd) -- (Bu) node [above] {\scriptsize $b$};
    \end{tikzpicture}   
    = \sum_k\frac{\Delta_k}{\Theta(a,b,k)}\verscheme{a}{a}{b}{b}{k}.
\ee
This gives
\be
    \begin{tikzpicture}[baseline={([yshift=-.5ex]current bounding box.center)}, scale=.5]
        \coordinate (O)  at (0,0);
        \coordinate (Ou) at (0,4);
        \coordinate (OX) at ($(O) + (120:1)$);
        \coordinate (OY) at ($(O) + (60:1)$);
        \coordinate (OXu) at ($(Ou) - (60:1)$);
        \coordinate (OYu) at ($(Ou) - (120:1)$);
        \draw[thick, pattern=north east lines] (O) circle (1);
        \draw[thick, pattern=north east lines] (Ou) circle (1);
        \draw[thick] (OX)  -- (OXu) node[midway, left]  {\scriptsize $X$};
        \draw[thick] (OY)  -- (OYu) node[midway, right] {\scriptsize $Y$};
        \node at ($(O)+(0,2)$) {\scriptsize $\ldots$};
    \end{tikzpicture}
    = 
    \sum_Z
    \frac{\Delta_Z}{\Theta(X,Y,Z)}
    \begin{tikzpicture}[baseline={([yshift=-.5ex]current bounding box.center)}, scale=.5]
        \coordinate (O)   at (0,0);
        \coordinate (a)   at (0,2);
        \coordinate (OX)  at ($(O) + (120:1)$);
        \coordinate (OY)  at ($(O) + (60:1)$);
        \coordinate (Ou)  at (0,5);
        \coordinate (au)  at (0,3);
        \coordinate (OXu) at ($(Ou) - (60:1)$);
        \coordinate (OYu) at ($(Ou) - (120:1)$);
        \draw[thick, pattern=north east lines] (O) circle (1);
        \draw[thick, pattern=north east lines] (Ou) circle (1);
        \draw[thick] (OX)  -- (a)  node[midway, left]  {\scriptsize $X$};
        \draw[thick] (OY)  -- (a)  node[midway, right] {\scriptsize $Y$};
        \draw[thick] (OXu) -- (au) node[midway, left]  {\scriptsize $X$};
        \draw[thick] (OYu) -- (au) node[midway, right] {\scriptsize $Y$};
        \draw[thick] (a)  -- (au) node[midway, left]  {\scriptsize $Z$};
        \node at ($(O)+(0,1.2)$) {\tiny $\textbf{\ldots}$};
        \node at ($(Ou)-(0,1.2)$) {\tiny $\textbf{\ldots}$};
    \end{tikzpicture} \in \Z,
\ee
where $\Delta_Z$ and $\Theta(X,Y,Z)$ are given in the previous section and Appendix~\ref{appendix : Delta and Theta}, and the dots represent other possible open ends (on which the projector does not apply).
Throughout this work, a hatched disk denotes a general spin-network, possibly with additional open ends beyond those shown (all of which are contracted when two copies of the network are contracted together).

Dividing both sides by the left-hand side gives 
\be
    1 =
    \sum_Z
        \frac{\Delta_Z}{\Theta(X,Y,Z)}
        \begin{tikzpicture}[baseline={([yshift=-.5ex]current bounding box.center)}, scale=.5]
            \coordinate (O)   at (0,0);
            \coordinate (a)   at (0,2);
            \coordinate (OX)  at ($(O) + (120:1)$);
            \coordinate (OY)  at ($(O) + (60:1)$);
            \coordinate (Ou)  at (0,5);
            \coordinate (au)  at (0,3);
            \coordinate (OXu) at ($(Ou) - (60:1)$);
            \coordinate (OYu) at ($(Ou) - (120:1)$);
            \draw[thick, pattern=north east lines] (O) circle (1);
            \draw[thick, pattern=north east lines] (Ou) circle (1);
            \draw[thick] (OX)  -- (a)  node[midway, left]  {\scriptsize $X$};
            \draw[thick] (OY)  -- (a)  node[midway, right] {\scriptsize $Y$};
            \draw[thick] (OXu) -- (au) node[midway, left]  {\scriptsize $X$};
            \draw[thick] (OYu) -- (au) node[midway, right] {\scriptsize $Y$};
            \draw[thick] (a)  -- (au) node[midway, left]  {\scriptsize $Z$};
            \node at ($(O)+(0,1.2)$) {\tiny $\textbf{\ldots}$};
            \node at ($(Ou)-(0,1.2)$) {\tiny $\textbf{\ldots}$};
        \end{tikzpicture}
        \cdot
        \begin{tikzpicture}[baseline={([yshift=-.5ex]current bounding box.center)}, scale=.5]
            \coordinate (O)  at (0,0);
            \coordinate (Ou) at (0,4);
            \coordinate (OX) at ($(O) + (120:1)$);
            \coordinate (OY) at ($(O) + (60:1)$);
            \coordinate (OXu) at ($(Ou) - (60:1)$);
            \coordinate (OYu) at ($(Ou) - (120:1)$);
            \draw[thick, pattern=north east lines] (O) circle (1);
            \draw[thick, pattern=north east lines] (Ou) circle (1);
            \draw[thick] (OX)  -- (OXu) node[midway, left]  {\scriptsize $X$};
            \draw[thick] (OY)  -- (OYu) node[midway, right] {\scriptsize $Y$};
            \node at ($(O)+(0,2)$) {\scriptsize $\ldots$};
        \end{tikzpicture}^{-1},
\ee
so, writing down the signs explicitly on the right-hand side and using Proposition~\ref{prop:sign of the value}, we get
\be
    1 = \sum_Z
        \abs{\frac{\Delta_Z}{\Theta(X,Y,Z)}}
        \frac{
        \norm{
            \begin{tikzpicture}[baseline={([yshift=-.5ex]current bounding box.center)}, scale=.5]
                \coordinate (O)   at (0,0);
                \coordinate (a)   at (0,2);
                \coordinate (OX)  at ($(O) + (120:1)$);
                \coordinate (OY)  at ($(O) + (60:1)$);
                \coordinate (au)  at (0,3);
                \draw[thick, pattern=north east lines] (O) circle (1);
                \draw[thick] (OX)  -- (a)  node[midway, left]  {\scriptsize $X$};
                \draw[thick] (OY)  -- (a)  node[midway, right] {\scriptsize $Y$};
                \draw[thick] (a)  -- (au) node[midway, left]  {\scriptsize $Z$};
                \node at ($(O)+(0,1.2)$) {\tiny $\textbf{\ldots}$};
            \end{tikzpicture}
        }
    }{
        \norm{
            \begin{tikzpicture}[baseline={([yshift=-.5ex]current bounding box.center)}, scale=.5]
                    \coordinate (O)   at (0,0);
                    \draw[thick, pattern=north east lines] (O) circle (1);
                    \foreach \angle/\label in {70/$Y$, 110/$X$} {
                        \coordinate (O\label) at ($(O) + (\angle:1)$);
                        \coordinate (\label) at ($(O\label) + (\angle:1.5)$);
                        \draw[thick] (O\label) -- (\label) node[at end, above] {\scriptsize \label};
                    }
                    \node at ($(O)+(0,2)$) {\scriptsize $\ldots$};
            \end{tikzpicture}
        }
    }
    =
    \sum_Z
     \frac{
            \norm{\unit{Z}}
        }{
            \norm{\vertex{Z}{X}{Y}}
        }
        \frac{
        \norm{
           \begin{tikzpicture}[baseline={([yshift=-.5ex]current bounding box.center)}, scale=.5]
                \coordinate (O)   at (0,0);
                \coordinate (a)   at (0,2);
                \coordinate (OX)  at ($(O) + (120:1)$);
                \coordinate (OY)  at ($(O) + (60:1)$);
                \coordinate (au)  at (0,3);
                \draw[thick, pattern=north east lines] (O) circle (1);
                \draw[thick] (OX)  -- (a)  node[midway, left]  {\scriptsize $X$};
                \draw[thick] (OY)  -- (a)  node[midway, right] {\scriptsize $Y$};
                \draw[thick] (a)  -- (au) node[midway, left]  {\scriptsize $Z$};
                \node at ($(O)+(0,1.2)$) {\tiny $\textbf{\ldots}$};
            \end{tikzpicture}
        }
    }{
        \norm{
            \begin{tikzpicture}[baseline={([yshift=-.5ex]current bounding box.center)}, scale=.5]
                    \coordinate (O)   at (0,0);
                    \draw[thick, pattern=north east lines] (O) circle (1);
                    \foreach \angle/\label in {70/$Y$, 110/$X$} {
                        \coordinate (O\label) at ($(O) + (\angle:1)$);
                        \coordinate (\label) at ($(O\label) + (\angle:1.5)$);
                        \draw[thick] (O\label) -- (\label) node[at end, above] {\scriptsize \label};
                    }
                    \node at ($(O)+(0,2)$) {\scriptsize $\ldots$};
            \end{tikzpicture}
        }
    }.
\ee
This is a sum of non-negative terms that equals 1, which suggests the following
\begin{definition}\label{def:proto-probability}
    The \textit{proto-probability}\footnote
    {
        Throughout this construction, the proto-probability always relates a spin-network $\omega$ to a spin-network $\omega'$, where $\omega$ is a \textit{subnetwork} of $\omega'$, but one may also carry out this construction without the subnetwork assumption, for example:
        \be
            1 = \sum_f\sj{a}{b}{f}{d}{c}{e}^2\frac{\norm{\verscheme{a}{b}{c}{d}{f}}}{\norm{\horscheme{a}{b}{c}{d}{e}}}.
        \ee
        The first kind of proto-probabilities, namely proto-probabilities of open-end couplings, will simply be called proto-probabilities; the second kind will not be named here, as they are not treated in this work. 
    } of ``going from'' a spin-network $\omega$ ``to'' a spin-network $\omega'_Z$ (where $\omega'_Z$ is obtained from $\omega$ by contracting two of its open ends $X$ and $Y$ to a single end $Z$ via a vertex) is defined as:
    \be 
        \prob_\omega(XY\mapsto Z) := 
        \frac{
            \norm{\unit{Z}}
        }{
            \norm{\vertex{Z}{X}{Y}}
        }
        \frac{
        \norm{
           \begin{tikzpicture}[baseline={([yshift=-.5ex]current bounding box.center)}, scale=.5]
                \coordinate (O)   at (0,0);
                \coordinate (a)   at (0,2);
                \coordinate (OX)  at ($(O) + (120:1)$);
                \coordinate (OY)  at ($(O) + (60:1)$);
                \coordinate (au)  at (0,3);
                \draw[thick, pattern=north east lines] (O) circle (1);
                \draw[thick] (OX)  -- (a)  node[midway, left]  {\scriptsize $X$};
                \draw[thick] (OY)  -- (a)  node[midway, right] {\scriptsize $Y$};
                \draw[thick] (a)  -- (au) node[midway, left]  {\scriptsize $Z$};
                \node at ($(O)+(0,1.2)$) {\tiny $\textbf{\ldots}$};
            \end{tikzpicture}
        }
    }{
        \norm{
            \begin{tikzpicture}[baseline={([yshift=-.5ex]current bounding box.center)}, scale=.5]
                    \coordinate (O)   at (0,0);
                    \draw[thick, pattern=north east lines] (O) circle (1);
                    \foreach \angle/\label in {70/$Y$, 110/$X$} {
                        \coordinate (O\label) at ($(O) + (\angle:1)$);
                        \coordinate (\label) at ($(O\label) + (\angle:1.5)$);
                        \draw[thick] (O\label) -- (\label) node[at end, above] {\scriptsize \label};
                    }
                    \node at ($(O)+(0,2)$) {\scriptsize $\ldots$};
            \end{tikzpicture}
        }
    } 
    \q \in \mathbb{Q}.
    \ee
    Throughout this work, all proto-probabilities are proto-probabilities of \textit{processes} and will therefore be written $\prob_\omega(XY \mapsto Z)$, where the $\omega$ subscript denotes that all proto-probabilities computed in this work are always conditioned on a certain context: the starting network $\omega$.
\end{definition}
\begin{definition}\label{def: conditional proto-probability}
    Let $\omega$ be a spin-network with at least three open ends $X, Y$ and $U$, $\omega'_Z$ be the network obtained from $\omega$ by contracting $X$ and $Y$ to $Z$, and $\omega''$ the network obtained from $\omega'_Z$ by contracting $Z$ and $U$ to $W$.
    The \textit{conditional proto-probability} of ``reaching'' $\omega''$ given that $\omega$ has already ``transitioned'' to $\omega_Z'$ is denoted as
    \be 
        \prob_\omega(UZ\mapsto W\,\vert\, UXY\mapsto UZ)=
        \abs{\frac{\Delta_W}{\Theta(Z,U,W)}} 
        \frac{
            \norm{
                \begin{tikzpicture}[baseline={([yshift=-.5ex]current bounding box.center)}, scale=.4]
                    \coordinate (O)   at (0,0);
                    \coordinate (a)   at (.8,3);
                    \coordinate (OX)  at ($(O) + (155:1.6)$);
                    \coordinate (OY)  at ($(O) + (110:1.05)$);
                    \coordinate (OU)  at ($(O) + (20:1.7)$);
                    \coordinate (au)  at (.8,4);
                    \draw[thick, pattern=north east lines] (O) ellipse (2 and 1);
                    \draw[thick] (OX)  -- ($(OX)!.4!(a)$)  node[midway, left]  {\scriptsize $X$};
                    \draw[thick] ($(OX)!.4!(a)$)  -- (a)  node[midway, left]  {\scriptsize $Z$};
                    \draw[thick] (OY)  -- ($(OX)!.4!(a)$)  node[midway, right] {\scriptsize $Y$};
                    \draw[thick] (a)  -- (au) node[at end, above]  {\scriptsize $W$};
                    \draw[thick] (OU)  -- (a) node[midway, right]  {\scriptsize $U$};
                    \node at ($(O)+(-.7,1.1)$) {\tiny $\textbf{\ldots}$};
                \end{tikzpicture}
            }
        }{
            \norm{
                \begin{tikzpicture}[baseline={([yshift=-.5ex]current bounding box.center)}, scale=.4]
                    \coordinate (O)   at (0,0);
                    \coordinate (az)  at (-.8,2);
                    \coordinate (azz)  at (-.8,3);
                    \coordinate (OX)  at ($(O) + (155:1.6)$);
                    \coordinate (OY)  at ($(O) + (110:1.05)$);
                    \coordinate (OU)  at ($(O) + (20:1.7)$);
                    \draw[thick, pattern=north east lines] (O) ellipse (2 and 1);
                    \draw[thick] (OX)  -- (az)  node[midway, left]  {\scriptsize $X$};
                    \draw[thick] (az)  -- (azz)  node[at end, above]  {\scriptsize $Z$};
                    \draw[thick] (OY)  -- (az)  node[midway, right] {\scriptsize $Y$};
                    \draw[thick] (OU) -- ($(OU)+(0,2.5)$) node[at end, above]  {\scriptsize $U$};
                    \node at ($(O)+(-.8,1.1)$) {\tiny $\textbf{\ldots}$};
                \end{tikzpicture}
            }
        }=\prob_{\omega'_Z}(UZ\mapsto W).
    \ee
\end{definition}
\begin{definition}
    Let $\omega$ be a spin-network with at least four open ends $X$, $Y$, $U$, and $V$. Let $\omega'_Z$ be the network obtained from $\omega$ by contracting $X$ and $Y$ to $Z$. Let $\omega'_W$ be the network obtained from $\omega$ by contracting $U$ and $V$ to $W$. Then we can define the \textit{joint proto-probability}
    \bea\label{eq:joint proto-probability}
        \prob_\omega\l((XY\mapsto Z)\, ,\,(UV\mapsto W)\r) & := \prob_{\omega'_W}\l(XY\mapsto Z\r)\cdot\prob_\omega\l(UV\mapsto W\r) \\
        & = \prob_{\omega'_Z}\l(UV\mapsto W\r)\cdot\prob_\omega\l(XY\mapsto Z\r),
    \eea
    where the equivalence between the two right-hand sides holds since in each line the denominator of the first factor cancels with the numerator of the second. We can also define the \textit{sequential proto-probability}
    \be\label{eq:sequential proto-probability}
        \prob_\omega(UXY\mapsto UZ\mapsto W):=\prob_{\omega'_Z}(UZ\to W)\cdot\prob_\omega(UXY\mapsto UZ).
    \ee
\end{definition}
Note that both joint and sequential proto-probabilities satisfy the total probability law
\bea\label{eq:total probability law}
    & \sum_Z\prob_\omega\l((XY\mapsto Z)\, ,\,(UV\mapsto W)\r) = \prob_\omega\l(UV\mapsto W\r), \\
    & \sum_Z\prob_\omega(UXY \mapsto UZ \mapsto W) = \prob_\omega\l(UXY\mapsto W\r),
\eea
where $\prob_\omega\l(UXY\mapsto W\r)$ is also a well-defined \textit{multi-sequential} proto-probability.

It is now worth justifying the use of the word ``proto-probability'' to qualify $\prob_\omega$. Within a given sequence of processes, the $\prob_\omega$'s combine following Eq.~\eqref{eq:sequential proto-probability}. What sets $\prob_\omega$ apart from the usual understanding of probabilities is that each $\prob_\omega$ is attached to a context $\omega$ (the starting spin-network), which records the entire (relevant) physical situation at hand, as well as the history of already obtained outcomes; the record this context contains can only grow. This is apparent from the two examples of the law of total probability in Eq.~\eqref{eq:total probability law}, which keeps its usual form, but the two factors on which they rest (see Eq.~\eqref{eq:joint proto-probability}) refer to two different networks, and hence to two different contexts. Every step is governed by a new context and a given context never recurs. No experiment can therefore be exactly repeated within the network, not even in principle, even if one could repeat the coupling of two open ends (this will be the point of \textit{repeatable operations}, which will be introduced in the following section). Proto-probabilities thus differ from usual probabilities because they express the expectation of an outcome for one particular step, given everything that has happened before it, but cannot be read as a long-run frequency over identical trials, since no such trials exist. In this respect, proto-probabilities resemble the conditional probabilities encountered in non-Markovian processes.

This is in sharp contrast with the Born rule. Indeed, in quantum mechanics the probability of an outcome $a$ for a system prepared in state $\psi$,
\begin{equation}\label{eq:probability in QM}
    \prob_\psi(a) = |\langle \varphi_a|\psi\rangle|^2,
\end{equation} 
where $|\varphi_a\rangle$ is the post-measurement state, is a fixed function of a preparation that can be reproduced at will, so the relative frequency $k_a/N$ over $N$ identically prepared runs tends to $\prob_\psi(a)$. Even for successive measurements,
\begin{equation}
    \prob_\psi(a \text{ then } b) = \prob_\psi(a)\,\prob_{\varphi_a}(b),
\end{equation}
the second factor depends only on the post-measurement state, by the same rule, and not on how that state was reached. Here, by contrast, the proto-probabilistic assignement to outcomes itself is dependent on the entire network $\omega$, including the history (and choices of the user) which produced the final network $\omega'$.

\subsection{Change, operations and \texorpdfstring{$\delta$}{delta}-classicality}\label{section: Operations and delta-classicality}

Examining the previous section, it seems that proto-probabilities in spin-networks involve processes relating an ``initial'' state of things to a ``final'' one; they seem to indicate how spin-networks can \textit{change}. 

Indeed, the careful reader might have noticed that until the last section, all the objects manipulated were abstract tensors, defined over the \textit{commutative ring} $\Z$, with a norm also sending them to $\N$. The previous section has, with the introduction of the proto-probability, introduced the \textit{field} $\mathbb{Q}$. This promotion is not innocent: it reveals an additional ingredient added to the theory which, from the left-hand side of Eq.~\eqref{eq:projector sum to 1} allows one to ``pick'' only one of the possible networks on its right-hand side. This picking is what we will call \textit{change}.

Spin-networks do not offer dynamics comparable to those of classical or quantum physics. Moreover, no ``transition law'' from one state of things to another is hidden in, or assumed by, the proto-probability rule; it is, for now, a purely formal relationship between norms, with no mechanism selecting one possible state of things over another.

Such a transition law (a quantum state update, a die showing a face, an agent acting according to their prior belief, the acquisition of knowledge, etc.) is precisely what introduces the overarching concepts of change, time, and subjective experience into a probabilistic or proto-probabilistic framework. 
It indicates the place, left in any theory, for its user to sit in.

Moreover, the theory leaves open the user's (free) choice of the operation. We can only assign proto-probabilities to the possible outcomes once the operation has been specified, but nothing in the theory itself determines which operation that will be. For example, consider three open ends $X$, $Y$, and $Z$ in a network $\omega$. We can ask, for instance: if $X$ and $Y$ are combined to form $W$, what is the proto-probability of obtaining a particular value of $W$? Equally, we could ask what the proto-probability of obtaining a particular value of $U$ is if $X$ and $Z$ are combined instead.

This resembles the situation in quantum mechanics, where the probability rule does not determine what will happen next without one specifying \textit{which} measurement will be performed. Only once the question has been specified, possibly by a user of the theory, can we calculate the probabilities of its possible answers. This is precisely what the Born rule provides, that is the conditional probability of an outcome given the preparation and the measurement setting. The user, through the choice of measurement setting, determines the question; the system (or Nature) provides the answer; the theory predicts the probability of a particular answer given the embodiment of the question in the arrangement of the preparation and measurement apparatuses.

The history of elementary processes in the evolution of a spin-network, namely, the insertion and coupling of units and open ends, might give the impression that the network's evolution, although proto-probabilistic, is entirely determined by its preceding history, as in a probabilistic cellular automaton or a random walk.
The above observation is then important in showing that, even below quantum mechanics, at the (more) fundamental level, the description \textit{still} takes the form of a sequence of questions, whose choice is left to the user, and whose answers are specified by the proto-probability rule.

Moreover, any interpretation of spin-networks must be consistent with the no-go theorems of quantum mechanics, whose predictions are recovered in the large-resource limit. The Kochen--Specker theorem and Bell-type arguments show, under their respective assumptions, that one cannot consistently assume that all possible measurement questions merely reveal pre-existing, context-independent answers. In a world in which this were possible, one could still maintain that the experimenter's choice determines only which answer is revealed, while all the answers are already ``there'', independently of that choice. 

As argued in the Introduction, a probability normally acquires its operational meaning through the statistics of repeated trials on identically prepared systems under fixed experimental conditions. The proto-probability rule \textit{can} nevertheless retain predictive power outside of these conditions. It can, for example, always be read as a degree of belief that a given outcome will occur, as in the Bayesian tradition.

\hidetoc{\subsubsection*{Operations}\label{section: Operations}}

There are many ways to relate spin-network norms to one another, but the only one that acts on open ends, relating a single norm to several, is the proto-probabilistic coupling. A further way to relate a single norm to another is via the insertion.

\begin{definition}
    An \textit{insertion} is the following rewriting of a norm:
    \be
        \norm{
            \begin{tikzpicture}[baseline={([yshift=-.5ex]current bounding box.center)}, scale=.5]
                    \coordinate (O)   at (0,0);
                    \draw[thick, pattern=north east lines] (O) circle (1);
                    \foreach \angle/\label in {60/$B$, 90/$Z$, 120/$A$} {
                        \coordinate (O\label) at ($(O) + (\angle:1)$);
                        \coordinate (\label) at ($(O\label) + (\angle:1.5)$);
                        \draw[thick] (O\label) -- (\label) node[at end, above] {\scriptsize \label};
                    }
                    \node at ($(O)+(.5,1.8)$) {\scriptsize $\ldots$};
                    \node at ($(O)+(-.5,1.8)$) {\scriptsize $\ldots$};
            \end{tikzpicture}
        }
        = \frac{\abs{\Delta_Z}}{
            \abs{
                \begin{tikzpicture}[baseline={([yshift=-.5ex]current bounding box.center)}, scale=.3]
                    \coordinate (O)  at (0,0);
                    \coordinate (Ou) at (0,4);
                    \coordinate (OX) at ($(O) + (120:1)$);
                    \coordinate (OY) at ($(O) + (60:1)$);
                    \coordinate (OXu) at ($(Ou) - (60:1)$);
                    \coordinate (OYu) at ($(Ou) - (120:1)$);
                    \draw[thick] (O) circle (1) node {\scriptsize $\alpha$};
                    \draw[thick] (Ou) circle (1) node {\scriptsize $\alpha$};
                    \draw[thick] (OX)  -- (OXu) node[midway, left]  {\scriptsize $X$};
                    \draw[thick] (OY)  -- (OYu) node[midway, right] {\scriptsize $Y$};
                    \node at (0,2) {\tiny $\textbf{\ldots}$};
                    \draw[thick, rounded corners=8mm] ($(O) + (-1,0)$)  -- ($(-4,2)$) -- ($(Ou) + (-1,0)$) node[midway, left]  {\scriptsize $Z$};
                \end{tikzpicture}
            }
            }
        \norm{
            \begin{tikzpicture}[baseline={([yshift=-.5ex]current bounding box.center)}, scale=.5]
                    \coordinate (O)   at (0,0);
                    \draw[thick, pattern=north east lines] (O) circle (1);
                    \foreach \angle/\label in {60/$B$, 120/$A$} {
                        \coordinate (O\label) at ($(O) + (\angle:1)$);
                        \coordinate (\label) at ($(O\label) + (\angle:1.5)$);
                        \draw[thick] (O\label) -- (\label) node[at end, above] {\scriptsize \label};
                    }
                    \coordinate (OZ) at ($(O) + (90:1)$);
                    \coordinate (Z) at ($(OZ) + (90:1.5)$);
                    \draw[thick] (OZ) -- (Z) node[near end, right] {\scriptsize $Z$};
                    \coordinate (a) at ($(Z) + (0,.5)$);
                    \draw[thick] (a) circle (.5) node {\scriptsize $\alpha$};
                    \foreach \angle/\label in {60/$Y$, 120/$X$} {
                        \coordinate (a\label) at ($(a) + (\angle:.5)$);
                        \coordinate (\label) at ($(a\label) + (\angle:1)$);
                        \draw[thick] (a\label) -- (\label) node[at end, above] {\scriptsize \label};
                    }
                    \node at ($(O) + (.5,1.8)$) {\scriptsize $\ldots$};
                    \node at ($(O) + (-.5,1.8)$) {\scriptsize $\ldots$};
                    \node at ($(a) + (0,1)$) {\scriptsize $\ldots$};
            \end{tikzpicture}
        },
    \ee
    where $\alpha$ can be any non-zero spin-network, including possibly disconnected ones, with open ends $X,\ldots,Y,Z$, where only one of them is an open end of the original spin-network.
    Note that the simplest insertion is the splitting of an edge, as in 
    \be
        \norm{
            \begin{tikzpicture}[baseline={([yshift=-.5ex]current bounding box.center)}, scale=.5]
                    \coordinate (O)   at (0,0);
                    \draw[thick, pattern=north east lines] (O) circle (1);
                    \foreach \angle/\label in {60/$B$, 90/$Z$, 120/$A$} {
                        \coordinate (O\label) at ($(O) + (\angle:1)$);
                        \coordinate (\label) at ($(O\label) + (\angle:1.5)$);
                        \draw[thick] (O\label) -- (\label) node[at end, above] {\scriptsize \label};
                    }
                    \node at ($(O)+(.5,1.8)$) {\scriptsize $\ldots$};
                    \node at ($(O)+(-.5,1.8)$) {\scriptsize $\ldots$};
            \end{tikzpicture}
        }
        = \abs{\frac{\Delta_Z}{\Theta(X,Y,Z)}}
        \norm{
            \begin{tikzpicture}[baseline={([yshift=-.5ex]current bounding box.center)}, scale=.5]
                    \coordinate (O)   at (0,0);
                    \draw[thick, pattern=north east lines] (O) circle (1);
                    \foreach \angle/\label in {60/$B$, 120/$A$} {
                        \coordinate (O\label) at ($(O) + (\angle:1)$);
                        \coordinate (\label) at ($(O\label) + (\angle:1.5)$);
                        \draw[thick] (O\label) -- (\label) node[at end, above] {\scriptsize \label};
                    }
                    \coordinate (OZ) at ($(O) + (90:1)$);
                    \coordinate (Z) at ($(OZ) + (90:1.5)$);
                    \draw[thick] (OZ) -- (Z) node[near end, right] {\scriptsize $Z$};
                    \coordinate (Y) at ($(Z) + (.5,.5)$);
                    \coordinate (X) at ($(Z) + (-.5,.5)$);
                    \draw[thick] (Z) -- (X) node[at end, above] {\scriptsize $X$};
                    \draw[thick] (Z) -- (Y) node[at end, above] {\scriptsize $Y$};
                    \node at ($(O)+(.5,1.8)$) {\scriptsize $\ldots$};
                    \node at ($(O)+(-.5,1.8)$) {\scriptsize $\ldots$};
            \end{tikzpicture}
        }.
    \ee
\end{definition}
Unlike the proto-probabilistic coupling, the insertion carries no implication of a notion of change; it is a purely mathematical relation between norms\footnote{
    As was argued before, the notion of change enters the theory in the proto-probabilities. An outcome with proto-probability $1$ is essentially the rewriting of a norm.
}. 

This does not, however, preclude combining non-proto-probabilistic and proto-probabilistic elements to produce richer structures that remain proto-probabilistic overall. This is formalised in the following:
\begin{definition}
    A \textit{spin-network operation} is a prescribed sequence of insertions and edge couplings (such as those arising in Def.~\ref{def:proto-probability}), applied to a set of open ends of a spin-network (inside a norm). 
    \begin{itemize}
        \item A spin-network operation has a \textit{direction}, specifying from which open ends the insertion originates and to which open ends the resulting open ends couple. 
        \item The \textit{outcome} of a spin-network operation is the set of new open ends (with specific units) produced through the proto-probabilistic coupling. Each outcome comes with a certain proto-probability. If several edges are coupled, the couplings may be ordered, and the proto-probability of a final outcome is then a conditional or joint proto-probability.
        \item A spin-network operation is \textit{repeatable} if a second application of it to the ``same'' set of open ends yields the same number of possible outcomes (with possibly different proto-probabilities).
    \end{itemize}    
\end{definition}
Finally, let us briefly discuss an important distinction between an operation and an experiment. The difference essentially boils down to the inclusion of the context. An operation is the relational skeleton of a question we pose to a physical situation: two similar operations in two similar spin-networks might answer formally similar questions, but framed in very different terms. One could be about which energy level we find an atom in, the other about the position of a particle. The experiment is the question in its full framing: it involves the operation, the setting choices of the experimenter, and the context inside which it is posed. One can thus always repeat a (repeatable) operation, but one cannot always repeat an experiment.

\hidetoc{\subsubsection*{$\delta$-classicality}\label{section: delta-classicality}}

In classical physics, probabilities can always be understood as accounting for incomplete knowledge of a deterministic but intractably complex situation, such as the initial positions and momenta of gas molecules. In quantum physics, probabilities play a deeper role: they govern the manifestations of individual particles themselves, and are already present in their fundamental description.
In both cases, one can arrange for a laboratory to repeat an experiment many times and verify that the relative frequencies of obtaining each outcome upon a repetition of the experiment converge to the corresponding probability. This always holds in classical mechanics. It also holds in quantum mechanics~\cite{Finkelstein1963,Hartle1968,Herbut2015prob}, under the infinite-resource idealisation, i.e.\ when the laboratory can prepare a large number of independent and identically distributed (i.i.d.) copies of the measured state.

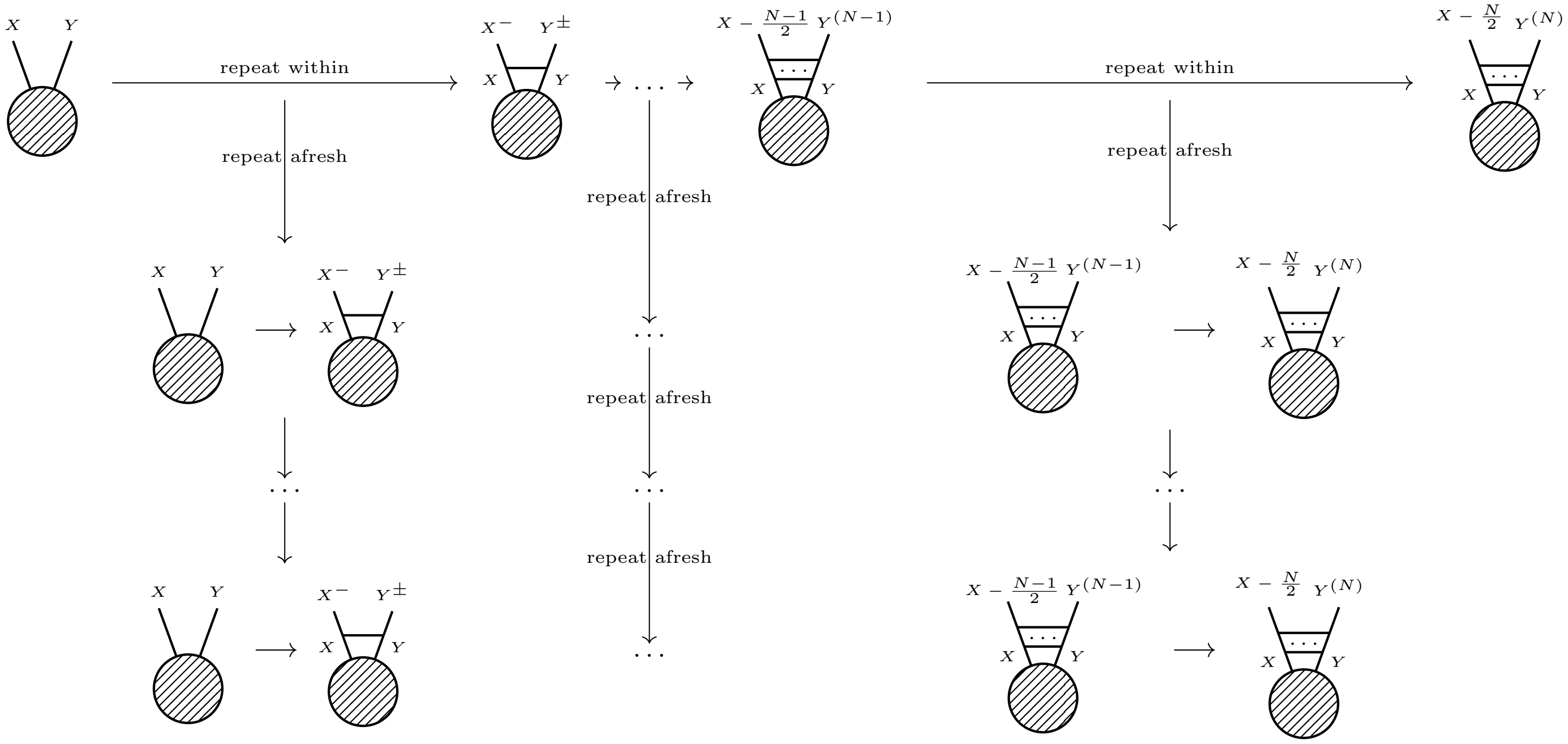
\begin{figure}
    \centering
    \begin{tikzcd}[row sep=small, column sep=tiny]
        \usebox{\Firstpic} \arrow[rr, "\text{repeat within}", above] & {} \arrow[dd, "\text{repeat afresh}"{sloped, rotate=90}]     & \usebox{\Secondpic} \arrow[r] & \ldots \arrow[r] \arrow[dd, "\text{repeat afresh}"{sloped, rotate=90}] & \usebox{\Nminusonethpic} \arrow[rr, "\text{repeat within}", above]& {} \arrow[dd, "\text{repeat afresh}"{sloped, rotate=90}]     & \usebox{\Nthpic} \\
                     &                   &             &                             &              &                   &   \\
                     & {\usebox{\Firstpic}} \longrightarrow {\usebox{\Secondpic}} \arrow[dd]  &             & \ldots \arrow[dd, "\text{repeat afresh}"{sloped, rotate=90}]           &              & {\usebox{\Nminusonethpic}} \longrightarrow {\usebox{\Nthpic}} \arrow[dd]  &   \\
                     &                   &             &                             &              &                   &   \\
                     & \ldots \arrow[dd] &             & \ldots \arrow[dd, "\text{repeat afresh}"{sloped, rotate=90}]           &              & \ldots \arrow[dd] &   \\
                     &                   &             &                             &              &                   &   \\
                     & {\usebox{\Firstpic}} \longrightarrow {\usebox{\Secondpic}}             &             & \ldots                      &              & {\usebox{\Nminusonethpic}} \longrightarrow {\usebox{\Nthpic}}             &
    \end{tikzcd}
    \caption{\justifying The two views on a spin-network, for the exchange of a half-unit from $X$ to $Y$. \textit{Vertical arrows (external view):} resources outside the network are used to build it afresh before each repetition. In the columns further to the right, this includes the exchanges that have already taken place, with the same outcomes. \textit{Horizontal arrows (internal view):} no outside resources are assumed, and the operation can only be applied successively to a single network, whose open end $X$ is lowered by one half each time. When $X$ and $Y$ are $\delta$-classical for this operation, and for $N$ large but small compared to $X$ and $Y$, the (proto-)probability can be read out from the unit of $Y$ after $N$ exchanges: $Y^{(N)}\simeq Y+\frac{N}{2}\l(2\prob_\omega(X^-\gives{1/2}Y^+)-1\r)$.}
    \label{fig:repetition structure}
\end{figure}

Spin-networks and their proto-probabilistic structure can then be described following two views, which come down to whether the network is assumed to represent \textit{all} the resources of a situation or not. They are illustrated in Figure~\ref{fig:repetition structure}, for a spin-network $\omega$ and a repeatable operation on it, the exchange of a half-unit from an open end $X$ to an open end $Y$.

In the \textit{external} view of a spin-network, the network is not assumed to represent all the resources needed to describe the situation. Some are left outside, and can be used to build the initial network $\omega$ afresh many times, and to perform the operation again on each copy of an ensemble of identical spin-networks (vertical arrows). The rounds are then i.i.d.\ by construction, and the proto-probability rule shows up in the statistics gathered over them, whatever the size of the units of $\omega$. Spin-networks, like any theory, can always be embedded in this view. 

In the \textit{internal} view of a spin-network, it is assumed that everything, that is, all resources relevant to the physical situation at hand, is inside the network. There is, even in principle, a single copy of $\omega$, and the proto-probability rule does not come with a repetition structure through which to make sense of it statistically. All one can do is to apply the same type of operation successively to this single network (horizontal arrows). But each operation acts on the network left by the previous one, and uses up part of its resources: each exchange in Figure~\ref{fig:repetition structure} lowers the unit of $X$ by one half and changes that of $Y$ by one half, so that at most $2X$ exchanges can take place. The context in which the operation is performed is thus gradually degraded, and successive operations are not, in general, repetitions of the same experiment. The proto-probability of the next outcome depends on the outcomes already obtained, and on the network they have left behind: in short, on an overall ``state of things''. If one takes the view that it is in principle impossible to reproduce exactly the same physical situation, one may regard the internal perspective as more fundamental. Even our laboratory experiments could then be understood as part of a single, long sequence of trials within one vast spin-network.

Can the proto-probability rule nevertheless acquire the operational meaning of a probability in the internal view? It can if the network itself provides the missing repetition structure, that is, if the proto-probability of a given outcome remains approximately the same at each successive application of the operation, up to some finite number of them. The degradation of the context must then be slow enough not to be noticed over these applications.

Applying a repeatable spin-network operation could thus allow one to probe the stabilised (proto-)probabilistic structure \textit{within} the spin-network and hence the (possibly physical) parameters that then could describe it (see Remark~\ref{remark: angle}).
For the proto-probabilistic structure of a spin-network with respect to some repeatable operation to be stable, it suffices to show that the proto-probability of an outcome at any given repetition remains (almost) the same at each repetition, whatever the outcomes obtained before.
This can be made into the following definition:
\begin{definition}\label{def:delta-classicality general}
    Let a repeatable operation with $K$ outcomes act on a set of open ends of a spin-network $\omega$. 
    The open ends in question are said to be $\delta$\textit{-classical} with respect to the operation if
    \be\label{eq: delta-classicality}
        \abs{\prob_\omega(\sigma_n^{(2)}\vert \sigma_m^{(1)}) - \prob_\omega(\sigma_n^{(1)})} < \delta_{(n,m)}, \text{ and with } \abs{\delta_{(n,m)}}<\delta\ll1, \q\forall n,m 
    \ee
    where $\sigma_n^{(t)}$ is shorthand for the process ``the $t$-th application of the operation yields its $n$-th outcome''; the condition must hold for all $n, m = 1,\ldots,K$. Note that this can also be written as the requirement that $\abs{\prob_{\omega^{\sigma_m^{(1)}}}(\sigma_n^{(2)})-\prob_\omega(\sigma_n^{(1)})}$ (almost) vanishes, hence the interpretation of this condition as being about the stability of the context $\omega$.
    Repeating this experiment an $N$-th time yields again the same proto-probability provided that\footnote{
        Throughout this work, we will use Eq.~\eqref{eq: delta-classicality} when we refer to $\delta$-classicality, for ease of notation. It is conceivable, however, that $\delta$-classicality holds ``by chance'' between two repetitions of an operation. This does not guarantee that the next iteration also yields the same proto-probability. The $N$-shot version is therefore what will be implicitly assumed throughout.
    }
    \be\label{eq:delta-classicality for N}
        \abs{\prob_\omega(\sigma_n^{(N)}\vert \sigma_m^{(N-1)} \ldots \sigma_l^{(1)}) - \prob_\omega(\sigma_n^{(1)})} \ll1.
    \ee
\end{definition}

The construction of a stable $\delta$-classical (proto-)probabilistic structure is a first step towards a possible connection to quantum theory. Indeed, this condition suggests that (proto-)probabilities no longer depend on the entirety of the spin-network: they are now stable and their structure is fixed, (almost) once and for all, by the ``bulk'' of the network (the hatched disk in our notation). One may therefore disregard this bulk and retain only the (proto-)probabilistic structure it imposes, at least for some operations, and for some open ends.
The specific form of the (proto-)probability depends on the repeatable operation itself. As discussed in the Introduction, this is analogous to quantum mechanics, where the Born rule is (almost) always expressed in terms of the classical preparation and measurement parameters of the experiment. This is the second, blurrier but richer, step towards quantum theory.

Once the bulk can be disregarded, a separation emerges between the operation and the context in which it is performed and it participates to creating.
This bears emphasis. In standard quantum mechanics, the separation between ``system'' and ``classical context'' is a prerequisite of the formalism: one must specify a Hilbert space for the system and a set of classical parameters for the apparatus before any calculation can begin. 
Here it is not posited but derived when the combinatorial resources are large enough to stabilise the (proto-)probabilities. 
This is the operational content of the system/context distinction.

One can already anticipate the content of the following section. Any theorem to be proven ought to assert something along these lines: ``If a set of open ends of a spin-network is $\delta$-classical with respect to a specific repeatable operation, then the spin-network (proto-)probability rule becomes a pure, experimentally realisable prediction, expressed by quantities produced in the bulk of the spin-network, quantities that summarise the context of the experiment.'' This is, in essence, what the Spin--Geometry Theorem asserts.

\section{The Spin--Geometry Theorem}\label{section:SGT}

Building on the previous section, this section illustrates how a particular choice of repeatable operation can give rise to these parameters. Specifically, it is shown that the half-unit exchange between two open ends produces a physical angle which the Spin--Geometry Theorem guarantees to be embedded inside three-dimensional Euclidean geometry. Within this context, the (proto-)probability rule of spin-networks takes both the form and the operational meaning of the Born rule.

\subsection{Groundwork and statement}\label{section: Groundwork and statement}

To introduce the Spin--Geometry Theorem smoothly and lighten its proof, the technical results leading to its demonstration will be presented in the following two subsections, and the proofs are delegated to Appendix~\ref{app:proofs}. In place of each delegated proof, we indicate what it uses and how.

As announced, the focus of the remainder of this work is the half-unit exchange between two open ends of a spin-network $\omega$. This half-unit exchange operation, when directed from an open end $X$ to an open end $Y$, is decomposed into: splitting $X$ into an $(X-\frac{1}{2})$-unit and a half-unit, and coupling the half-unit to the end $Y$. This operation is repeatable and yields two outcomes: $(X-\frac{1}{2},Y-\frac{1}{2})$ and $(X-\frac{1}{2},Y+\frac{1}{2})$, denoted respectively $Y^-$ and $Y^+$. Upon a second application, the outcomes are $(X-1,Y^\pm-\frac{1}{2})$ and $(X-1,Y^\pm+\frac{1}{2})$, where $Y^\pm$ denotes the outcome for edge $Y$ of the first application; these are denoted $Y^{\pm-}$ and $Y^{\pm+}$ respectively.

The $\delta$-classicality condition now reads
\be
    \abs{\prob_\omega(X^{--}\gives{1/2}Y^{ss'}\vert X^-\gives{1/2}Y^s) - \prob_\omega(X^-\gives{1/2}Y^{s'})} < \delta \q \text{ with } \delta\ll1,
\ee
where the signs $s,s'=\pm$ are uncorrelated, and a specific $\delta$ is associated with each combination of $s$ and $s'$.
Henceforth, unless otherwise stated, $\delta$-classicality will mean $\delta$-classicality with respect to the half-unit exchange.
Appendix~\ref{deltaclassicalityfortree} shows the conditions for this to hold in a tree spin-network.

Before returning to the meaning and implications of $\delta$-classicality, let us draw an analogy between spin-networks and actual spin. Consider two large magnets aligned along two different directions $\vec{n}$ and $\vec{m}$. Assume further that the magnets are classical and composed of an enormous number of spin-$\frac{1}{2}$ constituents, all or almost all aligned along each magnet's axis. Suppose the first magnet, aligned along $\vec{n}$, detaches and sends one of its spin-$\frac{1}{2}$ constituents to the second magnet, aligned along $\vec{m}$. The probability that the second magnet's total angular momentum increases by $\frac{1}{2}$ is related to the \textit{angle} between $\vec{n}$ and $\vec{m}$. In the spin-network language, the outcomes of the half-unit exchange may be described as ``the half-unit detached from (and aligned/anti-aligned with) $X$ is aligned/anti-aligned with $Y$''. These outcomes are thus easily identified across repeated applications of the half-unit exchange. 
The process of obtaining a proto-probability from a half-unit exchange will henceforth be referred to as \emph{probing an angle}, though ``producing an angle'' would be more precise (see Remark~\ref{remark: angle}). We denote the proto-probability associated with the outcomes of this angle probing as
\be
    \prob_\omega(X^\pm\gives{1/2}Y^\pm),
\ee
where the $\pm$ signs are uncorrelated, $X^\pm$ and $Y^\pm$ are the resulting units on the edges $X$ and $Y$, and the arrow specifies that $X$ sends the half-unit to $Y$.

This definition of ``probing'' an angle has several notable properties. \begin{definition}[Classically equivalent propositions]
    The proto-probability associated with the outcomes of an operation is classically equivalent if all formulations of the angle-probing proposition that are analogous by symmetry become mutually equivalent. For example, the following propositions are equivalent:
    \begin{itemize}
        \item An aligned half-unit is detached from $X$ and is aligned with $Y$.
        \item An anti-aligned half-unit is detached from $X$ and is anti-aligned with $Y$.
    \end{itemize}
    This means, for example, that
    \be\label{eq: classical equivalence 1}
        \prob_\omega(X^-\gives{1/2}Y^+) = \prob_\omega(X^+\gives{1/2}Y^-)
    \ee
    and 
    \be\label{eq: classical equivalence 2}
        \prob_\omega(X^-\gives{1/2}Y^-) = \prob_\omega(X^+\gives{1/2}Y^+).
    \ee
\end{definition}
\begin{proposition}\label{prop:classical equivalence}
    For large ``preparing'' and ``measuring'' axes, proto-probabilities coming from angle-probing are classically equivalent.
\end{proposition}
\begin{proof}
    See Appendix~\ref{app:proof of classical equivalence}. The proof is a straightforward calculation of both Eqs.~\eqref{eq: classical equivalence 1} and~\eqref{eq: classical equivalence 2} using Definition~\ref{def:proto-probability} and the recoupling identity~\eqref{twohalvesintozeroone}.
\end{proof}
Another possible property of these proto-probabilities is the following:
\begin{definition}[Undirectedness of proto-probabilities]
    The proto-probability associated with the outcomes of an operation is undirected if it is invariant under inverting the ``preparing'' and ``measuring'' axes. For example,
    \be 
        \prob_\omega(X^\pm\gives{1/2}Y^\pm) = \prob_\omega(Y^\pm\gives{1/2}X^\pm).
    \ee
\end{definition}
\begin{proposition}
    For large ``preparing'' and ``measuring'' axes, the proto-probabilities are undirected.
\end{proposition}
\begin{proof}
    Consider $\prob_\omega(X^-\gives{1/2}Y^+)$ and $\prob_\omega(Y^+\gives{1/2}X^-)$. We know that the norms of the ``initial'' and ``final'' spin-networks are the same in both expressions, so we can write:
    \be
        \frac{\Theta(X,X^-,\frac{1}{2})\Theta(Y,Y^+,\frac{1}{2})}{\Delta_X\Delta_{Y^+}}\prob_\omega(X^-\gives{1/2}Y^+) = \frac{\Theta(X,X^-,\frac{1}{2})\Theta(Y,Y^+,\frac{1}{2})}{\Delta_{X^-}\Delta_Y}\prob_\omega(Y^+\gives{1/2}X^-).
    \ee
    Hence
    \be\label{eq:undirectedness}
        \prob_\omega(Y^+\gives{1/2}X^-) = \frac{\Delta_{X^-}\Delta_Y}{\Delta_X\Delta_{Y^+}}\prob_\omega(X^-\gives{1/2}Y^+).
    \ee
    The proto-probability is approximately undirected when both $X$ and $Y$ are large.
\end{proof}
An undirected proto-probability is automatically classically equivalent and can simply be denoted as
\be
    \prob_\omega(X^\pm Y^\mp).
\ee

The following proposition, also cited by Moussouris~\cite{moussouris1984a}, characterises the conditions under which an $N\times N$ real symmetric matrix $T^{kl}$ is the matrix of scalar products of $N$ vectors in a Euclidean space.
\begin{proposition}\label{prop:matrix of scalar products}
    Suppose $T^{kl}$ is a real symmetric $N\times N$ matrix. The following conditions are equivalent:
    \begin{itemize}
        \item There exist $D$-dimensional vectors $\{\vec{v}^k\}_{k=1}^N$ such that $T^{kl}=(\vec{v}^k, \vec{v}^l)$, the Euclidean scalar products of these vectors.
        \item $T^{kl}$ is positive semi-definite of rank $\leq D$.
        \item  $x_kT^{kl}x_l \geq 0$ for all real $\l\{x_k\r\}_{k=1}^{N}$, and the determinants of all symmetric $(D+1)\times(D+1)$ sub-matrices of $T^{kl}$ vanish.
    \end{itemize}
\end{proposition}

\noindent
The Spin--Geometry Theorem can now be stated in full.
\begin{theorem}[Spin--Geometry]\label{theorem: SGT}
    Let $\omega$ be a spin-network with at least four large open ends, $\delta$-classical open ends with respect to the half-unit exchange operation. 
    Then, for each pair $(X,Y)$ of these open ends, the (proto-)probability associated with the half-unit exchange from $X$ to $Y$ takes the form 
    \bea
        \prob_\omega(X^\pm Y^\pm) & = \frac{1}{2}(1 - \cos\theta_{XY}) + \cO(\eta)\\
        \prob_\omega(X^\pm Y^\mp) & = \frac{1}{2}(1 + \cos\theta_{XY}) + \cO(\eta),
    \eea
    where the $\theta_{XY}$ satisfy all the constraints of angles between directions obeying three-dimensional Euclidean geometry, and $\eta\ll1$ when $\delta\ll1$ and all open ends satisfy $X_i\gg1$.
\end{theorem}

\subsection{Proof}\label{section:Proof}
 
The Spin--Geometry Theorem is proved following Penrose's suggestions. First, an eigenvalue-type equation is established, equating the operation of linking two $\delta$-classical open ends of a spin-network $\omega$ with a 1-unit to the multiplication of $\omega$ by a scalar $\kappa$ depending on the angle-probing (proto-)probability, plus an error network. From these operations acting on $\omega$, a \textit{binor matrix} is built. The proof then consists in showing that the matrix composed of the $\kappa$'s, each divided by the size of the two units it links, is positive semi-definite, and that its rank is related to that of the binor matrix plus some error that depends on $\delta$-classicality and the scale of the ends involved. Then, Proposition~\ref{prop:matrix of scalar products} shows that this matrix is the matrix of three-dimensional Euclidean scalar products, thereby relating the angle-probing proto-probability to a genuine Euclidean angle, in the limit of vanishing $\delta$'s and large open ends.

Let us start with the following:
\begin{proposition}\label{prop:spin1cosequiv}
    Let 
    \be
        \omega:=\XYnet
    \ee
    be a spin-network with open ends, two of which are denoted $X$ and $Y$.
    Then, if $X$ and $Y$ denote two different open ends:
    \be\label{eq:eigenbinor equation + error}
        \XYnets{X}{Y}{1} = \kappa_{XY}\XYnet + \omega_e^{XY}, \q\q\q \forall \omega, X, Y,
    \ee
    where $\omega_e^{XY}$ is another spin-network that satisfies $\langle\omega,\omega_e^{XY}\rangle=0$, and 
    \be
        \kappa_{XY} = (2X)(2Y+1)\l(2\prob_\omega(X^-\gives{1/2}Y^+)-1-\frac{1}{2Y+1}\r).
    \ee
    Moreover, the two sides of this equation are both undirected and classically equivalent, although the proto-probability they depend on is not.
    Finally, if $X=Y$ denote the same open end:
    \be\label{eq:eigenbinor equation same end}
        \kappa_{XX} = (2X)(2X+2).
    \ee
\end{proposition}
\begin{proof}
    See Appendix~\ref{app:proof of spin1cosequiv}.  There, we first write the $\delta$-classicality condition for two successive half-unit exchanges from $X$ to $Y$. We then apply Eq.~\eqref{eq:equivalent propositions full error} (from the proof of Proposition~\ref{prop:classical equivalence}) to replace the second exchange by one that restores the units $X$ and $Y$, and Eq.~\eqref{twohalvesintozeroone} to rewrite the two exchanged half-units as a $0$-unit and a $1$-unit. We then use the spin-network inner product to write Eq.~\eqref{eq:eigenbinor equation + error}. This fixes $\kappa_{XY}$ as a ratio of inner products. Using Eq.~\eqref{twohalvesintozeroone} in the reverse direction, we can identify $\prob_\omega(X^-\gives{1/2}Y^+)$ in the expression for this ratio. The undirectedness and classical equivalence are straightforwardly computed using Eqs.~\eqref{eq:undirectedness} and~\eqref{eq:equivalent propositions full error}. Schur's lemma gives the case $X=Y$.
\end{proof}

Let $O_{XY}\omega$ denote the left-hand side of Eq.~\eqref{eq:eigenbinor equation + error}. We define
\be\label{eq:normalised kappa}
    \hat O_{XY}:=\frac{O_{XY}}{(2X)(2Y)}, \q\q \hat\kappa_{XY}:=\frac{\kappa_{XY}}{(2X)(2Y)}, \q\q \hat\omega_e^{XY}:=\frac{\omega_e^{XY}}{(2X)(2Y)},
\ee
so that $\hat O_{XY}\omega=\hat\kappa_{XY}\omega+\hat\omega_e^{XY}$. We measure the size of the error network on the same scale, through the number $\eta_{XY}\geq0$ defined by
\be\label{eq:definition eta}
    \norm{\hat\omega_e^{XY}} = \eta_{XY}\norm{\omega}.
\ee
We have $\eta_{XX}=0$ by Schur's lemma, and Appendix~\ref{app:proof of spin1cosequiv} shows that, for two different open ends,
\be\label{eq:size of eta}
    \eta_{XY} = \cO\l(\frac{1}{X}+\frac{1}{Y}+\abs{\delta_{XY}}\r).
\ee

We can build a binor matrix $\hat O$ (see Ref.~\cite{Penrose:1956phd} for the straightforward generalisation of a tensor matrix to a binor matrix) such that each element is an $\hat O_{XY}$. Moreover, we can build a scalar matrix $M$ such that each element is a $\hat\kappa_{XY}$, as well as another binor matrix $\hat\Omega_e$ such that each element is an $\hat\omega_e^{XY}$. We then have
\be
    \hat{O}\omega = M\otimes\omega + \hat{\Omega}_e,
\ee
where each index of an element of $\hat O$ is contracted appropriately to the corresponding element of $\omega$.

As is established in Proposition~\ref{prop:spin1cosequiv}, $M$ is a symmetric matrix as $M_{ji}$ is the direction-reversed, $\pm$-reversed version of $M_{ij}$. It is straightforward to check that $M$ is a positive semi-definite matrix. Indeed, define $\hat \omega_X$ as the detaching of a $1$-unit along the open end $X$ with weight $\frac{1}{2X}$, leaving the unit of this open end unchanged, with chirality fixed to having the 1-unit facing right. Then, $\hat\kappa_{XY}=\frac{\langle\omega,\hat O_{XY}\omega\rangle}{\langle\omega,\omega\rangle}=-\frac{\langle\hat \omega_X,\hat \omega_Y\rangle}{\langle\omega,\omega\rangle}$ for all open ends $X$ and $Y$. Consequently, for any real vector $c$
\bea
    c^\top Mc = \sum_{X,Y}c_X\hat\kappa_{XY}c_Y 
    = -\sum_{X,Y}\frac{\langle c_X\hat \omega_X,c_Y\hat \omega_Y\rangle}{\langle\omega,\omega\rangle}
    = \frac{\norm{\sum_Xc_X\hat \omega_X}}{\norm{\omega}} \geq 0.
\eea

To know the rank of $M$, more work is needed. First, recall that, by Sylvester's criterion, all principal minors of a positive semi-definite matrix are non-negative, and that those of order higher than its rank vanish. Hence finding the rank that $M$ takes in the limit $\eta\to0$ reduces to finding from which order on its principal minors vanish in this limit.

Define the $N^\text{th}$ ``principal minor'' network as the network, denoted $P_N(\hat O\omega)$\footnote{
    Note that this cannot be defined as a principal minor of the binor matrix $O\omega$, as a binor matrix is non-commutative and therefore dependent on a choice of multiplication order.
} such that
\be
    \langle\omega,P_N(\hat O\omega)\rangle
    =
    \prod_{k=1}^{N}\frac{1}{(2X_k)^2}\;
    \begin{tikzpicture}[font=\tiny, baseline={([yshift=-.5ex]current bounding box.center)}, scale=.8]
      \def\ym{3}      
      \def\dy{0.3}    
      \def\hk{0.2}    
      \def\hw{0.4}    
      \def\xc{3.95}   
      \def\cx{1.8}    
      \def\R{0.75}    
      \def\fan{1.0}   
      \def\ylo{0.9}   
      \def\yhi{5.25}  
      \pgfmathsetmacro\ybar{\ym+\hk/2}   
     
      \coordinate (Cb) at (\cx,{\ylo-\fan});
      \coordinate (Ct) at (\cx,{\yhi+\fan});
     
      \foreach \x in {0,0.7,1.4,2.6,3.6}
        \draw[thick, rounded corners=5pt] ($(Cb)!\R cm!(\x,\ylo)$) -- (\x,\ylo)
              -- (\x,\yhi) -- ($(Ct)!\R cm!(\x,\yhi)$);
     
      \foreach \x/\k/\rx in {0/1/0.55, 0.7/2/0.9, 1.4/3/1.25, 2.6/4/2.0, 3.6/5/2.35}{
        \pgfmathsetmacro\yu{\ym+\dy*\k}
        \pgfmathsetmacro\yl{\ym-\dy*\k}
        \pgfmathsetmacro\ry{(\yu+\hk-\yl)/2}
        \draw[thick] (\x,\yu) .. controls (\x-\hw,\yu) and (\x-\hw,\yu+\hk) .. (\x,\yu+\hk)
              -- (\xc,\yu+\hk)
              arc[start angle=90, end angle=-90, x radius=\rx, y radius=\ry]
              -- (\x,\yl);
        \node[left, inner sep=1pt] at (\x-0.75*\hw,\yu+\hk/2) {\scriptsize $1$};
        \node[above, inner sep=1pt] at (\x+0.3,\yl) {\scriptsize $1$};
      }
     
      \draw[line width=1.6pt] (\xc+0.25,\ybar) -- (\xc+2.7,\ybar);
      \node[above, inner sep=2pt] at (\xc+1.625,\ybar) {\scriptsize $\ldots$};
     
      \draw[thick, preaction={fill=white}, pattern=north east lines] (Cb) circle (\R);
      \draw[thick, preaction={fill=white}, pattern=north east lines] (Ct) circle (\R);
     
      \foreach \x/\lab in {0.7/X_2, 1.4/X_3, 2.6/X_{N-1}, 3.6/X_N}{
        \node[right] at (\x-0.1,\yhi-0.2) {\scriptsize $\lab$};
        \node[right] at (\x-0.1,\ym)      {\scriptsize $\lab$};
        \node[right] at (\x-0.1,\ylo+0.2) {\scriptsize $\lab$};
      }
      \foreach \y in {\yhi-0.2, \ym, \ylo+0.2}
        \node[left] at (0,\y) {\scriptsize $X_1$};
      \node at (2.15,\ym) {\scriptsize $\cdots$};
    \end{tikzpicture},
\ee
where the thick horizontal bar denotes the antisymmetrisation of the $1$-units.
\begin{proposition}\label{prop:principal minors + error terms}
    The principal minors of $M$ are equal to $\frac{\langle\omega,P_N(\hat O\omega)\rangle}{\langle\omega,\omega\rangle}$ plus error terms that depend on the open-end units and the $\delta$'s. Mathematically:
    \be\label{eq:principal minor error}
        \frac{\langle\omega, P_N(\hat O\omega)\rangle}{\langle\omega, \omega\rangle} = P_N(M) + \cO(\eta),
    \ee
    where $\eta := \max_{X\neq Y}\eta_{XY}$ for the $N$ open ends concerned. For a given $N$, the constant implied by $\cO$ depends neither on the network nor on the angles between its open ends.
\end{proposition}
\begin{proof}
    See Appendix~\ref{app:proof of principal minors + error terms}. 

    The proof uses that, by Proposition~\ref{prop:spin1cosequiv}, adding a normalised $1$-unit exchange multiplies $\omega$ by $\hat\kappa$, up to an error network. In a product of $N$ such exchanges, the term without errors is the product of the $\hat\kappa$'s, and these products assemble into the principal minor. Terms with a single error vanish, since error networks are orthogonal to $\omega$. All others contain at least two error networks, and the Cauchy--Schwarz inequality bounds them by the norms of these networks, which $\delta$-classicality and large units keep small.
\end{proof}
\begin{proposition}\label{prop:antisym4}
    The antisymmetrisation of $N\geq4$ 1-units vanishes:
    \be
    \underbrace{\begin{tikzpicture}[baseline={([yshift=-.5ex]current bounding box.center)}, scale=0.6]
        \coordinate (Au) at (-0.6,1);
        \coordinate (Ad) at (-0.6,-1);
        \node at (0,.5) {\scriptsize $\ldots$};
        \coordinate (Du) at (0.6,1);
        \coordinate (Dd) at (0.6,-1);
        \coordinate (s1) at (0.8,0);
        \coordinate (s2) at (-0.8,0);
        \draw[thick] (Ad) -- (Au) node[at end, above] {\scriptsize $1$};
        \draw[thick] (Dd) -- (Du) node[at end, above] {\scriptsize $1$};
        \draw[thick] (s1) -- (s2);
    \end{tikzpicture}}_{N\geq4\text{ edges}}=0.
    \ee
\end{proposition}
\begin{proof}
    Recall that a $1$-unit, in its (normalised, positive-dimensional) tensor expression, reads:
    \be 
        \sigma_{ab}^{cd}:= \frac{1}{2}\sum_{s\in S_2}\delta_a^{s(c)}\delta_b^{s(d)}.
    \ee
    Note that one can rewrite $\sigma_{ab}^{cd}$ as $\sigma_A^B$, where $A,B$ are compound indices. The dimension of the compound index, owing to the pairwise symmetry of the original indices, is determined by the number of equivalence classes of strings of indices under pairwise permutation symmetry: 
    $\operatorname{dim}A=\operatorname{dim}B=2j+1=3$. \newline 
    This means that for a fixed $A$ the $\sigma_A^B$'s form a $3$-dimensional vector space, so the determinant of any $(N\geq4)\times(N\geq4)$-dimensional matrix formed from $\sigma$'s must vanish. This is equivalent to saying that the antisymmetrisation of $N\geq4$ $1$-units vanishes.
\end{proof}

Finally, using Propositions~\ref{prop:principal minors + error terms} and~\ref{prop:antisym4}, we can conclude that, for any $N\geq4$ of the open ends considered,
\be\label{eq:minors vanish}
    P_{N\geq4}(M) = \cO(\eta),
\ee
and so $P_{N\geq4}(M)\to0$ as $\eta\to0$.

\hidetoc{\subsubsection*{Conclusion}}

So, for at least four open ends that are large and pairwise $\delta$-classical, we have $\eta\ll1$. Then, the principal minors of $M$ of order four and above are negligible, and vanish in the limit $X_i\to\infty$ and $\delta\to0$. Proposition~\ref{prop:matrix of scalar products} then applies to the limit of $M$, and so its elements are the scalar products of three-dimensional unit vectors, i.e.\ the cosines of the angles $\theta_{XY}$ between them. We obtain in this limit
\be\label{eq:limit k_XY}
    \frac{2Y+2}{2Y}\l(2\frac{2Y+1}{2Y+2}\prob_\omega(X^-\gives{1/2}Y^+)-1\r) \to 2\prob_\omega(X^\pm Y^\mp)-1 = \operatorname{cos}{\theta_{XY}}.
\ee
Hence
\be\label{P equals positive cosine}
    \prob_\omega(X^\pm Y^\mp) = \frac{1}{2}(1+\operatorname{cos}{\theta_{XY}}),
\ee
with the converse
\be\label{P equals negative cosine}
    \prob_\omega(X^\mp Y^\mp) = \frac{1}{2}(1-\operatorname{cos}{\theta_{XY}}).
\ee

It has thus been shown that $\delta$-classicality and large open-end units give rise to angles, described by real numbers, between directions that vary continuously and obey three-dimensional Euclidean geometry..
\\
This proves the theorem. $\qedsymbol$
\\

The key difference from the proof of Moussouris~\cite{moussouris1984a} is that this proof invokes a \textit{deus ex machina} from the quantum formalism (states, operators acting on Hilbert spaces) inside spin-networks, thereby presupposing the very structures the theorem is meant to derive. Szabados~\cite{Szabados:2021uff} uses no spin-network: he takes independent aligned spins and shows that their angles become sharp for large spins. In their treatment, a spin-network is promoted to a quantum state upon which an operator (the scalar-product or cosine operator) acts, and the remainder of the proof follows from the properties of this operator and the eigenvalues of the resulting matrix. The present proof avoids this entirely by working within the combinatorics of binors and spin-network norms.

Let us close this proof with the following remarks.

\begin{remark}[Are the angles probed or produced?]\label{remark: angle}
    The angle $\theta_{XY}$ between two open ends $X$ and $Y$ is not a pre-existing property of the spin-network that the half-unit exchange merely uncovers, at least not before $\delta$-classicality is reached. An angle is mathematically brought into being by the probing operation: it is the specific combination of the network's combinatorial data that appears in the proto-probability formula for this particular operation. Prior to probing, the mathematical description of the theory only involves the norm of the spin-network, the units labelling its edges, and the rational proto-probabilities for various couplings, but no angles, for they are not among the combinatorial ingredients of the theory. To the user, like in quantum theory, this angle only appears upon a reading of the relative frequencies of outcomes of the operation. The $\delta$-classicality condition tells us that the repetitions involved in studying relative frequencies do not change the angle we obtain out of them. Hence, in this regime, the angles can be said to be ``probed'' by the measurement. In that case, the angles coexist operationally, and Theorem~\ref{theorem: SGT} tells us that together they obey three-dimensional Euclidean geometry. Outside of this regime, however, one cannot assume this, and each measurement participates in the production of the parameters in terms of which the proto-probability arising from the next measurement is expressed. No self-consistent angle assignment survives; in this sense, the geometry, and not merely the outcomes, is produced by the operations.
\end{remark}

\begin{remark}[The ``volume'']
    Consider the third principal minor of $M$. Proposition~\ref{prop:principal minors + error terms} says that $\langle\omega, P_3(\hat O\omega)\rangle= \l(P_3(M)+\cO(\eta)\r)\langle\omega,\omega\rangle$. Moreover, the following proposition holds:
    \begin{proposition}\label{prop:antisym3}
        The antisymmetrisation of three 1-units is proportional to two three-$1$-unit vertices:
        \be
            \begin{tikzpicture}[baseline={([yshift=-.5ex]current bounding box.center)}, scale=0.6]
                \coordinate (Au) at (-0.5,1);
                \coordinate (Ad) at (-0.5,-1);
                \coordinate (Bu) at (0,1);
                \coordinate (Bd) at (0,-1);
                \coordinate (Du) at (0.5,1);
                \coordinate (Dd) at (0.5,-1);
                \coordinate (s1) at (0.8,0);
                \coordinate (s2) at (-0.8,0);
                \draw[thick] (Ad) -- (Au) node[at end, above] {\scriptsize $1$};
                \draw[thick] (Dd) -- (Du) node[at end, above] {\scriptsize $1$};
                \draw[thick] (Bd) -- (Bu) node[at end, above] {\scriptsize $1$};
                \draw[thick] (s1) -- (s2);
            \end{tikzpicture} = -\frac{1}{4} \vertex{1}{1}{1} \vertex{1}{1}{1}.
        \ee
    \end{proposition}
    \begin{proof}
        See Appendix~\ref{app:proof of antisym3}. As in the proof of Proposition~\ref{prop:antisym4}, a $1$-unit behaves as an index taking three values. Antisymmetrising three of them gives the determinant of a $3\times3$ matrix of Kronecker deltas, i.e.\ a product of two Levi-Civita symbols. The vertex of three $1$-units is, up to a factor, the only network with these three ends, hence the Levi-Civita symbol itself.
    \end{proof}
    Hence we can write the following:
    \be
        \frac{\langle\omega,P_3(\hat O\omega)\rangle}{\langle\omega,\omega\rangle} = \;-\frac{1}{4}\;\frac{1}{(2X)^2(2Y)^2(2Z)^2}\;
        \frac{
            \l\langle
            \begin{tikzpicture}[baseline={([yshift=-5ex]current bounding box.center)}, scale=.6]
                \coordinate (O)   at (0,0);
                \draw[thick, pattern=north east lines] (O) circle (1);
                \foreach \angle/\label in {60/$Z$, 90/$Y$, 120/$X$} {
                    \coordinate (O\label) at ($(O) + (\angle:1)$);
                    \coordinate (\label) at ($(O\label) + (\angle:2)$);
                    \draw[thick] (O\label) -- (\label) node[at end, above] {\tiny \label};
                }
            \end{tikzpicture} ,
            \begin{tikzpicture}[font=\tiny, baseline={([yshift=-5ex]current bounding box.center)}, scale=.21]
                \def\R{2.85}    
                \def\gap{0.18}  
             
                \coordinate (X0) at (-1.45,2.45);  \coordinate (X1) at (-4.25,7.3);
                \coordinate (Y0) at (0,\R);        \coordinate (Y1) at (0,8.45);
                \coordinate (Z0) at (1.45,2.45);   \coordinate (Z1) at (4.25,7.3);
                
                \coordinate (xl) at ($(X0)!0.264!(X1)$);  \coordinate (xu) at ($(X0)!0.573!(X1)$);
                \coordinate (zl) at ($(Z0)!0.293!(Z1)$);  \coordinate (zu) at ($(Z0)!0.573!(Z1)$);
                \coordinate (yl) at (0,5.07);             \coordinate (yu) at (0,6.67);
                \coordinate (tl) at (-1.3,4.5);           \coordinate (tu) at (-2.18,6.05);
                
                \draw[thick] (X0) -- (X1) node[above] {\scriptsize $X$};
                \draw[thick] (Z0) -- (Z1) node[above] {\scriptsize $Z$};
                
                \draw[thick] (xl) -- node[above left, inner sep=1pt] {\scriptsize $1$} (tl);
                \draw[thick] (tl) -- node[above, inner sep=1pt] {\scriptsize $1$} (yl);
                \draw[thick][name path=low] (tl) -- node[pos=0.78, above, inner sep=2pt] {\scriptsize $1$} (zl);
                \draw[thick] (xu) -- node[above left, inner sep=1pt] {\scriptsize $1$} (tu);
                \draw[thick] (tu) -- node[above, inner sep=1pt] {\scriptsize $1$} (yu);
                \draw[thick][name path=up]  (tu) -- node[pos=0.8, above, inner sep=2pt] {\scriptsize $1$} (zu);
                
                \path[name path=yleg] (Y0) -- (Y1);
                \path[name intersections={of=yleg and low, by=cl}];
                \path[name intersections={of=yleg and up,  by=cu}];
                \draw[thick] (Y0) -- ($(cl)-(0,\gap)$);
                \draw[thick] ($(cl)+(0,\gap)$) -- ($(cu)-(0,\gap)$);
                \draw[thick] ($(cu)+(0,\gap)$) -- (Y1) node[above] {\scriptsize $Y$};
                
                \node[right] at (0,3.5) {\scriptsize $Y$};
                \node[right] at (0,6.2) {\scriptsize $Y$};
                \node[left]  at ($(X0)!0.1!(X1)$)  {\scriptsize $X$};
                \node[left]  at ($(X0)!0.42!(X1)$) {\scriptsize $X$};
                \node[right] at ($(Z0)!0.1!(Z1)$)  {\scriptsize $Z$};
                \node[right] at ($(Z0)!0.43!(Z1)$) {\scriptsize $Z$};
                
                \draw[thick, pattern=north east lines] (0,0) circle (\R);
            \end{tikzpicture}
            \r\rangle
        }{\langle\omega,\omega\rangle} = P_3(M) + \cO(\eta).
    \ee

    Moreover, as we have shown that $M$ tends to a matrix of scalar products of three-dimensional unit vectors $u_I$, its third principal minor tends to the squared volume of the parallelepiped they span. In terms of the vectors $v_I:=2I\,u_I$ of length $2I$, this reads $P_3(M)\to\frac{V^2_{XYZ}}{(2X)^2(2Y)^2(2Z)^2}$, with $V^2_{XYZ}=\vert(v_X\wedge v_Y)\cdot v_Z\vert^2$. Hence, as the open ends grow large and $\delta$-classical,
    \be
        \begin{tikzpicture}[font=\tiny, baseline={([yshift=-5ex]current bounding box.center)}, scale=.21]
            \def\R{2.85}    
            \def\gap{0.18}  
         
            \coordinate (X0) at (-1.45,2.45);  \coordinate (X1) at (-4.25,7.3);
            \coordinate (Y0) at (0,\R);        \coordinate (Y1) at (0,8.45);
            \coordinate (Z0) at (1.45,2.45);   \coordinate (Z1) at (4.25,7.3);
            
            \coordinate (xl) at ($(X0)!0.264!(X1)$);  \coordinate (xu) at ($(X0)!0.573!(X1)$);
            \coordinate (zl) at ($(Z0)!0.293!(Z1)$);  \coordinate (zu) at ($(Z0)!0.573!(Z1)$);
            \coordinate (yl) at (0,5.07);             \coordinate (yu) at (0,6.67);
            \coordinate (tl) at (-1.3,4.5);           \coordinate (tu) at (-2.18,6.05);
            
            \draw[thick] (X0) -- (X1) node[above] {\scriptsize $X$};
            \draw[thick] (Z0) -- (Z1) node[above] {\scriptsize $Z$};
            
            \draw[thick] (xl) -- node[above left, inner sep=1pt] {\scriptsize $1$} (tl);
            \draw[thick] (tl) -- node[above, inner sep=1pt] {\scriptsize $1$} (yl);
            \draw[thick][name path=low] (tl) -- node[pos=0.78, above, inner sep=2pt] {\scriptsize $1$} (zl);
            \draw[thick] (xu) -- node[above left, inner sep=1pt] {\scriptsize $1$} (tu);
            \draw[thick] (tu) -- node[above, inner sep=1pt] {\scriptsize $1$} (yu);
            \draw[thick][name path=up]  (tu) -- node[pos=0.8, above, inner sep=2pt] {\scriptsize $1$} (zu);
            
            \path[name path=yleg] (Y0) -- (Y1);
            \path[name intersections={of=yleg and low, by=cl}];
            \path[name intersections={of=yleg and up,  by=cu}];
            \draw[thick] (Y0) -- ($(cl)-(0,\gap)$);
            \draw[thick] ($(cl)+(0,\gap)$) -- ($(cu)-(0,\gap)$);
            \draw[thick] ($(cu)+(0,\gap)$) -- (Y1) node[above] {\scriptsize $Y$};
            
            \node[right] at (0,3.5) {\scriptsize $Y$};
            \node[right] at (0,6.2) {\scriptsize $Y$};
            \node[left]  at ($(X0)!0.1!(X1)$)  {\scriptsize $X$};
            \node[left]  at ($(X0)!0.42!(X1)$) {\scriptsize $X$};
            \node[right] at ($(Z0)!0.1!(Z1)$)  {\scriptsize $Z$};
            \node[right] at ($(Z0)!0.43!(Z1)$) {\scriptsize $Z$};
            
            \draw[thick, pattern=north east lines] (0,0) circle (\R);
        \end{tikzpicture} \longrightarrow \; -4V^2_{XYZ} 
        \begin{tikzpicture}[baseline={([yshift=-5ex]current bounding box.center)}, scale=.6]
            \coordinate (O)   at (0,0);
            \draw[thick, pattern=north east lines] (O) circle (1);
            \foreach \angle/\label in {60/$Z$, 90/$Y$, 120/$X$} {
                \coordinate (O\label) at ($(O) + (\angle:1)$);
                \coordinate (\label) at ($(O\label) + (\angle:2)$);
                \draw[thick] (O\label) -- (\label) node[at end, above] {\tiny \label};
            }
        \end{tikzpicture},
    \ee
    where both sides, which grow with the units, are understood to be divided by $(2X)^2(2Y)^2(2Z)^2$. 
    This equation is the combinatorial counterpart of loop quantum gravity's volume-squared operator built from $\varepsilon_{ijk}J^i J^j J^k$~\cite{Ashtekar_Lewandowski_1993,PietriRovelli1996,BrunnemannThiemann_2006}. In those terms, the proof shows ``semi-classical'' (understood as $\delta$-classical and large open-end units) limit of the squared-volume operator from pure combinatorics and with no recourse to quantisation of spacetime at any point.
\end{remark}

\section{Quantum mechanics}\label{section:Quantum Mechanics}

The Spin--Geometry Theorem shows that $\delta$-classicality makes it possible to recover angles that obey Euclidean geometry and parameterise the (proto-)probability rule for certain repeatable operations. These angles need not be literal spatial angles; they more generally parameterise an abstract $\SO(3)$ sphere. This section investigates the form and content one can give to the spin-networks generating such (proto-)probabilities.

\subsection{Quantum states and correlations}

The particular form of the (proto-)probabilities given by Theorem~\ref{theorem: SGT} shows that this sphere can be identified naturally with the Bloch sphere of a general qubit system. Since the correct Born rule is reproduced, it follows straightforwardly that a complete tomography of a half-unit detached from a large $X$-unit can be performed against any other large ($\delta$-classical) unit, provided they point in at least three independent directions. The resulting (proto-)probabilities identify this detached half-unit as the quantum state $\ket{1}_{\vec{X}}$. This state is ``prepared'' by the \textit{preparation axis} associated with the large $X$-unit, whilst the \textit{measurement axis} associated with a large $Y$-unit ``measures'' it in the basis $\{\ket{0}_{\vec{Y}},\ket{1}_{\vec{Y}}\}$.

As the Spin--Geometry Theorem provides a spin-network with pure states like qubits, one can also produce maximally mixed states as 
\be
    \prob_\omega\,(X\frac{1}{2}\mapsto X^\pm)=\abs{\frac{\Delta_{X^\pm}}{\Theta(X^\pm,X,\frac{1}{2})}} \frac{\norm{\XoYnet[X^\pm]}}{\norm{\XYnet 
    \begin{tikzpicture}[baseline={([yshift=-.5ex]current bounding box.center)}, scale=0.2]
        \coordinate (A) at (0,3);
        \coordinate (B) at (3,3);
        \draw[thick] (A) -- (B) node[midway, above] {\scriptsize $\frac{1}{2}$};
    \end{tikzpicture} }} = \frac{1}{2}\abs{\frac{\Delta_{X^\pm}}{\Delta_X}} \longrightarrow \frac{1}{2}.
\ee
Note that this mathematically holds regardless of $\delta$-classicality; only $X$ needs to be large. However, without a concept of direction in the first place, one can still construct a maximally mixed state, but it is not possible to specify \textit{of what} it is a maximally mixed state, since the notion of a ``system'' is lacking.

The theory, however, would be far less interesting if restricted to producing single qubits alone. The qubit product naturally extends to product states of qubits; it is shown in Appendix~\ref{appendix:Tomography of the spin-1 edge} that symmetric pairs of qubits are also produced in spin-networks. There, the detachment and coupling of a $1$-unit is decomposed into two successive half-unit exchanges. Since $\delta$-classical ends are barely affected by the first, the two (proto-)probabilities are equal and multiply, giving $\frac{1}{4}(1\pm\cos\theta_{XY})^2$, where $\pm$ is dependent on whether both qubits are aligned or anti-aligned. The remaining cases follow from Proposition~\ref{prop:spin1cosequiv} and from the (proto-)probabilities summing to $1$. The (proto-)probabilities are independent of the specific $Y$ end chosen (given it is $\delta$-classical with $X$ for the half-unit exchange) and so state tomography is possible for those quantum states.
This is also sufficient to produce any maximally entangled bipartite (i.e.\ Bell) state within spin-networks, since they can be written as spin states:
\bea
    \ket{\phi^-} & = \frac{1}{\sqrt{2}}(\ket{00}-\ket{11}) \equiv \ket{1,0}_{\vec{x}} \\    
    \ket{\phi^+} & = \frac{1}{\sqrt{2}}(\ket{00}+\ket{11}) \equiv \ket{1,0}_{\vec{y}} \\
    \ket{\psi^+} & = \frac{1}{\sqrt{2}}(\ket{01}+\ket{10}) \equiv \ket{1,0}_{\vec{z}}.
\eea
Finally the state $\ket{\psi^-}= \frac{1}{\sqrt{2}}(\ket{01}-\ket{10})$ is represented as a single disconnected half-unit, which reproduces the expected defining probabilities (here the $\pm$ signs are correlated between $X^\pm$ and $Y^\pm$):
\be
    \prob_\omega(XY\frac{1}{2}\mapsto X^\pm Y^\pm) = \abs{\frac{\Delta_{X^\pm}\Delta_{Y^\pm}}{\Theta(X^\pm,X,\frac{1}{2})\Theta(Y^\pm,Y,\frac{1}{2})}} \frac{\norm{\XYnets{X^\pm}{Y^\pm}{}}}{\norm{\XYnet 
    \begin{tikzpicture}[baseline={([yshift=-.5ex]current bounding box.center)}, scale=0.2]
        \coordinate (A) at (0,3);
        \coordinate (B) at (3,3);
        \draw[thick] (A) -- (B) node[midway, above] {\scriptsize $\frac{1}{2}$};
    \end{tikzpicture} }} = \frac{1}{4}(1-\operatorname{cos}(\theta_{XY})),
\ee
and similarly,
\be
    \prob_\omega(XY\frac{1}{2}\mapsto X^\pm Y^\mp) = \frac{1}{4}(1+\operatorname{cos}(\theta_{XY})).
\ee
The production of this state allows one to build a Bell scenario where a $\ket{\psi^-}$ state is handed over to Alice and Bob and where the correlation function coming from the two above equalities implies that $E(x,y)=-\cos\theta_{XY}$, with $x,y$ denoting Alice's and Bob's settings, i.e.\ their respective choice of which open end they choose as a measurement axis. A quick calculation shows that these correlations are non-signalling:
\bea
    \sum_b\prob_\omega(XY\frac{1}{2}\mapsto X^aY^b) & = \sum_b\abs{\frac{\Delta_{X+a}}{\Theta(X+a,X,\frac{1}{2})} \frac{\Delta_{Y+b}}{\Theta(Y+b,Y,\frac{1}{2})}} \frac{\norm{\XYnets{X+a\quad}{Y+b}{}}}{\norm{\XYnet 
    \begin{tikzpicture}[baseline={([yshift=-.5ex]current bounding box.center)}, scale=0.2]
        \coordinate (A) at (0,3);
        \coordinate (B) at (3,3);
        \draw[thick] (A) -- (B) node[midway, above] {\scriptsize $\frac{1}{2}$};
    \end{tikzpicture} }} \\
    & = 
    \abs{\frac{\Delta_{X+a}}{\Theta(X+a,X,\frac{1}{2})}} \frac{\norm{\XoYnet[X+a]}}{\norm{\XYnet 
    \begin{tikzpicture}[baseline={([yshift=-.5ex]current bounding box.center)}, scale=0.2]
        \coordinate (A) at (0,3);
        \coordinate (B) at (3,3);
        \draw[thick] (A) -- (B) node[midway, above] {\scriptsize $\frac{1}{2}$};
    \end{tikzpicture} }} \\
    & = \prob_\omega(X\frac{1}{2}\mapsto X^a),
\eea
and vice versa, where $x,y=X,Y$ denote the choice of the axis, and $a,b=\frac{1}{2}$. 
As expected, and given a spin-network with the correct maximising angles, one can thus violate a CHSH inequality up to the Tsirelson bound $2\sqrt{2}$.

Moreover, it is shown in Appendix~\ref{appendix:Tomography of the spin-1 edge} that we can measure individual qubits of a produced quantum state $\ket{1,0}_{\vec{X}}$. The $1$-unit is split into two half-units, one coupled to $Y$ and the other to $Z$. Then, Eq.~\eqref{eq:recoupling to 0 and 1 units} replaces each coupling by either no link or a $1$-unit link, so that only $1$-unit links between pairs of the ends $X$, $Y$ and $Z$ remain. By Proposition~\ref{prop:spin1cosequiv}, each of them contributes a factor $\kappa$, hence a cosine for large $\delta$-classical ends. The resulting (proto-)probability is then:
\bea
    \prob_\omega(X\gives{1}Y',Z') & = \abs{\frac{\Delta_1\Delta_{Y^\prime} \Delta_{Z^\prime} \Delta_{X}}{\Theta(\frac{1}{2},\frac{1}{2},1)\Theta(Y^\prime,Y,\frac{1}{2}) \Theta(Z^\prime,Z,\frac{1}{2})\Theta(X,X,1)}} \frac{\norm{
        \begin{tikzpicture}[baseline={([yshift=-.5ex]current bounding box.center)}, scale=.4]
            \coordinate (O) at (0,0);
            \foreach \angle/\label in {50/Y, 90/X, 130/Z} {
                \coordinate (O\label) at ($(O) + (\angle:1)$);
                \coordinate (\label) at ($(O\label) + (\angle:3)$);
            }
            \coordinate (ZZ) at ($(OZ)!.45!(Z)$);       
            \coordinate (YY) at ($(OY)!.8!(Y)$);      
            \coordinate (XX) at ($(OX)!.28!(X)$);      
            \coordinate (px) at (-.85,0);
            \coordinate (P)  at (px |- YY);            
            \draw[thick, pattern=north east lines] (O) circle (1);
            \draw[thick] (OZ) -- (ZZ) node[midway, left]  {\scriptsize $Z$};
            \draw[thick] (ZZ) -- (Z)  node[at end, above] {\scriptsize $Z'$};
            \draw[thick] (OX) -- (XX) node[midway, right] {\scriptsize $X$};
            \draw[thick] (XX) -- (X)  node[at end, above] {\scriptsize $X$};
            \draw[thick] (OY) -- (YY) node[midway, right] {\scriptsize $Y$};
            \draw[thick] (YY) -- (Y)  node[at end, above] {\scriptsize $Y'$};
            \draw[thick] (ZZ) -- (P)  node[midway, above left, inner sep=1pt] {\scriptsize $\frac12$};
            \draw[thick] (P)  -- (YY) node[pos=.6, above] {\scriptsize $\frac12$};
            \draw[thick] (P)  -- (XX) node[midway, below left, inner sep=1pt] {\scriptsize $1$};
        \end{tikzpicture}    
    }}{\norm{
        \begin{tikzpicture}[baseline={([yshift=-.5ex]current bounding box.center)}, scale=.4]
            \coordinate (O) at (0,0);
            \draw[thick, pattern=north east lines] (O) circle (1);
            \foreach \angle/\label in {50/Y, 90/X, 130/Z} {
                \coordinate (O\label) at ($(O) + (\angle:1)$);
                \coordinate (\label) at ($(O\label) + (\angle:1.5)$);
                \draw[thick] (O\label) -- (\label) node[at end, above] {\scriptsize $\label$};
            }
        \end{tikzpicture}
    }} \\
    & \simeq \frac{1}{4} \l(1+(-1)^{Y+Z-Y'-Z'}(-\cos{\theta_{ZY}} + 2\cos{\theta_{XZ}}\cos{\theta_{XY}})\r), \text{ when }X,Y,Z\gg1,
\eea
which is the probability given by quantum mechanics.
Note that in the case of a state $\ket{1,\pm1}_{\vec{u}}$, the (proto-)probabilities associated with the outcomes of measuring each qubit along $Y$ or $Z$ reduce to the product $\prob_\omega((X\pm1)\gives{1}Y',Z') = \prob_\omega(\,(X\pm1)\,Y'\,)\cdot\prob_\omega(\,(X\pm1)\,Z'\,)$.

\subsection{How to use the theory?}

Now that the production of the Born rule, of single-qubit states, and of maximally entangled and product two-qubit states has been shown, it remains to present an attempt at \textit{how} the theory is to be used: given a physical situation, which spin-network is to be assigned to it, and how are its open ends, its operations, and the angles they produce to be read? This subsection tries to answer these questions in the regime where they have a definite answer, that of $\delta$-classical spin-networks, in which the theory reproduces quantum mechanics. What becomes of them below $\delta$-classicality is the subject of the next subsection.

Following Bohr~\cite{Bohr1949}, however far quantum phenomena go beyond classical explanation, the account of an experiment, of its arrangement as well as of its results, must be given in classical terms, since only these allow one to communicate unambiguously what was done and what was learned. We therefore picture an experimenter who frames her questions in classical terms. The elementary ones are yes/no questions, such as ``does the photon leave the interferometer through this port?'' or ``is the particle in this well?''. A richer question, such as ``in which direction is this spin oriented?'', is answered by composing several yes/no questions and reconstructing the answer from their combined statistics. Note that a question is not a mere sequence of signifiers: it is embodied in an arrangement of preparation and measurement apparatuses, possibly with further operations in between, within the physical situation wherein the experimenter finds herself.

Not everything in a physical situation matters to determine an answer: neither every detail of the apparatuses, nor of the system, nor of the web of interactions surrounding them. Indeed, in an idealised Stern--Gerlach scenario, the mass of the particles, the position of the magnets, etc.\ do not (usually) determine in which half of the screen the particles will leave a spot. Asking the question ``will the particle leave a spot in the upper half?'' then involves only a subset of the exhaustive physical description of the situation, e.g.\ its spin and directional subset. Hence a specific question selects a specific physical sector (or a combination of several of those), and once this sector is selected, what determines the answer (or its statistics) to the question is the \textit{relational skeleton} of the sector-selected situation, namely which of its parts are related, by how many elementary relations, and how these relations are joined together. It is this skeleton that a spin-network represents: its units count the relations, its vertices record how they are joined, and its open ends are the parts of the situation on which a question can be posed.

Therefore, the angle $\theta_{XY}$ is not, in general, a spatial angle, and the network does not say which physical parameter it is. This is fixed by the description of the apparatuses in terms of their classical control parameters, through a relation $\theta_{XY}=f(\text{settings})$ that is not part of the network. In general, $\theta_{XY}$ is whatever parameter this description assigns to the relation between the preparation and measurement. What the network guarantees is that all such parameters, for all pairs of its $\delta$-classical open ends, relate to one another as angles between directions do in three-dimensional Euclidean geometry.
So, a \textit{single} spin-network is assigned to a specific physical situation together with a specified (type of) question, for instance about the direction of a spin, or about the port through which a photon leaves an interferometer; each particular question of that type is then an operation on this network. 
Note that, as established in Section~\ref{section: Operations and delta-classicality}, the user of the theory still in general sits \textit{outside} of the spin-network. Her choices of the question, of the open ends on which it is asked, and of the direction of the operation, are not described within the network.

The assignment then could proceed as follows. A yes/no question is a half-unit exchange between two open ends, directed from the end chosen as preparation apparatus, say $X$, to the end chosen as measurement apparatus, say $Y$; its two outcomes, $Y^+$ and $Y^-$, are the two possible answers. Each half-unit exchange lowers the preparation end by one half: an end of unit $X$ can initiate at most $2X$ exchanges, and its unit thus measures how many times the preparation can be repeated. For classical laboratory apparatuses, this number is astronomically large, as are the resource to store the results, and so repetitions can be assumed to be costless.
The bulk is what ties all these ends together. It is what allows two devices to stand in a definite relation, e.g.\ a relative orientation, and hence to serve as the preparation and the measurement of one and the same question. In quantum-mechanical terms, the bulk is what allows to assign a preparation and a measurement (or rather the prepared and measured states) in a common Hilbert space, so that they can be contracted into an amplitude at all.

Consider a qubit prepared with spin up along a given direction. To measure its spin along another direction, the experimenter may choose among several Stern--Gerlach magnets with different fixed orientations or rotate a single magnet to the desired orientation. In quantum mechanics, provided that the same preparation and measurement directions are realised, the predicted outcome probabilities are identical.

In the spin-network description, these two arrangements may correspond to networks with different combinatorial structures. In general, the proto-probabilities depend on how the relevant open ends are interconnected through the bulk of the network. The Spin--Geometry Theorem shows that, in the \(\delta\)-classical limit, the relevant information about this structure can be summarised by a single geometrical parameter, namely the relative angle between the preparation and measurement directions. What thus emerges in this limit is also the possibility of abstracting away from the particular physical realisation of an experiment, allowing us to speak of the same experiment being performed with different apparatuses.

Likewise, the exchanged half-unit is what quantum mechanics calls the system. The question gives it its physical instantiation: a spin-$\frac{1}{2}$ particle in one situation, a photon in an interferometer or a particle in a double well in others. What an elementary relation is, independently of any question, is then meaningless. Its meaning is fixed only teleologically. The system associated with a half-unit is defined by that which, at $\delta$-classicality, is exchanged between two apparatuses and receives its physical instantiation from the question. Had the network not been $\delta$-classical, no system would have appeared at all.

\begin{figure}[htbp]
    \centering

    \begin{subfigure}[b]{0.49\linewidth}
        \centering
        \resizebox{\linewidth}{!}{%
        \begin{tikzpicture}[
            >=Stealth,
            line width=0.8pt,
            magnet_base/.style={thick, rounded corners=1pt},
            comp1_draw/.style={draw=green!40!black},
            comp1_fill/.style={fill=green!10},
            comp2_draw/.style={draw=blue!50!cyan},
            comp2_fill/.style={fill=blue!10!cyan!10},
            magnet1/.style={magnet_base, comp1_draw, comp1_fill},
            magnet2/.style={magnet_base, comp2_draw, comp2_fill},
            frame_axis/.style={->, violet!80, thick},
            magnet_axis/.style={->, thick},
            beam/.style={
                draw=red!80!black,
                thick,
                dashed,
                preaction={draw, orange!50, line width=2.5pt, opacity=0.5}
            }
            ]

            \begin{scope}[shift={(-1.5,-1)}, scale=0.7]
                \draw[frame_axis] (0,0) -- (1.5,0) node[right] {\scriptsize $\vec{y}$};
                \draw[frame_axis] (0,0) -- (0,1.5) node[above] {\scriptsize $\vec{z}$};
                \draw[frame_axis] (0,0) -- (-.75,-.75) node[below left] {\scriptsize $\vec{x}$};
            \end{scope}

            \node[magnet_base, comp1_draw, comp1_fill, minimum width=1.5cm, minimum height=0.6cm, font=\small\bfseries] (source) at (-.2,-.2) {Source};

            \draw[magnet1] (1.5, 0.2) -- (1.5, 1) -- (1.9, 1) -- (1.9, 0.2) -- (1.7, 0.2) -- cycle;
            \draw[magnet1] (1.5, -0.8) -- (1.5, -1.4) -- (1.9, -1.4) -- (1.9, -0.8) -- (1.7, -0.6) -- cycle;
            \draw[magnet_axis, green!40!black] (1.7, -1.6) -- (1.7, 1.4) node[above] {\scriptsize $\vec{n}$};

            \draw[beam] (source.east) -- (1.7,-.2);

            \coordinate (SG2_in) at (4.3, 0.5);

            \draw[beam] (1.7, -0.2) to[out=0, in=180] (SG2_in);
            \node[above left] at (4, 0.5) {\scriptsize $\ket{\uparrow_{\vec{n}}}$};

            \draw[beam] (1.9, -0.2) to[out=0, in=180] (3.0, -0.9) -- (3, -0.9);
            \node[below,] at (2.6, -.8) {\scriptsize $\ket{\downarrow_{\vec{n}}}$};
            \draw[fill=gray!60, draw=black] (3, -0.7) rectangle (3.1, -1.1); 

            \begin{scope}[shift={(4.3, 0.5)}, rotate=-30]
                \draw[magnet2] (-0.2, 0.4) -- (-0.2, 1.2) -- (0.2, 1.2) -- (0.2, 0.4) -- (0, 0.4) -- cycle;
                \draw[magnet2] (-0.2, -0.6) -- (-0.2, -1.2) -- (0.2, -1.2) -- (0.2, -0.6) -- (0, -0.4) -- cycle;
                \draw[magnet_axis, blue!50!cyan] (0, -1.4) -- (0, 1.6) node[above] {\scriptsize $\vec{m}$};

                \coordinate (SG2_out_up) at (1.2, 0.5);
                \coordinate (SG2_out_down) at (1.2, -0.5);
            \end{scope}

            \draw[
                comp2_draw,
                line width=2.5pt,
                line cap=round
            ] (6.8, -1.4) -- (6.8, 1.4) node[above, font=\small\bfseries] {Screen};
            \coordinate (screen_up) at (6.8, 0.6);
            \coordinate (screen_down) at (6.8, -0.6);

            \draw[beam] (SG2_in) to[out=0, in=180] (screen_up);
            \draw[beam] (SG2_in) to[out=0, in=180] (screen_down);

            \node[above left] at (6.5, .6)  {\scriptsize $\ket{\uparrow_{\vec{m}}}$};
            \node[below left] at (6.5, -.5) {\scriptsize $\ket{\downarrow_{\vec{m}}}$};
        \end{tikzpicture}%
        }
        \caption{Stern--Gerlach experiment.}
        \label{fig:Stern-Gerlach physical situation}
    \end{subfigure}%
    \hfill
    \begin{subfigure}[b]{0.49\linewidth}
        \centering
        \resizebox{\linewidth}{!}{%
        \begin{tikzpicture}[
            >=Stealth,
            line width=0.8pt,
            component_base/.style={thick, rounded corners=1pt},
            comp1_draw/.style={draw=green!40!black},
            comp1_fill/.style={fill=green!10},
            comp2_draw/.style={draw=blue!50!cyan},
            comp2_fill/.style={fill=blue!10!cyan!10},
            splitter1/.style={component_base, comp1_draw, comp1_fill},
            splitter2/.style={component_base, comp2_draw, comp2_fill},
            mirror/.style={fill=gray!60, draw=black},
            frame_axis/.style={->, violet!80, thick},
            beam/.style={
                draw=red!80!black,
                thick,
                dashed,
                preaction={draw, orange!50, line width=2.5pt, opacity=0.5}
            }
            ]

            \coordinate (BS1) at (1.6, 0);
            \coordinate (Ma)  at (1.6, 1.4);
            \coordinate (Mb)  at (4.4, 0);
            \coordinate (BS2) at (4.4, 1.4);
            \coordinate (Dp)  at (5.9, 1.4);
            \coordinate (Dm)  at (4.4, 2.8);

            \begin{scope}[shift={(-0.9,1.0)}, scale=0.7]
                \draw[frame_axis] (0,0) -- (1.5,0) node[above] {\scriptsize $\Delta L=\lambda/4$};
                \draw[frame_axis] (0,0) -- (0,1.5) node[above] {\scriptsize which-path};
                \draw[frame_axis] (0,0) -- (-.75,-.75) node[below left] {\scriptsize $\Delta L=0$};
            \end{scope}

            \node[component_base, comp1_draw, comp1_fill, minimum width=1.5cm, minimum height=0.6cm, font=\small\bfseries] (source) at (-.2,0) {Source};

            \draw[beam] (source.east) -- (BS1);
            \draw[beam] (BS1) -- (Ma) -- (BS2);
            \draw[beam] (BS1) -- (Mb) -- (BS2);
            \draw[beam] (BS2) -- ($(Dp)-(0.15,0)$);
            \draw[beam] (BS2) -- ($(Dm)-(0,0.15)$);

            \node[above] at (3, 1.4) {\scriptsize $\ket{a}$};
            \node[below] at (3, 0)   {\scriptsize $\ket{b}$};

            \begin{scope}[shift={(BS1)}, rotate=45]
                \draw[splitter1] (-0.4,-0.06) rectangle (0.4,0.06);
            \end{scope}
            \node[below right, green!40!black] at ($(BS1)+(0.1,-0.1)$) {\scriptsize BS$_1$};

            \begin{scope}[shift={(Ma)}, rotate=45]
                \draw[mirror] (-0.4,-0.05) rectangle (0.4,0.05);
            \end{scope}
            \begin{scope}[shift={(Mb)}, rotate=45]
                \draw[mirror] (-0.4,-0.05) rectangle (0.4,0.05);
            \end{scope}
            \draw[<->, thick, blue!50!cyan] ($(Mb)+(0.25,-0.25)$) -- ($(Mb)+(0.7,-0.7)$) node[right] {\scriptsize $\Delta L$};

            \begin{scope}[shift={(BS2)}, rotate=45]
                \draw[splitter2] (-0.4,-0.06) rectangle (0.4,0.06);
            \end{scope}
            \node[below right, blue!50!cyan] at ($(BS2)+(0.1,-0.1)$) {\scriptsize BS$_2$};

            \draw[component_base, comp2_draw, comp2_fill] ($(Dp)+(-0.15,-0.3)$) arc (-90:90:0.3) -- cycle;
            \node[right] at ($(Dp)+(0.2,0)$) {\scriptsize $\mathbf{D_+}$};
            \draw[component_base, comp2_draw, comp2_fill] ($(Dm)+(0.3,-0.15)$) arc (0:180:0.3) -- cycle;
            \node[above] at ($(Dm)+(0,0.2)$) {\scriptsize $\mathbf{D_-}$};
        \end{tikzpicture}%
        }
        \caption{Mach--Zehnder experiment.}
        \label{fig:Mach-Zehnder physical situation}
    \end{subfigure}

    \vspace{0.5cm} 

    \begin{subfigure}[b]{\linewidth}
        \centering
        \begin{tikzpicture}[baseline={([yshift=-.5ex]current bounding box.center)}, scale=.8,
            beam/.style={
                draw=red!80!black,
                thick,
                dashed,
                preaction={draw, orange!50, line width=2.5pt, opacity=0.5}
            }]


            \coordinate (O) at (0,0);

            \draw[thick, pattern=north east lines] (O) circle (1);
                    \foreach \angle/\label/\mycolor in {100/$Z$/violet!80, 120/$Y$/violet!80, 140/$X$/violet!80} {
                        \coordinate (O\label) at ($(O) + (\angle:1)$);
                        \coordinate (\label) at ($(O\label) + (\angle:1.5)$);
                        \draw[thick, \mycolor] (O\label) -- (\label) node[at end, above] {\label};
                    };
                    \foreach \angle/\label/\mycolor in {70/$U$/green!40!black, 50/$V$/blue!50!cyan} {
                        \coordinate (O\label) at ($(O) + (\angle:1)$);
                        \coordinate (\label) at ($(O\label) + (\angle:1.5)$);
                        \draw[thick, \mycolor] (O\label) -- (\label) node[at end, above] {\label};
                    };

            \draw[->, line width=1pt, shorten >=0.5cm, shorten <=0.5cm]
                (1.6, 0) -- (4, 0) node[midway, above=5pt, font=\small] {``transitions to''};

            \coordinate (O') at (6,0);

            \draw[thick, pattern=north east lines] (O') circle (1);
                    \foreach \angle/\label/\mycolor in {100/$Z$/violet!80, 120/$Y$/violet!80, 140/$X$/violet!80} {
                        \coordinate (O'\label) at ($(O') + (\angle:1)$);
                        \coordinate (\label) at ($(O'\label) + (\angle:1.5)$);
                        \draw[thick, \mycolor] (O'\label) -- (\label) node[at end, above] {\label};
                    };

                    \coordinate (O'n) at ($(O') + (70:1)$);
                    \coordinate (n) at ($(O'n) + (70:1.5)$);
                    \draw[thick, green!40!black] (O'n) -- (n) node[at end, above] {\scriptsize $U-\frac{1}{2}$} node[near start, left] {\scriptsize $U$};

                    \coordinate (O'm) at ($(O') + (50:1)$);
                    \coordinate (m) at ($(O'm) + (50:1.5)$);
                    \draw[thick, blue!50!cyan] (O'm) -- (m) node[at end, right] {\scriptsize $V\pm\frac{1}{2}$} node[near start, right] {\scriptsize $V$};

                    \draw[beam] ($(O'm)!0.8!(m)$) -- ($(O'n)!0.8!(n)$) node[midway, below left] {\scriptsize $\frac{1}{2}$};
        \end{tikzpicture}
        \caption{Assigned spin-network.}
        \label{fig:SG MZ spin-network}
    \end{subfigure}

    \caption{\justifying The Stern--Gerlach (SG) and Mach--Zehnder (MZ) experiments in quantum mechanics and their spin-network translation. In the MZ figure, the violet frame stands for the three reference settings of the text, the which-path setting and the interference settings with $\Delta L=0$ and $\Delta L=\lambda/4$: they behave as mutually orthogonal directions, although none of them is spatial. 
    Both experiments give the same (proto-)probability $\frac{1}{2}(1+\cos\theta_{UV})$ for a positive answer to their defining question: ``is the spin-$\frac{1}{2}$ prepared along $\vec{n}$ found aligned with $\vec{m}$?'' for SG, with $\theta_{UV}=\arccos{\vec{n}\cdot\vec{m}}$ and ``is the photon with wavelength $\lambda$ and reflected against $\Delta L$-displaced mirrors detected at $D_+$?'' for MZ, with $\theta_{UV}=2\pi\Delta L/\lambda$.}
    \label{fig:Stern-Gerlach}
\end{figure}
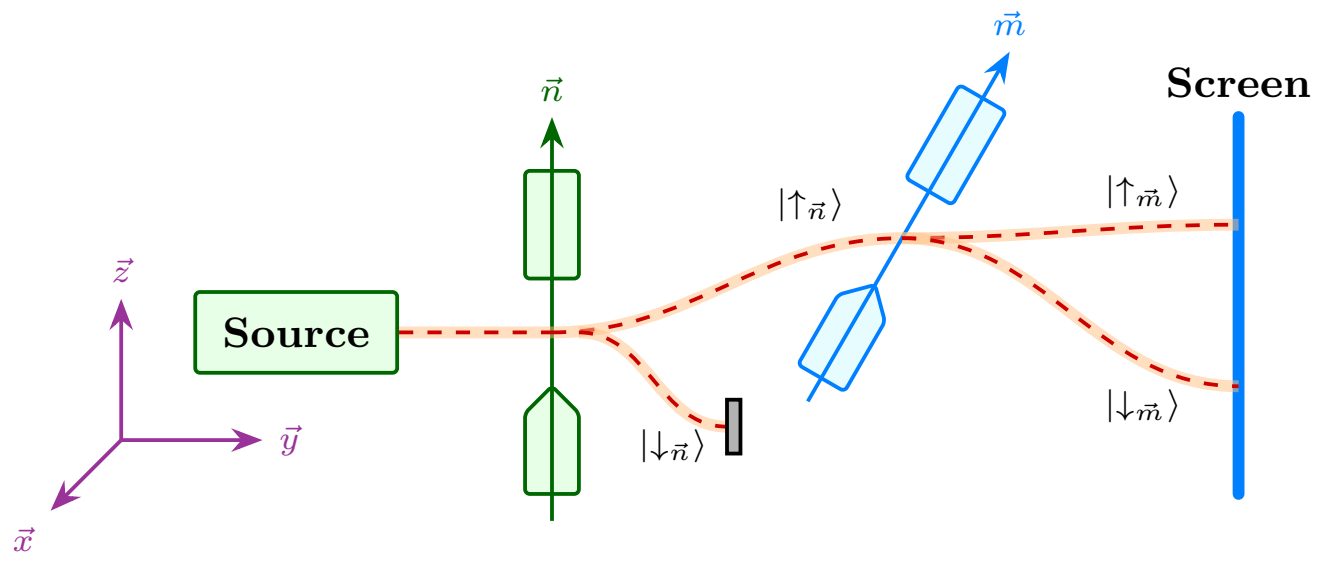
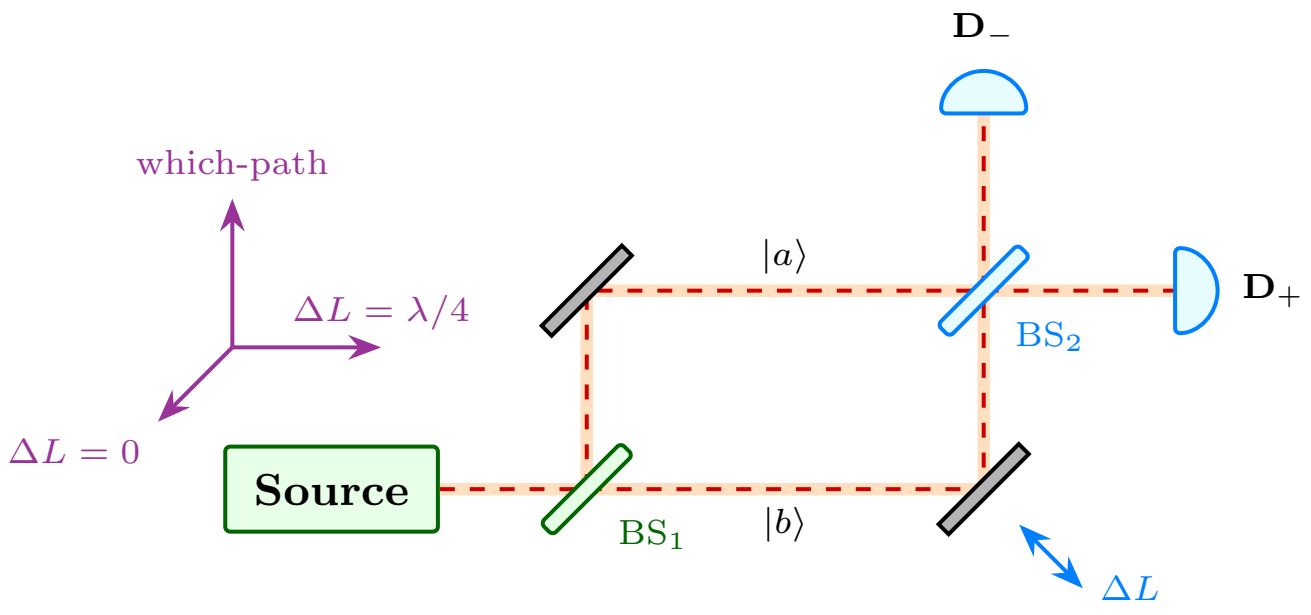
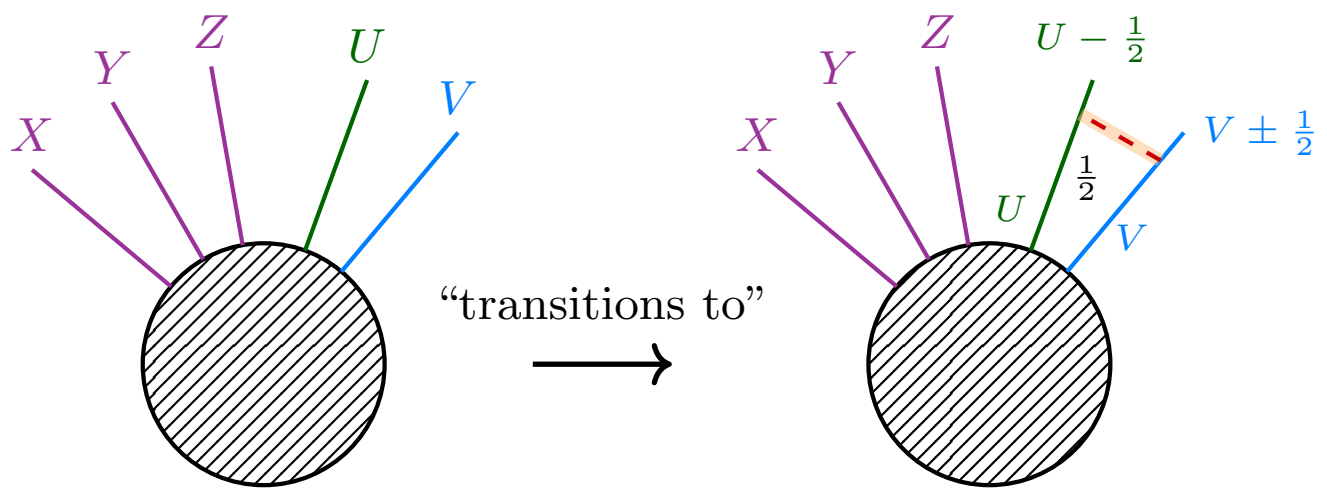

\hidetoc{\subsubsection*{Examples}}

Consider the already mentioned simplified Stern--Gerlach scenario, depicted in Figure~\ref{fig:Stern-Gerlach physical situation}. As said before, the type of question concerns the direction of a spin, and the question asked is whether a spin prepared along $\vec{n}$ is found aligned with $\vec{m}$. The source, the first magnet and the absorber (to retain the spins aligned along $\vec{n}$ only) embody the preparation, the open end $U$; the second magnet and the screen embody the measurement, the open end $V$; the spin is the half-unit detached from $U$ and coupled to $V$, and the two spots on the screen are the two outcomes $V\pm\frac{1}{2}$ (Figure~\ref{fig:SG MZ spin-network}). The bulk is roughly the laboratory room, which holds the two magnets in a definite relative orientation. The network is taken to be $\delta$-classical, $\theta_{UV}$ is identified with the spatial angle between $\vec{n}$ and $\vec{m}$, and so the half-unit is instantiated as a spin-$\frac{1}{2}$ particle. The three open ends $X$, $Y$, $Z$ of the figure form a reference frame $\vec{x},\vec{y},\vec{z}$. They are mutually orthogonal, in the sense that both outcomes of the half-unit exchange between any two of them have (proto-)probability $\frac{1}{2}$, and they are embodied, for instance, by the walls and floor of the laboratory. The direction of any other $\delta$-classical open end, such as $U$, is obtained from three series of repeated exchanges, one with each of $X$, $Y$ and $Z$, and it is fully resolved because the end, being $\delta$-classical, is barely changed by these repetitions.

Next, consider a Mach--Zehnder interferometer~\cite{Yurke1986} (Figure~\ref{fig:Mach-Zehnder physical situation}): a photon emitted by a source meets a first beam splitter, travels along two arms whose lengths differ by $\Delta L$, and meets a second beam splitter followed by two detectors. 
The question asked is then ``through which output port does the emitted photon leave?''. The source and the first beam splitter embody the preparation end $U$, the second beam splitter and the detectors the measurement end $V$; the photon is the exchanged half-unit, and the two detectors register the two outcomes. The bulk is what holds the beam splitters and mirrors in a definite relation, and allows in particular the setting difference $\varphi$ between two open ends to exist; displacing a mirror selects another open end, or a different network altogether (as explained earlier, this is irrelevant above $\delta$-classicality). The assigned network has the same form as Figure~\ref{fig:SG MZ spin-network}; when the statistics are stable it is $\delta$-classical, and the photon leaves through one of the two ports with (proto-)probability $\frac{1}{2}(1\pm\cos\theta_{UV})$. For balanced beam splitters, the description of the interferometer identifies this angle with the phase difference $\theta_{UV}=2\pi\Delta L/\lambda$, $\lambda$ being the wavelength and $\Delta L$ being displayed from a mirror position at which all photons reach $D_+$. The angle produced by the network is here a phase, and the half-unit is instantiated as a photon in the interferometer. 
Let $Z$ be the open end embodying the which-path setting, in which the detectors are placed directly in the arms, and $X$, $Y$ the open ends embodying two interference settings, with a balanced second beam splitter and phases $0$ and $\pi/2$. These three ends are mutually orthogonal in Bloch-vector representation: the half-unit exchange between any two of them has (proto-)probability $\frac{1}{2}$ for each outcome.
Picking another preparation end $U$ means changing how the photon is shared between the two arms: the transparency of the first beam splitter sets $\theta_{UZ}$, a fraction $\cos^2(\theta_{UZ}/2)$ of the photons being found in the arm associated with $Z^+$, while a delay in one arm rotates $U$ about $Z$. The measurement end $V$ is picked in the same way, with the transparency of the second beam splitter and the delay, $Z$ being the limit in which this beam splitter is removed.

Finally, a situation may not support a type of question at all. Asking for the interference phase of a photon in a situation that contains no phase reference, nothing relative to which a phase could be defined, is such a case. So is asking what the mass of an emitted particle is in a pure Stern--Gerlach experiment. In both cases, the spin-network assigned to the situation and this type of question has no open ends, or barely any: it is essentially empty, and the question cannot even be posed.

\subsection{Subquantum physics}\label{section:subquantum}

Every step of the procedure presented in the previous section relied on $\delta$-classicality. It is what allows (proto-)probabilities to be inferred from clicks, open ends to be read as apparatuses whose settings are stated in classical terms, angles to be identified with physical parameters, and the exchanged half-unit to be identified with a system. Below $\delta$-classicality lies a regime we call \textit{subquantum}\footnote{
    Note that $\delta$-classicality is not a property of a spin-network as a whole. By Definition~\ref{def:delta-classicality general}, it holds for a set of open ends, relative to a repeatable operation and, in its $N$-shot form, for a given number of repetitions. A network can therefore be subquantum for one question and quantum for another, and even large and well-connected open ends become subquantum once they have been used often enough.
}. There, operations can still be repeated, but experiments cannot: each click alters the context in which the next question is asked. Could we still have a means of making predictions there, and know what we are referring to?

In this regime, the spin-network must be regarded as a whole, without a given division into a ``system'' and a ``classical experimental context''. The successive answers to elementary yes/no questions do not merely represent the results of measurements performed on independently and identically prepared systems. All one can report is \textit{counting-based}, e.g.\ ``the unit of this end went up''.

Note that operations on a given set of open ends fall into three kinds. Repeatable and $\delta$-classical operations leave the context practically unchanged. Repeatable but non-$\delta$-classical operations describe the ``experiments'' of the subquantum regime, and are those of interest here. Finally, non-repeatable operations change the number of open ends they act on, as when two ends couple to form a third, and hence cannot be $\delta$-classical. They weave new relations, and can lead to \textit{context-building}, by which we mean any sequence of operations, repeatable ones included, that takes a non-$\delta$-classical spin-network to a $\delta$-classical one. By analogy, one might think of the growth of the universe or, more prosaically, of the processes through which physical systems are brought into relation to construct an experimental context. Within a spin-network that is already $\delta$-classical, non-repeatable operations signal instead the reconfiguration of the context itself.

The proto-probability rule, though, is the same in every regime, and only coincides with the Born rule when Theorem~\ref{theorem: SGT} applies. What is lost below $\delta$-classicality is not the rule, but the stability of its predictions: as in a non-Markovian process, the proto-probability of the next click, $\prob_\omega(\sigma_n^{(N)}\,\vert\,\sigma_m^{(N-1)}\dots\sigma_l^{(1)})$, depends on the preceding ones, given we started this sequence with a spin-network $\omega$. In the external view, this could still be checked by preparing the whole network afresh many times. In the internal view, there is a single history: the initial network, the questions the experimenter chose to ask, and the clicks she obtained, in the order in which they came.

This places the observer in a particular position when it comes to applying spin-network theory and comparing its predictions with experiment. In quantum mechanics, the observer can use the theory, together with knowledge of the preparation, to predict the probabilities of future outcomes. She can then estimate these probabilities by repeating the experimental trial under the same conditions. In the standard Markovian scenario, the prepared quantum state encapsulates all the information from the preceding history relevant to predicting the outcome of the next chosen measurement.

The status of a proto-probability differs in several respects. First, to make a theoretical prediction, the observer may need to know the entire history, or a sufficiently large part of it, of previous choices of operations and their outcomes. In practice, the observer might learn through trial and error, along a particular history, how much of the past she needs to take into account to identify, with some degree of confidence, the spin-network corresponding to the situation at hand. Second, the experimental trial cannot, in general, be repeated under identical conditions. Consequently, the proto-probability cannot be estimated from the statistics of repeated trials. It refers to the very next click.

What she can ask is how well she can predict what comes next. In doing so, she might entertain several candidate networks. Even if she succeeds in singling out one of them, the proto-probability assigned to a possible outcome may be regarded as her best estimate of its likelihood or, in Bayesian terms, her degree of belief encapsulating all the information available in principle for predicting that outcome. The prequential and game-theoretic approaches to probability~\cite{Dawid_prequential,DawidVovk_prequential,shafer_game-theoretic_2019} provide a framework for assessing the predictive adequacy of these assignments through their accumulated forecasting performance, using proper scoring methods, or through their resistance to systematic exploitation by betting strategies. Neither approach requires identical experimental conditions or relative frequencies that converge to a fixed value.

As long as each click noticeably shifts her forecast for the next one, she has thus no reason to treat her context as stable. It may also be that each shift is negligible on its own, but that their sum is not; in that case, the context looks stable from one click to the next, but will nevertheless have changed after many of them. We call this regime \textit{almost-$\delta$-classical}. If even the accumulated shifts remain negligible, learning no longer disturbs what is learned and so repetitions are available again: one can speak of probabilities, angles and systems.

Doing science below $\delta$-classicality would thus mean trading probabilities and stable statistics for the sequential rule. The rule still tells what to expect next from a given network; but which network is given can only be guessed from a single history, which her own questions help to write.

\vspace{0.7cm}
\section*{Conclusion}

Despite the enormous empirical success of quantum theory, there remain conceptual and interpretational difficulties in understanding its implications for our understanding of the nature of physical reality. 

That quantum theory can be expected to one day be superseded by a more general physical theory aligns with the historical pattern of theory change in physics, and it would be naive to assume that we are at the ``end'' of physics. Indeed, such sentiments have surfaced before e.g.\ in Albert A.\ Michelson's 1894 suggestion that future discoveries would merely refine the decimal places of physical constants, and again in the 1970s, when some researchers speculated that a ``theory of everything'' was just around the corner.

One attempt to go beyond quantum theory emerged from the programme of reconstructing quantum mechanics within the broader framework of generalised probabilistic theories (GPTs)~\cite{Hardy2001FiveAxioms,DakicBrukner2011EntanglementSpecial,MasanesMueller2011Derivation,ChiribellaDArianoPerinotti2011Informational,Hohn2017Toolbox}
. The idea is that, by relaxing one or more of the axioms that single out quantum theory, one may arrive at generalisations capable of describing a broader range of phenomena, of which quantum phenomena form a subset. However, one lesson from these efforts so far is that, within the GPT framework, no non-trivial extension of quantum theory has been identified, highlighting the theory's robustness and, to a large extent, its uniqueness within GPTs. One possible takeaway is that the implicit assumptions shared by all GPTs, namely a system separated from its context and a well-defined probability for each outcome, may not be the ones on which predictability in a future theory will necessarily be based. 

In this work, we explore another route beyond quantum theory by asking how a physical theory should be formulated when the available resources are insufficient to establish the classical context that standard quantum mechanics presupposes. Our answer starts with abstract relations and their counting. From these, together with the ``picking'' of a single outcome among many, and the user's choice of which operation to apply, the proto-probability rule is built and given a meaning of the best guess for the next outcome given the spin-network history. In doing so, the spin-network approach relaxes both assumptions behind GPTs. It generalises probability to a degradable notion of predictability, which approaches the Born-rule probabilities only in the infinite-resource limit. There, the (proto-)probability assigned to each outcome of an operation becomes stable under the repetition of the process and can be read, in the usual operational sense of limits of relative frequencies. Then, a system can approximately be separated from its (classical) context, and a half-unit exchange can be read as measuring a qubit with a measurement apparatus  that is ``rotated'' with respect to the preparation apparatus. This echoes Penrose's motivation to reconstruct both (preparation--measurement) space and quantum theory from common primitives in appropriate limits.

Note that the proto-probability rule itself is never inferred: it is given, and is the same for every network. What her clicks can teach an experimenter is which network she is in, as in Bayesian inference; but, contrary to ordinary Bayesian inference, each click also changes that network. The structure is thus built as much as it is discovered (see Remark~\ref{remark: angle}). 

Some of the ingredients of our approach to spin-networks are related to research within standard quantum theory. First, the idea that the structure of quantum theory is intertwined with the dimensionality of space has been explored in reconstructions of quantum theory~\cite{Weizsaecker1985,Mueller_2013,DakicBrukner2013}. Second, the theory of imperfect quantum reference frames already lifts part of the infinite-resource idealisation, by limiting the resources to form a \textit{reference frame} to which a quantum state is assigned, but not those needed to assign a \textit{quantum state} in the first place. The resulting theory is not standard quantum theory but a quantum theory nonetheless.
Nevertheless, the links between imperfect QRFs and spin-networks remain to be unravelled.

Following the comparison to other lines of research, it is worth disambiguating again the spin-networks of the present work from those commonly employed in LQG (see Appendix~\ref{appendix:A brief history of spin-networks}). 
The latter are quantum states spanning a Hilbert space and parameterised by real, continuous parameters. Although LQG is \textit{background}-independent and the measured geometric quantities are discrete, it still inherits the infinite-resource idealisation, and with it a classical context and, possibly, the gravitational field generated by the physical systems that constitute this context. In a genuinely low-resource setting, by contrast, the very notions of angle and area are not well-defined; there is nothing to ``quantise'' until the limit of infinite resources is taken.

Textbook quantum mechanics is not recovered here in full. What the present work delivers is the production of pure and maximally mixed qubits, maximally entangled and product two-qubit states, as well as ``completely (anti-)aligned spin-$j$ quantum states'' (not shown, but straightforward to derive). Whether (kinematical) quantum mechanics can be recovered in its entirety---and if not, which precise class of it spin-networks do produce---remains open. Moreover, whether one can recover a time evolution, intrinsic dynamics (at least at $\delta$-classicality), and so on, are all questions that are, at best, open---and, at worst, ill-posed.
One path forward is already under investigation: the ``almost-$\delta$-classical'' regime hinted at in the body of this work. 
The challenge there, as in the rest of the subquantum regime, is to find new ways to do science without relying on implicitly assumed notions of, even in principle, repeatability of an experiment or division between a ``system'' and the ``classical context''.

This work is theoretically experimenting at the edge of what Bohr called the \textit{``simple logical demand''}~\cite{Bohr_atomsandhumanknowledge,Bohr1958-atomicphysicsandhumanknowledge}: namely, \textit{``that (suitably refined) everyday concepts must be used for unambiguous communication, no matter how far the processes under study transcend the range of ordinary experience.''} If Bohr's requirement includes a well-defined description of configurations in space and time, then it would mean that understanding spin-network physics before the $\delta$-classicality limit is beyond our reach. Moreover, much in line with Kant, one could take the position that space and time are \emph{a priori} conditions of knowledge, outside of which no meaning can exist. 

An alternative reading of the above Bohr quote is that \textit{``(suitably refined) everyday concepts''} need not require spatiotemporal structure, but are instead those sufficient for developing a pre-space and subquantum physics. In this sense, spin-networks may play a role in quantum mechanics analogous to that of logic in science, namely as a set of semantic rules within which knowledge, or science, must evolve in order to speak consistently. The domain in which this logic can apply and produce human knowledge, then, is wider than that in which our ``everyday concepts'' lie coherently. The situation one might then face may be analogous to the Pirah\~a language of the Brazilian Amazon, which, according to Everett~\cite{Everett_Piraha}, lacks conventional lexical resources for exact numerals, rich tense morphology, and basic colour terms, yet nonetheless allows for precise and effective communication. Pirah\~a speakers use context, descriptions, one-to-one matching, gestures, aspect, evidentiality, and sequences of simple sentences to express what other languages encode in numerals, tense, colour vocabulary, and complex syntax. Likewise, a fundamental theory formulated without explicit spatiotemporal notions might still be fully capable of describing physical reality, provided that an appropriate repertoire of relational and operational concepts is developed, through which our familiar ``everyday'' space--time language can be recovered as an emergent limit.

\hidetoc{\subsection*{Acknowledgements}}
This research was funded in whole or in part by the
Austrian Science Fund (FWF) [No. 10.55776/F71] and
[No. 10.55776/COE1]. This publication was made possible through the support of Grants 63683 and 63795 from the John Templeton Foundation. The opinions expressed in this publication are those of the authors and do not necessarily reflect the views of the John Templeton Foundation. This work contributes to the European Union COST Action CA23130 ``BridgeQG'' and to the
European Union COST Action CA23115 ``RQi''. This work has been supported by the Klaus Tschira Foundation. For the purpose of open access, the authors have applied a CC BY license to any author-accepted manuscript version arising from this submission.
The mathematical results and core proofs in this paper were developed primarily prior to the availability of modern generative artificial intelligence (AI) tools. During manuscript preparation, the authors used AI-assisted tools to (i) explore a simplification of one proof step, (ii) draft TikZ code for figures, and (iii) assist with language editing and rewriting. All mathematical claims, proof steps, and figures were independently verified by the authors, who take full responsibility for the content of the paper. The conceptual developments, however, are solely due to the authors.

\newpage

\nocite{LawtonPeterson2006}
\bibliography{PR}

@article{Rovelli_volume,
    title = {Discreteness of area and volume in quantum gravity},
    journal = {Nuclear Physics B},
    volume = {442},
    number = {3},
    pages = {593-619},
    year = {1995},
    issn = {0550-3213},
    doi = {10.1016/0550-3213(95)00150-Q},
    url = {https://www.sciencedirect.com/science/article/pii/055032139500150Q},
    author = {Carlo Rovelli and Lee Smolin}
}

@misc{spalvieri2026,
      title={A unified algebraic framework for quantum reference frames}, 
      author={Spalvieri, Alberto and Boschi, Giacomo and de la Hamette, Anne-Catherine and Brukner, {\v{C}}aslav},
      year={2026},
      eprint={2612.27338},
      archivePrefix={arXiv},
      primaryClass={quant-ph},
      url={https://arxiv.org/abs/2612.27338}, 
}

@article{Yurke1986,
    author = {{Yurke}, B. and {McCall}, S.~L. and {Klauder}, J.~R.},
    title = "{SU(2) and SU(1,1) interferometers}",
    journal = {Physical Review A},
    year = 1986,
    month = jun,
    volume = {33},
    number = {6},
    pages = {4033-4054},
    doi = {10.1103/PhysRevA.33.4033},
    adsurl = {https://scixplorer.org/abs/1986PhRvA..33.4033Y}
}

@article{DawidVovk_prequential,
author = {Dawid, Alexander and Vovk, Vladimir},
year = {1999},
month = {02},
pages = {125},
title = {Prequential Probability: Principles and Properties},
volume = {5},
journal = {Bernoulli},
doi = {10.2307/3318616}
}

@article{Dawid_prequential,
 ISSN = {00359238, 23972327},
 URL = {http://www.jstor.org/stable/2981683},
 author = {A. P. Dawid},
 journal = {Journal of the Royal Statistical Society. Series A (General)},
 number = {2},
 pages = {278--292},
 publisher = {[Royal Statistical Society, Oxford University Press]},
 title = {Present Position and Potential Developments: Some Personal Views: Statistical Theory: The Prequential Approach},
 urldate = {2026-12-23},
 volume = {147},
 year = {1984}
}

@article{Regge1961,
      author        = "Regge, Tullio Eugenio",
      title         = "{General relativity without coordinates}",
      journal       = "Nuovo Cimento",
      volume        = "19",
      pages         = "558-571",
      year          = "1961",
      url           = "https://cds.cern.ch/record/472394",
      doi           = "10.1007/BF02733251",
}

@article{Barrett_1998,
   title={Relativistic spin networks and quantum gravity},
   volume={39},
   ISSN={1089-7658},
   url={http://dx.doi.org/10.1063/1.532254},
   DOI={10.1063/1.532254},
   number={6},
   journal={Journal of Mathematical Physics},
   publisher={AIP Publishing},
   author={Barrett, John W. and Crane, Louis},
   year={1998},
   month=jun, pages={3296--3302} }

@article{Reisenberger_1997,
   title={``{S}um over surfaces'' form of loop quantum gravity},
   volume={56},
   ISSN={1089-4918},
   url={http://dx.doi.org/10.1103/PhysRevD.56.3490},
   DOI={10.1103/physrevd.56.3490},
   number={6},
   journal={Physical Review D},
   publisher={American Physical Society (APS)},
   author={Reisenberger, Michael P. and Rovelli, Carlo},
   year={1997},
   month=sep, pages={3490--3508} }

@article{Baez_1998,
   title={Spin foam models},
   volume={15},
   ISSN={1361-6382},
   url={http://dx.doi.org/10.1088/0264-9381/15/7/004},
   DOI={10.1088/0264-9381/15/7/004},
   number={7},
   journal={Classical and Quantum Gravity},
   publisher={IOP Publishing},
   author={Baez, John C},
   year={1998},
   month=jul, pages={1827--1858} }

@inbook{Livine_2025,
   title={Spinfoam Models for Quantum Gravity},
   ISBN={9780323957069},
   url={http://dx.doi.org/10.1016/B978-0-323-95703-8.00253-6},
   DOI={10.1016/b978-0-323-95703-8.00253-6},
   booktitle={Encyclopedia of Mathematical Physics},
   publisher={Elsevier},
   author={Livine, Etera R.},
   year={2025},
   pages={507--519} }

@article{Barrett_1997,
   title={An algebraic interpretation of the {Wheeler--DeWitt} equation},
   volume={14},
   ISSN={1361-6382},
   url={http://dx.doi.org/10.1088/0264-9381/14/8/011},
   DOI={10.1088/0264-9381/14/8/011},
   number={8},
   journal={Classical and Quantum Gravity},
   publisher={IOP Publishing},
   author={Barrett, John W and Crane, Louis},
   year={1997},
   month=Aug, pages={2113--2121} }

@article{Everett_Piraha,
 ISSN = {00113204, 15375382},
 URL = {http://www.jstor.org/stable/10.1086/431525},
 author = {Everett, Daniel L.},
 journal = {Current Anthropology},
 number = {4},
 pages = {621--646},
 title = {Cultural Constraints on Grammar and Cognition in {Pirah{\~a}}: Another Look at the Design Features of Human Language},
 urldate = {2026-12-17},
 volume = {46},
 year = {2005}
}

@article{Zeilinger1999-ZEIAFP,
	author = {Anton Zeilinger},
	doi = {10.1023/a:1018820410908},
	journal = {Foundations of Physics},
	number = {4},
	pages = {631--643},
	publisher = {Kluwer Academic Publishers-Plenum Publishers},
	title = {A Foundational Principle for Quantum Mechanics},
	volume = {29},
	year = {1999}
}

@article{Born1953-BORPR,
	author = {Max Born},
	doi = {10.2307/2216882},
	journal = {Philosophical Quarterly},
	number = {11},
	pages = {139--149},
	publisher = {Wiley-Blackwell},
	title = {Physical Reality},
	volume = {3},
	year = {1953}
}

@article{Pl_vala_2023,
   title={General probabilistic theories: An introduction},
   volume={1033},
   ISSN={0370-1573},
   url={http://dx.doi.org/10.1016/j.physrep.2023.09.001},
   DOI={10.1016/j.physrep.2023.09.001},
   journal={Physics Reports},
   publisher={Elsevier BV},
   author={Pl{\'a}vala, Martin},
   year={2023},
   month=sep, pages={1--64} }

@article{barrett2006informationprocessinggeneralizedprobabilistic,
  author        = {Barrett, Jonathan},
  title         = {Information processing in generalized probabilistic theories},
  journal       = {Physical Review A},
  volume        = {75},
  number        = {3},
  pages         = {032304},
  year          = {2007},
  doi           = {10.1103/PhysRevA.75.032304},
  eprint        = {quant-ph/0508211},
  archiveprefix = {arXiv},
  primaryclass  = {quant-ph}
}

@incollection{Bohr1949,
	author = {Niels Bohr},
	booktitle = {The Library of Living Philosophers, Volume 7. Albert Einstein: Philosopher-Scientist},
	editor = {Paul Arthur Schilpp},
	pages = {199--241},
	publisher = {Open Court},
	title = {Discussion with {Einstein} on Epistemological Problems in Atomic Physics},
	year = {1949}
}

@article{Miyadera_2016,
   title={Approximating relational observables by absolute quantities: a quantum accuracy-size trade-off},
   volume={49},
   ISSN={1751-8121},
   url={http://dx.doi.org/10.1088/1751-8113/49/18/185301},
   DOI={10.1088/1751-8113/49/18/185301},
   number={18},
   journal={Journal of Physics A: Mathematical and Theoretical},
   publisher={IOP Publishing},
   author={Miyadera, Takayuki and Loveridge, Leon and Busch, Paul},
   year={2016},
   month= mar, 
   pages={185301}
}

@article{PoulinYard_2007,
   title={Dynamics of a quantum reference frame},
   volume={9},
   ISSN={1367-2630},
   url={http://dx.doi.org/10.1088/1367-2630/9/5/156},
   DOI={10.1088/1367-2630/9/5/156},
   number={5},
   journal={New Journal of Physics},
   publisher={IOP Publishing},
   author={Poulin, David and Yard, Jon},
   year={2007},
   month= may, 
   pages={156}
}

@article{Bartlett_2006,
   title={Degradation of a quantum reference frame},
   volume={8},
   ISSN={1367-2630},
   url={http://dx.doi.org/10.1088/1367-2630/8/4/058},
   DOI={10.1088/1367-2630/8/4/058},
   number={4},
   journal={New Journal of Physics},
   publisher={IOP Publishing},
   author={Bartlett, Stephen D and Rudolph, Terry and Spekkens, Robert W and Turner, Peter S},
   year={2006},
   month= apr, 
   pages={58} 
}

@misc{garmier2025perspectives,
  author = {Garmier, S{\'e}bastien Christophe and Hausmann, Ladina and Castro-Ruiz, Esteban},
  title = {The Perspectives of Non-Ideal Quantum Reference Frames},
  year = {2025},
  eprint = {2512.19343},
  archivePrefix = {arXiv}
}

@book{peres1995quantum,
  title={Quantum Theory: Concepts and Methods},
  author={Peres, A.},
  isbn={9780792336327},
  lccn={93032994},
  series={Fundamental Theories of Physics},
  address={Dordrecht},
  year={1995},
  publisher={Kluwer Academic Publishers}
}

@article{BrunnemannThiemann_2006,
   title={Simplification of the spectral analysis of the volume operator in loop quantum gravity},
   volume={23},
   ISSN={1361-6382},
   url={http://dx.doi.org/10.1088/0264-9381/23/4/014},
   DOI={10.1088/0264-9381/23/4/014},
   number={4},
   journal={Classical and Quantum Gravity},
   publisher={IOP Publishing},
   author={Brunnemann, J and Thiemann, T},
   year={2006},
   month=Feb, pages={1289--1346} 
}

@article{Orus_tensornetworks2014,
  author    = {Or{\'u}s, Rom{\'a}n},
  title     = {{A practical introduction to tensor networks: Matrix product states and projected entangled pair states}},
  journal   = {Annals of Physics},
  volume    = {349},
  pages     = {117--158},
  year      = {2014},
  month     = oct,
  publisher = {Elsevier BV},
  doi       = {10.1016/j.aop.2014.06.013},
  issn      = {0003-4916},
  url       = {http://dx.doi.org/10.1016/j.aop.2014.06.013}
}

@incollection{Selinger_2010,
  author    = {Selinger, P.},
  title     = {{A Survey of Graphical Languages for Monoidal Categories}},
  booktitle = {New Structures for Physics},
  pages     = {289--355},
  publisher = {Springer Berlin Heidelberg},
  year      = {2010},
  doi       = {10.1007/978-3-642-12821-9_4},
  isbn      = {9783642128219},
  issn      = {1616-6361},
  url       = {http://dx.doi.org/10.1007/978-3-642-12821-9_4}
}

@book{Yutsis1962,
  author    = {Yutsis, Adolfas P. and Levinson, I. B. and Vanagas, V. V.},
  title     = {{Mathematical Apparatus of the Theory of Angular Momentum}},
  year      = {1962},
  url       = {https://ui.adsabs.harvard.edu/abs/1962mata.book.....Y},
  publisher = {Israel Program for Scientific Translations}
}

@book{Cvitanovic_Birdtracks,
  author    = {Cvitanovi{\'c}, Predrag},
  title     = {{Group Theory: Birdtracks, Lie's, and Exceptional Groups}},
  publisher = {Princeton University Press},
  year      = {2008},
  isbn      = {9780691118369},
  url       = {http://www.jstor.org/stable/j.ctt7rnjq}
}

@article{Coecke_2011,
  author    = {Coecke, Bob and Duncan, Ross},
  title     = {{Interacting quantum observables: categorical algebra and diagrammatics}},
  journal   = {New Journal of Physics},
  volume    = {13},
  number    = {4},
  pages     = {043016},
  year      = {2011},
  month     = apr,
  publisher = {IOP Publishing},
  doi       = {10.1088/1367-2630/13/4/043016},
  issn      = {1367-2630},
  url       = {http://dx.doi.org/10.1088/1367-2630/13/4/043016}
}

@inproceedings{abramsky2007categoricalsemanticsquantumprotocols,
  author        = {Abramsky, Samson and Coecke, Bob},
  title         = {{A categorical semantics of quantum protocols}},
  booktitle     = {Proceedings of the 19th Annual {IEEE} Symposium on Logic in Computer Science ({LICS} 2004)},
  pages         = {415--425},
  publisher     = {IEEE Computer Society},
  year          = {2004},
  eprint        = {quant-ph/0402130},
  archiveprefix = {arXiv},
  primaryclass  = {quant-ph}
}

@unpublished{PenroseLetter1981,
  author = {Penrose, Roger},
  title  = {{Letter to Predrag Cvitanovi{\'c}}},
  year   = {1981},
  note   = {Unpublished personal correspondence. As cited in~\cite{LawtonPeterson2006}}
}

@incollection{LawtonPeterson2006,
  author    = {Lawton, Sean and Peterson, E.},
  title     = {{Spin networks and SL(2,C)-character varieties}},
  booktitle = {Handbook of Teichm{\"u}ller Theory, Volume II},
  series    = {IRMA Lectures in Mathematics and Theoretical Physics},
  pages     = {685--730},
  publisher = {EMS Press},
  year      = {2009},
  month     = mar,
  doi       = {10.4171/055},
  isbn      = {9783037195550},
  issn      = {2523-5141},
  url       = {http://dx.doi.org/10.4171/055}
}

@article{GiacominiCastroBrukner_2019,
  author    = {Giacomini, Flaminia and Castro-Ruiz, Esteban and Brukner, {\v{C}}aslav},
  title     = {{Quantum mechanics and the covariance of physical laws in quantum reference frames}},
  journal   = {Nature Communications},
  volume    = {10},
  number    = {1},
  year      = {2019},
  month     = jan,
  publisher = {Springer Science and Business Media LLC},
  pages     = {494},
  doi       = {10.1038/s41467-018-08155-0},
  issn      = {2041-1723},
  url       = {http://dx.doi.org/10.1038/s41467-018-08155-0}
}

@article{BartlettRudolphSpekkens_2007,
  author    = {Bartlett, Stephen D. and Rudolph, Terry and Spekkens, Robert W.},
  title     = {{Reference frames, superselection rules, and quantum information}},
  journal   = {Reviews of Modern Physics},
  volume    = {79},
  number    = {2},
  pages     = {555--609},
  year      = {2007},
  month     = apr,
  publisher = {American Physical Society (APS)},
  doi       = {10.1103/revmodphys.79.555},
  issn      = {1539-0756},
  url       = {http://dx.doi.org/10.1103/RevModPhys.79.555}
}

@book{Kauffman:On-Knots,
  author    = {Kauffman, Louis H.},
  title     = {{On Knots}},
  series    = {Annals of Mathematics Studies, AM-115},
  publisher = {Princeton University Press},
  year      = {1987},
  isbn      = {9780691084343},
  url       = {http://www.jstor.org/stable/j.ctt1b9rzkz}
}

@book{Kauffman:Knots-and-Physics,
  author    = {Kauffman, Louis H.},
  title     = {{Knots and Physics}},
  series    = {K \& E Series on Knots and Everything, v. 53},
  edition   = {4th},
  address   = {Singapore},
  publisher = {World Scientific Pub. Co.},
  year      = {2013},
  isbn      = {9789814383028}
}

@article{Altaisky2024,
  author    = {Altaisky, Mikhail V.},
  title     = {{Poincar{\'e} Group Spin Networks}},
  journal   = {International Journal of Theoretical Physics},
  volume    = {63},
  number    = {6},
  pages     = {145},
  year      = {2024},
  month     = jun,
  publisher = {Springer Science and Business Media LLC},
  doi       = {10.1007/s10773-024-05688-7},
  issn      = {1572-9575},
  url       = {http://dx.doi.org/10.1007/s10773-024-05688-7}
}

@incollection{BruknerZeilinger2005QuantumPhysicsInfo,
  author    = {Brukner, {\v{C}}aslav and Zeilinger, Anton},
  editor    = {Elitzur, Avshalom C. and Dolev, Shahar and Kolenda, Nancy},
  title     = {{Quantum Physics as a Science of Information}},
  booktitle = {Quo Vadis Quantum Mechanics?},
  series    = {The Frontiers Collection},
  pages     = {47--61},
  address   = {Berlin, Heidelberg},
  publisher = {Springer},
  year      = {2005},
  doi       = {10.1007/3-540-26669-0_3},
  isbn      = {978-3-540-22188-3}
}

@article{Bekenstein1981,
  author  = {Bekenstein, Jacob D.},
  title   = {{Universal upper bound on the entropy-to-energy ratio for bounded systems}},
  journal = {Physical Review D},
  volume  = {23},
  pages   = {287},
  year    = {1981},
  doi     = {10.1103/PhysRevD.23.287}
}

@article{Bousso2002Holographic,
  author        = {Bousso, Raphael},
  title         = {{The Holographic Principle}},
  journal       = {Reviews of Modern Physics},
  volume        = {74},
  number        = {3},
  pages         = {825--874},
  year          = {2002},
  doi           = {10.1103/RevModPhys.74.825},
  eprint        = {hep-th/0203101},
  archiveprefix = {arXiv}
}

@misc{Brukner2021QubitsNotObservers,
  author        = {Brukner, {\v{C}}aslav},
  title         = {{Qubits are not observers -- a no-go theorem}},
  year          = {2021},
  eprint        = {2107.03513},
  archiveprefix = {arXiv},
  primaryclass  = {quant-ph}
}

@incollection{BarbadoBrukner2024FiniteResources,
  author        = {Barbado, Luis C. and Brukner, {\v{C}}aslav},
  title         = {{Relational objectivity in presence of finite quantum resources}},
  booktitle     = {Open Systems: Physics, Metaphysics, and Methodology},
  editor        = {Cuffaro, Michael E. and Hartmann, Stephan},
  publisher     = {Oxford University Press},
  address       = {Oxford},
  year          = {2026},
  eprint        = {2407.04391},
  archiveprefix = {arXiv},
  primaryclass  = {quant-ph}
}

@article{Altaisky2026,
  author    = {Altaisky, Mikhail V.},
  title     = {{Combinatorial Spacetime from Loop Quantum Gravity}},
  journal   = {Physics of Particles and Nuclei Letters},
  volume    = {23},
  number    = {1},
  pages     = {65--75},
  year      = {2026},
  month     = feb,
  publisher = {Pleiades Publishing Ltd},
  doi       = {10.1134/s154747712570195x},
  issn      = {1531-8567},
  url       = {http://dx.doi.org/10.1134/S154747712570195X}
}

@misc{Hardy2001FiveAxioms,
  author        = {Hardy, Lucien},
  title         = {{Quantum Theory From Five Reasonable Axioms}},
  year          = {2001},
  eprint        = {quant-ph/0101012},
  archiveprefix = {arXiv},
  primaryclass  = {quant-ph}
}

@incollection{DakicBrukner2011EntanglementSpecial,
  author        = {Daki{\'c}, Borivoje and Brukner, {\v{C}}aslav},
  editor        = {Halvorson, Hans},
  title         = {{Quantum Theory and Beyond: Is Entanglement Special?}},
  booktitle     = {Deep Beauty: Understanding the Quantum World through Mathematical Innovation},
  pages         = {365--392},
  publisher     = {Cambridge University Press},
  year          = {2011},
  doi           = {10.1017/CBO9780511976971.011},
  eprint        = {0911.0695},
  archiveprefix = {arXiv},
  primaryclass  = {quant-ph}
}

@article{MasanesMueller2011Derivation,
  author        = {Masanes, Llu{\'i}s and M{\"u}ller, Markus P.},
  title         = {{A derivation of quantum theory from physical requirements}},
  journal       = {New Journal of Physics},
  volume        = {13},
  number        = {6},
  pages         = {063001},
  year          = {2011},
  doi           = {10.1088/1367-2630/13/6/063001},
  eprint        = {1004.1483},
  archiveprefix = {arXiv},
  primaryclass  = {quant-ph}
}

@article{vanrietvelde2020change,
  title={A change of perspective: switching quantum reference frames via a perspective-neutral framework},
  author={Vanrietvelde, Augustin and H{\"o}hn, Philipp A and Giacomini, Flaminia and Castro-Ruiz, Esteban},
  journal={Quantum},
  volume={4},
  pages={225},
  year={2020},
  publisher={Verein zur F{\"o}rderung des Open Access Publizierens in den Quantenwissenschaften}
}

@article{troger2026complete,
  title={Complete Relational Description of Spin in a Quantum Background},
  author={Troger, Hannah and Bengyat, Ofek and Galley, Thomas D and Christodoulou, Marios},
  journal={arXiv preprint arXiv:2606.15873},
  year={2026}
}

@article{mattei2026quantum,
  title={Quantum physics relative to a single particle},
  author={Mattei, Davide and D'Esposito, Vittorio and Panella, Emanuele and {Lo Giudice}, Giorgio and Giacomini, Flaminia},
  journal={arXiv preprint arXiv:2612.27437},
  year={2026}
}

@article{aharonov1967charge,
  title={Charge superselection rule},
  author={Aharonov, Yakir and Susskind, Leonard},
  journal={Physical Review},
  volume={155},
  number={5},
  pages={1428},
  year={1967},
  publisher={APS}
}

@article{aharonov1984quantum,
  title={Quantum frames of reference},
  author={Aharonov, Yakir and Kaufherr, Tirzah},
  journal={Physical Review D},
  volume={30},
  number={2},
  pages={368},
  year={1984},
  publisher={APS}
}

@article{de2021perspective,
  title={Perspective-neutral approach to quantum frame covariance for general symmetry groups},
  author={de la Hamette, Anne-Catherine and Galley, Thomas D and Hoehn, Philipp A and Loveridge, Leon and Mueller, Markus P},
  journal={arXiv preprint arXiv:2110.13824},
  year={2021}
}

@article{castro2025relative,
  title={Relative subsystems and quantum reference frame transformations},
  author={Castro-Ruiz, Esteban and Oreshkov, Ognyan},
  journal={Communications Physics},
  volume={8},
  number={1},
  pages={187},
  year={2025},
  publisher={Nature Publishing Group UK, London}
}

@article{de2020quantum,
  title={Quantum reference frames for general symmetry groups},
  author={de la Hamette, Anne-Catherine and Galley, Thomas D},
  journal={Quantum},
  volume={4},
  pages={367},
  year={2020},
  publisher={Verein zur F{\"o}rderung des Open Access Publizierens in den Quantenwissenschaften}
}

@article{carette2025operational,
  title={Operational quantum reference frame transformations},
  author={Carette, Titouan and Glowacki, Jan and Loveridge, Leon},
  journal={Quantum},
  volume={9},
  pages={1680},
  year={2025},
  publisher={Verein zur F{\"o}rderung des Open Access Publizierens in den Quantenwissenschaften}
}

@article{ChiribellaDArianoPerinotti2011Informational,
  author        = {Chiribella, Giulio and D'Ariano, Giacomo Mauro and Perinotti, Paolo},
  title         = {{Informational derivation of quantum theory}},
  journal       = {Physical Review A},
  volume        = {84},
  number        = {1},
  pages         = {012311},
  year          = {2011},
  doi           = {10.1103/PhysRevA.84.012311},
  eprint        = {1011.6451},
  archiveprefix = {arXiv},
  primaryclass  = {quant-ph}
}

@article{Hohn2017Toolbox,
  author        = {H{\"o}hn, Philipp Andres},
  title         = {{Toolbox for reconstructing quantum theory from rules on information acquisition}},
  journal       = {Quantum},
  volume        = {1},
  pages         = {38},
  year          = {2017},
  doi           = {10.22331/q-2017-12-14-38},
  eprint        = {1412.8323},
  archiveprefix = {arXiv},
  primaryclass  = {quant-ph}
}

@article{Finkelstein1963,
  author  = {Finkelstein, David},
  title   = {{The Logic of quantum physics}},
  journal = {Transactions of the New York Academy of Sciences},
  volume  = {25},
  number  = {6},
  pages   = {621--637},
  year    = {1963},
  doi     = {10.1111/j.2164-0947.1963.tb01483.x},
  url     = {https://nyaspubs.onlinelibrary.wiley.com/doi/abs/10.1111/j.2164-0947.1963.tb01483.x}
}

@article{Hartle1968,
  author  = {Hartle, J. B.},
  title   = {{Quantum Mechanics of Individual Systems}},
  journal = {American Journal of Physics},
  volume  = {36},
  number  = {8},
  pages   = {704--712},
  year    = {1968},
  month   = aug,
  doi     = {10.1119/1.1975096},
  url     = {https://ui.adsabs.harvard.edu/abs/1968AmJPh..36..704H}
}

@unpublished{EinsteinToDallenbach,
  author = {Einstein, Albert},
  title  = {{Letter to D{\"a}llenbach}},
  year   = {1917},
  note   = {Personal correspondence}
}

@book{Bohr1958-atomicphysicsandhumanknowledge,
  author    = {Bohr, Niels},
  title     = {{Atomic Physics and Human Knowledge}},
  address   = {New York},
  publisher = {Wiley},
  year      = {1958}
}

@article{Bohr_atomsandhumanknowledge,
  author    = {Bohr, Niels},
  title     = {{On Atoms and Human Knowledge}},
  journal   = {Daedalus},
  volume    = {87},
  number    = {2},
  pages     = {164--175},
  year      = {1958},
  publisher = {The MIT Press},
  issn      = {00115266},
  url       = {http://www.jstor.org/stable/20026444}
}

@incollection{DakicBrukner2013,
  author    = {Daki{\'c}, Borivoje and Brukner, {\v{C}}aslav},
  editor    = {Chiribella, Giulio and Spekkens, Robert W.},
  title     = {{The Classical Limit of a Physical Theory and the Dimensionality of Space}},
  booktitle = {Quantum Theory: Informational Foundations and Foils},
  pages     = {249--282},
  address   = {Dordrecht},
  publisher = {Springer Netherlands},
  year      = {2016},
  doi       = {10.1007/978-94-017-7303-4_8},
  isbn      = {978-94-017-7303-4},
  url       = {https://doi.org/10.1007/978-94-017-7303-4_8}
}

@article{Mueller_2013,
  author    = {M{\"u}ller, Markus P. and Masanes, Llu{\'i}s},
  title     = {{Three-dimensionality of space and the quantum bit: an information-theoretic approach}},
  journal   = {New Journal of Physics},
  volume    = {15},
  number    = {5},
  pages     = {053040},
  year      = {2013},
  month     = may,
  publisher = {IOP Publishing},
  doi       = {10.1088/1367-2630/15/5/053040},
  url       = {https://doi.org/10.1088/1367-2630/15/5/053040}
}

@book{Weizsaecker1985,
  author    = {von Weizs{\"a}cker, Carl Friedrich},
  title     = {{Aufbau der Physik}},
  publisher = {Carl Hanser Verlag},
  year      = {1985},
  isbn      = {3-446-14020-2}
}

@incollection{BrukneZeilinger2002inf,
  author    = {Brukner, {\v{C}}aslav and Zeilinger, Anton},
  editor    = {Castell, Lutz and Ischebeck, Otfried},
  title     = {{Information and Fundamental Elements of the Structure of Quantum Theory}},
  booktitle = {Time, Quantum and Information},
  pages     = {323--354},
  address   = {Berlin, Heidelberg},
  publisher = {Springer Berlin Heidelberg},
  year      = {2003},
  doi       = {10.1007/978-3-662-10557-3_21},
  isbn      = {978-3-662-10557-3},
  url       = {https://doi.org/10.1007/978-3-662-10557-3_21}
}

@book{Schrodinger_ScienceHumanism,
  author    = {Schr{\"o}dinger, Erwin},
  title     = {{``Nature and the Greeks'' and ``Science and Humanism''}},
  series    = {Canto original series},
  address   = {Cambridge},
  publisher = {Cambridge University Press},
  year      = {1996}
}

@article{Del_Santo_2019,
  author    = {Del Santo, F. and Gisin, N.},
  title     = {{Physics without determinism: Alternative interpretations of classical physics}},
  journal   = {Physical Review A},
  volume    = {100},
  number    = {6},
  pages     = {062107},
  year      = {2019},
  month     = dec,
  publisher = {American Physical Society (APS)},
  doi       = {10.1103/physreva.100.062107},
  issn      = {2469-9934},
  url       = {http://dx.doi.org/10.1103/PhysRevA.100.062107}
}

@article{Gisin_2019,
  author    = {Gisin, N.},
  title     = {{Real numbers are the hidden variables of classical mechanics}},
  journal   = {Quantum Studies: Mathematics and Foundations},
  volume    = {7},
  number    = {2},
  pages     = {197--201},
  year      = {2020},
  publisher = {Springer Science and Business Media LLC},
  doi       = {10.1007/s40509-019-00211-8},
  issn      = {2196-5617},
  url       = {http://dx.doi.org/10.1007/s40509-019-00211-8}
}

@misc{Herbut2015prob,
  author        = {Herbut, Fedor},
  title         = {{Indeterminate Probabilities and the Weak Quantum Law of Large Numbers}},
  year          = {2015},
  eprint        = {1512.00474},
  archiveprefix = {arXiv},
  primaryclass  = {quant-ph},
  url           = {https://arxiv.org/abs/1512.00474}
}

@inproceedings{Wootters:Asym1994,
  author    = {Wootters, W. K.},
  editor    = {Halliwell, J. J. and P{\'e}rez-Mercader, J. and Zurek, W. H.},
  title     = {{Is time asymmetry logically prior to quantum mechanics?}},
  booktitle = {Physical Origins of Time Asymmetry},
  pages     = {259--267},
  year      = {1994},
  month     = jan,
  url       = {https://ui.adsabs.harvard.edu/abs/1994pota.conf..259W}
}

@article{MikuschEtAl2021_QRFspin,
  author    = {Mikusch, Marion and Barbado, Luis C. and Brukner, {\v{C}}aslav},
  title     = {{Transformation of spin in quantum reference frames}},
  journal   = {Physical Review Research},
  volume    = {3},
  number    = {4},
  pages     = {043138},
  year      = {2021},
  month     = nov,
  publisher = {American Physical Society},
  doi       = {10.1103/PhysRevResearch.3.043138},
  url       = {https://link.aps.org/doi/10.1103/PhysRevResearch.3.043138}
}

@incollection{Penrose1972OnTN,
  author    = {Penrose, Roger},
  title     = {{On the Nature of Quantum Geometry}},
  booktitle = {Magic Without Magic: John Archibald Wheeler},
  editor    = {Klauder, John R.},
  pages     = {333--354},
  publisher = {Freeman},
  address   = {San Francisco},
  year      = {1972}
}

@incollection{Penrose1971AngularMA,
  author    = {Penrose, Roger},
  title     = {{Angular Momentum: an Approach to Combinatorial Space-Time}},
  booktitle = {Quantum Theory and Beyond},
  editor    = {Bastin, Ted},
  pages     = {151--180},
  publisher = {Cambridge University Press},
  address   = {Cambridge},
  year      = {1971}
}

@misc{summhammer2000,
  author        = {Summhammer, Johann},
  title         = {{Invariants of Elementary Observations}},
  year          = {2000},
  eprint        = {quant-ph/0008098},
  archiveprefix = {arXiv},
  primaryclass  = {quant-ph},
  url           = {https://arxiv.org/abs/quant-ph/0008098}
}

@phdthesis{East:2022these,
  author = {East, Richard},
  title  = {{Physique formelle de spin diagrammatique}},
  school = {Universit{\'e} Grenoble Alpes},
  year   = {2022},
  month  = mar,
  url    = {https://theses.hal.science/tel-03719945}
}

@article{Szabados:2025lni,
  author        = {Szabados, L{\'a}szl{\'o} B.},
  title         = {{Curved Spacetimes from Quantum Mechanics}},
  journal       = {Foundations of Physics},
  volume        = {55},
  number        = {3},
  pages         = {33},
  year          = {2025},
  doi           = {10.1007/s10701-025-00847-0},
  eprint        = {2502.07668},
  archiveprefix = {arXiv},
  primaryclass  = {gr-qc}
}

@article{Szabados:2023gfq,
  author        = {Szabados, L{\'a}szl{\'o} B.},
  title         = {{Minkowski Space from Quantum Mechanics}},
  journal       = {Foundations of Physics},
  volume        = {54},
  number        = {3},
  pages         = {25},
  year          = {2024},
  doi           = {10.1007/s10701-024-00753-x},
  eprint        = {2309.06150},
  archiveprefix = {arXiv},
  primaryclass  = {quant-ph}
}

@article{Szabados:2022one,
  author        = {Szabados, L{\'a}szl{\'o} B.},
  title         = {{Three-Space from Quantum Mechanics}},
  journal       = {Foundations of Physics},
  volume        = {52},
  number        = {5},
  pages         = {102},
  year          = {2022},
  doi           = {10.1007/s10701-022-00617-2},
  eprint        = {2203.04827},
  archiveprefix = {arXiv},
  primaryclass  = {quant-ph}
}

@article{Poulin_2006,
  author    = {Poulin, David},
  title     = {{Toy Model for a Relational Formulation of Quantum Theory}},
  journal   = {International Journal of Theoretical Physics},
  volume    = {45},
  number    = {7},
  pages     = {1189--1215},
  year      = {2006},
  month     = jun,
  publisher = {Springer Science and Business Media LLC},
  doi       = {10.1007/s10773-006-9052-0},
  issn      = {1572-9575},
  url       = {http://dx.doi.org/10.1007/s10773-006-9052-0}
}

@misc{ruiz2012toroidal,
  author        = {Ruiz, Hans-Christian},
  title         = {{Toroidal Spin Networks: Towards a Generalization of the Decomposition Theorem}},
  year          = {2012},
  eprint        = {1210.0865},
  archiveprefix = {arXiv},
  primaryclass  = {math-ph},
  url           = {https://arxiv.org/abs/1210.0865}
}

@article{Pietri_1997,
  author    = {de Pietri, Roberto},
  title     = {{On the relation between the connection and the loop representation of quantum gravity}},
  journal   = {Classical and Quantum Gravity},
  volume    = {14},
  number    = {1},
  pages     = {53--69},
  year      = {1997},
  month     = jan,
  publisher = {IOP Publishing},
  doi       = {10.1088/0264-9381/14/1/009},
  issn      = {1361-6382},
  url       = {http://dx.doi.org/10.1088/0264-9381/14/1/009}
}

@article{KauffmanSpinnet1990,
  author  = {Kauffman, Louis H.},
  title   = {{Spin networks and knot polynomials}},
  journal = {International Journal of Modern Physics A},
  volume  = {5},
  number  = {1},
  pages   = {93--115},
  year    = {1990},
  doi     = {10.1142/S0217751X90000039},
  url     = {https://doi.org/10.1142/S0217751X90000039}
}

@article{HasslacherPerry1981,
  author  = {Hasslacher, Brosl and Perry, Malcolm J.},
  title   = {{Spin networks are simplicial quantum gravity}},
  journal = {Physics Letters B},
  volume  = {103},
  number  = {1},
  pages   = {21--24},
  year    = {1981},
  doi     = {10.1016/0370-2693(81)90185-4},
  issn    = {0370-2693},
  url     = {https://www.sciencedirect.com/science/article/pii/0370269381901854}
}

@article{Rovelli_1995,
  author    = {Rovelli, Carlo and Smolin, Lee},
  title     = {{Spin networks and quantum gravity}},
  journal   = {Physical Review D},
  volume    = {52},
  number    = {10},
  pages     = {5743--5759},
  year      = {1995},
  month     = nov,
  publisher = {American Physical Society (APS)},
  doi       = {10.1103/physrevd.52.5743},
  issn      = {0556-2821},
  url       = {http://dx.doi.org/10.1103/PhysRevD.52.5743}
}

@article{Szabados:2021uff,
  author        = {Szabados, L{\'a}szl{\'o} B.},
  title         = {{A Note on Penrose's Spin-Geometry Theorem and the Geometry of `Empirical Quantum Angles'}},
  journal       = {Foundations of Physics},
  volume        = {52},
  number        = {4},
  pages         = {96},
  year          = {2022},
  doi           = {10.1007/s10701-022-00616-3},
  eprint        = {2112.14538},
  archiveprefix = {arXiv},
  primaryclass  = {gr-qc}
}

@phdthesis{Penrose:1956phd,
  author = {Penrose, Roger},
  title  = {{Tensor methods in algebraic geometry}},
  school = {St John's College, Cambridge},
  year   = {1956}
}

@incollection{Moussouris:Vect1979,
  author    = {Moussouris, John P.},
  editor    = {Hughston, L. P. and Ward, R. S.},
  series    = {Research Notes in Mathematics},
  number    = {37},
  address   = {San Francisco},
  title     = {{Vector coupling coefficients and spin networks}},
  booktitle = {Advances in Twistor Theory},
  pages     = {313--317},
  publisher = {Pitman},
  year      = {1979}
}

@incollection{Moussouris:Chrom1979,
  author    = {Moussouris, John P.},
  editor    = {Hughston, L. P. and Ward, R. S.},
  series    = {Research Notes in Mathematics},
  number    = {37},
  address   = {San Francisco},
  title     = {{The chromatic evaluation of strand networks}},
  booktitle = {Advances in Twistor Theory},
  pages     = {308--312},
  publisher = {Pitman},
  year      = {1979}
}

@incollection{Penrose:AppNegTens,
  author    = {Penrose, Roger},
  editor    = {Welsh, D. J. A.},
  title     = {{Applications of Negative Dimensional Tensors}},
  booktitle = {Combinatorial Mathematics and Its Applications},
  pages     = {221--244},
  publisher = {Academic Press, New York},
  year      = {1971}
}

@misc{Seifert2001AU2,
  author        = {Seifert, Michael D.},
  title         = {{Angle and Volume Studies in Quantized Space}},
  year          = {2001},
  note          = {{B.A.} thesis, Swarthmore College},
  eprint        = {gr-qc/0108047},
  archiveprefix = {arXiv},
  primaryclass  = {gr-qc}
}

@book{KauffmanLins1994,
  author    = {Kauffman, Louis H. and Lins, S. L.},
  title     = {{Temperley-Lieb Recoupling Theory and Invariants of 3-Manifolds}},
  series    = {Annals of Mathematics Studies, AM-134},
  publisher = {Princeton University Press},
  year      = {1994},
  isbn      = {9780691036403},
  url       = {http://www.jstor.org/stable/j.ctt1bgzb7v}
}

@incollection{PenroseChapter31,
  author    = {Penrose, Roger},
  title     = {{Theory of quantized directions}},
  booktitle = {Collected Works, Volume 1: 1953-1967},
  chapter   = {31},
  address   = {Oxford, UK},
  publisher = {OUP Oxford},
  year      = {2010}
}

@phdthesis{moussouris1984a,
  author = {Moussouris, John P.},
  title  = {{Quantum models of space-time based on recoupling theory}},
  school = {University of Oxford},
  year   = {1984}
}

@incollection{PonzanoRegge1968,
  author    = {Ponzano, Giorgio and Regge, Tullio},
  editor    = {Bloch, F.},
  title     = {{Semiclassical Limit of Racah Coefficients}},
  booktitle = {Spectroscopic and Group Theoretical Methods in Physics},
  pages     = {1--58},
  publisher = {North-Holland Publ. Co., Amsterdam, Netherlands},
  year      = {1968}
}

@article{SG6j,
  author  = {Schulten, K. and Gordon, R. G.},
  title   = {{Semiclassical approximations to 3j- and 6j-coefficients for quantum-mechanical coupling of angular momenta}},
  journal = {Journal of Mathematical Physics},
  volume  = {16},
  number  = {10},
  pages   = {1971--1988},
  year    = {1975},
  month   = oct,
  doi     = {10.1063/1.522427},
  url     = {https://www.osti.gov/biblio/4135825}
}

@book{VarshalovichQuantAng,
  author    = {Varshalovich, Dmitrii A. and Moskalev, A. N. and Khersonskii, V. K.},
  title     = {{Quantum Theory of Angular Momentum}},
  publisher = {World Scientific},
  year      = {1988}
}

@article{Roberts_6j,
  author    = {Roberts, Justin},
  title     = {{Classical 6j-symbols and the tetrahedron}},
  journal   = {Geometry \& Topology},
  volume    = {3},
  number    = {1},
  pages     = {21--66},
  year      = {1999},
  month     = mar,
  publisher = {Mathematical Sciences Publishers},
  doi       = {10.2140/gt.1999.3.21},
  url       = {https://arxiv.org/abs/math-ph/9812013}
}

@article{Bonzom_WdW,
  author    = {Bonzom, Valentin and Freidel, Laurent},
  title     = {{The Hamiltonian constraint in 3d Riemannian loop quantum gravity}},
  journal   = {Classical and Quantum Gravity},
  volume    = {28},
  number    = {19},
  pages     = {195006},
  year      = {2011},
  month     = sep,
  publisher = {IOP Publishing},
  doi       = {10.1088/0264-9381/28/19/195006},
  eprint    = {1101.3524},
  archiveprefix = {arXiv},
  primaryclass  = {gr-qc}
}

@article{Freidel_Livine_Rovelli_length,
  author    = {Freidel, Laurent and Livine, Etera R. and Rovelli, Carlo},
  title     = {{Spectra of length and area in (2 + 1) Lorentzian loop quantum gravity}},
  journal   = {Classical and Quantum Gravity},
  volume    = {20},
  number    = {8},
  pages     = {1463--1478},
  year      = {2003},
  month     = mar,
  publisher = {IOP Publishing},
  doi       = {10.1088/0264-9381/20/8/304},
  eprint    = {gr-qc/0212077},
  archiveprefix = {arXiv}
}

@incollection{Ashtekar_Lewandowski_1993,
  author        = {Ashtekar, Abhay and Lewandowski, Jerzy},
  title         = {{Representation Theory of Analytic Holonomy $C^\ast$ Algebras}},
  booktitle     = {Knots and Quantum Gravity},
  editor        = {Baez, John C.},
  publisher     = {Oxford University Press},
  address       = {Oxford},
  year          = {1994},
  eprint        = {gr-qc/9311010},
  archiveprefix = {arXiv}
}

@book{Turaev_knots,
  author    = {Turaev, Vladimir G.},
  title     = {{Quantum Invariants of Knots and 3-Manifolds}},
  address   = {Berlin, Boston},
  publisher = {De Gruyter},
  year      = {2016},
  doi       = {10.1515/9783110435221},
  isbn      = {9783110435221},
  url       = {https://doi.org/10.1515/9783110435221}
}

@article{Turaev_Viro,
  author  = {Turaev, V. G. and Viro, O. Y.},
  title   = {{State sum invariants of 3-manifolds and quantum 6j-symbols}},
  journal = {Topology},
  volume  = {31},
  number  = {4},
  pages   = {865--902},
  year    = {1992},
  doi     = {10.1016/0040-9383(92)90015-A},
  issn    = {0040-9383},
  url     = {https://www.sciencedirect.com/science/article/pii/004093839290015A}
}

@article{thiemann_closed_1998,
  title = {Closed formula for the matrix elements of the volume operator in canonical quantum gravity},
  volume = {39},
  issn = {0022-2488, 1089-7658},
  url = {http://arxiv.org/abs/gr-qc/9606091},
  doi = {10.1063/1.532259},
  number = {6},
  urldate = {2026-08-17},
  journal = {Journal of Mathematical Physics},
  author = {Thiemann, T.},
  month = jun,
  year = {1998},
  eprint = {gr-qc/9606091},
  archiveprefix = {arXiv},
  pages = {3347--3371},
}

@article{PietriRovelli1996,
  title = {Geometry eigenvalues and scalar product from recoupling theory in loop quantum gravity},
  volume = {54},
  issn = {0556-2821, 1089-4918},
  url = {http://arxiv.org/abs/gr-qc/9602023},
  doi = {10.1103/PhysRevD.54.2664},
  number = {4},
  journal = {Physical Review D},
  author = {de Pietri, Roberto and Rovelli, Carlo},
  month = aug,
  year = {1996},
  eprint = {gr-qc/9602023},
  archiveprefix = {arXiv},
  pages = {2664--2690},
}

@book{shafer_game-theoretic_2019,
  series = {Wiley {Series} in {Probability} and {Statistics}},
  title = {Game-{Theoretic} {Foundations} for {Probability} and {Finance}},
  isbn = {978-1-118-54793-9},
  url = {https://books.google.ch/books?id=MaiODwAAQBAJ},
  publisher = {Wiley},
  author = {Shafer, G. and Vovk, V.},
  year = {2019},
  lccn = {2019005392},
}

\newpage

\appendix

\section{A brief history of spin-networks}\label{appendix:A brief history of spin-networks}

This section presents a brief history of the development of spin-networks following Penrose's original proposal, circulated in 1967 and published in 1971.

Spin-networks are familiar to many theoretical physicists and mathematicians largely because, in the 1990s, Rovelli and Smolin~\cite{Rovelli_1995} identified a \textit{quantum} version of spin-networks as the natural basis for the quantum states of the geometry of a spatial slice in nonperturbative quantum gravity. In this framework, spin-networks arise physically from the quantisation of the holonomies of the gravitational connection. The edges of the graph are labelled by spins encoding quanta of area on transversally pierced surfaces, while the vertices hold $\SU(2)$ intertwiners encoding quanta of volume.

The story of spin-networks, however, begins earlier. While attending W.\ V.\ D.\ Hodge's differential geometry lectures in the early 1950s, Roger Penrose developed his first diagrammatic notation, designed to help him manage the intricate index contractions of the tensorial calculus covered in those lectures~\cite{PenroseLetter1981}. A few years later, Penrose began his PhD under Hodge's initial supervision, with the goal of investigating polynomial identities arising in the intersection theory of algebraic varieties~\cite{Penrose:1956phd}. Recognising that the problem was fundamentally tensorial, he refined his earlier diagrammatic notation to keep track, this time, of a generalised version of index contractions, thereby developing the notion of an \textit{abstract tensor system}. However, the intricate and unconventional notation adopted in his thesis greatly limited its initial impact. A decade later, after turning decisively to physics, Penrose returned to these ideas and reformulated them as ``strand networks'', out of which one can build spin-networks.

Almost simultaneously, in 1968, Ponzano and Regge~\cite{PonzanoRegge1968} proposed the first state-sum model\footnote{
    A state-sum model is a discrete path-integral construction in which one triangulates a manifold, assigns algebraic data (typically group representations) to the simplices of the triangulation, and defines the partition function as a sum over all such labellings, weighted by local amplitudes associated with the building blocks (e.g.\ tetrahedra).
} for three-dimensional Euclidean quantum gravity.
In their seminal work, they identified Wigner and Racah's $6j$-symbol as the fundamental building block of the model. 
The $6j$-symbol, which algebraically describes the recoupling of three angular momenta into a fourth, with six spins arrayed on the edges of a tetrahedron, can be represented diagrammatically as a tetrahedron~\cite{Yutsis1962}. In particular, one can triangulate a 3-manifold by gluing such tetrahedra along their faces. Crucially, Ponzano and Regge interpreted as quantised lengths the spins labelling the edges of those tetrahedra. They then proposed, without proof, a (then) surprising asymptotic limit: as the $j$'s grow large (the semi-classical limit),
\begin{equation}
    \begin{Bmatrix} j_1 & j_2 & j_3 \\ j_4 & j_5 & j_6 \end{Bmatrix}
    \simeq \frac{1}{\sqrt{12\pi V}}\,
    \cos\!\Big(\sum_{e=1}^{6}\big(j_e+\tfrac12\big)\,\theta_e+\frac{\pi}{4}\Big),
\end{equation}
where $V$ is the volume of the Euclidean tetrahedron with edge lengths $j_e+\tfrac12$ and $\theta_e$ are its exterior dihedral angles, so that the argument of the cosine is, up to the phase $\pi/4$, the Regge action~\cite{Regge1961} of three-dimensional Euclidean gravity for a single tetrahedron.
This result suggested that quantum amplitudes for \textit{discrete} geometries could be expressed purely in terms of representation-theoretic data, namely the labels of irreducible $\SU(2)$ representations (the spins $j$) and the associated recoupling coefficients such as the $6j$-symbols. This formula was later proven by Roberts~\cite{Roberts_6j}.
This connection was deepened in the following decade by Schulten and Gordon~\cite{SG6j}, who analysed the exact recurrence relations of the $6j$-symbols. They showed that these symbols behave like semi-classical wave functions: they oscillate in the ``classically allowed'' region (where the six lengths $j+\frac{1}{2}$ form a real Euclidean tetrahedron with $V^2>0$) and decay exponentially in the ``classically forbidden'' region ($V^2<0$), just as a WKB solution to a Schr\"odinger equation does. Building on this analysis, Hasslacher and Perry~\cite{HasslacherPerry1981} proposed that the Ponzano--Regge (PR) state sum provides a simplicial path-integral formulation of three-dimensional Euclidean quantum gravity. Later, Barrett and Crane~\cite{Barrett_1997} and Bonzom and Freidel~\cite{Bonzom_WdW} noticed that the recurrence relations found by Schulten and Gordon were not merely mathematical identities, but discrete versions of the Wheeler--DeWitt equation, and so the PR spin-network evaluations solve the Hamiltonian constraint of three-dimensional simplicial gravity. 

By the early 1980s, spin-networks had diverged into two strands: Penrose's original combinatorial, pre-geometric construction, and the state-sum models that would later be elaborated into the spinfoam programme of modern quantum gravity~\cite{Reisenberger_1997, Barrett_1998, Baez_1998, Livine_2025}.

Meanwhile, in the late 1970s, John Moussouris, Roger Penrose's PhD student, sought to provide a unifying framework between the Ponzano--Regge approach to quantum gravity and Penrose's spin-networks---Penrose had by then largely set spin-networks aside to focus on twistor theory.
Moussouris strengthened the mathematical foundations of spin-networks and made the first rigorous use of the chromatic method (which evaluates a spin-network value by counting the colourings of bundles of its strands)~\cite{Moussouris:Chrom1979,Moussouris:Vect1979}. In his PhD thesis (Oxford, 1983), he attempted a proof of, and gave a name to, the Spin--Geometry Theorem (see Section~\ref{section:Proof}). He also gave a new proof and algorithm for Ponzano and Regge's planar Decomposition Theorem (further developed into a toroidal version in Ref.~\cite{ruiz2012toroidal}). Finally, he extended his interpretation of spin-networks to arbitrary Lie groups via his theory of ``fabrics''~\cite{moussouris1984a}. 
After his work, the Spin--Geometry Theorem was widely regarded as established by most of the quantum gravity community, with the exception of Penrose himself and a few others. 

The technical richness of spin-networks led to extensive generalisations in topological quantum field theory, quantum groups, and knot theory~\cite{Turaev_knots, Turaev_Viro, KauffmanSpinnet1990, KauffmanLins1994}. In parallel, their role within loop quantum gravity (LQG) yielded major developments, including the derivation of geometric operators with discrete spectra~\cite{Rovelli_1995,PietriRovelli1996,Pietri_1997}.

Since the turn of the twenty-first century, spin-networks have remained primarily associated with LQG, although their original combinatorial formulation has continued to attract interest in foundational and reconstruction-oriented approaches to quantum theory~\cite{summhammer2000,Wootters:Asym1994}. In 2006, Poulin~\cite{Poulin_2006} demonstrated that spin-networks could support a relational formulation of quantum mechanics, in which operations are defined and performed relative to a quantum reference frame. In his framework, transformations effected by an operator, such as a Pauli matrix, imply a ``resource cost'' in total angular momentum, provided by the reference frame, placing the concept of (reference frame) resources in a central role.
This approach was inspired by, and in turn influenced, the theory of quantum reference frames~\cite{BartlettRudolphSpekkens_2007, GiacominiCastroBrukner_2019, MikuschEtAl2021_QRFspin}. 

More recently, Szabados has made new advances along two directions. One is a more rigorous reconstruction of Moussouris' argument for the Spin--Geometry Theorem, still employing the standard quantum-mechanical formalism~\cite{Szabados:2021uff}. The other is a series of works~\cite{Szabados:2022one,Szabados:2023gfq,Szabados:2025lni} proposing that spacetime emerges from particle-interaction data encoded in spin-networks, advancing a programme conceptually close to Moussouris' theory of fabrics. In a similar direction, Altaisky has explored Poincar\'{e} extensions of these structures, termed ``matter spin-networks''~\cite{Altaisky2024, Altaisky2026}.

\section{Proof of Theorem~\ref{theorem:tensor representation}\label{appendix:proof tensors}}

Consider the most general mapping from strands to tensors, up to a choice of orientation:
\be
    \begin{tikzpicture}[baseline={([yshift=-.5ex]current bounding box.center)}, scale=0.4]
            \coordinate (Au) at (0,1);
            \coordinate (Ad) at (0,-1);
            \draw[thick] (Ad) -- (Au) node [at start, below] {\scriptsize $a$}  node [at end, above] {\scriptsize $b$};
    \end{tikzpicture}
    = A^b_a \q\q\q
    \begin{tikzpicture}[baseline={([yshift=-.5ex]current bounding box.center)}, scale=0.6]
            \coordinate (Ad) at (-0.5,0);
            \coordinate (Au) at (-0.5,1);
            \coordinate (Bd) at (0.5,0);
            \coordinate (Bu) at (0.5,1);
            \draw[thick, rounded corners=3mm] (Ad) -- (Au) -- (Bu) -- (Bd);
            \node at (Ad) [below] {\scriptsize $a$};
            \node at (Bd) [below] {\scriptsize $b$};
    \end{tikzpicture} = B_{ab} \q\q\q
    \begin{tikzpicture}[baseline={([yshift=-.5ex]current bounding box.center)}, scale=0.6]
            \coordinate (Ad) at (-0.5,0);
            \coordinate (Au) at (-0.5,1);
            \coordinate (Bd) at (0.5,0);
            \coordinate (Bu) at (0.5,1);
            \draw[thick, rounded corners=3mm] (Au) -- (Ad) -- (Bd) -- (Bu);
            \node at (Au) [above] {\scriptsize $a$};
            \node at (Bu) [above] {\scriptsize $b$};
    \end{tikzpicture} = C^{ab} \q\q\q
    \begin{tikzpicture}[baseline={([yshift=-.5ex]current bounding box.center)}, scale=0.6]
            \draw[thick] (0,0) circle (.5);
    \end{tikzpicture} = B_{ab}C^{ab} = X.
\ee
Here, let $V$ be a vector space over a field $F$ and $A:V\to V$, $B:V\otimes V\to F$, and $C:F\to V\otimes V$.
Recall that the logic of relations has been expressed in graphical terms as the no-self-pairing condition~\eqref{eq:no self-pairing}, together with invariance under continuous deformation and Reidemeister moves.

Consider first the simplest continuous deformation: elongation. Elongation imposes that
\bea\label{eq:elongation}
    \begin{tikzpicture}[baseline={([yshift=-.5ex]current bounding box.center)}, scale=0.4]
            \coordinate (Au) at (0,1);
            \coordinate (Ad) at (0,-1);
            \draw[thick] (Ad) -- (Au) node [at start, below] {\scriptsize $a$}  node [at end, above] {\scriptsize $b$} node [midway, left] {\scriptsize $c$};
    \end{tikzpicture} = 
    \begin{tikzpicture}[baseline={([yshift=-.5ex]current bounding box.center)}, scale=0.4]
            \coordinate (Au) at (0,1);
            \coordinate (Ad) at (0,-1);
            \draw[thick] (Ad) -- (Au) node [at start, below] {\scriptsize $a$}  node [at end, above] {\scriptsize $b$};
    \end{tikzpicture}
    & \q\Leftrightarrow\q A_a^cA_c^b=A_a^b \\
    \begin{tikzpicture}[baseline={([yshift=-.5ex]current bounding box.center)}, scale=0.6]
            \coordinate (Ad) at (-0.5,0);
            \coordinate (Au) at (-0.5,1);
            \coordinate (Bd) at (0.5,0);
            \coordinate (Bu) at (0.5,1);
            \coordinate (Bdd)at (0.5,-0.5);
            \draw[thick, rounded corners=3mm] (Ad) -- (Au) -- (Bu) -- (Bd);
            \draw[thick] (Bd) -- (Bdd) node [at start, left] {\scriptsize $c$} node [at end, below] {\scriptsize $b$};
            \node at (Ad) [below] {\scriptsize $a$};
    \end{tikzpicture} =
    \begin{tikzpicture}[baseline={([yshift=-.5ex]current bounding box.center)}, scale=0.6]
            \coordinate (Ad) at (-0.5,0);
            \coordinate (Au) at (-0.5,1);
            \coordinate (Bd) at (0.5,0);
            \coordinate (Bu) at (0.5,1);
            \draw[thick, rounded corners=3mm] (Ad) -- (Au) -- (Bu) -- (Bd);
            \node at (Ad) [below] {\scriptsize $a$};
            \node at (Bd) [below] {\scriptsize $b$};
    \end{tikzpicture}
    & \q\Leftrightarrow\q B_{ac}A^c_b=B_{ab} \\
    \begin{tikzpicture}[baseline={([yshift=-.5ex]current bounding box.center)}, scale=0.6]
            \coordinate (Ad) at (-0.5,0);
            \coordinate (Au) at (-0.5,1);
            \coordinate (Bd) at (0.5,0);
            \coordinate (Bu) at (0.5,1);
            \coordinate (Buu)at (0.5,1.5);
            \draw[thick, rounded corners=3mm] (Au) -- (Ad) -- (Bd) -- (Bu);
            \draw[thick] (Bu) -- (Buu) node [at start, left] {\scriptsize $c$} node [at end, above] {\scriptsize $b$};
            \node at (Au) [above] {\scriptsize $a$};
    \end{tikzpicture} =
    \begin{tikzpicture}[baseline={([yshift=-.5ex]current bounding box.center)}, scale=0.6]
            \coordinate (Ad) at (-0.5,0);
            \coordinate (Au) at (-0.5,1);
            \coordinate (Bd) at (0.5,0);
            \coordinate (Bu) at (0.5,1);
            \draw[thick, rounded corners=3mm] (Au) -- (Ad) -- (Bd) -- (Bu);
            \node at (Au) [above] {\scriptsize $a$};
            \node at (Bu) [above] {\scriptsize $b$};
    \end{tikzpicture}
    & \q\Leftrightarrow\q C^{ac}A_c^b=C^{ab}. \\
\eea
This is enough to deduce that $A_a^b$ is an idempotent tensor with $V=\operatorname{im}A\oplus\operatorname{ker}A$ (where $\operatorname{ker}A=\{v\in V\vert A^b_av^a=0\}$ and $\operatorname{im}A =\{v\in V\vert A^b_av^a=v^b\}$), and that both $B$ and $C$ have support on $\operatorname{im}A\otimes\operatorname{im}A$. Furthermore, all contractions or combinations of $A$, $B$, and $C$ have support on $\operatorname{im}A$, hence any vector in $\operatorname{ker}A$ will be annihilated by contraction with $A$, $B$, or $C$. This subspace is therefore invisible: it represents ``objects'' which cannot relate to anything and hence do not participate in the logic of relations. 

From now on, we will thus safely restrict all tensors to their evaluation on $\operatorname{im}A$, in particular $A_a^b\vert_{\operatorname{im}A}=\delta_a^b$. Moreover, $\delta_a^a=\operatorname{dim}(\operatorname{im}A)=n\in\mathbb{N}$ with $n>1$, as we require this mapping to be to actual tensors and not merely to scalars, which would be trivial.

The second continuous deformation is the ``snake'' identity:
\be
    \begin{tikzpicture}[baseline={([yshift=-.5ex]current bounding box.center)}, scale=1]
        \draw [thick] (0,0) -- (0,.5) to[out=90, in=90]  (.5,.5) to[out=270, in=270]  (1,.5) -- (1,1);
        \node at (0,0)   [below] {\scriptsize $a$};
        \node at (1,1)   [above] {\scriptsize $b$};
        \node at (0,.5)  [left]  {\scriptsize $c$};
        \node at (.5,.5) [left]  {\scriptsize $d$};
        \node at (1,.5)  [right] {\scriptsize $e$};
    \end{tikzpicture}
    = 
    \begin{tikzpicture}[baseline={([yshift=-.5ex]current bounding box.center)}, scale=1]
        \draw [thick] (1,0) -- (1,.5) to[out=90, in=90]  (.5,.5) to[out=270, in=270]  (0,.5) -- (0,1);
        \node at (1,0)   [below] {\scriptsize $a$};
        \node at (0,1)   [above] {\scriptsize $b$};
        \node at (0,.5) [left] {\scriptsize $e$};
        \node at (.5,.5)   [left] {\scriptsize $d$};
        \node at (1,.5)  [right] {\scriptsize $c$};
    \end{tikzpicture}
    = 
    \begin{tikzpicture}[baseline={([yshift=-.5ex]current bounding box.center)}, scale=0.4]
            \coordinate (Au) at (0,1);
            \coordinate (Ad) at (0,-1);
            \draw[thick] (Ad) -- (Au) node [at start, below] {\scriptsize $a$}  node [at end, above] {\scriptsize $b$};
    \end{tikzpicture} \q \Leftrightarrow \q B_{ad}C^{db}=B_{da}C^{bd}=\delta_a^b.
\ee

To verify the conditions under which this tensor system is invariant under displacement of strands, we must check that the three Reidemeister moves hold. Together with invariance under continuous deformation, this suffices to establish full topological invariance~\cite{Kauffman:On-Knots}. To this end, one must determine the correct tensor associated with the crossing of two strands\footnote{
    This is an $R$-matrix in the knot-theoretical sense~\cite{Kauffman:Knots-and-Physics}.
} satisfying all three moves; this tensor is denoted
\be
    \begin{tikzpicture}[baseline={([yshift=-.5ex]current bounding box.center)}, scale=.6]
        \draw [thick] (0, 0) -- (1,1);
        \draw [thick] (1, 0) -- (0,1);
        \node at (0,0) [below] {\scriptsize $a$};
        \node at (0,1) [above] {\scriptsize $c$};
        \node at (1,0) [below] {\scriptsize $b$};
        \node at (1,1) [above] {\scriptsize $d$};
    \end{tikzpicture}
    =
    R_{ab}^{cd}.
\ee
Translated from strands, the moves are as follows.
\begin{itemize}
    \item 
        The ``vertical'' first Reidemeister moves:
        \bea\label{eq:R1 vertical}
            \begin{tikzpicture}[baseline={([yshift=-.5ex]current bounding box.center)}, scale=1]
                \draw [thick] (0, 0) to[out=90, in=0] (-.5, 1.1) to[out=180, in=180] (-.5, .4) to[out=0, in=-90] (0, 1.5);
                \node at (0,0)    [below]      {\scriptsize $b$};
                \node at (0,1.5)  [above]      {\scriptsize $d$};
                \node at (-.5,1.1) [below right] {\scriptsize $c$};
                \node at (-.5,.4)  [above right] {\scriptsize $a$};
                \node at (-.7,.75) [left]      {\scriptsize $e$};
            \end{tikzpicture}
            =
            \begin{tikzpicture}[baseline={([yshift=-.5ex]current bounding box.center)}, scale=1]
                    \coordinate (Au) at (0,1.5);
                    \coordinate (Ad) at (0,0);
                    \draw[thick] (Ad) -- (Au) node [at start, below] {\scriptsize $b$}  node [at end, above] {\scriptsize $d$};
            \end{tikzpicture}
            \q &\Leftrightarrow \q B_{ec}C^{ea} R_{ab}^{cd}= \delta_b^d \\
            &\text{and} \\
            \begin{tikzpicture}[baseline={([yshift=-.5ex]current bounding box.center)}, scale=1]
                \draw [thick] (0, 0) to[out=90, in=180] (.5, 1.1) to[out=0, in=0] (.5, .4) to[out=-180, in=-90] (0, 1.5);
                \node at (0,0)    [below]      {\scriptsize $a$};
                \node at (0,1.5)  [above]      {\scriptsize $c$};
                \node at (.5,1.1) [below left] {\scriptsize $d$};
                \node at (.5,.4)  [above left] {\scriptsize $b$};
                \node at (.7,.75) [right]      {\scriptsize $e$};
            \end{tikzpicture}
            =
            \begin{tikzpicture}[baseline={([yshift=-.5ex]current bounding box.center)}, scale=1]
                \coordinate (Au) at (0,1.5);
                \coordinate (Ad) at (0,0);
                \draw[thick] (Ad) -- (Au) node [at start, below] {\scriptsize $a$}  node [at end, above] {\scriptsize $c$};
            \end{tikzpicture}
            \q & \Leftrightarrow \q R_{ab}^{cd}B_{de}C^{be} = \delta_a^c.
        \eea
    \item 
        The ``horizontal'' first Reidemeister moves:
        \bea\label{eq:R1 horizontal}
            \begin{tikzpicture}[baseline={([yshift=-.5ex]current bounding box.center)}, scale=1]
                \draw [thick] (0, 0) to[out=90, in=270] (.8, 1.2) to[out=90, in=90] (.2, 1.2) to[out=270, in=90] (1, 0);
                \node at (0,0)  [left]       {\scriptsize $a$};
                \node at (1,0)  [right]      {\scriptsize $b$};
                \node at (.8,.8)[above right]{\scriptsize $d$};
                \node at (.2,.8)[above left] {\scriptsize $c$};
            \end{tikzpicture}
            =
            \begin{tikzpicture}[baseline={([yshift=-.5ex]current bounding box.center)}, scale=1]
                    \coordinate (Ad) at (0,0);
                    \coordinate (Au) at (0,1.2);
                    \coordinate (Bd) at (1,0);
                    \coordinate (Bu) at (1,1.2);
                    \draw[thick, rounded corners=5mm] (Ad) -- (Au) -- (Bu) -- (Bd);
                    \node at (Ad) [below] {\scriptsize $a$};
                    \node at (Bd) [below] {\scriptsize $b$};
            \end{tikzpicture}
            \q &\Leftrightarrow \q R_{ab}^{cd}B_{cd} = B_{ab} \\
            &\text{and} \\
            \begin{tikzpicture}[baseline={([yshift=-.5ex]current bounding box.center)}, scale=1]
                \draw [thick] (0, 1.2) to[out=270, in=90] (.8, .2) to[out=270, in=270] (.2, .2) to[out=90, in=270] (1, 1.2);
                \node at (0,1.2) [above]      {\scriptsize $c$};
                \node at (1,1.2) [above]      {\scriptsize $d$};
                \node at (.8,.5) [below right]{\scriptsize $b$};
                \node at (.2,.5) [below left] {\scriptsize $a$};
            \end{tikzpicture}
            =
            \begin{tikzpicture}[baseline={([yshift=-.5ex]current bounding box.center)}, scale=1]
                    \coordinate (Ad) at (0,0);
                    \coordinate (Au) at (0,1.2);
                    \coordinate (Bd) at (1,0);
                    \coordinate (Bu) at (1,1.2);
                    \draw[thick, rounded corners=5mm] (Au) -- (Ad) -- (Bd) -- (Bu);
                    \node at (Au) [above] {\scriptsize $c$};
                    \node at (Bu) [above] {\scriptsize $d$};
            \end{tikzpicture}
            \q &\Leftrightarrow \q R_{ab}^{cd}C^{ab} = C^{cd}.
        \eea
        Note that satisfaction of these moves automatically implies satisfaction of Eq.~\eqref{eq:no self-pairing} for two strands, with antisymmetrisation as our ``order-ignoring procedure''.
    \item 
        The second Reidemeister moves:
        \bea\label{eq:R2}
            \begin{tikzpicture}[baseline={([yshift=-.5ex]current bounding box.center)}, scale=1]
                \draw [thick] (0,0) to[out=90, in=270] (.75,.75) to[out=90, in=270] (0,1.5);
                \draw [thick] (1,0) to[out=90, in=270] (.25,.75) to[out=95, in=270] (1,1.5);
                \node at (0,0)   [below] {\scriptsize $a$};
                \node at (0,1.5) [above] {\scriptsize $c$};
                \node at (1,1.5) [above] {\scriptsize $d$};
                \node at (1,0)   [below] {\scriptsize $b$};
                \node at (.2,.75) [left]  {\scriptsize $e$};
                \node at (.8,.75) [right] {\scriptsize $f$};
            \end{tikzpicture}
            =
            \begin{tikzpicture}[baseline={([yshift=-.5ex]current bounding box.center)}, scale=1]
                    \coordinate (Au) at (0,1.5);
                    \coordinate (Ad) at (0,0);
                    \coordinate (Bu) at (.75,1.5);
                    \coordinate (Bd) at (.75,0);
                    \draw[thick] (Ad) -- (Au) node [at start, below] {\scriptsize $a$}  node [at end, above] {\scriptsize $c$};
                    \draw[thick] (Bd) -- (Bu) node [at start, below] {\scriptsize $b$}  node [at end, above] {\scriptsize $d$};
            \end{tikzpicture}
            \q &\Leftrightarrow \q R_{ab}^{ef}R_{ef}^{cd} = \delta_a^c\delta_b^d \\
            &\text{and} \\
            \begin{tikzpicture}[baseline={([yshift=-.5ex]current bounding box.center)}, scale=1]
                \draw [thick] (0,0) to[out=90, in=180]  (.5,1) to[out=0, in=90]  (1,0);
                \draw [thick] (0,1.5) to[out=270, in=180] (.5,.5) to[out=0, in=270] (1,1.5);
                \node at (0,0)   [below] {\scriptsize $a$};
                \node at (0,1.5) [above] {\scriptsize $c$};
                \node at (1,1.5) [above] {\scriptsize $d$};
                \node at (1,0)   [below] {\scriptsize $b$};
                \node at (.5,1)  [above left] {\scriptsize $f$};
                \node at (.5,.5) [above left] {\scriptsize $e$};
                \node at (.5,1)  [above right] {\scriptsize $j$};
                \node at (.5,.5) [above right] {\scriptsize $i$};
            \end{tikzpicture}
            =
            \begin{tikzpicture}[baseline={([yshift=-.5ex]current bounding box.center)}, scale=1]
                \draw [thick] (0,0)   to[out=90, in=180]  (.5,.5) to[out=0, in=90]  (1,0);
                \draw [thick] (0,1.5) to[out=270, in=180] (.5,1) to[out=0, in=270] (1,1.5);
                \node at (0,0)   [below] {\scriptsize $a$};
                \node at (0,1.5) [above] {\scriptsize $c$};
                \node at (1,1.5) [above] {\scriptsize $d$};
                \node at (1,0)   [below] {\scriptsize $b$};
            \end{tikzpicture}
            \q &\Leftrightarrow \q R_{ae}^{cf}C^{ei}B_{fj}R_{ib}^{jd} = B_{ab}C^{cd}.
        \eea
    \item
        The ``vertical'' third Reidemeister move:
        \be\label{eq:R3 vertical}
            \begin{tikzpicture}[baseline={([yshift=-.5ex]current bounding box.center)}, scale=1.5]
                \draw [thick] (0,0)   -- (1,1);
                \draw [thick] (0.25,0) -- (.25,1);
                \draw [thick] (1,0) -- (0,1);                
                \node at (0,0)   [below] {\scriptsize $a$};
                \node at (0.25,0) [below] {\scriptsize $b$};
                \node at (1,0) [below] {\scriptsize $e$};
                \node at (0,1)   [above] {\scriptsize $c$};
                \node at (0.25,1) [above] {\scriptsize $d$};
                \node at (1,1) [above] {\scriptsize $f$};
                \node at (.25,.5) [left] {\scriptsize $i$};
                \node at (.4,.45) [below] {\scriptsize $j$};
                \node at (.4,.6) [above] {\scriptsize $k$};
            \end{tikzpicture}
            =
            \begin{tikzpicture}[baseline={([yshift=-.5ex]current bounding box.center)}, scale=1.5]
                \draw [thick] (0,0)   -- (1,1);
                \draw [thick] (0.75,0) -- (.75,1);
                \draw [thick] (1,0) -- (0,1);                
                \node at (0,0)   [below] {\scriptsize $a$};
                \node at (0.75,0) [below] {\scriptsize $b$};
                \node at (1,0) [below] {\scriptsize $e$};
                \node at (0,1)   [above] {\scriptsize $c$};
                \node at (0.75,1) [above] {\scriptsize $d$};
                \node at (1,1) [above] {\scriptsize $f$};
                \node at (.75,.5) [right] {\scriptsize $i$};
                \node at (.6,.4) [below] {\scriptsize $j$};
                \node at (.6,.6) [above] {\scriptsize $k$};
            \end{tikzpicture}
            \q \Leftrightarrow \q R_{ab}^{ij}R_{je}^{kf}R_{ik}^{cd} = R_{aj}^{ck}R_{be}^{ji}R_{ki}^{df}.
        \ee
    \item
        The ``horizontal'' third Reidemeister moves:
        \bea\label{eq:R3 horizontal}
            \begin{tikzpicture}[baseline={([yshift=-.5ex]current bounding box.center)}, scale=1.5]
                \draw [thick] (0,1) to[out=270, in=180] (.5,.15) to[out=0, in=270] (1,1);
                \draw [thick] (.25,0) -- (.75,1);
                \draw [thick] (.75,0) -- (.25,1);                
                \node at (0,1)   [above] {\scriptsize $e$};
                \node at (0.25,0) [below] {\scriptsize $a$};
                \node at (1,1) [above] {\scriptsize $f$};
                \node at (0.25,1) [above] {\scriptsize $c$};
                \node at (.75,1) [above] {\scriptsize $d$};
                \node at (.75,0) [below] {\scriptsize $b$};
                \node at (.55,.4) [right] {\scriptsize $j$};
                \node at (.4,.2) [below] {\scriptsize $k$};
                \node at (.6,.2) [below] {\scriptsize $l$};
                \node at (.45,.4) [left] {\scriptsize $i$};
            \end{tikzpicture}
            =
            \begin{tikzpicture}[baseline={([yshift=-.5ex]current bounding box.center)}, scale=1.5]
                \draw [thick] (0,1) to[out=270, in=180] (.5,.75) to[out=0, in=270] (1,1);
                \draw [thick] (.25,0) -- (.75,1);
                \draw [thick] (.75,0) -- (.25,1);                
                \node at (0,1)   [above] {\scriptsize $e$};
                \node at (0.25,0) [below] {\scriptsize $a$};
                \node at (1,1) [above] {\scriptsize $f$};
                \node at (0.25,1) [above] {\scriptsize $c$};
                \node at (.75,1) [above] {\scriptsize $d$};
                \node at (.75,0) [below] {\scriptsize $b$};
                \node at (.55,.6) [right] {\scriptsize $j$};
                \node at (.4,.75) [above] {\scriptsize $k$};
                \node at (.6,.75) [above] {\scriptsize $l$};
                \node at (.45,.6) [left] {\scriptsize $i$};
            \end{tikzpicture}
            \q & \Leftrightarrow \q R_{ak}^{ei}C^{kl}R_{lb}^{jf}R_{ij}^{cd} = R_{ab}^{ij}R_{ik}^{ec}C^{kl}R_{lj}^{df} \\
            &\text{and} \\
            \begin{tikzpicture}[baseline={([yshift=-.5ex]current bounding box.center)}, scale=1.5]
                \draw [thick] (0,0) to[out=90, in=180] (.5,.85) to[out=0, in=90] (1,0);
                \draw [thick] (.25,0) -- (.75,1);
                \draw [thick] (.75,0) -- (.25,1);                
                \node at (0,0)   [below] {\scriptsize $e$};
                \node at (0.25,0) [below] {\scriptsize $a$};
                \node at (1,0) [below] {\scriptsize $f$};
                \node at (0.25,1) [above] {\scriptsize $c$};
                \node at (.75,1) [above] {\scriptsize $d$};
                \node at (.75,0) [below] {\scriptsize $b$};
                \node at (.5,.6) [right] {\scriptsize $j$};
                \node at (.4,.85) [above] {\scriptsize $k$};
                \node at (.6,.85) [above] {\scriptsize $l$};
                \node at (.45,.6) [left] {\scriptsize $i$};
            \end{tikzpicture}
            =
            \begin{tikzpicture}[baseline={([yshift=-.5ex]current bounding box.center)}, scale=1.5]
                \draw [thick] (0,0) to[out=90, in=180] (.5,.25) to[out=0, in=90] (1,0);
                \draw [thick] (.25,0) -- (.75,1);
                \draw [thick] (.75,0) -- (.25,1);                
                \node at (0,0)   [below] {\scriptsize $e$};
                \node at (0.25,0) [below] {\scriptsize $a$};
                \node at (1,0) [below] {\scriptsize $f$};
                \node at (0.25,1) [above] {\scriptsize $c$};
                \node at (.75,1) [above] {\scriptsize $d$};
                \node at (.75,0) [below] {\scriptsize $b$};
                \node at (.55,.4) [right] {\scriptsize $j$};
                \node at (.4,.25) [below] {\scriptsize $k$};
                \node at (.6,.25) [below] {\scriptsize $l$};
                \node at (.45,.4) [left] {\scriptsize $i$};
            \end{tikzpicture}
            \q &\Leftrightarrow \q R_{ab}^{ij}R_{ei}^{ck}B_{kl}R_{jf}^{ld} = R_{ea}^{ik}B_{kl}R_{bf}^{lj}R_{ij}^{cd}.
        \eea
\end{itemize}
Now, to stay within the logic of relations, not all tensors can be written, only those which represent a relation/strand: the $R$-matrix must be written as a combination of $(\delta,B,C)$. The simplest $R$-matrix to try is $R_{ab}^{cd} = \gamma\delta_a^d\delta_b^c$. Substituting this into the second Reidemeister moves implies that $\gamma^2=1$. Moreover, substituting into Eq.~\eqref{eq:R1 horizontal} yields
\bea
    B_{ab} & = \gamma B_{ba} \\
    C^{cd} & = \gamma C^{dc}.
\eea
This implies either that $\gamma\delta_a^d\delta_b^c$ is not a valid $R$-matrix, or that $B_{ba}=\xi_BB_{ab}$ and $C^{dc}=\xi_CC^{cd}$ for some $\xi_B$ and $\xi_C$, and so $\xi:=\xi_B=\xi_C=\gamma$ (since $\gamma=\frac{1}{\gamma}=\pm1$). We adopt the second option, bearing in mind that if other equations force $\xi$ to vanish, then $\gamma\delta_a^d\delta_b^c$ is not a valid $R$-matrix.
\\
It is straightforward to verify that the third Reidemeister moves are automatically satisfied for all $\gamma$'s and $\xi$'s. 
\\
A further equation constraining the parameters is the following:
\be\label{eq:infinity to circle}
    \begin{tikzpicture}[baseline={([yshift=-.5ex]current bounding box.center)}, scale=1]
        \draw [thick] (-.5, 1.1) to[out=180, in=180] (-.5, .4) to[out=0, in=180] (.5, 1.1) to[out=0, in=0] (.5, .4) to[out=-180, in=0] (-.5, 1.1);
        \node at (-.5,1.1) [below right] {\scriptsize $c$};
        \node at (-.5,.4)  [above right] {\scriptsize $a$};
        \node at (-.7,.75) [left]      {\scriptsize $e$};
        \node at (.5,1.1) [below left] {\scriptsize $d$};
        \node at (.5,.4)  [above left] {\scriptsize $b$};
        \node at (.7,.75) [right]      {\scriptsize $f$};
    \end{tikzpicture}
    =
    \begin{tikzpicture}[baseline={([yshift=-.5ex]current bounding box.center)}, scale=1]
            \draw[thick] (0,0) circle (.5);
    \end{tikzpicture}
    \q\Leftrightarrow\q B_{ec}C^{ea}R_{ab}^{cd}B_{df}C^{bf} = X,
\ee
which, on substituting our Ansatz, yields:
\be\label{eq:gammanX}
    \gamma n=X.
\ee
Note that for $\gamma=1$, the order-ignoring procedure antisymmetrises the labels, so any set of more than $n$ objects would vanish. As sets may have any size, we must therefore have $\boxed{\gamma=-1}$ and hence $\boxed{\xi=-1}$ and $X=-n$. Then $B$ and $C$ are antisymmetric and invertible. This does not fix $n$.
Moreover, given fixed indices and orientation, two strands that cross once still cannot be rewritten in terms of uncrossed strands. A crossing represents two relations, but also the fact that the two strands cross. This is not a property of the relations, but rather of how we draw them on the sheet. For the target tensor system to be purely expressed out of relations, we require that every crossing be expressible in terms of the line, the cap and the cup.

The crossing must therefore admit a second form, which also has to satisfy the Reidemeister moves and Eq.~\eqref{eq:infinity to circle}. With four open ends, the only diagrams without closed loops that can be built from the line, the cap and the cup are two parallel lines, and a cup above a cap. Then, another possible $R$-matrix is:
\be
    R_{ab}^{cd} = \alpha\delta_a^c\delta_b^d + \beta B_{ab}C^{cd}.
\ee
We now determine whether unique values of $\alpha$ or $\beta$ exist such that all Reidemeister moves are satisfied. Substituting this $R$-matrix into the ``horizontal'' first Reidemeister moves~\eqref{eq:R1 horizontal} yields
\bea
    B_{ab} & = (\alpha+\beta X)B_{ab}, \\
    C^{cd} & = (\alpha+\beta X)C^{cd}.
\eea
Hence
\be\label{eq:eq1}
    \alpha + \beta X = 1.
\ee
The ``vertical'' first Reidemeister moves~\eqref{eq:R1 vertical} both read:
\be 
    \delta^a_c = (\alpha X+\beta) \delta^a_c,
\ee
and so
\be\label{eq:eq2}
    \alpha X+\beta = 1.
\ee
Subtracting Eq.~\eqref{eq:eq2} from Eq.~\eqref{eq:eq1}, we find that
\be
    (\alpha-\beta)(X-1)=0.
\ee
By Eq.~\eqref{eq:gammanX}, together with $\gamma=-1$ and $n>1$, $X$ cannot equal $1$; hence the above equation enforces $\alpha=\beta$.

We now turn to the second Reidemeister moves. Substituting our Ansatz into Eq.~\eqref{eq:R2} and using $\alpha=\beta$ gives
\be
    \delta_a^c\delta_b^d = \alpha^2\delta_a^c\delta_b^d + \alpha^2(2+X)B_{ab}C^{cd},
\ee
and so
\bea
    \alpha^2=1, \\
    \boxed{X=-2}.
\eea
This then fixes $\boxed{n=2}$, again using Eq.~\eqref{eq:gammanX} with $n>1$. Substituting $X=-2$ and $\alpha=\beta$ into Eq.~\eqref{eq:eq1}, we finally obtain $\boxed{\alpha=\beta=-1}$.

This determines the $R$-matrix to be $R_{ab}^{cd}=-\delta_a^c\delta_b^d-B_{ab}C^{cd}$, which is readily verified to satisfy the remaining Reidemeister moves.

Since $n=2$, we now know that $A^b_a=\delta_a^b$ is a two-dimensional Kronecker delta. Moreover, $B_{ab}$ and $C^{ab}$ are antisymmetric two-indexed two-dimensional tensors; they must therefore be proportional to the Levi-Civita tensor, with respective proportionality constants $b$ and $c$. To find the relation between $b$ and $c$, consider:
\be
    X = -2 = B_{ab}C^{ab} = b\varepsilon_{ab}c\varepsilon^{ab} = 2bc.
\ee
Thus, $b=-\frac{1}{c}$.

In summary, we have found a \textit{unique} tensor system (modulo $c$, which will always cancel with $\frac{1}{c}$ in any strand configuration) that is topologically invariant, and admits two equivalent solutions for the mapping from crossings to tensors. Since both solutions coincide, we can write:
\be
    \begin{tikzpicture}[baseline={([yshift=-.5ex]current bounding box.center)}, scale=.6]
        \draw [thick] (0, 0) -- (1,1);
        \draw [thick] (1, 0) -- (0,1);
        \node at (0,0) [below] {\scriptsize $a$};
        \node at (0,1) [above] {\scriptsize $c$};
        \node at (1,0) [below] {\scriptsize $b$};
        \node at (1,1) [above] {\scriptsize $d$};
    \end{tikzpicture}
    =
    -\delta_a^d\delta_b^c = -\delta_a^c\delta_b^d-\varepsilon_{ab}\varepsilon^{cd}.
\ee
Thus, going back to strands, we find a graphical rule to undo crossings:
\be
    \begin{tikzpicture}[baseline={([yshift=-.5ex]current bounding box.center)}, scale=0.5]
        \coordinate (Au) at (-0.5,1);
        \coordinate (Ad) at (-0.5,-1);
        \coordinate (Bu) at (0.5,1);
        \coordinate (Bd) at (0.5,-1);
        \draw[thick] (Ad) -- (Au);
        \draw[thick] (Bd) -- (Bu);
    \end{tikzpicture}
    +
    \begin{tikzpicture}[baseline={([yshift=-.5ex]current bounding box.center)}, scale=0.5]
        \coordinate (Au) at (-0.5,1);
        \coordinate (Ad) at (-0.5,-1);
        \coordinate (Bu) at (0.5,1);
        \coordinate (Bd) at (0.5,-1);
        \draw[thick] (Ad) -- (Bu);
        \draw[thick] (Bd) -- (Au);
    \end{tikzpicture}
    +
    \begin{tikzpicture}[baseline={([yshift=-.5ex]current bounding box.center)}, scale=0.5]
        \coordinate (Au) at (-0.5,-0.2);
        \coordinate (Ad) at (-0.5,-1);
        \coordinate (Bu) at (0.5,-0.2);
        \coordinate (Bd) at (0.5,-1);
        \coordinate (Cu) at (-0.5,1);
        \coordinate (Cd) at (-0.5,0.2);
        \coordinate (Du) at (0.5,1);
        \coordinate (Dd) at (0.5,0.2);
        \draw[thick, rounded corners=2mm] (Ad) -- (Au) -- (Bu) -- (Bd);
        \draw[thick, rounded corners=2mm] (Cu) -- (Cd) -- (Dd) -- (Du);
    \end{tikzpicture}
    =
    0.
\ee
Note that a crossing is mapped to a cross-indexed product of Kronecker deltas \textit{times a minus sign}.
Finally, we verify that this graphical rule renders strands topologically invariant. Since orientation does not matter on returning to strands, it suffices to check one representative of each Reidemeister move. The first one reads:
\be
    \begin{tikzpicture}[baseline={([yshift=-.5ex]current bounding box.center)}, scale=.75]
        \draw [thick] (0, 0) to[out=90, in=180] (.5, 1.1) to[out=0, in=0] (.5, .4) to[out=-180, in=-90] (0, 1.5);
    \end{tikzpicture}
    =
    -
    \begin{tikzpicture}[baseline={([yshift=-.5ex]current bounding box.center)}, scale=.75]
        \coordinate (Au) at (0,1.5);
        \coordinate (Ad) at (0,0);
        \draw[thick] (Ad) -- (Au);
        \draw[thick] (.5,.75) circle (.4);
    \end{tikzpicture}
    -
    \begin{tikzpicture}[baseline={([yshift=-.5ex]current bounding box.center)}, scale=.75]
        \draw [thick] (0, 0) to[out=90, in=180] (.5, .4) to[out=0, in=0] (.5, 1.1) to[out=-180, in=-90] (0, 1.5);
    \end{tikzpicture}
    =
    \begin{tikzpicture}[baseline={([yshift=-.5ex]current bounding box.center)}, scale=.75]
        \coordinate (Au) at (0,1.5);
        \coordinate (Ad) at (0,0);
        \draw[thick] (Ad) -- (Au);
    \end{tikzpicture}
\ee
using $X=-2$.

The second Reidemeister move reads:
\be
    \begin{tikzpicture}[baseline={([yshift=-.5ex]current bounding box.center)}, scale=.75]
        \draw [thick] (0,0) to[out=90, in=270] (.75,.75) to[out=90, in=270] (0,1.5);
        \draw [thick] (1,0) to[out=90, in=270] (.25,.75) to[out=95, in=270] (1,1.5);
    \end{tikzpicture}
    \;
    =
    \;
    -
    \begin{tikzpicture}[baseline={([yshift=-.5ex]current bounding box.center)}, scale=.75]
        \draw [thick] (0,0) to[out=90, in=270] (.75,.75) to[out=90, in=270] (1,1.5);
        \draw [thick] (1,0) to[out=90, in=270] (.25,.75) to[out=95, in=270] (0,1.5);
    \end{tikzpicture}
    \;
    -
    \;
    \begin{tikzpicture}[baseline={([yshift=-.5ex]current bounding box.center)}, scale=.75]
        \draw [thick] (0,1.5) to[out=270, in=270] (1,1.5);
        \draw [thick] (0,0) to[out=90, in=270] (.75,.75) to[out=90, in=90] (.25,.75) to[out=270, in=90] (1,0);
    \end{tikzpicture}
    \;
    =
    \;
    \begin{tikzpicture}[baseline={([yshift=-.5ex]current bounding box.center)}, scale=.75]
        \coordinate (Au) at (0,1.5);
        \coordinate (Ad) at (0,0);
        \coordinate (Bu) at (.75,1.5);
        \coordinate (Bd) at (.75,0);
        \draw[thick] (Ad) -- (Au);
        \draw[thick] (Bd) -- (Bu);
    \end{tikzpicture}
    \;
    +
    \;
    \begin{tikzpicture}[baseline={([yshift=-.5ex]current bounding box.center)}, scale=.75]
        \draw [thick] (0,0)   to[out=90, in=180]  (.5,.6) to[out=0, in=90]  (1,0);
        \draw [thick] (0,1.5) to[out=270, in=180] (.5,.9) to[out=0, in=270] (1,1.5);
    \end{tikzpicture}
    \;
    -
    \;
    \begin{tikzpicture}[baseline={([yshift=-.5ex]current bounding box.center)}, scale=.75]
        \draw [thick] (0,0)   to[out=90, in=180]  (.5,.6) to[out=0, in=90]  (1,0);
        \draw [thick] (0,1.5) to[out=270, in=180] (.5,.9) to[out=0, in=270] (1,1.5);
    \end{tikzpicture}
    \;
    =
    \;
    \begin{tikzpicture}[baseline={([yshift=-.5ex]current bounding box.center)}, scale=.75]
        \coordinate (Au) at (0,1.5);
        \coordinate (Ad) at (0,0);
        \coordinate (Bu) at (.75,1.5);
        \coordinate (Bd) at (.75,0);
        \draw[thick] (Ad) -- (Au);
        \draw[thick] (Bd) -- (Bu);
    \end{tikzpicture}
\ee
where the first Reidemeister move was used between the first and second equalities.

Finally, one may verify that the third Reidemeister move reads:
\be
    \begin{tikzpicture}[baseline={([yshift=-.5ex]current bounding box.center)}, scale=1]
        \draw [thick] (0,0)   -- (1,1);
        \draw [thick] (0.25,0) -- (.25,1);
        \draw [thick] (1,0) -- (0,1);                
    \end{tikzpicture}
    =
    \;-\;
    \begin{tikzpicture}[baseline={([yshift=-.5ex]current bounding box.center)}, scale=1]
        \draw [thick] (0,0)   -- (0,1);
        \draw [thick] (.2,0) -- (.2,1);
        \draw [thick] (.4,0) -- (.4,1);                
    \end{tikzpicture}
    \;-\;
    \begin{tikzpicture}[baseline={([yshift=-.5ex]current bounding box.center)}, scale=1]
        \draw [thick] (0,0) -- (1,1);
        \draw [thick] (0.5,0) to[out=90, in=180] (.75,.4) to[out=0, in=90] (1,0);
        \draw [thick] (0,1) to[out=270, in=180] (.25,.6) to[out=0, in=270] (.5,1);              
    \end{tikzpicture}
    \;-\;
    \begin{tikzpicture}[baseline={([yshift=-.5ex]current bounding box.center)}, scale=1]
        \draw [thick] (.7,0) -- (.7,1);
        \draw [thick] (0,0) to[out=90, in=180] (.25,.4) to[out=0, in=90] (.5,0);
        \draw [thick] (0,1) to[out=270, in=180] (.25,.6) to[out=0, in=270] (.5,1);              
    \end{tikzpicture}
    \;-\;
    \begin{tikzpicture}[baseline={([yshift=-.5ex]current bounding box.center)}, scale=1]
        \draw [thick] (.3,0) -- (.3,1);
        \draw [thick] (.5,0) to[out=90, in=180] (.75,.4) to[out=0, in=90] (1,0);
        \draw [thick] (.5,1) to[out=270, in=180] (.75,.6) to[out=0, in=270] (1,1);              
    \end{tikzpicture}
    \;-\;
    \begin{tikzpicture}[baseline={([yshift=-.5ex]current bounding box.center)}, scale=1]
        \draw [thick] (0,1) -- (1,0);
        \draw [thick] (0,0) to[out=90, in=180] (.25,.4) to[out=0, in=90] (.5,0);
        \draw [thick] (.5,1) to[out=270, in=180] (.75,.6) to[out=0, in=270] (1,1);              
    \end{tikzpicture}
    \;
    =
    \begin{tikzpicture}[baseline={([yshift=-.5ex]current bounding box.center)}, scale=1]
        \draw [thick] (0,0)   -- (1,1);
        \draw [thick] (0.75,0) -- (.75,1);
        \draw [thick] (1,0) -- (0,1);                
    \end{tikzpicture}.
\ee
This proves the theorem. $\qedsymbol$

\section{Values of the simplest spin-networks and SU(2) machinery}\label{appendix: SU(2)}
 
Despite not being constructed from group-theoretical ingredients, spin-networks turn out to be equivalent to trivalent graphs with $\SU(2)$ irreducible-representation labels on their edges. Importantly, the principal tools associated with $\SU(2)$ irreducible representations are also present in spin-networks: namely Schur's lemma, a notion of $6j$-symbols, and the Wigner--Eckart theorem.

To this end, the full, correct conventions for spin-networks are developed here following Penrose. The convention follows Ref.~\cite{KauffmanLins1994} but with half-integer labels and the correct normalisation for passing from spin-networks to strand networks. The convention of this work is unsubscripted (bare); Kauffman--Lins' convention is denoted by a $\mathsf{KL}$ sub- or superscript, and Wigner's by a $\mathsf{W}$ subscript.

\hidetoc{\subsection*{$\Delta$ and $\Theta$}\label{appendix : Delta and Theta}}

The construction presented in the main body of this work already enables the computation of the theta-function graph:
\bea 
    \Theta(j,k,l) = \operatorname{value}\l(\,\thetanet{j}{k}{l}\,\r) = \frac{1}{\l((j+k-l)!(j-k+l)!(-j+k+l)!\r)^2}\q
    \begin{tikzpicture}[baseline={([yshift=-10pt]current bounding box.center)}, scale=0.5]
        \draw[thick] (0,0) circle[radius=1.5];
        \draw[thick] (0.779,0.21) arc[start angle=-90, end angle=27.769, radius=0.2] arc[start angle=27.769, end angle=152.231, radius=1.08] arc[start angle=152.231, end angle=270, radius=0.2] -- (0.779,0.21);
        \draw[thick] (0.779,-0.21) arc[start angle=90, end angle=-27.769, radius=0.2] arc[start angle=-27.769, end angle=-152.231, radius=1.08] arc[start angle=-152.231, end angle=-270, radius=0.2] -- (0.779,-0.21);
        \draw[thick] (0,1.67) -- (0,0.91);
        \draw[thick] (0,0.38) -- (0,-0.38);
        \draw[thick] (0,-1.67) -- (0,-0.91);
        \fill (0.765,0.912) circle[radius=0.022]; \fill (0.829,0.988) circle[radius=0.022]; \fill (0.893,1.065) circle[radius=0.022];
        \fill (-0.765,0.912) circle[radius=0.022]; \fill (-0.829,0.988) circle[radius=0.022]; \fill (-0.893,1.065) circle[radius=0.022];
        \fill (-0.765,-0.912) circle[radius=0.022]; \fill (-0.829,-0.988) circle[radius=0.022]; \fill (-0.893,-1.065) circle[radius=0.022];
        \fill (0.765,-0.912) circle[radius=0.022]; \fill (0.829,-0.988) circle[radius=0.022]; \fill (0.893,-1.065) circle[radius=0.022];
        \fill (-0.55,-0.1) circle[radius=0.022]; \fill (-0.55,0) circle[radius=0.022]; \fill (-0.55,0.1) circle[radius=0.022];
        \fill (0.55,-0.1) circle[radius=0.022]; \fill (0.55,0) circle[radius=0.022]; \fill (0.55,0.1) circle[radius=0.022];
        \node[anchor=270, inner sep=1pt] at (0,1.73) {\scriptsize $2j$};
        \node at (0,0.645) {\scriptsize $2k$};
        \node at (0,-0.645) {\scriptsize $2l$};
    \end{tikzpicture},
\eea
with
\be
    \begin{tikzpicture}[baseline={([yshift=-10pt]current bounding box.center)}, scale=0.5]
        \draw[thick] (0,0) circle[radius=1.5];
        \draw[thick] (0.779,0.21) arc[start angle=-90, end angle=27.769, radius=0.2] arc[start angle=27.769, end angle=152.231, radius=1.08] arc[start angle=152.231, end angle=270, radius=0.2] -- (0.779,0.21);
        \draw[thick] (0.779,-0.21) arc[start angle=90, end angle=-27.769, radius=0.2] arc[start angle=-27.769, end angle=-152.231, radius=1.08] arc[start angle=-152.231, end angle=-270, radius=0.2] -- (0.779,-0.21);
        \draw[thick] (0,1.67) -- (0,0.91);
        \draw[thick] (0,0.38) -- (0,-0.38);
        \draw[thick] (0,-1.67) -- (0,-0.91);
        \fill (0.765,0.912) circle[radius=0.022]; \fill (0.829,0.988) circle[radius=0.022]; \fill (0.893,1.065) circle[radius=0.022];
        \fill (-0.765,0.912) circle[radius=0.022]; \fill (-0.829,0.988) circle[radius=0.022]; \fill (-0.893,1.065) circle[radius=0.022];
        \fill (-0.765,-0.912) circle[radius=0.022]; \fill (-0.829,-0.988) circle[radius=0.022]; \fill (-0.893,-1.065) circle[radius=0.022];
        \fill (0.765,-0.912) circle[radius=0.022]; \fill (0.829,-0.988) circle[radius=0.022]; \fill (0.893,-1.065) circle[radius=0.022];
        \fill (-0.55,-0.1) circle[radius=0.022]; \fill (-0.55,0) circle[radius=0.022]; \fill (-0.55,0.1) circle[radius=0.022];
        \fill (0.55,-0.1) circle[radius=0.022]; \fill (0.55,0) circle[radius=0.022]; \fill (0.55,0.1) circle[radius=0.022];
        \node[anchor=270, inner sep=1pt] at (0,1.73) {\scriptsize $2j$};
        \node at (0,0.645) {\scriptsize $2k$};
        \node at (0,-0.645) {\scriptsize $2l$};
    \end{tikzpicture}
    =(2j)!(2k)!(2l)!\Theta_{\mathsf{KL}}(2j,2k,2l).
\ee    
Using Kauffman and Lins' chromatic evaluation\footnote
{
    This can be done for any spin-network value calculation, but is actually advantageous only for the theta and the tetrahedral network.
}\footnote{
    Kauffman and Lins omit the normalisation of the overcounting of strand configurations from edges to strands when computing values of networks.
}
for $\Theta_{\mathsf{KL}}(2j,2k,2l)$, as computed in Ref.~\cite{KauffmanLins1994}, we obtain
\bea
    \Theta(j,k,l) = \frac{(-1)^{j+k+l}(j+k+l+1)!}{(j+k-l)!(j-k+l)!(-j+k+l)!}.
\eea
In the same way, the $j$-loop evaluates to
\be
    \Delta_j = \operatorname{value}\l(
    \begin{tikzpicture}[baseline={([yshift=-10pt]current bounding box.center)}, scale=0.7, thick]
        \draw (0,0) circle[radius=0.8];
        \draw (0,0) circle[radius=1.2];
        \draw (0,0.67) -- (0,1.33);
        \fill (0.9,0) circle[radius=0.022]; \fill (1,0) circle[radius=0.022]; \fill (1.1,0) circle[radius=0.022];
        \node[anchor=south, inner sep=1pt] at (0,1.39) {\scriptsize $2j$};
    \end{tikzpicture}\r)
    = \Theta(j,j,0) = (-1)^{2j}(2j+1) = \Delta^{\mathsf{KL}}_{2j}.
\ee
Throughout this work, the convention is adopted that whenever a network closes, its value is implicitly understood.

\par\medskip \par\medskip \par\medskip
\hidesubsection{Schur's lemma}

Following Ref.~\cite{PenroseChapter31}, consider a spin-network $\omega$ with exactly two open ends $r$ and $s$. In its strand form, it reads
\be
    \begin{tikzpicture}[baseline={([yshift=-10pt]current bounding box.center)}, scale=0.6]
        \draw[thick] (-0.2,2.9) -- (-0.2,2.256) arc[start angle=0, end angle=-60, radius=0.85] -- (-1.061,1.269) arc[start angle=120, end angle=180, radius=1.05] -- (-1.586,0.33);
        \draw[thick] (-1.186,0.33) -- (-1.186,0.359) arc[start angle=180, end angle=120, radius=0.65] -- (-0.425,1.174) arc[start angle=120, end angle=60, radius=0.85] -- (0.861,0.922) arc[start angle=60, end angle=0, radius=0.65] -- (1.186,0.33);
        \draw[thick] (-0.986,0.33) -- (-0.986,0.359) arc[start angle=180, end angle=120, radius=0.45] -- (-0.325,1) arc[start angle=120, end angle=60, radius=0.65] -- (0.761,0.749) arc[start angle=60, end angle=0, radius=0.45] -- (0.986,0.33);
        \draw[thick] (1.586,0.33) -- (1.586,0.359) arc[start angle=0, end angle=60, radius=1.05] -- (0.625,1.52) arc[start angle=-120, end angle=-180, radius=0.85] -- (0.2,2.9);
        \draw[thick] (1.786,0.33) -- (1.786,0.359) arc[start angle=0, end angle=60, radius=1.25] -- (0.725,1.693) arc[start angle=-120, end angle=-180, radius=0.65] -- (0.4,2.9);
        \draw[thick] (0.2,-2.9) -- (0.2,-2.256) arc[start angle=180, end angle=120, radius=0.85] -- (1.061,-1.269) arc[start angle=-60, end angle=0, radius=1.05] -- (1.586,-0.33);
        \draw[thick] (1.186,-0.33) -- (1.186,-0.359) arc[start angle=0, end angle=-60, radius=0.65] -- (0.425,-1.174) arc[start angle=-60, end angle=-120, radius=0.85] -- (-0.861,-0.922) arc[start angle=-120, end angle=-180, radius=0.65] -- (-1.186,-0.33);
        \draw[thick] (0.986,-0.33) -- (0.986,-0.359) arc[start angle=0, end angle=-60, radius=0.45] -- (0.325,-1) arc[start angle=-60, end angle=-120, radius=0.65] -- (-0.761,-0.749) arc[start angle=-120, end angle=-180, radius=0.45] -- (-0.986,-0.33);
        \draw[thick] (-1.586,-0.33) -- (-1.586,-0.359) arc[start angle=180, end angle=240, radius=1.05] -- (-0.625,-1.52) arc[start angle=60, end angle=0, radius=0.85] -- (-0.2,-2.9);
        \draw[thick] (-1.786,-0.33) -- (-1.786,-0.359) arc[start angle=180, end angle=240, radius=1.25] -- (-0.725,-1.693) arc[start angle=60, end angle=0, radius=0.65] -- (-0.4,-2.9);
        \draw[thick] (-1.986,-0.33) -- (-1.986,-0.359) arc[start angle=180, end angle=240, radius=1.45] -- (-0.825,-1.867) arc[start angle=60, end angle=0, radius=0.45] -- (-0.6,-2.9);
        \draw[thick] (0.53,2.5) -- (-0.33,2.5);
        \draw[thick] (-0.988,1.461) -- (-0.558,0.716);
        \draw[thick] (0.558,0.716) -- (1.088,1.634);
        \draw[thick] (-0.73,-2.5) -- (0.33,-2.5);
        \draw[thick] (0.988,-1.461) -- (0.558,-0.716);
        \draw[thick] (-0.558,-0.716) -- (-1.188,-1.807);
        \fill (0.1,2.7) circle[radius=0.022]; \fill (0,2.7) circle[radius=0.022]; \fill (-0.1,2.7) circle[radius=0.022];
        \fill (-1.089,1.137) circle[radius=0.022]; \fill (-1.039,1.05) circle[radius=0.022]; \fill (-0.989,0.963) circle[radius=0.022];
        \fill (0.989,0.963) circle[radius=0.022]; \fill (1.039,1.05) circle[radius=0.022]; \fill (1.089,1.137) circle[radius=0.022];
        \fill (-0.1,-2.7) circle[radius=0.022]; \fill (0,-2.7) circle[radius=0.022]; \fill (0.1,-2.7) circle[radius=0.022];
        \fill (1.089,-1.137) circle[radius=0.022]; \fill (1.039,-1.05) circle[radius=0.022]; \fill (0.989,-0.963) circle[radius=0.022];
        \fill (-0.989,-0.963) circle[radius=0.022]; \fill (-1.039,-1.05) circle[radius=0.022]; \fill (-1.089,-1.137) circle[radius=0.022];
        \draw[thick, dashed, rounded corners=3pt] (-2.266,-0.33) rectangle (2.066,0.33);
        \node at (-0.1,0) {\Large$\alpha$};
        \node[anchor=270, inner sep=1pt] at (0.1,2.96) {\scriptsize $2s$};
        \node[anchor=90, inner sep=1pt] at (-0.2,-2.96) {\scriptsize $2r$};
    \end{tikzpicture},
\ee
where $\alpha$ is an arbitrary strand network. Expanding $\alpha$ into strand configurations, closed loops contribute only their value, and every remaining strand starts and ends on one of the two antisymmetrisers. A strand with both ends on the same antisymmetriser gives zero, by the no-self-pairing condition~\eqref{eq:no self-pairing}. Hence every one of the $2r$ strands leaving the lower bar must reach the upper one, so $r\le s$, and likewise $s\le r$: the network vanishes unless $r=s$.

Upon fully expanding the network, the strands can be deformed so as to factor out the $r$ edge. Then, 
\be
    \begin{tikzpicture}[baseline={([yshift=-10pt]current bounding box.center)}, scale=0.6]
        \draw[thick] (-0.2,2.9) -- (-0.2,2.256) arc[start angle=0, end angle=-60, radius=0.85] -- (-1.061,1.269) arc[start angle=120, end angle=180, radius=1.05] -- (-1.586,0.33);
        \draw[thick] (-1.186,0.33) -- (-1.186,0.359) arc[start angle=180, end angle=120, radius=0.65] -- (-0.425,1.174) arc[start angle=120, end angle=60, radius=0.85] -- (0.861,0.922) arc[start angle=60, end angle=0, radius=0.65] -- (1.186,0.33);
        \draw[thick] (-0.986,0.33) -- (-0.986,0.359) arc[start angle=180, end angle=120, radius=0.45] -- (-0.325,1) arc[start angle=120, end angle=60, radius=0.65] -- (0.761,0.749) arc[start angle=60, end angle=0, radius=0.45] -- (0.986,0.33);
        \draw[thick] (1.586,0.33) -- (1.586,0.359) arc[start angle=0, end angle=60, radius=1.05] -- (0.625,1.52) arc[start angle=-120, end angle=-180, radius=0.85] -- (0.2,2.9);
        \draw[thick] (1.786,0.33) -- (1.786,0.359) arc[start angle=0, end angle=60, radius=1.25] -- (0.725,1.693) arc[start angle=-120, end angle=-180, radius=0.65] -- (0.4,2.9);
        \draw[thick] (0.2,-2.9) -- (0.2,-2.256) arc[start angle=180, end angle=120, radius=0.85] -- (1.061,-1.269) arc[start angle=-60, end angle=0, radius=1.05] -- (1.586,-0.33);
        \draw[thick] (1.186,-0.33) -- (1.186,-0.359) arc[start angle=0, end angle=-60, radius=0.65] -- (0.425,-1.174) arc[start angle=-60, end angle=-120, radius=0.85] -- (-0.861,-0.922) arc[start angle=-120, end angle=-180, radius=0.65] -- (-1.186,-0.33);
        \draw[thick] (0.986,-0.33) -- (0.986,-0.359) arc[start angle=0, end angle=-60, radius=0.45] -- (0.325,-1) arc[start angle=-60, end angle=-120, radius=0.65] -- (-0.761,-0.749) arc[start angle=-120, end angle=-180, radius=0.45] -- (-0.986,-0.33);
        \draw[thick] (-1.586,-0.33) -- (-1.586,-0.359) arc[start angle=180, end angle=240, radius=1.05] -- (-0.625,-1.52) arc[start angle=60, end angle=0, radius=0.85] -- (-0.2,-2.9);
        \draw[thick] (-1.786,-0.33) -- (-1.786,-0.359) arc[start angle=180, end angle=240, radius=1.25] -- (-0.725,-1.693) arc[start angle=60, end angle=0, radius=0.65] -- (-0.4,-2.9);
        \draw[thick] (-1.986,-0.33) -- (-1.986,-0.359) arc[start angle=180, end angle=240, radius=1.45] -- (-0.825,-1.867) arc[start angle=60, end angle=0, radius=0.45] -- (-0.6,-2.9);
        \draw[thick] (0.53,2.5) -- (-0.33,2.5);
        \draw[thick] (-0.988,1.461) -- (-0.558,0.716);
        \draw[thick] (0.558,0.716) -- (1.088,1.634);
        \draw[thick] (-0.73,-2.5) -- (0.33,-2.5);
        \draw[thick] (0.988,-1.461) -- (0.558,-0.716);
        \draw[thick] (-0.558,-0.716) -- (-1.188,-1.807);
        \fill (0.1,2.7) circle[radius=0.022]; \fill (0,2.7) circle[radius=0.022]; \fill (-0.1,2.7) circle[radius=0.022];
        \fill (-1.089,1.137) circle[radius=0.022]; \fill (-1.039,1.05) circle[radius=0.022]; \fill (-0.989,0.963) circle[radius=0.022];
        \fill (0.989,0.963) circle[radius=0.022]; \fill (1.039,1.05) circle[radius=0.022]; \fill (1.089,1.137) circle[radius=0.022];
        \fill (-0.1,-2.7) circle[radius=0.022]; \fill (0,-2.7) circle[radius=0.022]; \fill (0.1,-2.7) circle[radius=0.022];
        \fill (1.089,-1.137) circle[radius=0.022]; \fill (1.039,-1.05) circle[radius=0.022]; \fill (0.989,-0.963) circle[radius=0.022];
        \fill (-0.989,-0.963) circle[radius=0.022]; \fill (-1.039,-1.05) circle[radius=0.022]; \fill (-1.089,-1.137) circle[radius=0.022];
        \draw[thick, dashed, rounded corners=3pt] (-2.266,-0.33) rectangle (2.066,0.33);
        \node at (-0.1,0) {\Large$\alpha$};
        \node[anchor=270, inner sep=1pt] at (0.1,2.96) {\scriptsize $2s$};
        \node[anchor=90, inner sep=1pt] at (-0.2,-2.96) {\scriptsize $2r$};
    \end{tikzpicture}
    \q = \q 
    \delta_{s,r} \cdot t \cdot
    \underbrace{
        \begin{tikzpicture}[baseline={([yshift=-.5ex]current bounding box.center)}, scale=0.6]
            \coordinate (Au) at (-0.6,1);
            \coordinate (Ad) at (-0.6,-1);
            \node at (0,.5) {\scriptsize $\ldots$};
            \coordinate (Du) at (0.6,1);
            \coordinate (Dd) at (0.6,-1);
            \coordinate (s1) at (0.8,0);
            \coordinate (s2) at (-0.8,0);
            \draw[thick] (Ad) -- (Au);
            \draw[thick] (Dd) -- (Du);
            \draw[thick] (s1) -- (s2);
        \end{tikzpicture}
    }_{2r}.
\ee
To find $t$, close the open ends on both sides. The right-hand side becomes $t \cdot\Delta_r$, and $\Delta_r=(-1)^{2r}(2r+1)\neq 0$, so
\be
    \begin{tikzpicture}[baseline={([yshift=-.5ex]current bounding box.center)}, scale=0.6]
        \draw[thick] (-0.988,1.461) -- (-0.558,0.716);
        \draw[thick] (0.558,0.716) -- (1.088,1.634);
        \draw[thick] (0.988,-1.461) -- (0.558,-0.716);
        \draw[thick] (-0.558,-0.716) -- (-1.088,-1.634);
        \fill (-1.089,1.137) circle[radius=0.022]; \fill (-1.039,1.05) circle[radius=0.022]; \fill (-0.989,0.963) circle[radius=0.022];
        \fill (0.989,0.963) circle[radius=0.022]; \fill (1.039,1.05) circle[radius=0.022]; \fill (1.089,1.137) circle[radius=0.022];
        \fill (1.089,-1.137) circle[radius=0.022]; \fill (1.039,-1.05) circle[radius=0.022]; \fill (0.989,-0.963) circle[radius=0.022];
        \fill (-0.989,-0.963) circle[radius=0.022]; \fill (-1.039,-1.05) circle[radius=0.022]; \fill (-1.089,-1.137) circle[radius=0.022];
        \draw[thick, dashed, rounded corners=3pt] (-2.066,-0.33) rectangle (2.066,0.33);
        \node at (0,0) {\Large$\alpha$};
        \draw[thick] (-1.186,0.33) -- (-1.186,0.359) arc[start angle=180, end angle=120, radius=0.65] -- (-0.425,1.174) arc[start angle=120, end angle=60, radius=0.85] -- (0.861,0.922) arc[start angle=60, end angle=0, radius=0.65] -- (1.186,0.33);
        \draw[thick] (-0.986,0.33) -- (-0.986,0.359) arc[start angle=180, end angle=120, radius=0.45] -- (-0.325,1) arc[start angle=120, end angle=60, radius=0.65] -- (0.761,0.749) arc[start angle=60, end angle=0, radius=0.45] -- (0.986,0.33);
        \draw[thick] (1.186,-0.33) -- (1.186,-0.359) arc[start angle=0, end angle=-60, radius=0.65] -- (0.425,-1.174) arc[start angle=-60, end angle=-120, radius=0.85] -- (-0.861,-0.922) arc[start angle=-120, end angle=-180, radius=0.65] -- (-1.186,-0.33);
        \draw[thick] (0.986,-0.33) -- (0.986,-0.359) arc[start angle=0, end angle=-60, radius=0.45] -- (0.325,-1) arc[start angle=-60, end angle=-120, radius=0.65] -- (-0.761,-0.749) arc[start angle=-120, end angle=-180, radius=0.45] -- (-0.986,-0.33);
        \draw[thick] (-1.586,0.33) -- (-1.586,0.359) arc[start angle=180, end angle=120, radius=1.05] -- (-0.625,1.52) arc[start angle=-60, end angle=0, radius=0.85] -- (-0.2,2.4) arc[start angle=180, end angle=90, radius=0.8] -- (1.366,3.2) arc[start angle=90, end angle=0, radius=1.7] -- (3.066,-1.5) arc[start angle=0, end angle=-90, radius=1.7] -- (0.4,-3.2) arc[start angle=-90, end angle=-180, radius=0.8] -- (-0.4,-2.256) arc[start angle=0, end angle=60, radius=0.65] -- (-1.161,-1.442) arc[start angle=-120, end angle=-180, radius=1.25] -- (-1.786,-0.33);
        \draw[thick] (1.586,0.33) -- (1.586,0.359) arc[start angle=0, end angle=60, radius=1.05] -- (0.625,1.52) arc[start angle=-120, end angle=-180, radius=0.85] -- (0.2,2.5) arc[start angle=180, end angle=90, radius=0.5] -- (1.366,3) arc[start angle=90, end angle=0, radius=1.5] -- (2.866,-1.5) arc[start angle=0, end angle=-90, radius=1.5] -- (0.4,-3) arc[start angle=-90, end angle=-180, radius=0.6] -- (-0.2,-2.256) arc[start angle=0, end angle=60, radius=0.85] -- (-1.061,-1.269) arc[start angle=-120, end angle=-180, radius=1.05] -- (-1.586,-0.33);
        \draw[thick] (1.786,0.33) -- (1.786,0.359) arc[start angle=0, end angle=60, radius=1.25] -- (0.725,1.693) arc[start angle=-120, end angle=-180, radius=0.65] -- (0.4,2.5) arc[start angle=180, end angle=90, radius=0.3] -- (1.366,2.8) arc[start angle=90, end angle=0, radius=1.3] -- (2.666,-1.5) arc[start angle=0, end angle=-90, radius=1.3] -- (0.5,-2.8) arc[start angle=-90, end angle=-180, radius=0.3] -- (0.2,-2.256) arc[start angle=180, end angle=120, radius=0.85] -- (1.061,-1.269) arc[start angle=-60, end angle=0, radius=1.05] -- (1.586,-0.33);
        \fill (-0.1,2.5) circle[radius=0.022]; \fill (0,2.5) circle[radius=0.022]; \fill (0.1,2.5) circle[radius=0.022];
        \fill (-0.1,-2.5) circle[radius=0.022]; \fill (0,-2.5) circle[radius=0.022]; \fill (0.1,-2.5) circle[radius=0.022];
        \draw[thick] (2.536,0) -- (3.196,0);
        \node[anchor=180, inner sep=1pt] at (3.256,0) {\scriptsize $2r$};
    \end{tikzpicture}
    = \delta_{s,r}\cdot t\cdot\Delta_r,
\ee
hence
\be
    \begin{tikzpicture}[baseline={([yshift=-10pt]current bounding box.center)}, scale=0.6]
        \draw[thick] (-0.2,2.9) -- (-0.2,2.256) arc[start angle=0, end angle=-60, radius=0.85] -- (-1.061,1.269) arc[start angle=120, end angle=180, radius=1.05] -- (-1.586,0.33);
        \draw[thick] (-1.186,0.33) -- (-1.186,0.359) arc[start angle=180, end angle=120, radius=0.65] -- (-0.425,1.174) arc[start angle=120, end angle=60, radius=0.85] -- (0.861,0.922) arc[start angle=60, end angle=0, radius=0.65] -- (1.186,0.33);
        \draw[thick] (-0.986,0.33) -- (-0.986,0.359) arc[start angle=180, end angle=120, radius=0.45] -- (-0.325,1) arc[start angle=120, end angle=60, radius=0.65] -- (0.761,0.749) arc[start angle=60, end angle=0, radius=0.45] -- (0.986,0.33);
        \draw[thick] (1.586,0.33) -- (1.586,0.359) arc[start angle=0, end angle=60, radius=1.05] -- (0.625,1.52) arc[start angle=-120, end angle=-180, radius=0.85] -- (0.2,2.9);
        \draw[thick] (1.786,0.33) -- (1.786,0.359) arc[start angle=0, end angle=60, radius=1.25] -- (0.725,1.693) arc[start angle=-120, end angle=-180, radius=0.65] -- (0.4,2.9);
        \draw[thick] (0.2,-2.9) -- (0.2,-2.256) arc[start angle=180, end angle=120, radius=0.85] -- (1.061,-1.269) arc[start angle=-60, end angle=0, radius=1.05] -- (1.586,-0.33);
        \draw[thick] (1.186,-0.33) -- (1.186,-0.359) arc[start angle=0, end angle=-60, radius=0.65] -- (0.425,-1.174) arc[start angle=-60, end angle=-120, radius=0.85] -- (-0.861,-0.922) arc[start angle=-120, end angle=-180, radius=0.65] -- (-1.186,-0.33);
        \draw[thick] (0.986,-0.33) -- (0.986,-0.359) arc[start angle=0, end angle=-60, radius=0.45] -- (0.325,-1) arc[start angle=-60, end angle=-120, radius=0.65] -- (-0.761,-0.749) arc[start angle=-120, end angle=-180, radius=0.45] -- (-0.986,-0.33);
        \draw[thick] (-1.586,-0.33) -- (-1.586,-0.359) arc[start angle=180, end angle=240, radius=1.05] -- (-0.625,-1.52) arc[start angle=60, end angle=0, radius=0.85] -- (-0.2,-2.9);
        \draw[thick] (-1.786,-0.33) -- (-1.786,-0.359) arc[start angle=180, end angle=240, radius=1.25] -- (-0.725,-1.693) arc[start angle=60, end angle=0, radius=0.65] -- (-0.4,-2.9);
        \draw[thick] (-1.986,-0.33) -- (-1.986,-0.359) arc[start angle=180, end angle=240, radius=1.45] -- (-0.825,-1.867) arc[start angle=60, end angle=0, radius=0.45] -- (-0.6,-2.9);
        \draw[thick] (0.53,2.5) -- (-0.33,2.5);
        \draw[thick] (-0.988,1.461) -- (-0.558,0.716);
        \draw[thick] (0.558,0.716) -- (1.088,1.634);
        \draw[thick] (-0.73,-2.5) -- (0.33,-2.5);
        \draw[thick] (0.988,-1.461) -- (0.558,-0.716);
        \draw[thick] (-0.558,-0.716) -- (-1.188,-1.807);
        \fill (0.1,2.7) circle[radius=0.022]; \fill (0,2.7) circle[radius=0.022]; \fill (-0.1,2.7) circle[radius=0.022];
        \fill (-1.089,1.137) circle[radius=0.022]; \fill (-1.039,1.05) circle[radius=0.022]; \fill (-0.989,0.963) circle[radius=0.022];
        \fill (0.989,0.963) circle[radius=0.022]; \fill (1.039,1.05) circle[radius=0.022]; \fill (1.089,1.137) circle[radius=0.022];
        \fill (-0.1,-2.7) circle[radius=0.022]; \fill (0,-2.7) circle[radius=0.022]; \fill (0.1,-2.7) circle[radius=0.022];
        \fill (1.089,-1.137) circle[radius=0.022]; \fill (1.039,-1.05) circle[radius=0.022]; \fill (0.989,-0.963) circle[radius=0.022];
        \fill (-0.989,-0.963) circle[radius=0.022]; \fill (-1.039,-1.05) circle[radius=0.022]; \fill (-1.089,-1.137) circle[radius=0.022];
        \draw[thick, dashed, rounded corners=3pt] (-2.266,-0.33) rectangle (2.066,0.33);
        \node at (-0.1,0) {\Large$\alpha$};
        \node[anchor=270, inner sep=1pt] at (0.1,2.96) {\scriptsize $2s$};
        \node[anchor=90, inner sep=1pt] at (-0.2,-2.96) {\scriptsize $2r$};
    \end{tikzpicture}
    = \delta_{s,r} \,\frac{1}{\Delta_r}\;
    \begin{tikzpicture}[baseline={([yshift=-.5ex]current bounding box.center)}, scale=0.6]
        \draw[thick] (-0.988,1.461) -- (-0.558,0.716);
        \draw[thick] (0.558,0.716) -- (1.088,1.634);
        \draw[thick] (0.988,-1.461) -- (0.558,-0.716);
        \draw[thick] (-0.558,-0.716) -- (-1.088,-1.634);
        \fill (-1.089,1.137) circle[radius=0.022]; \fill (-1.039,1.05) circle[radius=0.022]; \fill (-0.989,0.963) circle[radius=0.022];
        \fill (0.989,0.963) circle[radius=0.022]; \fill (1.039,1.05) circle[radius=0.022]; \fill (1.089,1.137) circle[radius=0.022];
        \fill (1.089,-1.137) circle[radius=0.022]; \fill (1.039,-1.05) circle[radius=0.022]; \fill (0.989,-0.963) circle[radius=0.022];
        \fill (-0.989,-0.963) circle[radius=0.022]; \fill (-1.039,-1.05) circle[radius=0.022]; \fill (-1.089,-1.137) circle[radius=0.022];
        \draw[thick, dashed, rounded corners=3pt] (-2.066,-0.33) rectangle (2.066,0.33);
        \node at (0,0) {\Large$\alpha$};
        \draw[thick] (-1.186,0.33) -- (-1.186,0.359) arc[start angle=180, end angle=120, radius=0.65] -- (-0.425,1.174) arc[start angle=120, end angle=60, radius=0.85] -- (0.861,0.922) arc[start angle=60, end angle=0, radius=0.65] -- (1.186,0.33);
        \draw[thick] (-0.986,0.33) -- (-0.986,0.359) arc[start angle=180, end angle=120, radius=0.45] -- (-0.325,1) arc[start angle=120, end angle=60, radius=0.65] -- (0.761,0.749) arc[start angle=60, end angle=0, radius=0.45] -- (0.986,0.33);
        \draw[thick] (1.186,-0.33) -- (1.186,-0.359) arc[start angle=0, end angle=-60, radius=0.65] -- (0.425,-1.174) arc[start angle=-60, end angle=-120, radius=0.85] -- (-0.861,-0.922) arc[start angle=-120, end angle=-180, radius=0.65] -- (-1.186,-0.33);
        \draw[thick] (0.986,-0.33) -- (0.986,-0.359) arc[start angle=0, end angle=-60, radius=0.45] -- (0.325,-1) arc[start angle=-60, end angle=-120, radius=0.65] -- (-0.761,-0.749) arc[start angle=-120, end angle=-180, radius=0.45] -- (-0.986,-0.33);
        \draw[thick] (-1.586,0.33) -- (-1.586,0.359) arc[start angle=180, end angle=120, radius=1.05] -- (-0.625,1.52) arc[start angle=-60, end angle=0, radius=0.85] -- (-0.2,2.4) arc[start angle=180, end angle=90, radius=0.8] -- (1.366,3.2) arc[start angle=90, end angle=0, radius=1.7] -- (3.066,-1.5) arc[start angle=0, end angle=-90, radius=1.7] -- (0.4,-3.2) arc[start angle=-90, end angle=-180, radius=0.8] -- (-0.4,-2.256) arc[start angle=0, end angle=60, radius=0.65] -- (-1.161,-1.442) arc[start angle=-120, end angle=-180, radius=1.25] -- (-1.786,-0.33);
        \draw[thick] (1.586,0.33) -- (1.586,0.359) arc[start angle=0, end angle=60, radius=1.05] -- (0.625,1.52) arc[start angle=-120, end angle=-180, radius=0.85] -- (0.2,2.5) arc[start angle=180, end angle=90, radius=0.5] -- (1.366,3) arc[start angle=90, end angle=0, radius=1.5] -- (2.866,-1.5) arc[start angle=0, end angle=-90, radius=1.5] -- (0.4,-3) arc[start angle=-90, end angle=-180, radius=0.6] -- (-0.2,-2.256) arc[start angle=0, end angle=60, radius=0.85] -- (-1.061,-1.269) arc[start angle=-120, end angle=-180, radius=1.05] -- (-1.586,-0.33);
        \draw[thick] (1.786,0.33) -- (1.786,0.359) arc[start angle=0, end angle=60, radius=1.25] -- (0.725,1.693) arc[start angle=-120, end angle=-180, radius=0.65] -- (0.4,2.5) arc[start angle=180, end angle=90, radius=0.3] -- (1.366,2.8) arc[start angle=90, end angle=0, radius=1.3] -- (2.666,-1.5) arc[start angle=0, end angle=-90, radius=1.3] -- (0.5,-2.8) arc[start angle=-90, end angle=-180, radius=0.3] -- (0.2,-2.256) arc[start angle=180, end angle=120, radius=0.85] -- (1.061,-1.269) arc[start angle=-60, end angle=0, radius=1.05] -- (1.586,-0.33);
        \fill (-0.1,2.5) circle[radius=0.022]; \fill (0,2.5) circle[radius=0.022]; \fill (0.1,2.5) circle[radius=0.022];
        \fill (-0.1,-2.5) circle[radius=0.022]; \fill (0,-2.5) circle[radius=0.022]; \fill (0.1,-2.5) circle[radius=0.022];
        \draw[thick] (2.536,0) -- (3.196,0);
        \node[anchor=180, inner sep=1pt] at (3.256,0) {\scriptsize $2r$};
    \end{tikzpicture}
    \;\underbrace{
        \begin{tikzpicture}[baseline={([yshift=-.5ex]current bounding box.center)}, scale=0.6]
            \coordinate (Au) at (-0.6,1);
            \coordinate (Ad) at (-0.6,-1);
            \node at (0,.5) {\scriptsize $\ldots$};
            \coordinate (Du) at (0.6,1);
            \coordinate (Dd) at (0.6,-1);
            \coordinate (s1) at (0.8,0);
            \coordinate (s2) at (-0.8,0);
            \draw[thick] (Ad) -- (Au);
            \draw[thick] (Dd) -- (Du);
            \draw[thick] (s1) -- (s2);
        \end{tikzpicture}
    }_{2r}.
\ee
Translating into spin-network language, we find:
\be
    \begin{tikzpicture}[baseline={([yshift=-.5ex]current bounding box.center)}, scale=.5]
        \coordinate (O)   at (0,0);
        \coordinate (a)   at (0,2);
        \coordinate (OX)  at ($(O) + (130:1)$);
        \coordinate (OY)  at ($(O) + (50:1)$);
        \coordinate (ad)  at (0,-2);
        \coordinate (OXd) at ($(O) - (50:1)$);
        \coordinate (OYd) at ($(O) - (130:1)$);
        \coordinate (bu)  at (0,2.5);
        \coordinate (bd)  at (0,-2.5);
        \draw[thick, pattern=north east lines] (O) circle (1);
        \draw[thick] (OX)  -- (a);
        \draw[thick] (OY)  -- (a);
        \draw[thick] (OXd) -- (ad);
        \draw[thick] (OYd) -- (ad);
        \draw[thick] (a) -- (bu) node[at end, above] {\scriptsize $s$};
        \draw[thick] (ad) -- (bd)node[at end, below] {\scriptsize $r$};
    \end{tikzpicture}
    \q = \q \delta_{s,r} \cdot\frac{
        \begin{tikzpicture}[baseline={([yshift=1ex]current bounding box.center)}, scale=.5]
            \coordinate (O)   at (0,0);
            \coordinate (a)   at (0,2);
            \coordinate (OX)  at ($(O) + (130:1)$);
            \coordinate (OY)  at ($(O) + (50:1)$);
            \coordinate (ad)  at (0,-2);
            \coordinate (OXd) at ($(O) - (50:1)$);
            \coordinate (OYd) at ($(O) - (130:1)$);
            \coordinate (b)   at (2,0);
            \draw[thick, pattern=north east lines] (O) circle (1);
            \draw[thick] (OX)  -- (a);
            \draw[thick] (OY)  -- (a);
            \draw[thick] (OXd) -- (ad);
            \draw[thick] (OYd) -- (ad);
            \draw[thick] (a) to[out=90, in=90] (b) to[out=270, in=270] (ad);
            \node at (b) [right] {\scriptsize $r$};
        \end{tikzpicture}
    }
    {
        \begin{tikzpicture}[baseline={([yshift=-.5ex]current bounding box.center)}, scale=1]
            \draw[thick] (0,0) circle (.5);
            \node at (.35,-.35) [right] {\scriptsize $r$};
        \end{tikzpicture}
    } \q
    \begin{tikzpicture}[baseline={([yshift=-.5ex]current bounding box.center)}, scale=0.6]
        \coordinate (A) at (0,0);
        \coordinate (B) at (0,2);
        \draw[thick] (A) -- (B) node[at end, above] {\scriptsize $r$};
    \end{tikzpicture}.
\ee
This is the spin-network counterpart of Schur's lemma, whose usual formulation states that a map between two irreducible representations vanishes unless they are equivalent, in which case it is a multiple of the identity. Here a similar statement follows from counting alone, and it relies on the no-self-pairing condition: without it, strands could return to the end they came from, and the network would not reduce to a multiple of the identity.

\hidetoc{\subsection*{The $6j$-symbol}\label{6j}}

Here, we show how to obtain the value of a specific convention of the $6j$-symbol using the spin-network formalism.

Any spin-network of the form
\be
    \horscheme{a}{b}{d}{c}{e}
\ee
can be expressed as a strand network (omitting the normalisation):
\be
    \begin{tikzpicture}[baseline={([yshift=-.5ex]current bounding box.center)}, scale=0.6]
        \draw[thick] (-1.675,1.025) -- (-1.084,0.434) arc[start angle=-135, end angle=-90, radius=0.8] -- (0.177,0.2) arc[start angle=-90, end angle=-45, radius=0.6] -- (1.463,1.237);
        \draw[thick] (-1.746,-0.955) -- (-1.026,-0.234) arc[start angle=135, end angle=90, radius=0.8] -- (0.177,0) arc[start angle=-90, end angle=-45, radius=0.8] -- (1.605,1.096);
        \draw[thick] (-1.605,-1.096) -- (-0.884,-0.376) arc[start angle=135, end angle=90, radius=0.6] -- (0.236,-0.2) arc[start angle=90, end angle=45, radius=0.8] -- (1.534,-1.167);
        \draw[thick] (1.675,-1.025) -- (1.286,-0.636) arc[start angle=-135, end angle=-225, radius=0.8] -- (1.746,0.955);
        \draw[thick] (1.817,-0.884) -- (1.428,-0.495) arc[start angle=-135, end angle=-225, radius=0.6] -- (1.887,0.813);
        \draw[thick] (-1.626,-0.651) -- (-1.301,-0.976);
        \draw[thick] (1.767,0.509) -- (1.159,1.117);
        \draw[thick] (1.23,-1.047) -- (1.697,-0.58);
        \draw[thick] (0,0.33) -- (0,-0.33);
        \node[anchor=315, inner sep=1pt] at (-1.718,1.068) {\scriptsize $2a$};
        \node[anchor=45, inner sep=1pt] at (-1.718,-1.068) {\scriptsize $2b$};
        \node[anchor=225, inner sep=1pt] at (1.718,1.068) {\scriptsize $2d$};
        \node[anchor=135, inner sep=1pt] at (1.718,-1.068) {\scriptsize $2c$};
        \node[anchor=270, inner sep=1pt] at (0,0.39) {\scriptsize $2e$};
    \end{tikzpicture}
    = 
    \begin{tikzpicture}[baseline={([yshift=-.5ex]current bounding box.center)}, scale=0.6]
        \draw[thick] (-1.675,1.025) -- (-1.084,0.434) arc[start angle=-135, end angle=-90, radius=0.8] -- (0.177,0.2) arc[start angle=-90, end angle=-45, radius=0.6] -- (1.463,1.237);
        \draw[thick] (-1.746,-0.955) -- (-1.026,-0.234) arc[start angle=135, end angle=90, radius=0.8] -- (0.177,0) arc[start angle=-90, end angle=-45, radius=0.8] -- (1.605,1.096);
        \draw[thick] (-1.605,-1.096) -- (-0.884,-0.376) arc[start angle=135, end angle=90, radius=0.6] -- (0.236,-0.2) arc[start angle=90, end angle=45, radius=0.8] -- (1.534,-1.167);
        \draw[thick] (1.675,-1.025) -- (1.286,-0.636) arc[start angle=-135, end angle=-225, radius=0.8] -- (1.746,0.955);
        \draw[thick] (1.817,-0.884) -- (1.428,-0.495) arc[start angle=-135, end angle=-225, radius=0.6] -- (1.887,0.813);
        \draw[thick] (-1.626,-0.651) -- (-1.301,-0.976);
        \draw[thick] (1.767,0.509) -- (1.159,1.117);
        \draw[thick] (1.23,-1.047) -- (1.697,-0.58);
        \node[anchor=315, inner sep=1pt] at (-1.718,1.068) {\scriptsize $2a$};
        \node[anchor=45, inner sep=1pt] at (-1.718,-1.068) {\scriptsize $2b$};
        \node[anchor=225, inner sep=1pt] at (1.718,1.068) {\scriptsize $2d$};
        \node[anchor=135, inner sep=1pt] at (1.718,-1.068) {\scriptsize $2c$};
        \node[anchor=270, inner sep=1pt] at (0,0.38) {\scriptsize $2e$};
    \end{tikzpicture}
    - \q \ldots.
\ee

These strand networks, thanks to their topological invariance, can always be deformed as
\be
    \begin{tikzpicture}[baseline={([yshift=-.5ex]current bounding box.center)}, scale=0.6]
        \draw[thick] (-1.675,1.025) -- (-1.084,0.434) arc[start angle=-135, end angle=-90, radius=0.8] -- (0.177,0.2) arc[start angle=-90, end angle=-45, radius=0.6] -- (1.463,1.237);
        \draw[thick] (-1.746,-0.955) -- (-1.026,-0.234) arc[start angle=135, end angle=90, radius=0.8] -- (0.177,0) arc[start angle=-90, end angle=-45, radius=0.8] -- (1.605,1.096);
        \draw[thick] (-1.605,-1.096) -- (-0.884,-0.376) arc[start angle=135, end angle=90, radius=0.6] -- (0.236,-0.2) arc[start angle=90, end angle=45, radius=0.8] -- (1.534,-1.167);
        \draw[thick] (1.675,-1.025) -- (1.286,-0.636) arc[start angle=-135, end angle=-225, radius=0.8] -- (1.746,0.955);
        \draw[thick] (1.817,-0.884) -- (1.428,-0.495) arc[start angle=-135, end angle=-225, radius=0.6] -- (1.887,0.813);
        \draw[thick] (-1.626,-0.651) -- (-1.301,-0.976);
        \draw[thick] (1.767,0.509) -- (1.159,1.117);
        \draw[thick] (1.23,-1.047) -- (1.697,-0.58);
        \node[anchor=315, inner sep=1pt] at (-1.718,1.068) {\scriptsize $2a$};
        \node[anchor=45, inner sep=1pt] at (-1.718,-1.068) {\scriptsize $2b$};
        \node[anchor=225, inner sep=1pt] at (1.718,1.068) {\scriptsize $2d$};
        \node[anchor=135, inner sep=1pt] at (1.718,-1.068) {\scriptsize $2c$};
        \node[anchor=270, inner sep=1pt] at (0,0.38) {\scriptsize $2e$};
    \end{tikzpicture} - \q \ldots \q  = 
    \begin{tikzpicture}[baseline={([yshift=-.5ex]current bounding box.center)}, scale=0.6]
        \draw[thick] (0.955,1.746) -- (0.034,0.826) arc[start angle=135, end angle=180, radius=0.8] -- (-0.2,-0.377) arc[start angle=0, end angle=-45, radius=0.8] -- (-1.096,-1.605);
        \draw[thick] (1.096,1.605) -- (0.176,0.684) arc[start angle=135, end angle=180, radius=0.6] -- (0,-0.319) arc[start angle=180, end angle=225, radius=0.8] -- (1.025,-1.675);
        \draw[thick] (1.237,1.463) -- (0.317,0.543) arc[start angle=135, end angle=180, radius=0.4] -- (0.2,-0.319) arc[start angle=180, end angle=225, radius=0.6] -- (1.167,-1.534);
        \draw[thick] (0.813,1.887) -- (0.354,1.428) arc[start angle=-45, end angle=-135, radius=0.8] -- (-1.025,1.675);
        \draw[thick] (-0.955,-1.746) -- (-0.636,-1.428) arc[start angle=135, end angle=45, radius=0.8] -- (0.884,-1.817);
        \draw[thick] (1.117,1.159) -- (0.509,1.767);
        \draw[thick] (-0.976,-1.301) -- (-0.651,-1.626);
        \draw[thick] (0.58,-1.697) -- (1.047,-1.23);
        \node[anchor=315, inner sep=1pt] at (-1.068,1.718) {\scriptsize $2a$};
        \node[anchor=225, inner sep=1pt] at (1.068,1.718) {\scriptsize $2d$};
        \node[anchor=45, inner sep=1pt] at (-1.068,-1.718) {\scriptsize $2b$};
        \node[anchor=135, inner sep=1pt] at (1.068,-1.718) {\scriptsize $2c$};
        \node[anchor=180, inner sep=1pt] at (0.38,0) {\scriptsize $2e$};
    \end{tikzpicture}    
    - \q \ldots,
\ee
which, translated back into spin-network notation, reads:
\be 
    \horscheme{a}{b}{d}{c}{e} = \sum_f\alpha_f \verscheme{a}{b}{d}{c}{f}.
\ee

Defining $\alpha_f :=\bsj a & b & f \\ c & d & e \esj$ and contracting upper open ends yields
\be
    \begin{tikzpicture}[baseline={([yshift=-.5ex]current bounding box.center)}, scale=0.4]
        \coordinate (A)   at (-2,-1.5);
        \coordinate (B)   at (0,1);
        \coordinate (D)   at (2,-1.5);
        \coordinate (O)   at (0,0);
        \coordinate (OAB) at ($(A)!.5!(B)$);
        \coordinate (OBD) at ($(D)!.5!(B)$);
        \draw[thick]   (A) -- (OAB) node[at start, below]  {\scriptsize $b$};
        \draw[thick]   (B) -- (OAB) node[midway, left]  {\scriptsize $a$};
        \draw[thick]   (B) -- (OBD) node[midway, right] {\scriptsize $d$};
        \draw[thick]   (D) -- (OBD) node[at start, below] {\scriptsize $c$};
        \draw[thick] (OAB) -- (OBD) node[midway, below] {\scriptsize $e$}; 
        \draw[thick] (B) -- ($(B)+(0,1)$) node[at end, above] {\scriptsize $f$}; 
    \end{tikzpicture} 
    = \sum_i\bsj a & b & i \\ c & d & e \esj
    \begin{tikzpicture}[baseline={([yshift=-1ex]current bounding box.center)}, scale=0.4]
        \coordinate (B)   at (-1.5,-2);
        \coordinate (D)   at (1.5,-2);
        \coordinate (OBD) at (0,-1.5);
        \coordinate (O)   at (0,0);
        \node at ($(OBD)+(0.8,1.5)$) {\scriptsize $d$};
        \node at ($(OBD)+(-0.9,1.5)$) {\scriptsize $a$};
        \draw[thick] (B) -- (OBD) node[at start, below]  {\scriptsize $b$};
        \draw[thick] (D) -- (OBD) node[at start, below] {\scriptsize $c$};
        \draw[thick] (OBD) -- ($(OBD)+(0,1)$) node[midway, right] {\scriptsize $i$}; 
        \draw[thick] ($(OBD)+(0,2)$) -- ($(OBD)+(0,3)$) node[at end, above] {\scriptsize $f$}; 
        \draw[thick]($(OBD)+(0,1.5)$) circle (0.5); 
    \end{tikzpicture} 
    = \bsj a & b & f \\ c & d & e \esj \frac{\Theta(a,d,f)}{\Delta_f}\vertex{f}{b}{c}
\ee
(see previous subsections of Appendix~\ref{appendix : Delta and Theta} for the definition of $\Delta$ and $\Theta$ and the use of Schur's lemma).

Contracting both sides of the above equation with a copy of the vertex on the right-hand side gives
\be
    \tetnet{d}{c}{b}{a}{f}{e} = \bsj a & b & f \\ c & d & e \esj \frac{\Theta(a,d,f)\Theta(b,c,f)}{\Delta_f}.
\ee

Kauffman's chromatic evaluation~\cite{KauffmanLins1994} of the tetrahedral network can be used here, with the correct normalisation. Comparing this with the definition of Wigner's $6j$-symbol~\cite{VarshalovichQuantAng}, one finds\footnote
{
    Note that this translation differs in sign from that of Seifert~\cite{Seifert2001AU2}. 
}
\be
    \tetnet{d}{c}{b}{a}{f}{e} = \abs{\sqrt{\Theta(a,b,e)\Theta(c,d,e)\Theta(c,b,f)\Theta(a,d,f)}} \sj{a}{b}{e}{c}{d}{f}_\mathsf{W}.
\ee
Finally,
\be\label{eq:6j to Wigner}
    \bsj a & b & f \\ c & d & e \esj = (-1)^{a+b+c+d} \abs{\Delta_f}\sqrt{\abs{\frac{\Theta(a,b,e)\Theta(c,d,e)}{\Theta(c,b,f)\Theta(a,d,f)}}} \bsj a & b & e \\ c & d & f \esj_\mathsf{W},
\ee 
hence the $6j$-symbol found is that of Ref.~\cite{KauffmanLins1994}, with half-integer indices and the correct translation to Wigner's. Note that this $6j$-symbol does not have the same symmetries as Wigner's: only the first and second columns share these symmetries. Nevertheless, the orthogonality relation still holds. 

\vspace{0.7cm}
\hidetoc{\subsection*{The projection operator}\label{proj}}

Given two disconnected edges $a$ and $b$, one can always act as though a $0$-unit were connecting them, thereby permitting application of the $6j$-symbol (see Appendix~\ref{6j}). Indeed,
\bea\label{projector}
    \begin{tikzpicture}[baseline={([yshift=-1.5ex]current bounding box.center)}, scale=1.4]
        \coordinate (Ad) at (0,0);
        \coordinate (Au) at (0,1);
        \coordinate (Bd) at (.5,0);
        \coordinate (Bu) at (.5,1);
        \draw[thick] (Ad) -- (Au) node [above] {\scriptsize $a$};
        \draw[thick] (Bd) -- (Bu) node [above] {\scriptsize $b$};
    \end{tikzpicture}   
    \equiv\Hnet{a}{a}{0}{b}{b} & = \sum_k\bsj a & a & k \\ b & b & 0 \esj \verscheme{a}{a}{b}{b}{k} \\
    & = \sum_k\frac{\Delta_k}{\Theta(a,b,k)}\verscheme{a}{a}{b}{b}{k}.
\eea
Following Moussouris' (quantum-mechanics-influenced) terminology, this rewriting of any pair of edges is called ``applying a projector\footnote
{
    It is also sometimes called projection operator.
}
on $a$ and $b$''. This terminology is justified, since applying the operation several times always yields the same result.

Note that taking the norm on both sides of Eq.~\eqref{projector} gives the dimensional relation between two representation spaces and a third space composed from both:
\be 
    \Delta_a\Delta_b=\sum_{c=\abs{a-b}}^{a+b}\Delta_c.
\ee

\par\medskip \par\medskip
\hidetoc{\subsection*{The Wigner--Eckart theorem}}

In its usual statement, the Wigner--Eckart theorem states that a matrix element of a tensor operator factorises into a Clebsch--Gordan coefficient, which depends only on the units and their orientation, and a reduced matrix element, which carries the dynamics. Moussouris~\cite{moussouris1984a} identifies the following fact as the spin-network form of the Wigner--Eckart theorem.

Consider a spin-network with exactly three open ends $a,b,c$:
\be
    \begin{tikzpicture}[baseline={([yshift=-.5ex]current bounding box.center)}, scale=.6]
        \coordinate (O)   at (0,0);
        \draw[thick, pattern=north east lines] (O) circle (1);
        \foreach \angle/\label in {60/$b$, -90/$c$, 120/$a$} {
        \coordinate (O\label) at ($(O) + (\angle:1)$);
        \coordinate (\label) at ($(O\label) + (\angle:1.5)$);
        \draw[thick] (O\label) -- (\label) node[at end, right] {\label};
        }
    \end{tikzpicture}.
\ee
Applying the projection operator, say between $a$ and $b$, and then Schur's lemma, the $\Delta_c$ factors cancel, leaving
\be
    \begin{tikzpicture}[baseline={([yshift=-.5ex]current bounding box.center)}, scale=.6]
        \coordinate (O)   at (0,0);
        \draw[thick, pattern=north east lines] (O) circle (1);
        \foreach \angle/\label in {60/$b$, -90/$c$, 120/$a$} {
        \coordinate (O\label) at ($(O) + (\angle:1)$);
        \coordinate (\label) at ($(O\label) + (\angle:1.5)$);
        \draw[thick] (O\label) -- (\label) node[at end, right] {\label};
        }
    \end{tikzpicture}
    = \q
    \frac{
        \begin{tikzpicture}[baseline={([yshift=-.5ex]current bounding box.center)}, scale=.6]
            \coordinate (O)  at (0,0);
            \coordinate (d)  at (0,1.5);
            \coordinate (du) at (0,3);
            \coordinate (dr) at (1.8,0);
            \coordinate (dd) at (0,-3);
            \coordinate (Oa) at ($(O) + (120:1)$);
            \coordinate (Ob) at ($(O) + (60:1)$);
            \coordinate (Oc) at ($(O) + (-90:1)$);
            \coordinate (a)  at ($(Oa) + (120:1.5)$);
            \coordinate (b)  at ($(Ob) + (60:1.5)$);
            \coordinate (c)  at ($(Oc) + (-90:1.5)$);
            \draw[thick, pattern=north east lines] (O) circle (1);
            \draw[thick] (Oa) -- (d) node[midway, left] {\scriptsize $a$};
            \draw[thick] (Ob) -- (d) node[midway, right] {\scriptsize $b$};
            \draw[thick] (d) to[out=90, in=90] (dr) to[out=270, in=270] (Oc);
            \node at (Oc) [below left] {\scriptsize $c$};
        \end{tikzpicture}
    }{\Theta(a,b,c)} \q
    \begin{tikzpicture}[baseline={([yshift=-.5ex]current bounding box.center)}, scale=0.4]
        \coordinate (O) at (0,0);
        \coordinate (A) at (-1.5,1);
        \coordinate (B) at (1.5,1);
        \coordinate (C) at (0,-2);
        \draw[thick] (O) -- (B) node[at end, above] {\scriptsize $b$};
        \draw[thick] (O) -- (A) node[at end, above] {\scriptsize $a$};
        \draw[thick] (O) -- (C) node[at end, below] {\scriptsize $c$};
    \end{tikzpicture}.
\ee
Every three-ended spin-network is therefore a multiple of the single vertex $v_{abc}$.
The argument needs exactly three open ends. With more, the network left after the projector still has more than two open ends, so Schur's lemma does not apply. Applying the projector repeatedly instead expands such a network over trivalent trees, with closed networks as coefficients.
\\ \\
\section{Proofs of the propositions in Section~\ref{section:SGT}}\label{app:proofs}

\hidetoc{\subsection{Proof of Proposition~\ref{prop:classical equivalence}}\label{app:proof of classical equivalence}}

Using properties of $6j$-symbols we can write
    \be\label{twohalvesintozeroone}
            \XYnetss{X^-}{Y^+}{X}{Y} = \alpha_{XY}\XYnet + \beta_{XY}\XYnets{X}{Y}{1},
    \ee
    with
    \bea 
        \alpha_{XY} & = \sj{X}{\frac{1}{2}}{0}{\frac{1}{2}}{X}{X^-}\sj{Y}{\frac{1}{2}}{0}{\frac{1}{2}}{Y}{Y^+}\Delta_{\frac{1}{2}} = \frac{1}{2}\abs{\frac{\Theta(X,X^-,\frac{1}{2})\Theta(Y^+,Y,\frac{1}{2})}{\Delta_{X}\Delta_{Y}}} \\
        \beta_{XY} & = \sj{X}{\frac{1}{2}}{1}{\frac{1}{2}}{X}{X^-}\sj{Y}{\frac{1}{2}}{1}{\frac{1}{2}}{Y}{Y^+}\frac{\Theta(\frac{1}{2},\frac{1}{2},1)}{\Delta_{1}} = \frac{1}{2}.
    \eea
    We can then use Eq.~\eqref{twohalvesintozeroone} to write
    \bea
        \prob_\omega(X^-\gives{1/2}Y^+) & = \abs{\frac{\Delta_{Y^+}\Delta_X}{\Theta(Y^+,Y,\frac{1}{2})\Theta(X,X^-,\frac{1}{2})}}\abs{\XYnethalfhalfclosed{X^-}{Y^+}}\norm{\XYnet}^{-1} \\
        & = \abs{\frac{\Delta_{Y^+}\Delta_X}{\Theta(Y^+,Y,\frac{1}{2})\Theta(X,X^-,\frac{1}{2})}}\l( \alpha_{XY} \norm{\XYnet} + \beta_{XY}(-1)^r\XYnetoneclosed\r)\norm{\XYnet}^{-1} \\
        & = \frac{1}{2}\abs{\frac{\Delta_{Y^+}}{\Delta_{Y}}} + \frac{1}{2}\abs{\frac{\Delta_X\Delta_{Y^+}}{\Theta(X^-,X,\frac{1}{2})\Theta(Y^+,Y,\frac{1}{2})}}(-1)^r\XYnetoneclosed\norm{\XYnet}^{-1}.
    \eea
    Similarly,
    \be
        \prob_\omega(X^+\gives{1/2}Y^-) = \frac{1}{2}\abs{\frac{\Delta_{Y^-}}{\Delta_{Y}}} + \frac{1}{2}\abs{\frac{\Delta_X\Delta_{Y^-}}{\Theta(X^+,X,\frac{1}{2})\Theta(Y^-,Y,\frac{1}{2})}}(-1)^r\XYnetoneclosed\norm{\XYnet}^{-1}.
    \ee
    Hence 
    \bea\label{eq:equivalent propositions full error}
        \prob_\omega(X^+\gives{1/2}Y^-) & = \frac{1}{2}\abs{\frac{\Delta_{Y^-}}{\Delta_{Y}}} + \l(\prob_\omega(X^-\gives{1/2}Y^+)-\frac{1}{2}\abs{\frac{\Delta_{Y^+}}{\Delta_{Y}}}\r) \frac{\Delta_{Y^-}}{\Delta_{Y^+}} \frac{\Theta(Y^+,Y,\frac{1}{2})}{\Theta(Y^-,Y,\frac{1}{2})} \frac{\Theta(X,X^-,\frac{1}{2})}{\Theta(X,X^+,\frac{1}{2})} \\
        & =  \frac{1}{2}\abs{\frac{\Delta_{Y^-}}{\Delta_{Y}}} + \l(\prob_\omega(X^-\gives{1/2}Y^+)-\frac{1}{2}\abs{\frac{\Delta_{Y^+}}{\Delta_{Y}}}\r) \frac{\Delta_{X^-}}{\Delta_{X^+}} \\
        & = \abs{\frac{\Delta_{X^-}}{\Delta_{X^+}}}\prob_\omega(X^-\gives{1/2}Y^+) + \frac{\vert\Delta_Y\vert-\vert\Delta_X\vert}{\vert\Delta_Y\Delta_{X^+}\vert}.
    \eea
    A spin-network proto-probability associated with a certain proposition is classically equivalent if $X$ and $Y$, the ``preparing'' and ``measuring'' axes, are large.

\hidetoc{\subsection{Proof of Proposition~\ref{prop:spin1cosequiv}}\label{app:proof of spin1cosequiv}}

Let $X^\pm=X\pm\frac{1}{2}$, $X^{\pm\pm}=X\pm1$, and similarly for $Y$. Henceforth, unlabelled edges denote $\frac{1}{2}$-units.
In general, we can write
\be
    \abs{ \frac{\Delta_{Y^{++}}}{\Theta(Y^{++},Y^+,\frac{1}{2})}}  \frac{\norm{\XYnetss{X^-}{Y^+}{X^{--}}{Y^{++}}}}{\norm{\XoYnets{X^-}{Y^+}{X^{--}}}} = \abs{ \frac{\Delta_{Y^+}}{\Theta(Y^+,Y,\frac{1}{2})}}  \frac{\norm{\XYnets{X^-}{Y^+}{}}}{\norm{\XoYnet[X^-]}} + \delta_{XY},
\ee
where $\delta_{XY}$ is not necessarily small. When $X$ and $Y$ are $\delta$-classical, $\abs{\delta_{XY}}<\delta$.

The proto-probability that ``$X^-$ \textit{sends an aligned half-unit and this half-unit is aligned with }$Y^+$'' can be written in terms of the proto-probability that ``$X^-$ \textit{sends an anti-aligned half-unit and this half-unit is anti-aligned with} $Y^+$'' using Eq.~\eqref{eq:equivalent propositions full error}, without being exactly equal to it. That is:
\be 
    \abs{ \frac{\Delta_{Y^{++}}}{\Theta(Y^{++},Y^+,\frac{1}{2})}}  \frac{\norm{\XYnetss{X^-}{Y^+}{X^{--}}{Y^{++}}}}{\norm{\XoYnets{X^-}{Y^+}{X^{--}}}} = \abs{\frac{\Delta_{X}}{\Delta_{X^{--}}}\frac{\Delta_{Y}}{\Theta(Y^+,Y,\frac{1}{2})}}  \frac{\norm{\XYnetss{X^-}{Y^+}{X}{Y}}}{\norm{\XoYnets{X^-}{Y^+}{X}}} - \frac{\vert\Delta_{Y^+}\vert-\vert\Delta_{X^-}\vert}{\vert\Delta_{Y^+}\Delta_{X^{--}}\vert},
\ee
and so 
\be
    \frac{\norm{\XYnetss{X^-}{Y^+}{X}{Y}}}{\norm{\XYnets{X^-}{Y^+}{}}} = \abs{ \frac{\Delta_{Y^+}\Delta_{X^{--}}}{\Delta_Y\Delta_{X^-}}} \frac{\norm{\XYnets{X^-}{Y^+}{}}}{\norm{\XYnet}} + \zeta_{XY},
\ee
with $\zeta_{XY}:=\abs{\Delta_{Y^+}\Delta_{X^{--}}}\,\delta_{XY}+\abs{\Delta_{Y^+}}-\abs{\Delta_{X^-}}$, which can be rewritten as
\be
    \norm{\XYnet}\norm{\XYnetss{X^-}{Y^+}{X}{Y}}-\abs{\XYnethalfhalfclosed{X^-}{Y^+}}^2 \abs{ \frac{\Delta_{Y^+}\Delta_{X^{--}}}{\Delta_Y\Delta_{X^-}}}  = \zeta_{XY}\, \abs{\XYnethalfhalfclosed{X^-}{Y^+}}\norm{\XYnet}.
\ee
Using Eq.~\eqref{twohalvesintozeroone} we can rewrite
\bea
    \zeta_{XY}\, & \abs{\XYnethalfhalfclosed{X^-}{Y^+}}\, \norm{\XYnet} \\
    & = \norm{\XYnet} \cdot\abs{\alpha^2\norm{\XYnet} + 2\alpha\beta\,(-1)^r\XYnetoneclosed + \beta^2\norm{\XYnets{X}{Y}{1}}\;} \\ 
    & \q\q - \abs{\alpha^2\norm{\XYnet}^2+\beta^2\abs{\XYnetoneclosed}^2+2\alpha\beta\,(-1)^r\XYnetoneclosed\cdot\norm{\XYnet}\;}\abs{ \frac{\Delta_{Y^+}\Delta_{X^{--}}}{\Delta_Y\Delta_{X^-}}} 
\eea
Let us write the last factor as $1+\gamma_{XY}$, with $\gamma_{XY}:=\abs{ \frac{\Delta_{Y^+}\Delta_{X^{--}}}{\Delta_Y\Delta_{X^-}}}-1$. The terms in $\alpha^2$ and $\alpha\beta$ then cancel, except in the part multiplied by $\gamma_{XY}$. Since $\beta=\frac{1}{2}$, we conclude that
\be\label{eq:approximate equality cauchy-schwarz}
    \norm{\XYnets{X}{Y}{1}}\cdot\norm{\XYnet} = \abs{\XYnetoneclosed}^2 + \eta_{XY}\,(2X)^2(2Y)^2\norm{\XYnet}^2,
\ee
with
\be
    \eta_{XY} := \frac{4}{(2X)^2(2Y)^2}\, \abs{\XYnethalfhalfclosed{X^-}{Y^+}}\norm{\XYnet}^{-1} \l( \gamma_{XY} \abs{\XYnethalfhalfclosed{X^-}{Y^+}}\norm{\XYnet}^{-1} + \zeta_{XY} \r).
\ee
The error is \textit{added} to the square of the closed network on the right-hand side of Eq.~\eqref{eq:approximate equality cauchy-schwarz}, and does not multiply it. It can therefore be read off for any angle, including when this closed network vanishes, i.e.\ when $X$ and $Y$ are orthogonal. Writing $\eta_{XY}$ explicitly proves Eq.~\eqref{eq:size of eta}.

Using the properties of the spin-network inner product, we can define the binor expressions
\be\label{eq:definition omega, OXYomega}
    \omega := \XYnet, \q\q O_{XY}\omega := \XYnets{X}{Y}{1}
\ee
and decompose $O_{XY}\omega$ into 
\be\label{eq:binor decomposition}
    O_{XY}\omega=\kappa_{XY}\omega + \omega_e^{XY}
\ee 
and ask that $\langle\omega,\omega_e^{XY}\rangle=0$ (such a spin-network decomposition always exists, although it can be trivial). 
This orthogonality holds if and only if $\kappa_{XY}=\frac{\langle\omega,O_{XY}\omega\rangle}{\langle\omega,\omega\rangle}$. 
Importantly, note here that since we are defining this operation without talking about norms, there is a chirality ambiguity on ``from'' which side of $X$ we detach the 1-unit, and ``to'' which side of $Y$ we attach it. We will fix it to the order drawn in Eq.~\eqref{eq:definition omega, OXYomega}. Hence when $X=Y$ denote the same open end, $O_{XX}\omega$ picks up a sign from the change of chirality between the ``from'' vertex and the ``to'' vertex, so $O_{XX}\omega=-\frac{\Theta(X,X,1)}{\Delta_X}\omega$.

Let us compute $\kappa_{XY}$ for \textit{different} open ends $X$ and $Y$. Applying Eq.~\eqref{twohalvesintozeroone} in the reverse direction:
    \bea
        \kappa_{XY} & = \frac{\alpha_{XY}}{\beta_{XY}} \l(\frac{1}{\alpha_{XY}}\XYnethalfhalfclosed{X^-}{Y^+} - \XYnetclosed\r)\,\XYnetclosed^{-1} \\
        & = \frac{\alpha_{XY}}{\beta_{XY}}(-1)^{r-r}\l(\frac{1}{\alpha_{XY}}\abs{\XYnethalfhalfclosed{X^-}{Y^+}} - \norm{\XYnet}\r)\,\norm{\XYnet}^{-1} \\
        & = \frac{\alpha_{XY}}{\beta_{XY}}\cdot\l(\frac{1}{\alpha_{XY}}\cdot\abs{\frac{\Theta(X,X^-,\frac{1}{2})\Theta(Y^+,Y,\frac{1}{2})}{\Delta_{X}\Delta_{Y^+}}} \cdot \prob_\omega(X^-\gives{1/2}Y^+)-1\r),
    \eea
where $r$ is that of Proposition~\ref{prop:sign of the value}. 

Hence
\be
    \kappa_{XY} = \abs{\frac{\Theta(X,X^-,\frac{1}{2})\Theta(Y^+,Y,\frac{1}{2})}{\Delta_X\Delta_{Y}}}\cdot\l(2\abs{\frac{\Delta_Y}{\Delta_{Y^+}}}\prob_\omega(X^-\gives{1/2}Y^+)-1\r).
\ee
From this, Eq.~\eqref{eq:eigenbinor equation + error} follows.

We now need to show $\kappa_{XY}$ is undirected and classically equivalent.
Direct calculation and the use of Eq.~\eqref{eq:undirectedness} show that 
\be
    \kappa_{XY}^{\scriptscriptstyle \text{reversed direction}} = \abs{\frac{\Theta(X,X^-,\frac{1}{2})\Theta(Y^+,Y,\frac{1}{2})}{\Delta_X\Delta_{Y}}}\cdot\l(2\abs{\frac{\Delta_X}{\Delta_{X^-}}}\prob_\omega(Y^+\gives{1/2}X^-)-1\r) = \kappa_{XY}.
\ee
Direct calculation and the use of Eq.~\eqref{eq:equivalent propositions full error} show that
\bea
    \kappa_{XY}^{\scriptscriptstyle+\,\leftrightarrow\,-} & = \abs{\frac{\Theta(X,X^+,\frac{1}{2})\Theta(Y^-,Y,\frac{1}{2})}{\Delta_X\Delta_{Y}}}\cdot\l(2\abs{\frac{\Delta_Y}{\Delta_{Y^-}}}\prob_\omega(X^+\gives{1/2}Y^-)-1\r) \\
    & = \abs{\frac{\Theta(X,X^-,\frac{1}{2})\Theta(Y^+,Y,\frac{1}{2})}{\Delta_X\Delta_{Y}}\frac{\Delta_{X^+}\Delta_{Y^-}}{\Delta_{X^-}\Delta_{Y^+}}}\cdot\l(2\abs{\frac{\Delta_Y}{\Delta_{Y^-}}}\prob_\omega(X^+\gives{1/2}Y^-)-1\r) \\
    & = \abs{\frac{\Theta(X,X^-,\frac{1}{2})\Theta(Y^+,Y,\frac{1}{2})}{\Delta_X\Delta_{Y}}}\cdot\l(2\abs{\frac{\Delta_{X^+}\Delta_{Y}}{\Delta_{X^-}\Delta_{Y^+}}}\prob_\omega(X^+\gives{1/2}Y^-)-\abs{\frac{\Delta_{X^+}\Delta_{Y^-}}{\Delta_{X^-}\Delta_{Y^+}}}\r) \\
    & = \kappa_{XY}.
\eea
Finally, Eq.~\eqref{eq:eigenbinor equation same end} follows from Schur's lemma.

\hidetoc{\subsection{Proof of Proposition~\ref{prop:principal minors + error terms}}\label{app:proof of principal minors + error terms}}

Denoting $a=(X_i,Y_j)$ and $b=(X_k,Y_l)$ for an arbitrary choice of $i,j,k,l$, and using Eq.~\eqref{eq:binor decomposition} divided by $(2X_i)(2Y_j)$, the following equality holds:
\be\label{eq:OOw 1}
    \hat O_b\hat O_a\omega = \hat\kappa_b\hat\kappa_a\omega + \hat\kappa_a\hat\omega_e^b + \hat O_b\hat\omega_e^a
\ee
as well as
\be\label{eq:OOw 2}
    \hat O_b\hat O_a\omega = \hat\kappa_b^a\omega + \hat\omega_{e,a}^b,
\ee
where $\hat\omega_{e,a}^b$ follows from the same reasoning that led to $\omega_e^{XY}$ in Eq.~\eqref{eq:binor decomposition}. Contracting both sides of Eq.~\eqref{eq:OOw 2} with $\omega$ leads to $\hat\kappa_b^a=\hat\kappa_a\hat\kappa_b + \frac{\langle\hat\omega_e^a,\hat\omega_e^b\rangle}{\langle\omega,\omega\rangle}$. 
Equating Eq.~\eqref{eq:OOw 1} and Eq.~\eqref{eq:OOw 2} we find
\be\label{eq:O on error}
    \hat O_b\hat\omega_e^a = \frac{\langle\hat\omega_e^a,\hat\omega_e^b\rangle}{\langle\omega,\omega\rangle} \omega + \hat\omega_{e,a}^b - \hat\kappa_a\hat\omega_e^b.
\ee
Hence:
\bea
    \langle\omega,\hat O_b\hat\omega_e^a\rangle & = \langle\hat\omega_e^b,\hat\omega_e^a\rangle \\
    \langle\hat\omega_e^c,\hat O_b\hat\omega_e^a\rangle & = \langle\hat\omega_e^c,\hat\omega_{e,a}^b\rangle - \hat\kappa_a\langle\hat\omega_e^c,\hat\omega_e^b\rangle \\
    \langle\hat\omega_e^d,\hat O_c\hat O_b\hat\omega_e^a\rangle & = \langle \hat O_c\hat\omega_e^d,\hat O_b\hat\omega_e^a\rangle = \frac{\langle\hat\omega_e^a,\hat\omega_e^b\rangle\langle\hat\omega_e^c,\hat\omega_e^d\rangle}{\langle\omega,\omega\rangle} + \langle\hat\omega_{e,d}^c,\hat\omega_{e,a}^b\rangle - \hat\kappa_a\langle\hat\omega_e^b,\hat\omega_{e,d}^c\rangle - \hat\kappa_d\langle\hat\omega_e^c,\hat\omega_{e,a}^b\rangle + \hat\kappa_a\hat\kappa_d\langle\hat\omega_e^b,\hat\omega_e^c\rangle.
\eea
Using Eq.~\eqref{eq:approximate equality cauchy-schwarz} we can write
\be\label{eq:norm error binor}
    \norm{\hat\omega_e^a}=\eta_a\norm{\omega}.
\ee
Consequently, the Cauchy--Schwarz inequality for the error binors gives the following bound:
\be\label{eq:cauchy-schwarz error term}
    \vert \langle\hat\omega_e^a,\hat\omega_e^b\rangle\vert \leq\sqrt{\norm{\hat\omega_e^a}\cdot\norm{\hat\omega_e^b}}
    = \sqrt{\eta_a\eta_b}\,\norm{\omega},
\ee
which we can use to conclude that, with $\eta_b^a$ defined by $\norm{\hat\omega_{e,a}^b}=\eta_b^a\norm{\omega}$,
\bea
    \vert\langle\omega,\hat O_b\hat\omega_e^a\rangle\vert & \leq \sqrt{\eta_a\eta_b}\, \norm{\omega} \\
    \vert\langle\hat\omega_e^c,\hat O_b\hat\omega_e^a\rangle\vert & \leq \l(\sqrt{\eta_b^a\eta_c} + \sqrt{\eta_b\eta_c}\,\vert\hat\kappa_a\vert\,\r)\norm{\omega} \\
    \vert\langle\hat\omega_e^d,\hat O_c\hat O_b\hat\omega_e^a\rangle\vert & \leq \l(\sqrt{\eta_a\eta_b\eta_c\eta_d} + \sqrt{\eta_c^d\eta_b^a} + \sqrt{\eta_b\eta_c^d}\,\vert\hat\kappa_a\vert +  \sqrt{\eta_c\eta_b^a}\,\vert\hat\kappa_d\vert + \sqrt{\eta_b\eta_c}\,\vert\hat\kappa_a\hat\kappa_d\vert\,\r) \norm{\omega}.
\eea
The number $\eta_b^a$ is small whenever $\eta_a$ and $\eta_b$ are.

Note that, like other binors, we can rewrite the ``principal minor'' network as
\be
    P_N(\hat O\omega)_a = \hat\kappa_a\omega + \hat\omega_e^a,
\ee
where $a=(X_{i_1}\ldots X_{i_N})$.

In order to compute the quantities $\langle\omega,P_N(\hat O\omega)_a\rangle$ let us investigate one general term, e.g.\ $\langle\omega,\hat O_{i_N}\ldots \hat O_{i_1}\omega\rangle$. Defining $E_{i_m}=\hat O_{i_m} - \hat\kappa_{i_m}$ we can write
\bea\label{eq:term minor first version}
    \langle\omega,\hat O_{i_N}\ldots \hat O_{i_1}\omega\rangle & = \langle\omega,(E_{i_N}+\hat\kappa_{i_N})\ldots(E_{i_1}+\hat\kappa_{i_1})\omega\rangle \\
    & = \sum_{S\subseteq\{i_1,\ldots,i_N\}}\langle\omega,E_S\omega\rangle\prod_{m\notin S}\hat\kappa_{i_m},
\eea
where $S$ is an ordered sequence of $i_m=(X_m,Y_m)$'s. Note that the only term with $\vert S\vert =0$ is $\hat\kappa_{i_1}\cdots \hat\kappa_{i_N}\langle\omega,\omega\rangle$. The terms with $\vert S\vert =1$ are proportional to $\langle\omega,E_{i_m}\omega\rangle=\langle\omega,\hat\omega_e^{i_m}\rangle=0$ for all $m=1,\ldots,N$. 
\\
For $\vert S\vert =2$, we can write
\be
    \langle\omega,E_S\omega\rangle = \langle\hat\omega_e^{i_2},\hat\omega_e^{i_1}\rangle,
\ee
so
\be
    \abs{\langle\omega,E_S\omega\rangle} \leq \sqrt{\eta_{i_1}\eta_{i_2}}\,\norm{\omega}.
\ee
For $\vert S\vert =3$,
\be
    \langle\omega,E_S\omega\rangle = \langle\hat\omega_e^{i_3},E_{i_2}\hat\omega_e^{i_1}\rangle = \langle\hat\omega_e^{i_3},\hat O_{i_2}\hat\omega_e^{i_1}\rangle - \hat\kappa_{i_2}\langle\hat\omega_e^{i_3},\hat\omega_e^{i_1}\rangle,
\ee
so
\be
    \vert\langle\omega,E_S\omega\rangle\vert \leq \l(\sqrt{\eta_{i_3}\eta_{i_2}^{i_1}} + \sqrt{\eta_{i_3}\eta_{i_2}}\,\vert\hat\kappa_{i_1}\vert + \sqrt{\eta_{i_3}\eta_{i_1}}\,\vert\hat\kappa_{i_2}\vert\,\r) \norm{\omega}.
\ee
As a matter of fact, it is straightforward to check that for all $\vert S\vert\geq 2 $
\bea\label{eq:bound single term sandwich}
    \langle\omega,E_S\omega\rangle = \cO(\max_{a,b\in S}\sqrt{\eta_a\eta_b})\cdot \langle\omega,\omega\rangle,
\eea
using the big-$\cO$ notation.

Using the triangle inequality, Proposition~\ref{prop:sign of the value}, as well as Eq.~\eqref{eq:bound single term sandwich} we can then write:
\be\label{eq:bound single term minor}
    \frac{\langle\omega,\hat O_{i_N}\ldots \hat O_{i_1}\omega\rangle}{\langle\omega,\omega\rangle} = \hat\kappa_{i_1}\ldots\hat\kappa_{i_N} + \cO(\max_{a,b}\sqrt{\eta_a\eta_b}).
\ee

Finally, applying the determinant formula to Eq.~\eqref{eq:bound single term minor}, we get:
\be
    \frac{\langle\omega, P_N(\hat O\omega)\rangle}{\langle\omega,\omega\rangle} = P_N(M) + \cO(N!\,\eta),
\ee
which is equal to the $N^\text{th}$ principal minor of $M$ plus small corrections, with $\eta:=\max_{X\neq Y}\eta_{XY}$.

\vspace{0.7cm}
\hidetoc{\subsection{Proof of Proposition~\ref{prop:antisym3}}\label{app:proof of antisym3}}

From the previous proof, each pair of indices in a (positive-dimensional) tensor expression of a $1$-unit forms a three-dimensional compound index: $\sigma_A^B$ is then promoted to the three-dimensional Kronecker delta. This effectively maps the $(-2)$-dimensional abstract tensor system and its graphical representation to the regular Cartesian $3$-dimensional one~\cite{Penrose:AppNegTens}. In this tensor system, the three-$1$-unit vertex is represented by a tensor with three (three-dimensional) indices, any two of which are antisymmetric under permutation. Effectively, this means, by the spin-network equivalent of the Wigner--Eckart theorem (see Appendix~\ref{6j}):
 \be\label{epsilonthreespins}
    \varepsilon_{ABC} = \mu\vertex{1}{1}{1},
\ee
where the left-hand side can be expressed in non-compound indices as $\varepsilon_{ABC}=\varepsilon_{ab,cd,ef}$ (the three-dimensional Levi-Civita symbol) and the above equality in terms of binors reads $\varepsilon_{ABC}=\mu\delta_{\alpha\beta,\mu\nu}\delta_{\gamma\rho,\mu\xi}\delta_{\theta\phi,\nu\xi}$. Recall that the three-dimensional Levi-Civita symbol is related to the Kronecker delta by:
\be
    \abs{
        \begin{array}{ccc}
            \delta_A^D & \delta_A^E & \delta_A^F \\
            \delta_B^D & \delta_B^E & \delta_B^F \\
            \delta_C^D & \delta_C^E & \delta_C^F              
        \end{array}
    }
    = \varepsilon_{ABC}\varepsilon^{DEF}= \mu^2\vertex{1}{1}{1}\vertex{1}{1}{1}.
\ee
To determine $\mu$, one re-expresses this in terms of the $(-2)$-dimensional tensor system and contracts covariant and contravariant indices to find:
\bea
    \begin{tikzpicture}[baseline={([yshift=-.5ex]current bounding box.center)}, scale=0.4]
        \node at (0,1.4) {\scriptsize $1$};
        \node at (0,2.4) {\scriptsize $1$};
        \node at (0,3.4) {\scriptsize $1$};
        \draw[thick] (.6,0) -- (3.4,0);
        \draw[thick](0,0) circle (1);
        \draw[thick](0,0) circle (2);
        \draw[thick](0,0) circle (3);
    \end{tikzpicture}
    & = \mu^2\q\thetanet{1}{1}{1} \\
    \Delta_1^3 - 3\Delta_1^2 + 2\Delta_1 & = \mu^2\,\Theta(1,1,1),
\eea
and so $\mu^2=-\frac{1}{4}$. Finally, expressing everything in terms of spin-networks:
\be
    \begin{tikzpicture}[baseline={([yshift=-.5ex]current bounding box.center)}, scale=0.6]
        \coordinate (Au) at (-0.5,1);
        \coordinate (Ad) at (-0.5,-1);
        \coordinate (Bu) at (0,1);
        \coordinate (Bd) at (0,-1);
        \coordinate (Du) at (0.5,1);
        \coordinate (Dd) at (0.5,-1);
        \coordinate (s1) at (0.8,0);
        \coordinate (s2) at (-0.8,0);
        \draw[thick] (Ad) -- (Au) node[at end, above] {\scriptsize $1$};
        \draw[thick] (Dd) -- (Du) node[at end, above] {\scriptsize $1$};
        \draw[thick] (Bd) -- (Bu) node[at end, above] {\scriptsize $1$};
        \draw[thick] (s1) -- (s2);
    \end{tikzpicture} = -\frac{1}{4} \vertex{1}{1}{1} \vertex{1}{1}{1}.
\ee
Note that the introduction of a complex number in Eq.~\eqref{epsilonthreespins} is not problematic, since it lives in a different abstract tensor system from the one of interest here.

\vspace{0.7cm}
\section{\texorpdfstring{$\delta$}{delta}-classicality for a tree spin-network}\label{deltaclassicalityfortree}

This appendix analyses how to write down half-unit $\delta$-classicality between two open ends explicitly, focusing on simple tree spin-networks. To avoid evaluating many $6j$-symbols, the focus is on the proto-probability of being anti-aligned rather than aligned. Let $\mathrm{B}$ and $\overline{\mathrm{B}}$ be two tree spin-networks related by a splitting:
\be
    \mathrm{B} := \verscheme{X}{Y}{l}{j}{k} 
    \q\text{ and }\q
    \overline{\mathrm{B}} :=
    \begin{tikzpicture}[baseline={([yshift=-.5ex]current bounding box.center)}, scale=0.4]
        \coordinate (A) at (-1.5,2);
        \coordinate (B) at (-1.5,-2);
        \coordinate (C) at (1.5,2);
        \coordinate (D) at (1.5,-2);
        \coordinate (O) at (0,0);
        \coordinate (OAC) at ($(O)!.333!(A)!.333!(C)$);
        \coordinate (OBD) at ($(O)!.333!(B)!.333!(D)$);
        \coordinate (E) at ($(A) - (C) + (OAC)$);
        \coordinate (F) at ($2*(A) - (OAC)$);
        \draw[thick]   (A) -- (OAC) node[midway, above]  {\scriptsize $X$};
        \draw[thick]   (B) -- (OBD) node[at start, left]  {\scriptsize $Y$};
        \draw[thick]   (C) -- (OAC) node[at start, right] {\scriptsize $l$};
        \draw[thick]   (D) -- (OBD) node[at start, right] {\scriptsize $j$};
        \draw[thick] (OAC) -- (OBD) node[midway, right]   {\scriptsize $k$};
        \draw[thick]   (A) -- (E)   node[at end, left]   {\scriptsize $\frac{1}{2}$};
        \draw[thick]   (A) -- (F)   node[at end, above]   {\scriptsize $X-\frac{1}{2}$};
    \end{tikzpicture}.
\ee
Then,
\be\label{eq:Bbarnorm}
    \norm{\overline{\mathrm{B}}} = \abs{\frac{\Theta(X,X-\frac{1}{2},\frac{1}{2})}{\Delta_X}} \norm{\B{}{}}.
\ee
Recoupling the free half-unit to $Y$ amounts to applying the half-unit exchange operation from $X$ to $Y$ on $\mathrm{B}$; the resulting spin-network is
\bea 
    \overline{\mathrm{B}}' 
    :=
    \begin{tikzpicture}[baseline={([yshift=-.5ex]current bounding box.center)}, scale=0.4]
        \coordinate (A) at (-1.5,2);
        \coordinate (B) at (-1.5,-2);
        \coordinate (C) at (1.5,2);
        \coordinate (D) at (1.5,-2);
        \coordinate (O) at (0,0);
        \coordinate (OAC) at ($(O)!.333!(A)!.333!(C)$);
        \coordinate (OBD) at ($(O)!.333!(B)!.333!(D)$);
        \coordinate (F) at ($2*(A) - (OAC)$);
        \coordinate (I) at ($2*(B) - (OBD)$);
        \draw[thick]   (A) -- (OAC) node[midway, above]  {\scriptsize $X$};
        \draw[thick]   (B) -- (OBD) node[midway, below]  {\scriptsize $Y$};
        \draw[thick]   (C) -- (OAC) node[at start, right] {\scriptsize $l$};
        \draw[thick]   (D) -- (OBD) node[at start, right] {\scriptsize $j$};
        \draw[thick] (OAC) -- (OBD) node[midway, right]   {\scriptsize $k$};
        \draw[thick]   (A) -- (F)   node[at end, above]   {\scriptsize $X-\frac{1}{2}$};
        \draw[thick]   (A) -- (B)   node[midway, left]   {\scriptsize $\frac{1}{2}$};
        \draw[thick]   (B) -- (I)   node[at end, left]   {\scriptsize $Y-\frac{1}{2}$};
    \end{tikzpicture}
    = \sum_{q=k-\frac{1}{2}}^{k+\frac{1}{2}}\frac{\Theta(\frac{1}{2},k,q)}{\Delta_q} \sj{X-\frac{1}{2}}{\frac{1}{2}}{q}{k}{l}{X} \sj{Y-\frac{1}{2}}{\frac{1}{2}}{q}{k}{j}{Y} \verscheme{X-\frac{1}{2}}{Y-\frac{1}{2}}{l}{j}{q}.
\eea
Then,
\bea
    \norm{\overline{\mathrm{B}}'} 
    = \norm{\B{}{}} \cdot \abs{\Delta_k \Theta(X,X-\frac{1}{2},\frac{1}{2}) \Theta(Y,Y-\frac{1}{2},\frac{1}{2})} \cdot 
    \sum_{q=k-\frac{1}{2}}^{k+\frac{1}{2}} \abs{\Delta_q} \sj{\frac{1}{2}}{X-\frac{1}{2}}{X}{l}{k}{q}^2_\mathsf{W} \sj{\frac{1}{2}}{Y-\frac{1}{2}}{Y}{j}{k}{q}^2_\mathsf{W},
\eea
and so
\bea
    \prob_\omega^(X^-\gives{1/2}Y^-) & = \abs{\frac{\Delta_{Y-\frac{1}{2}}}{\Theta(Y-\frac{1}{2},Y,\frac{1}{2})}} \frac{\norm{\overline{\B{}{}}'}}{\norm{\overline{\B{}{}}}} \\
    & = \abs{\Delta_k\Delta_X\Delta_{Y-\frac{1}{2}}} \cdot 
    \sum_{q=k-\frac{1}{2}}^{k+\frac{1}{2}}\abs{ \Delta_q }\sj{\frac{1}{2}}{X-\frac{1}{2}}{X}{l}{k}{q}^2_\mathsf{W} \sj{\frac{1}{2}}{Y-\frac{1}{2}}{Y}{j}{k}{q}^2_\mathsf{W}.
\eea

Now, to compute the conditional proto-probability, first denote
\be
    \overline{\overline{\B{}{}}} :=
    \begin{tikzpicture}[baseline={([yshift=-.5ex]current bounding box.center)}, scale=0.4]
        \coordinate (A) at (-1.5,2);
        \coordinate (B) at (-1.5,-2);
        \coordinate (C) at (1.5,2);
        \coordinate (D) at (1.5,-2);
        \coordinate (O) at (0,0);
        \coordinate (OAC) at ($(O)!.333!(A)!.333!(C)$);
        \coordinate (OBD) at ($(O)!.333!(B)!.333!(D)$);
        \coordinate (F) at ($2*(A) - (OAC)$);
        \coordinate (G) at ($(F) - (C) + (OAC)$);
        \coordinate (H) at ($3*(A) - 2*(OAC)$);
        \coordinate (I) at ($2*(B) - (OBD)$);
        \draw[thick]   (A) -- (OAC) node[midway, above]  {\scriptsize $X$};
        \draw[thick]   (B) -- (OBD) node[midway, below]  {\scriptsize $Y$};
        \draw[thick]   (C) -- (OAC) node[at start, right] {\scriptsize $l$};
        \draw[thick]   (D) -- (OBD) node[at start, right] {\scriptsize $j$};
        \draw[thick] (OAC) -- (OBD) node[midway, right]   {\scriptsize $k$};
        \draw[thick]   (A) -- (F)   node[near start, above]   {\scriptsize $X-\frac{1}{2}$};
        \draw[thick]   (F) -- (G)   node[at end, left]   {\scriptsize $\frac{1}{2}$};
        \draw[thick]   (F) -- (H)   node[at end, above]   {\scriptsize $X-1$};
        \draw[thick]   (A) -- (B)   node[midway, left]   {\scriptsize $\frac{1}{2}$};
        \draw[thick]   (B) -- (I)   node[at end, left]   {\scriptsize $Y-\frac{1}{2}$};
    \end{tikzpicture}
    \q \text{ with } \q
    \norm{\overline{\overline{\B{}{}}}} = \frac{\Theta(X-1,X-\frac{1}{2},\frac{1}{2})}{\Delta_{X-\frac{1}{2}}}\norm{\overline{\B{}{}}'}.
\ee
Proceeding as before, denote
\bea
    \overline{\overline{\B{}{}}}' := & 
    \begin{tikzpicture}[baseline={([yshift=-.5ex]current bounding box.center)}, scale=0.7]
        \coordinate (O)   at (0,0);
        \coordinate (L)   at ($(O) + (0,0.5)$);
        \coordinate (J)   at ($(O) - (0,0.5)$);
        \coordinate (B1)  at ($(J) + (-3,-2)$);
        \coordinate (B11) at ($(J)!.5!(B1)$);
        \coordinate (B12) at ($(J)!.8!(B1)$);
        \coordinate (A1)  at ($(L) + (-3,2)$);
        \coordinate (A11) at ($(L)!.5!(A1)$);
        \coordinate (A12) at ($(L)!.8!(A1)$);
        \coordinate (BM)  at ($(J) + (1.5,-1)$);
        \coordinate (AN)  at ($(L) + (1.5,1)$);
        \draw[thick]   (J)   -- (L)     node[midway, right]     {\scriptsize $k$};
        \draw[thick]   (B12) -- (B1)    node[at end, below]    {\scriptsize $Y-1$};
        \draw[thick]   (J)   -- (B11)   node[midway, below]    {\scriptsize $Y$};
        \draw[thick]   (L)   -- (A11)   node[midway, above]    {\scriptsize $X$};
        \draw[thick]   (A12) -- (A1)    node[at end, above]    {\scriptsize $X-1$};
        \draw[thick]   (A11) -- (B11)   node[midway, left]     {\scriptsize $\frac{1}{2}$};
        \draw[thick]   (A12) -- (B12)   node[midway, left]     {\scriptsize $\frac{1}{2}$};
        \draw[thick]   (A11) -- (A12)   node[at end, right]    {\scriptsize $X-\frac{1}{2}$};
        \draw[thick]   (B11) -- (B12)  node[at end, right]     {\scriptsize $Y-\frac{1}{2}$};
        \draw[thick]   (J)   -- (BM)   node[at end, below] {\scriptsize $j$};
        \draw[thick]   (L)   -- (AN)   node[at end, above] {\scriptsize $l$};
    \end{tikzpicture} \\
    = & 
    \sj{X-1}{\frac{1}{2}}{1}{\frac{1}{2}}{X}{X-\frac{1}{2}} 
    \sj{Y-1}{\frac{1}{2}}{1}{\frac{1}{2}}{Y}{Y-\frac{1}{2}} 
    \frac{\Theta(\frac{1}{2},\frac{1}{2},1)}{\Delta_1} 
    \cdot \\ & \cdot
    \sum_{q=k-1}^{k+1} 
    \sj{1}{X-1}{q}{l}{k}{X} \sj{1}{Y-1}{q}{j}{k}{Y}\frac{\Theta(1,k,q)}{\Delta_q} 
    \verscheme{X-1}{Y-1}{l}{j}{q},
\eea
and so
\bea 
    \norm{\overline{\overline{\B{}{}}}'} =
    \norm{\B{}{}} & \cdot\abs{\Delta_1^2\Delta_k\Theta(X-1,X-\frac{1}{2},\frac{1}{2})\Theta(X-\frac{1}{2},X,\frac{1}{2}) \Theta(Y-1,Y-\frac{1}{2},\frac{1}{2})\Theta(Y-\frac{1}{2},Y,\frac{1}{2})} \\
    &\cdot
    \sj{X-1}{\frac{1}{2}}{X-\frac{1}{2}}{\frac{1}{2}}{X}{1}^2_\mathsf{W}
    \sj{Y-1}{\frac{1}{2}}{Y-\frac{1}{2}}{\frac{1}{2}}{Y}{1}^2_\mathsf{W} \\
    &
    \cdot 
    \abs{ 
        \sum_{q=k-1}^{k+1} \abs{\Delta_q}
        \sj{1}{X-1}{X}{l}{k}{q}^2_\mathsf{W}
        \sj{1}{Y-1}{Y}{j}{k}{q}^2_\mathsf{W} 
    }.
\eea

Assuming $X,Y\gg1$, the $\delta$-classicality condition reads
\bea
    0 \simeq \delta & = \prob_\omega(X^{--}\gives{1/2}Y^{--}\vert X^-\gives{1/2}Y^-) - \prob_\omega(X^-\gives{1/2}Y^-) 
    \\ & 
    = 
    \abs{\frac{\Delta_{Y-1}}{\Theta(Y-1,Y-\frac{1}{2},\frac{1}{2})}}
    \frac{\norm{\overline{\overline{\B{}{}}}'}}{\norm{\overline{\overline{\B{}{}}}}} -
    \abs{\frac{\Delta_{Y-\frac{1}{2}}}{\Theta(Y-\frac{1}{2},Y,\frac{1}{2})}}
    \frac{\norm{\overline{\B{}{}}'}}{\norm{\overline{\B{}{}}}} \\
    & \simeq \frac{1}{(2X)(2Y)}
    \frac{\norm{\B{}{}}}{\norm{\overline{\B{}{}}'}} \l(
    \frac{\norm{\overline{\overline{\B{}{}}}'}}{\norm{\B{}{}}} -
    \frac{\norm{\overline{\B{}{}}'}^2}{\norm{\B{}{}}^2}\r) \\
    & =
    \frac{\norm{\B{}{}}}{\norm{\overline{\B{}{}}'}} \l(
     \frac{1}{(2X)(2Y)}\frac{\norm{\overline{\overline{\B{}{}}}'}}{\norm{\B{}{}}} -
    (2X)(2Y)
    \prob_\omega(X^-\gives{1/2}Y^-)^2 \r) 
    =: \frac{\norm{\B{}{}}}{\norm{\overline{\B{}{}}'}} S_B.
\eea

After messy but straightforward calculations, $S_B$ can be expressed as
\bea\label{Sbasisfull}
    S_B = \frac{1}{(2X)(2Y)} & \l[\frac{\l(X+k+l\r)^2\l(X+k-l\r)\l(X+k-l-1\r)\l(Y+k+j\r)^2\l(Y+k-j\r)\l(Y+k-j-1\r)}{\l(2k-1\r)\l(2k\r)^2\l(2k+1\r)} \r. \\
    & \q + 4 \frac{\l(X+l-k\r)\l(X+k-l\r)\l(k+l-X+1\r)\l(X+k+l\r)}{(2k)^2} \\
    & \q\q\q\cdot \frac{\l(Y+j-k\r)\l(Y+k-j\r)\l(k+j-Y+1\r)\l(Y+k+j\r)}{\l(2k+2\r)^2}\\
    & \l. \q +  \frac{\l(X+l-k\r)\l(X+l-k-1\r)\l(k+l-X+1\r)\l(k+l-X+2\r)}{\l(2k+2\r)^2}\r. \\
    & \q\q\q\cdot \frac{\l(Y+j-k\r)\l(Y+j-k-1\r)\l(k+j-Y+1\r)\l(k+j-Y+2\r)}{\l(2k+1\r)\l(2k+3\r)} \\
    & \q - 
    \l\{\frac{\l(X+k+l+1\r)\l(X+k-l\r)\l(Y+k+j+1\r)\l(Y+k-j\r)}{\l(2k\r)\l(2k+1\r)}\r. \\
    & \q\q\q + \l.\l. \frac{\l(k+l-X+1\r)\l(X+l-k\r)\l(k+j-Y+1\r)\l(Y+j-k\r)}{\l(2k+2\r)\l(2k+1\r)}\r\}^2\r].
\eea

A more tractable and illuminating way to understand this condition is to rewrite it using a third graphical representation of spin-networks, due to Penrose~\cite{PenroseChapter31}:
\begin{equation}
    \verscheme{X}{Y}{l}{j}{k} = 
    \begin{tikzpicture}[baseline={([yshift=-.5ex]current bounding box.center)}, scale=2]
        \coordinate (A) at (.2, 0);
        \coordinate (B) at (.8, 0);
        \coordinate (C) at (.2, 1);
        \coordinate (D) at (.8, 1);
        \coordinate (Ax) at (0, 0);
        \coordinate (Bx) at (1, 0);
        \coordinate (Cx) at (0, 1);
        \coordinate (Dx) at (1, 1);
        \coordinate (E) at (.5, .4);
        \coordinate (F) at (.5, .6);
        \draw[thick] (Ax) -- (A);
        \draw[thick] (A) to[out=0, in=270] (E);
        \draw[thick] (E) -- (F);
        \draw[thick] (F) to[out=90, in=0] (C);
        \draw[thick] (C) -- (Cx);
        \draw[thick] (Bx) -- (B); 
        \draw[thick] (B) to[out=180, in=270] (E);
        \draw[thick] (E) -- (F);
        \draw[thick] (F) to[out=90, in=180] (D);
        \draw[thick] (D) -- (Dx);
        \draw[thick] (Ax) -- (Bx) node [midway, below] {\scriptsize $u_{Yj}$} node [at start, left] {\scriptsize $2Y$} node [at end, right] {\scriptsize $2j$};
        \draw[thick] (Cx) -- (Dx) node [midway, above] {\scriptsize $u_{Xl}$} node [at start, left] {\scriptsize $2X$} node [at end, right] {\scriptsize $2l$};
        \node at (.5,.5) [right] {\scriptsize $2k$};
        \node at (.25,.2) {\scriptsize $u_{Yk}$};
        \node at (.75,.2) {\scriptsize $u_{kj}$};
        \node at (.25,.8) {\scriptsize $u_{Xk}$};
        \node at (.75,.8) {\scriptsize $u_{kl}$};
        \foreach \p in {A, B, C, D} {
        \draw[line width=1pt] ([yshift=-0.075cm]\p) -- ([yshift=0.075cm]\p);
        }
        \draw[line width=1pt] ([xshift=-0.075cm]F) -- ([xshift=0.075cm]F);
        \draw[line width=1pt] ([xshift=-0.075cm]E) -- ([xshift=0.075cm]E);
    \end{tikzpicture},
\end{equation}
where for each spin-network vertex $ABC$, $u_{AB}=A+B-C$, $u_{BC}=B+C-A$, and $u_{AC}=A+C-B$; also $A=\frac{1}{2}(u_{AB}+u_{AC})$, $B=\frac{1}{2}(u_{AB}+u_{BC})$, and $C=\frac{1}{2}(u_{BC}+u_{AC})$.
For the above figure, the following additional identities hold:
\bea 
    k & = \frac{1}{2}(u_{Xk}+u_{kl}) = \frac{1}{2}(u_{Yk}+u_{kj}) \\
    X+k+l & = u_{Xl} + 2k \\
    Y+k+j & = u_{Yj} + 2k.
\eea 
Then one can rewrite $S_B$ as
\bea
    S_B = \frac{1}{(2X)(2Y)} & \l[\frac{\l(u_{Xl}+2k\r)^2\l(u_{Xk}\r)\l(u_{Xk}-1\r)\l(u_{Yj}+2k\r)^2\l(u_{Yk}\r)\l(u_{Yk}-1\r)}{\l(2k-1\r)\l(2k\r)^2\l(2k+1\r)} \r. \\
    &\q + 4 \frac{\l(u_{Xl}\r)\l(u_{Xl}+2k\r)\l(u_{Xk}\r)\l(u_{kl}+1\r) \l(u_{Yj}\r)\l(u_{Yj}+2k\r)\l(u_{Yk}\r)\l(u_{kj}+1\r)}{\l(2k\r)^2\l(2k+2\r)^2} \\
    &\q + \frac{\l(u_{Xl}\r)\l(u_{Xl}-1\r)\l(u_{kl}+1\r)\l(u_{kl}+2\r) \l(u_{Yj}\r)\l(u_{Yj}-1\r)\l(u_{kj}+1\r)\l(u_{kj}+2\r)}{\l(2k+1\r)\l(2k+2\r)^2\l(2k+3\r)} \\
    & \q -
    \l.\l\{\frac{\l(u_{Xl}+2k\r)\l(u_{Xk}\r)\l(u_{Yj}+2k\r)\l(u_{Yk}\r)}{\l(2k\r)\l(2k+1\r)} + \frac{\l(u_{kl}+1\r)\l(u_{Xl}\r)\l(u_{kj}+1\r)\l(u_{Yj}\r)}{\l(2k+2\r)\l(2k+1\r)}\r\}^2\r].
\eea
It follows that $\frac{S_B}{2X\cdot2Y}\approx0$ and hence $\delta$-classicality holds when $k\gg1$ and:
\begin{itemize}
    \item $u_{Xk}\approx0$ or $u_{Yk}\approx0$ and $u_{kl},u_{Xl},u_{kj},u_{Yj}, j,l\gg1$. \\
    This means $l=X+k$, so the $l$-unit transfers an aligned $k$-unit connecting to the $j$- and $Y$-units, and an aligned $X$-unit: our ``preparation'' axis.
    \begin{equation}
        \verscheme{X}{Y}{l}{j}{k} \approx
        \begin{tikzpicture}[baseline={([yshift=-.5ex]current bounding box.center)}, scale=2]
            \coordinate (A) at (.2, 0);
            \coordinate (B) at (.8, 0);
            \coordinate (C) at (.2, 1);
            \coordinate (D) at (.8, 1);
            \coordinate (Ax) at (0, 0);
            \coordinate (Bx) at (1, 0);
            \coordinate (Cx) at (0, 1);
            \coordinate (Dx) at (1, 1);
            \coordinate (E) at (.5, .4);
            \coordinate (F) at (.5, .6);
            \draw[thick] (Ax) -- (A);
            \draw[thick] (A) to[out=0, in=270] (E);
            \draw[thick] (E) -- (F);
            \draw[thick] (C) -- (Cx);
            \draw[thick] (Bx) -- (B); 
            \draw[thick] (B) to[out=180, in=270] (E);
            \draw[thick] (E) -- (F);
            \draw[thick] (F) to[out=90, in=180] (D);
            \draw[thick] (D) -- (Dx);
            \draw[thick] (Ax) -- (Bx) node [midway, below] {\scriptsize $u_{Yj}$} node [at start, left] {\scriptsize $2Y$} node [at end, right] {\scriptsize $2j$};
            \draw[thick] (Cx) -- (Dx) node [midway, above] {} node [at start, left] {\scriptsize $2X$} node [at end, right] {\scriptsize $2X+2k$};
            \node at (.5,.5) [right] {\scriptsize $2k$};
            \node at (.25,.2) {\scriptsize $u_{Yk}$};
            \node at (.75,.2) {\scriptsize $u_{kj}$};
            \foreach \p in {A, B, D} {
            \draw[line width=1pt] ([yshift=-0.075cm]\p) -- ([yshift=0.075cm]\p);
            }
            \draw[line width=1pt] ([xshift=-0.075cm]E) -- ([xshift=0.075cm]E);
        \end{tikzpicture}
    \end{equation}
    and, using $\prob_\omega\l(X^-Y^-\r)=\frac{1}{2}(1-\cos\theta_{XY})$ from Theorem~\ref{theorem: SGT},
    \be
        \theta\approx\arccos{\l(1-2\frac{(u_{kj}+1)u_{Yj}}{(2k)(2Y)}\r)}.
    \ee
    Alternatively: $j=Y+k$, so the $j$-unit transfers an aligned $k$-unit to the $l$- and $X$-units, and an aligned $Y$-unit: our ``measurement'' axis. \\ 
    \begin{equation}
        \verscheme{X}{Y}{l}{j}{k} \approx
        \begin{tikzpicture}[baseline={([yshift=-.5ex]current bounding box.center)}, scale=2]
            \coordinate (A) at (.2, 0);
            \coordinate (B) at (.8, 0);
            \coordinate (C) at (.2, 1);
            \coordinate (D) at (.8, 1);
            \coordinate (Ax) at (0, 0);
            \coordinate (Bx) at (1, 0);
            \coordinate (Cx) at (0, 1);
            \coordinate (Dx) at (1, 1);
            \coordinate (E) at (.5, .4);
            \coordinate (F) at (.5, .6);
            \draw[thick] (Ax) -- (A);
            \draw[thick] (E) -- (F);
            \draw[thick] (F) to[out=90, in=0] (C);
            \draw[thick] (C) -- (Cx);
            \draw[thick] (Bx) -- (B); 
            \draw[thick] (B) to[out=180, in=270] (E);
            \draw[thick] (E) -- (F);
            \draw[thick] (F) to[out=90, in=180] (D);
            \draw[thick] (D) -- (Dx);        
            \draw[thick] (Ax) -- (Bx) node [midway, below] {} node [at start, left] {\scriptsize $2Y$} node [at end, right] {\scriptsize $2Y+2k$};
            \draw[thick] (Cx) -- (Dx) node [midway, above] {\scriptsize $u_{Xl}$} node [at start, left] {\scriptsize $2X$} node [at end, right] {\scriptsize $2l$};
            \node at (.5,.5) [right] {\scriptsize $2k$};
            \node at (.25,.8) {\scriptsize $u_{Xk}$};
            \node at (.75,.8) {\scriptsize $u_{kl}$};
            \foreach \p in {B, C, D} {
            \draw[line width=1pt] ([yshift=-0.075cm]\p) -- ([yshift=0.075cm]\p);
            }
            \draw[line width=1pt] ([xshift=-0.075cm]F) -- ([xshift=0.075cm]F);
        \end{tikzpicture}
    \end{equation}
    and
    \be
        \theta\approx\arccos{\l(1-2\frac{(u_{kl}+1)u_{Xl}}{(2k)(2X)}\r)}.
    \ee

    \item $u_{Xl}\approx0$ or $u_{Yj}\approx0$ and $u_{Xk},u_{Yk}\gg1$. \\
    This means $k=X+l$, so the $X$-unit (the ``preparation'' axis) is wholly transmitted through the $k$-unit, which is then absorbed by the $Y$- and $j$-units, given that the $Y$-unit (the ``measurement'' axis) absorbs a large amount of it.
    \begin{equation}
        \verscheme{X}{Y}{l}{j}{k} \approx 
        \begin{tikzpicture}[baseline={([yshift=-.5ex]current bounding box.center)}, scale=2]
            \coordinate (A) at (.2, 0);
            \coordinate (B) at (.8, 0);
            \coordinate (C) at (.2, 1);
            \coordinate (D) at (.8, 1);
            \coordinate (Ax) at (0, 0);
            \coordinate (Bx) at (1, 0);
            \coordinate (Cx) at (0, 1);
            \coordinate (Dx) at (1, 1);
            \coordinate (E) at (.5, .4);
            \coordinate (F) at (.5, .6);
            \draw[thick] (Ax) -- (A);
            \draw[thick] (A) to[out=0, in=270] (E);
            \draw[thick] (E) -- (F);
            \draw[thick] (F) to[out=90, in=0] (C);
            \draw[thick] (C) -- (Cx);
            \draw[thick] (Bx) -- (B); 
            \draw[thick] (B) to[out=180, in=270] (E);
            \draw[thick] (E) -- (F);
            \draw[thick] (F) to[out=90, in=180] (D);
            \draw[thick] (D) -- (Dx);
            \draw[thick] (Ax) -- (Bx) node [midway, below] {\scriptsize $u_{Yj}$} node [at start, left] {\scriptsize $2Y$} node [at end, right] {\scriptsize $2j$};
            \node at (.5,.5) [right] {\scriptsize $2X+2l$};
            \node at (.25,.2) {\scriptsize $u_{Yk}$};
            \node at (.75,.2) {\scriptsize $u_{kj}$};
            \node at (Cx) [left] {\scriptsize $2X$};
            \node at (Dx) [right] {\scriptsize $2l$};
            \foreach \p in {A, B} {
            \draw[line width=1pt] ([yshift=-0.075cm]\p) -- ([yshift=0.075cm]\p);
            }
            \draw[line width=1pt] ([xshift=-0.075cm]F) -- ([xshift=0.075cm]F);
            \draw[line width=1pt] ([xshift=-0.075cm]E) -- ([xshift=0.075cm]E);
        \end{tikzpicture}
    \end{equation}
    and 
    \be 
        \theta\approx\arccos{\l(1-2\frac{(u_{Yj}+2k+1)u_{Yk}}{(2k)(2Y)}\r)}.
    \ee
    Alternatively, $k=Y+j$, so the $Y$-unit (the ``measurement'' axis) is wholly transmitted through the $k$-unit, which is then absorbed by the $X$- and $l$-units, given that the $X$-unit (the ``preparation'' axis) absorbs a large amount of it.
    \begin{equation}
        \verscheme{X}{Y}{l}{j}{k} \approx 
        \begin{tikzpicture}[baseline={([yshift=-.5ex]current bounding box.center)}, scale=2]
            \coordinate (A) at (.2, 0);
            \coordinate (B) at (.8, 0);
            \coordinate (C) at (.2, 1);
            \coordinate (D) at (.8, 1);
            \coordinate (Ax) at (0, 0);
            \coordinate (Bx) at (1, 0);
            \coordinate (Cx) at (0, 1);
            \coordinate (Dx) at (1, 1);
            \coordinate (E) at (.5, .4);
            \coordinate (F) at (.5, .6);
            \draw[thick] (Ax) -- (A);
            \draw[thick] (A) to[out=0, in=270] (E);
            \draw[thick] (E) -- (F);
            \draw[thick] (F) to[out=90, in=0] (C);
            \draw[thick] (C) -- (Cx);
            \draw[thick] (Bx) -- (B); 
            \draw[thick] (B) to[out=180, in=270] (E);
            \draw[thick] (E) -- (F);
            \draw[thick] (F) to[out=90, in=180] (D);
            \draw[thick] (D) -- (Dx);
            \draw[thick] (Cx) -- (Dx) node [midway, above] {\scriptsize $u_{Xl}$} node [at start, left] {\scriptsize $2X$} node [at end, right] {\scriptsize $2l$};
            \node at (.5,.5) [right] {\scriptsize $2Y+2j$};
            \node at (.25,.8) {\scriptsize $u_{Xk}$};
            \node at (.75,.8) {\scriptsize $u_{kl}$};
            \node at (Ax) [left] {\scriptsize $2Y$};
            \node at (Bx) [right] {\scriptsize $2j$};
            \foreach \p in {C, D} {
            \draw[line width=1pt] ([yshift=-0.075cm]\p) -- ([yshift=0.075cm]\p);
            }
            \draw[line width=1pt] ([xshift=-0.075cm]F) -- ([xshift=0.075cm]F);
            \draw[line width=1pt] ([xshift=-0.075cm]E) -- ([xshift=0.075cm]E);
        \end{tikzpicture}
    \end{equation}
    and 
    \be 
        \theta\approx\arccos{\l(1-2\frac{(u_{Xl}+2k+1)u_{Xk}}{(2k)(2X)}\r)}.
    \ee

    \item $u_{Xk}\approx0$ and $u_{Yj}\approx0$ or $u_{Yk}\approx0$ and $u_{Xl}\approx0$. \\
    This means $l=X+Y+j$: the $l$-unit ``prepares'' all the other units; the whole network is aligned with it.
    \begin{equation}
        \verscheme{X}{Y}{l}{j}{k} \approx
        \begin{tikzpicture}[baseline={([yshift=-.5ex]current bounding box.center)}, scale=2]
            \coordinate (A) at (.2, 0);
            \coordinate (B) at (.8, 0);
            \coordinate (C) at (.2, 1);
            \coordinate (D) at (.8, 1);
            \coordinate (Ax) at (0, 0);
            \coordinate (Bx) at (1, 0);
            \coordinate (Cx) at (0, 1);
            \coordinate (Dx) at (1, 1);
            \coordinate (E) at (.5, .4);
            \coordinate (F) at (.5, .6);
            \draw[thick] (Ax) -- (A);
            \draw[thick] (A) to[out=0, in=270] (E);
            \draw[thick] (E) -- (F);
            \draw[thick] (C) -- (Cx);
            \draw[thick] (Bx) -- (B); 
            \draw[thick] (B) to[out=180, in=270] (E);
            \draw[thick] (E) -- (F);
            \draw[thick] (F) to[out=90, in=180] (D);
            \draw[thick] (D) -- (Dx);
            \draw[thick] (Cx) -- (Dx) node [midway, above] {} node [at start, left] {\scriptsize $2X$} node [at end, right] {\scriptsize $2X+2Y+2j$};
            \node at (.5,.5) [right] {\scriptsize $2Y+2j$};
            \node at (Ax) [left] {\scriptsize $2Y$};
            \node at (Bx) [right] {\scriptsize $2j$};
            \foreach \p in {D} {
            \draw[line width=1pt] ([yshift=-0.075cm]\p) -- ([yshift=0.075cm]\p);
            }
            \draw[line width=1pt] ([xshift=-0.075cm]E) -- ([xshift=0.075cm]E);
        \end{tikzpicture}
    \end{equation}
    and $\theta=0$.
    Alternatively, $j=X+Y+l$: the $j$-unit ``prepares'' all the other units; the whole network is aligned with it.
    \begin{equation}
        \verscheme{X}{Y}{l}{j}{k} \approx 
        \begin{tikzpicture}[baseline={([yshift=-.5ex]current bounding box.center)}, scale=2]
            \coordinate (A) at (.2, 0);
            \coordinate (B) at (.8, 0);
            \coordinate (C) at (.2, 1);
            \coordinate (D) at (.8, 1);
            \coordinate (Ax) at (0, 0);
            \coordinate (Bx) at (1, 0);
            \coordinate (Cx) at (0, 1);
            \coordinate (Dx) at (1, 1);
            \coordinate (E) at (.5, .4);
            \coordinate (F) at (.5, .6);
            \draw[thick] (Ax) -- (A);
            \draw[thick] (E) -- (F);
            \draw[thick] (F) to[out=90, in=0] (C);
            \draw[thick] (C) -- (Cx);
            \draw[thick] (Bx) -- (B); 
            \draw[thick] (B) to[out=180, in=270] (E);
            \draw[thick] (E) -- (F);
            \draw[thick] (F) to[out=90, in=180] (D);
            \draw[thick] (D) -- (Dx);
            \draw[thick] (Ax) -- (Bx) node [midway, below] {\scriptsize $$} node [at start, left] {\scriptsize $2Y$} node [at end, right] {\scriptsize $2Y+2X+2l$};
            \node at (.5,.5) [right] {\scriptsize $2X+2l$};
            \node at (Cx) [left] {\scriptsize $2X$};
            \node at (Dx) [right] {\scriptsize $2l$};
            \foreach \p in {B} {
            \draw[line width=1pt] ([yshift=-0.075cm]\p) -- ([yshift=0.075cm]\p);
            }
            \draw[line width=1pt] ([xshift=-0.075cm]F) -- ([xshift=0.075cm]F);
        \end{tikzpicture}
    \end{equation}
    also with $\theta=0$.
\end{itemize}
Temporarily borrowing East's idea of spin (here units) as \textit{unordered quantum information}\footnote
{
    East~\cite{East:2022these} establishes a conceptual association between the spins arising in LQG spin-networks and the concept of ``orderless quantum information'', where each qubit (identified with a spin-$\frac{1}{2}$ edge in LQG or a strand in our construction) can be seen as a datum about which side of a (hypothetical) hyperplane an object lies on; the more qubits, the more hyperplanes, and so the more precise the reconstruction of spacetime. There, spin is understood as information about the geometric relation between the ``from'' end and the ``to'' end of a spin-network edge. This information is \textit{orderless} as one symmetrises those qubits to form a higher spin representation, losing the surplus information contained in the order of the qubits.
}, one can interpret each $u_{IJ}$ as the amount of information about edge $I$ transmitted to $J$ (or vice versa, since spin-networks are undirected).
Those three cases display the need for both the ``preparation'' axis $X$ and the ``measurement'' axis $Y$ to ``exchange a lot of information''. Within the framework of the present work, the interpretation is that, given the four sets of ``objects'' $[2X]$, $[2Y]$, $[2l]$, and $[2j]$, proportionally, lots of objects in $[2X]$ and $[2Y]$ need either to relate (possibly indirectly) across each set, or both to relate to objects in a third set, $[2j]$ or $[2l]$.

\section{Tomography of the 1-unit}\label{appendix:Tomography of the spin-1 edge}

This section considers another repeatable operation: the $1$-unit exchange. Throughout, $\delta$-classicality for the half-unit operation is assumed. It will be shown that this assumption suffices to identify edges other than the half-unit edges as quantum states.

Consider first the case when the $1$-unit is prepared either aligned or anti-aligned along a direction $X$, and is measured to be either aligned or anti-aligned along another direction $Y$. The third case, in which the 1-unit is neither aligned nor anti-aligned, follows from the fact that the (proto-)probabilities for all outcomes sum to $1$. All these (proto-)probabilities are of the form (where all $\pm$'s are uncorrelated, and $\prob_\omega(U'\overset{\scriptscriptstyle n}{\leftrightarrow} V'\cdot)$ denotes the undirected and classically equivalent (proto-)probability associated with the exchange of an $n$-unit between $U$ and $V$ to produce $U'$ and $V'$):
\bea
    \prob_\omega\l((X\pm1)\overset{\scriptscriptstyle 1}{\leftrightarrow}(Y\pm1)\r) & = \abs{\frac{\Delta_{Y\pm1}\Delta_{X}}{\Theta(Y\pm1,Y,1)\Theta(X\pm1,X,1)}}\frac{\norm{\XYnetsspaced{X\pm1}{Y\pm1}{1}}}{\norm{\XYnet}} \\
    & = \abs{\frac{\Delta_{Y\pm1}\Delta_{X}}{\Theta(Y\pm1,Y,1)\Theta(X\pm1,X,1)}} \frac{\Delta_1^2}{\Theta(\frac{1}{2},\frac{1}{2},1)^2} \sj{\frac{1}{2}}{\frac{1}{2}}{X\pm\frac{1}{2}}{X}{X\pm1}{1}^2 \\ 
    & \q\cdot\sj{\frac{1}{2}}{\frac{1}{2}}{Y\pm\frac{1}{2}}{Y}{Y\pm1}{1}^2 \frac{\norm{\XYnetss{X\pm\frac{1}{2}}{Y\pm\frac{1}{2}}{X\pm1}{Y\pm1}}}{\norm{\XYnet}} \frac{\norm{\XYnetsspaced{X\pm\frac{1}{2}}{Y\pm\frac{1}{2}}{}}}{\norm{\XYnetsspaced{X\pm\frac{1}{2}}{Y\pm\frac{1}{2}}{}}}
    \\
    & = \prob_\omega\l((X\pm1)(Y\pm1)\vert X^\pm Y^\pm\r) \cdot \prob_\omega\l(X^\pm Y^\pm\r) \longrightarrow \frac{1}{4}(1+\epsilon\operatorname{cos}(\theta_{XY}))^2,
\eea
where $\epsilon=1$ when $X\pm1$ and $Y\pm1$ have a different $\pm$, and $\epsilon=-1$ when they have the same. Moreover, the fact that proto-probabilities sum to 1 makes it so that
\bea
    \prob_\omega\l((X\pm1)\overset{\scriptscriptstyle 1}{\leftrightarrow}Y\r) = \frac{1}{2}\operatorname{sin^2}(\theta_{XY}).
\eea
Using Proposition~\ref{prop:spin1cosequiv} and Eq.~\eqref{eq:limit k_XY} we also have that, in the limit $\eta\to0$,
\be\label{spin-1 orthogonal}
    \prob_\omega(X\overset{\scriptscriptstyle 1}{\leftrightarrow}Y) = \abs{\frac{\Delta_Y\Delta_X}{\Theta(Y,Y,1)\Theta(X,X,1)}}\frac{\norm{\XYnetsspaced{X}{Y}{1}}}{\norm{\XYnet}} = \operatorname{cos^2}(\theta_{XY}).
\ee

These (proto-)probabilities suffice to identify a $1$-unit prepared by a given axis, say $X$, with one of the quantum states $\l\{\ket{11}_{\vec{X}},\ket{00}_{\vec{X}},\frac{1}{\sqrt{2}}\l(\ket{10}_{\vec{X}}+\ket{01}_{\vec{X}}\r)\r\}$, or, if the qubit is taken to be a spin qubit, with the quantum state $\ket{1,m}_{\vec{X}}$. 

In addition to this, one can also measure single qubits individually out of a two-qubit state. Let us build the general form for a proto-probability of preparing a $1$-unit orthogonal to an axis $X$, and measuring the two half-units along $Z$ and $Y$ by doing the following:
\bea
    \begin{tikzpicture}[baseline={([yshift=-.5ex]current bounding box.center)}, scale=.4]
        \coordinate (O)  at (0,0);
        \coordinate (Ou) at (0,5.6);
        \coordinate (OZ)  at ($(O) + (145:2.5 and .8)$);
        \coordinate (OX)  at ($(O) + (90:2.5 and .8)$);
        \coordinate (OY)  at ($(O) + (35:2.5 and .8)$);
        \coordinate (OZu) at ($(Ou) + (-145:2.5 and .8)$);
        \coordinate (OXu) at ($(Ou) + (-90:2.5 and .8)$);
        \coordinate (OYu) at ($(Ou) + (-35:2.5 and .8)$);
        \draw[thick, pattern=north east lines] (O) ellipse (2.5 and .8);
        \draw[thick, pattern=north east lines] (Ou) ellipse (2.5 and .8);
        \draw[thick] (OZ) -- (OZu) node[midway, left]  {\scriptsize $Z$};
        \draw[thick] (OX) -- (OXu) node[midway, left]  {\scriptsize $X$};
        \draw[thick] (OY) -- (OYu) node[midway, right] {\scriptsize $Y$};
    \end{tikzpicture}
    & =
    \frac{\Delta_X}{\Theta(X,X,1)}\frac{\Delta_1}{\Theta(1,\frac{1}{2},\frac{1}{2})}
    \begin{tikzpicture}[baseline={([yshift=-.5ex]current bounding box.center)}, scale=.4]
        \coordinate (O)  at (0,0);
        \coordinate (Ou) at (0,5.6);
        \coordinate (OZ)  at ($(O) + (162:2.5 and .8)$);
        \coordinate (OX)  at ($(O) + (64:2.5 and .8)$);
        \coordinate (OY)  at ($(O) + (16:2.5 and .8)$);
        \coordinate (OZu) at ($(Ou) + (-162:2.5 and .8)$);
        \coordinate (OXu) at ($(Ou) + (-64:2.5 and .8)$);
        \coordinate (OYu) at ($(Ou) + (-16:2.5 and .8)$);
        \coordinate (hU) at (0,3.85);              
        \coordinate (hL) at (0,1.75);              
        \coordinate (OXX1) at (OX |- hU);
        \coordinate (OXX2) at (OX |- hL);
        \coordinate (C)  at (-.4,2.8);           
        \def\r{.4}
        \coordinate (Ct) at ($(C) + (90:\r)$);
        \coordinate (Cb) at ($(C) + (-90:\r)$);
        \draw[thick, pattern=north east lines] (O) ellipse (2.5 and .8);
        \draw[thick, pattern=north east lines] (Ou) ellipse (2.5 and .8);
        \draw[thick] (OZ) -- (OZu) node[midway, left]  {\scriptsize $Z$};
        \draw[thick] (OX)   -- (OXX2) node[midway, right] {\scriptsize $X$};
        \draw[thick] (OXX2) -- (OXX1) node[midway, right] {\scriptsize $X$};
        \draw[thick] (OXX1) -- (OXu)  node[midway, right] {\scriptsize $X$};
        \draw[thick] (OY) -- (OYu) node[midway, right] {\scriptsize $Y$};
        \draw[thick, rounded corners=2pt] (OXX1) -| (Ct) node[pos=.1, above] {\scriptsize $1$};
        \draw[thick, rounded corners=2pt] (OXX2) -| (Cb) node[pos=.1, below] {\scriptsize $1$};
        \draw[thick] (C) circle (\r);
        \node[left]  at ($(C) + (180:\r)$) {\scriptsize $\frac12$};
        \node[right] at ($(C) + (0:\r)$)   {\scriptsize $\frac12$};
    \end{tikzpicture} \\
    & = \frac{1}{2}\frac{\Delta_X}{\Theta(X,X,1)}\sum_{Y^\prime, Z^\prime}\frac{\Delta_{Y^\prime}\Delta_{Z^\prime}}{\Theta(Y^\prime,Y,\frac{1}{2})\Theta(Z^\prime,Z,\frac{1}{2})}
    \begin{tikzpicture}[baseline={([yshift=-.5ex]current bounding box.center)}, scale=.4]
        \coordinate (O)  at (0,0);
        \coordinate (Ou) at (0,5.6);
        \coordinate (OZ)  at ($(O) + (145:2.5 and .8)$);
        \coordinate (OX)  at ($(O) + (90:2.5 and .8)$);
        \coordinate (OY)  at ($(O) + (35:2.5 and .8)$);
        \coordinate (OZu) at ($(Ou) + (-145:2.5 and .8)$);
        \coordinate (OXu) at ($(Ou) + (-90:2.5 and .8)$);
        \coordinate (OYu) at ($(Ou) + (-35:2.5 and .8)$);
        \coordinate (hA) at (0,4.15);             
        \coordinate (hU) at (0,3.5);              
        \coordinate (hL) at (0,2.1);              
        \coordinate (hB) at (0,1.45);             
        \coordinate (OZZ1) at (OZ |- hU);
        \coordinate (OZZ2) at (OZ |- hL);
        \coordinate (OYY1) at (OY |- hU);
        \coordinate (OYY2) at (OY |- hL);
        \coordinate (OXX1) at (OX |- hA);
        \coordinate (OXX2) at (OX |- hB);
        \coordinate (P1) at (-.6,3.5);           
        \coordinate (P2) at (-.6,2.1);           
        \draw[thick, pattern=north east lines] (O) ellipse (2.5 and .8);
        \draw[thick, pattern=north east lines] (Ou) ellipse (2.5 and .8);
        \draw[thick] (OZ)   -- (OZZ2) node[midway, left]  {\scriptsize $Z$};
        \draw[thick] (OZZ2) -- (OZZ1) node[midway, left]  {\scriptsize $Z'$};
        \draw[thick] (OZZ1) -- (OZu)  node[midway, left]  {\scriptsize $Z$};
        \draw[thick] (OY)   -- (OYY2) node[midway, right] {\scriptsize $Y$};
        \draw[thick] (OYY2) -- (OYY1) node[midway, right] {\scriptsize $Y'$};
        \draw[thick] (OYY1) -- (OYu)  node[midway, right] {\scriptsize $Y$};
        \draw[thick] (OX)   -- (OXX2) node[midway, right] {\scriptsize $X$};
        \draw[thick] (OXX2) -- (OXX1) node[midway, right] {\scriptsize $X$};
        \draw[thick] (OXX1) -- (OXu)  node[midway, right] {\scriptsize $X$};
        \draw[thick] (OZZ1) -- (P1)   node[pos=.35, above] {\scriptsize $\frac12$};
        \draw[thick] (P1)   -- (OYY1) node[pos=.8, above] {\scriptsize $\frac12$};
        \draw[thick] (OZZ2) -- (P2)   node[pos=.35, above] {\scriptsize $\frac12$};
        \draw[thick] (P2)   -- (OYY2) node[pos=.8, above] {\scriptsize $\frac12$};
        \draw[thick] (OXX1) to[out=180, in=90]  (P1);
        \node[left, inner sep=1pt] at ($(P1) + (0,.45)$)  {\scriptsize $1$};
        \draw[thick] (OXX2) to[out=180, in=-90] (P2);
        \node[left, inner sep=1pt] at ($(P2) - (0,.45)$)  {\scriptsize $1$};
    \end{tikzpicture}.
\eea
Note that the following holds:
\be\label{eq:recoupling to 0 and 1 units}
    \verscheme{W}{W}{\frac{1}{2}}{\frac{1}{2}}{W^\prime} = -\frac{1}{2}\frac{\Theta(W^\prime, W, \frac{1}{2})}{\Delta_W} 
    \begin{tikzpicture}[baseline={([yshift=-1.5ex]current bounding box.center)}, scale=1.4]
        \coordinate (Ad) at (0,0);
        \coordinate (Au) at (0,1);
        \coordinate (Bd) at (.5,0);
        \coordinate (Bu) at (.5,1);
        \draw[thick] (Ad) -- (Au) node [above] {\scriptsize $W$};
        \draw[thick] (Bd) -- (Bu) node [above] {\scriptsize $\frac{1}{2}$};
    \end{tikzpicture}   
    + \frac{1}{2}\Hnet{W}{W}{1}{\frac{1}{2}}{\frac{1}{2}}.
\ee
Using Eq.~\eqref{eq:recoupling to 0 and 1 units} we can write
\bea
    \begin{tikzpicture}[baseline={([yshift=-.5ex]current bounding box.center)}, scale=.4]
        \coordinate (O)  at (0,0);
        \coordinate (Ou) at (0,5.6);
        \coordinate (OZ)  at ($(O) + (145:2.5 and .8)$);
        \coordinate (OX)  at ($(O) + (90:2.5 and .8)$);
        \coordinate (OY)  at ($(O) + (35:2.5 and .8)$);
        \coordinate (OZu) at ($(Ou) + (-145:2.5 and .8)$);
        \coordinate (OXu) at ($(Ou) + (-90:2.5 and .8)$);
        \coordinate (OYu) at ($(Ou) + (-35:2.5 and .8)$);
        \draw[thick, pattern=north east lines] (O) ellipse (2.5 and .8);
        \draw[thick, pattern=north east lines] (Ou) ellipse (2.5 and .8);
        \draw[thick] (OZ) -- (OZu) node[midway, left]  {\scriptsize $Z$};
        \draw[thick] (OX) -- (OXu) node[midway, left]  {\scriptsize $X$};
        \draw[thick] (OY) -- (OYu) node[midway, right] {\scriptsize $Y$};
    \end{tikzpicture} =\, &
    \frac{1}{8}
    \frac{\Delta_X}{\Theta(X,X,1)}\sum_{Y^\prime, Z^\prime}\frac{\Delta_{Y^\prime}\Delta_{Z^\prime}}{\Theta(Y^\prime,Y,\frac{1}{2})\Theta(Z^\prime,Z,\frac{1}{2})}
    \l(
    \frac{\Theta(Y^\prime,Y,\frac{1}{2})\Theta(Z^\prime,Z,\frac{1}{2})}{\Delta_{Y}\Delta_{Z}}
    \begin{tikzpicture}[baseline={([yshift=-.5ex]current bounding box.center)}, scale=.4]
        \coordinate (O)  at (0,0);
        \coordinate (Ou) at (0,5.6);
        \coordinate (OZ)  at ($(O) + (162:2.5 and .8)$);
        \coordinate (OX)  at ($(O) + (64:2.5 and .8)$);
        \coordinate (OY)  at ($(O) + (16:2.5 and .8)$);
        \coordinate (OZu) at ($(Ou) + (-162:2.5 and .8)$);
        \coordinate (OXu) at ($(Ou) + (-64:2.5 and .8)$);
        \coordinate (OYu) at ($(Ou) + (-16:2.5 and .8)$);
        \coordinate (hU) at (0,3.85);              
        \coordinate (hL) at (0,1.75);              
        \coordinate (OXX1) at (OX |- hU);
        \coordinate (OXX2) at (OX |- hL);
        \coordinate (C)  at (-.4,2.8);           
        \def\r{.4}
        \coordinate (Ct) at ($(C) + (90:\r)$);
        \coordinate (Cb) at ($(C) + (-90:\r)$);
        \draw[thick, pattern=north east lines] (O) ellipse (2.5 and .8);
        \draw[thick, pattern=north east lines] (Ou) ellipse (2.5 and .8);
        \draw[thick] (OZ) -- (OZu) node[midway, left]  {\scriptsize $Z$};
        \draw[thick] (OX)   -- (OXX2) node[midway, right] {\scriptsize $X$};
        \draw[thick] (OXX2) -- (OXX1) node[midway, right] {\scriptsize $X$};
        \draw[thick] (OXX1) -- (OXu)  node[midway, right] {\scriptsize $X$};
        \draw[thick] (OY) -- (OYu) node[midway, right] {\scriptsize $Y$};
        \draw[thick, rounded corners=2pt] (OXX1) -| (Ct) node[pos=.1, above] {\scriptsize $1$};
        \draw[thick, rounded corners=2pt] (OXX2) -| (Cb) node[pos=.1, below] {\scriptsize $1$};
        \draw[thick] (C) circle (\r);
        \node[left]  at ($(C) + (180:\r)$) {\scriptsize $\frac12$};
        \node[right] at ($(C) + (0:\r)$)   {\scriptsize $\frac12$};
    \end{tikzpicture} \r. \\
    & \l. \q - \frac{\Theta(Y^\prime,Y,\frac{1}{2})}{\Delta_Y}
    \begin{tikzpicture}[baseline={([yshift=-.5ex]current bounding box.center)}, scale=.4]
        \coordinate (O)  at (0,0);
        \coordinate (Ou) at (0,5.6);
        \coordinate (OZ)  at ($(O) + (162:2.5 and .8)$);
        \coordinate (OX)  at ($(O) + (64:2.5 and .8)$);
        \coordinate (OY)  at ($(O) + (16:2.5 and .8)$);
        \coordinate (OZu) at ($(Ou) + (-162:2.5 and .8)$);
        \coordinate (OXu) at ($(Ou) + (-64:2.5 and .8)$);
        \coordinate (OYu) at ($(Ou) + (-16:2.5 and .8)$);
        \coordinate (hU) at (0,3.85);
        \coordinate (hM) at (0,2.8);
        \coordinate (hL) at (0,1.75);
        \coordinate (OZZ1) at (OZ |- hM);
        \coordinate (OXX1) at (OX |- hU);
        \coordinate (OXX2) at (OX |- hL);
        \coordinate (C)  at (-.2,2.8);
        \def\r{.4}
        \coordinate (Cl) at ($(C) + (180:\r)$);
        \coordinate (Ct) at ($(C) + (90:\r)$);
        \coordinate (Cb) at ($(C) + (-90:\r)$);
        \draw[thick, pattern=north east lines] (O) ellipse (2.5 and .8);
        \draw[thick, pattern=north east lines] (Ou) ellipse (2.5 and .8);
        \draw[thick] (OZ)   -- (OZZ1) node[midway, left] {\scriptsize $Z$};
        \draw[thick] (OZZ1) -- (OZu)  node[midway, left] {\scriptsize $Z$};
        \draw[thick] (OX)   -- (OXX2) node[midway, right] {\scriptsize $X$};
        \draw[thick] (OXX2) -- (OXX1) node[midway, right] {\scriptsize $X$};
        \draw[thick] (OXX1) -- (OXu)  node[midway, right] {\scriptsize $X$};
        \draw[thick] (OY) -- (OYu) node[midway, right] {\scriptsize $Y$};
        \draw[thick] (OZZ1) -- (Cl) node[midway, above] {\scriptsize $1$};
        \draw[thick, rounded corners=2pt] (OXX1) -| (Ct) node[pos=.1, above] {\scriptsize $1$};
        \draw[thick, rounded corners=2pt] (OXX2) -| (Cb) node[pos=.1, below] {\scriptsize $1$};
        \draw[thick] (C) circle (\r);
        \node[above left, inner sep=1pt] at ($(C) + (150:\r)$)  {\scriptsize $\frac12$};
        \node[below left, inner sep=1pt] at ($(C) + (-150:\r)$) {\scriptsize $\frac12$};
        \node[right]      at ($(C) + (0:\r)$)    {\scriptsize $\frac12$};
    \end{tikzpicture} - \frac{\Theta(Z^\prime,Z,\frac{1}{2})}{\Delta_Z}
    \begin{tikzpicture}[baseline={([yshift=-.5ex]current bounding box.center)}, scale=.4]
        \coordinate (O)  at (0,0);
        \coordinate (Ou) at (0,5.6);
        \coordinate (OZ)  at ($(O) + (162:2.5 and .8)$);
        \coordinate (OX)  at ($(O) + (64:2.5 and .8)$);
        \coordinate (OY)  at ($(O) + (16:2.5 and .8)$);
        \coordinate (OZu) at ($(Ou) + (-162:2.5 and .8)$);
        \coordinate (OXu) at ($(Ou) + (-64:2.5 and .8)$);
        \coordinate (OYu) at ($(Ou) + (-16:2.5 and .8)$);
        \coordinate (hU) at (0,3.85);
        \coordinate (hM) at (0,2.8);
        \coordinate (hL) at (0,1.75);
        \coordinate (OYY1) at (OY |- hM);
        \coordinate (OXX1) at (OX |- hU);
        \coordinate (OXX2) at (OX |- hL);
        \coordinate (OXX3) at (OX |- hM);         
        \coordinate (C)  at (-.4,2.8);
        \def\r{.4}
        \coordinate (Cr) at ($(C) + (0:\r)$);
        \coordinate (Ct) at ($(C) + (90:\r)$);
        \coordinate (Cb) at ($(C) + (-90:\r)$);
        \draw[thick, pattern=north east lines] (O) ellipse (2.5 and .8);
        \draw[thick, pattern=north east lines] (Ou) ellipse (2.5 and .8);
        \draw[thick] (OZ) -- (OZu) node[midway, left] {\scriptsize $Z$};
        \draw[thick] (OX)   -- (OXX2) node[midway, right] {\scriptsize $X$};
        \draw[thick] (OXX2) -- (OXX3) node[midway, right] {\scriptsize $X$};
        \draw[thick] (OXX3) -- (OXX1);
        \draw[thick] (OXX1) -- (OXu)  node[midway, right] {\scriptsize $X$};
        \draw[thick] (OY)   -- (OYY1) node[midway, right] {\scriptsize $Y$};
        \draw[thick] (OYY1) -- (OYu)  node[midway, right] {\scriptsize $Y$};
        \draw[thick] (Cr) -- (OYY1) node[pos=.75, above] {\scriptsize $1$};
        \draw[thick, rounded corners=2pt] (OXX1) -| (Ct) node[pos=.1, above] {\scriptsize $1$};
        \draw[thick, rounded corners=2pt] (OXX2) -| (Cb) node[pos=.1, below] {\scriptsize $1$};
        \draw[thick] (C) circle (\r);
        \node[left]        at ($(C) + (180:\r)$) {\scriptsize $\frac12$};
        \node[right, inner sep=1pt] at ($(C) + (30:\r) + (0,.32)$)  {\scriptsize $\frac12$};
        \node[right, inner sep=1pt] at ($(C) + (-30:\r) - (0,.32)$) {\scriptsize $\frac12$};
    \end{tikzpicture}
    + 
    \begin{tikzpicture}[baseline={([yshift=-.5ex]current bounding box.center)}, scale=.4]
        \coordinate (O)  at (0,0);
        \coordinate (Ou) at (0,5.6);
        \coordinate (OZ)  at ($(O) + (162:2.5 and .8)$);
        \coordinate (OX)  at ($(O) + (64:2.5 and .8)$);
        \coordinate (OY)  at ($(O) + (16:2.5 and .8)$);
        \coordinate (OZu) at ($(Ou) + (-162:2.5 and .8)$);
        \coordinate (OXu) at ($(Ou) + (-64:2.5 and .8)$);
        \coordinate (OYu) at ($(Ou) + (-16:2.5 and .8)$);
        \coordinate (hU) at (0,3.85);
        \coordinate (hM) at (0,2.8);
        \coordinate (hL) at (0,1.75);
        \coordinate (OZZ1) at (OZ |- hM);
        \coordinate (OYY1) at (OY |- hM);
        \coordinate (OXX1) at (OX |- hU);
        \coordinate (OXX2) at (OX |- hL);
        \coordinate (OXX3) at (OX |- hM);         
        \coordinate (C)  at (-.3,2.8);
        \def\r{.4}
        \coordinate (Cl) at ($(C) + (180:\r)$);
        \coordinate (Cr) at ($(C) + (0:\r)$);
        \coordinate (Ct) at ($(C) + (90:\r)$);
        \coordinate (Cb) at ($(C) + (-90:\r)$);
        \draw[thick, pattern=north east lines] (O) ellipse (2.5 and .8);
        \draw[thick, pattern=north east lines] (Ou) ellipse (2.5 and .8);
        \draw[thick] (OZ)   -- (OZZ1) node[midway, left] {\scriptsize $Z$};
        \draw[thick] (OZZ1) -- (OZu)  node[midway, left] {\scriptsize $Z$};
        \draw[thick] (OX)   -- (OXX2) node[midway, right] {\scriptsize $X$};
        \draw[thick] (OXX2) -- (OXX3) node[midway, right] {\scriptsize $X$};
        \draw[thick] (OXX3) -- (OXX1);
        \draw[thick] (OXX1) -- (OXu)  node[midway, right] {\scriptsize $X$};
        \draw[thick] (OY)   -- (OYY1) node[midway, right] {\scriptsize $Y$};
        \draw[thick] (OYY1) -- (OYu)  node[midway, right] {\scriptsize $Y$};
        \draw[thick] (OZZ1) -- (Cl) node[midway, above] {\scriptsize $1$};
        \draw[thick] (Cr) -- (OYY1) node[pos=.75, above] {\scriptsize $1$};
        \draw[thick, rounded corners=2pt] (OXX1) -| (Ct) node[pos=.1, above] {\scriptsize $1$};
        \draw[thick, rounded corners=2pt] (OXX2) -| (Cb) node[pos=.1, below] {\scriptsize $1$};
        \draw[thick] (C) circle (\r);
        \node[above left, inner sep=1pt]  at ($(C) + (150:\r)$)  {\scriptsize $\frac12$};
        \node[right, inner sep=1pt] at ($(C) + (30:\r) + (0,.32)$)   {\scriptsize $\frac12$};
        \node[below left, inner sep=1pt]  at ($(C) + (-150:\r)$) {\scriptsize $\frac12$};
        \node[right, inner sep=1pt] at ($(C) + (-30:\r) - (0,.32)$)  {\scriptsize $\frac12$};
    \end{tikzpicture}\r),
\eea
using that $\forall 2X\in\N$, $\lambda_{XX}^1=-1$ and
\be
    \bsj X & 1 & 1 \\ 1 & X & X \esj = \frac{\Delta_1}{\Theta(\frac{1}{2},\frac{1}{2},1)} = - \frac{\Delta_0}{\Theta(\frac{1}{2},\frac{1}{2},0)} = \frac{1}{2},
\ee
we find
\bea\label{eq:temp derivation 1,1/2,1/2 prob}
    \begin{tikzpicture}[baseline={([yshift=-.5ex]current bounding box.center)}, scale=.4]
        \coordinate (O)  at (0,0);
        \coordinate (Ou) at (0,5.6);
        \coordinate (OZ)  at ($(O) + (145:2.5 and .8)$);
        \coordinate (OX)  at ($(O) + (90:2.5 and .8)$);
        \coordinate (OY)  at ($(O) + (35:2.5 and .8)$);
        \coordinate (OZu) at ($(Ou) + (-145:2.5 and .8)$);
        \coordinate (OXu) at ($(Ou) + (-90:2.5 and .8)$);
        \coordinate (OYu) at ($(Ou) + (-35:2.5 and .8)$);
        \draw[thick, pattern=north east lines] (O) ellipse (2.5 and .8);
        \draw[thick, pattern=north east lines] (Ou) ellipse (2.5 and .8);
        \draw[thick] (OZ) -- (OZu) node[midway, left]  {\scriptsize $Z$};
        \draw[thick] (OX) -- (OXu) node[midway, left]  {\scriptsize $X$};
        \draw[thick] (OY) -- (OYu) node[midway, right] {\scriptsize $Y$};
    \end{tikzpicture} =\, &
    \frac{1}{8}
    \frac{\Delta_X}{\Theta(X,X,1)}\sum_{Y^\prime, Z^\prime} \frac{\Delta_{Y^\prime}\Delta_{Z^\prime}}{\Theta(Y^\prime,Y,\frac{1}{2})\Theta(Z^\prime,Z,\frac{1}{2})}\cdot \\
    & \cdot\l(
    2\;\frac{\Theta(X,X,1)\Theta(Y^\prime,Y,\frac{1}{2})\Theta(Z^\prime,Z,\frac{1}{2})}{\Delta_X\Delta_{Y^\prime}\Delta_{Z^\prime}}
    \begin{tikzpicture}[baseline={([yshift=-.5ex]current bounding box.center)}, scale=.4]
        \coordinate (O)  at (0,0);
        \coordinate (Ou) at (0,5.6);
        \coordinate (OZ)  at ($(O) + (145:2.5 and .8)$);
        \coordinate (OX)  at ($(O) + (90:2.5 and .8)$);
        \coordinate (OY)  at ($(O) + (35:2.5 and .8)$);
        \coordinate (OZu) at ($(Ou) + (-145:2.5 and .8)$);
        \coordinate (OXu) at ($(Ou) + (-90:2.5 and .8)$);
        \coordinate (OYu) at ($(Ou) + (-35:2.5 and .8)$);
        \draw[thick, pattern=north east lines] (O) ellipse (2.5 and .8);
        \draw[thick, pattern=north east lines] (Ou) ellipse (2.5 and .8);
        \draw[thick] (OZ) -- (OZu) node[midway, left]  {\scriptsize $Z$};
        \draw[thick] (OX) -- (OXu) node[midway, left]  {\scriptsize $X$};
        \draw[thick] (OY) -- (OYu) node[midway, right] {\scriptsize $Y$};
    \end{tikzpicture}
    + 4\;\frac{\Theta(Y^\prime,Y,\frac{1}{2})}{\Delta_Y}
   \begin{tikzpicture}[baseline={([yshift=-.5ex]current bounding box.center)}, scale=.4]
        \coordinate (O)  at (0,0);
        \coordinate (Ou) at (0,5.6);
        \coordinate (OZ)  at ($(O) + (145:2.5 and .8)$);
        \coordinate (OX)  at ($(O) + (90:2.5 and .8)$);
        \coordinate (OY)  at ($(O) + (35:2.5 and .8)$);
        \coordinate (OZu) at ($(Ou) + (-145:2.5 and .8)$);
        \coordinate (OXu) at ($(Ou) + (-90:2.5 and .8)$);
        \coordinate (OYu) at ($(Ou) + (-35:2.5 and .8)$);
        \coordinate (hM) at (0,2.8);
        \coordinate (OZZ1) at (OZ |- hM);
        \coordinate (OXX1) at (OX |- hM);
        \draw[thick, pattern=north east lines] (O) ellipse (2.5 and .8);
        \draw[thick, pattern=north east lines] (Ou) ellipse (2.5 and .8);
        \draw[thick] (OZ)   -- (OZZ1) node[midway, left]  {\scriptsize $Z$};
        \draw[thick] (OZZ1) -- (OZu)  node[midway, left]  {\scriptsize $Z$};
        \draw[thick] (OX)   -- (OXX1) node[midway, right] {\scriptsize $X$};
        \draw[thick] (OXX1) -- (OXu)  node[midway, right] {\scriptsize $X$};
        \draw[thick] (OY)   -- (OYu)  node[midway, right] {\scriptsize $Y$};
        \draw[thick] (OZZ1) -- (OXX1) node[midway, above] {\scriptsize $1$};
    \end{tikzpicture} \r. \\
    & \l.\q\q + 
    4\;\frac{\Theta(Z^\prime,Z,\frac{1}{2})}{\Delta_Z}
    \begin{tikzpicture}[baseline={([yshift=-.5ex]current bounding box.center)}, scale=.4]
        \coordinate (O)  at (0,0);
        \coordinate (Ou) at (0,5.6);
        \coordinate (OZ)  at ($(O) + (145:2.5 and .8)$);
        \coordinate (OX)  at ($(O) + (90:2.5 and .8)$);
        \coordinate (OY)  at ($(O) + (35:2.5 and .8)$);
        \coordinate (OZu) at ($(Ou) + (-145:2.5 and .8)$);
        \coordinate (OXu) at ($(Ou) + (-90:2.5 and .8)$);
        \coordinate (OYu) at ($(Ou) + (-35:2.5 and .8)$);
        \coordinate (hM) at (0,2.8);
        \coordinate (OXX1) at (OX |- hM);
        \coordinate (OYY1) at (OY |- hM);
        \draw[thick, pattern=north east lines] (O) ellipse (2.5 and .8);
        \draw[thick, pattern=north east lines] (Ou) ellipse (2.5 and .8);
        \draw[thick] (OZ)   -- (OZu)  node[midway, left]  {\scriptsize $Z$};
        \draw[thick] (OX)   -- (OXX1) node[midway, left]  {\scriptsize $X$};
        \draw[thick] (OXX1) -- (OXu)  node[midway, left]  {\scriptsize $X$};
        \draw[thick] (OY)   -- (OYY1) node[midway, right] {\scriptsize $Y$};
        \draw[thick] (OYY1) -- (OYu)  node[midway, right] {\scriptsize $Y$};
        \draw[thick] (OXX1) -- (OYY1) node[midway, above] {\scriptsize $1$};
    \end{tikzpicture}
    +
    2\;\begin{tikzpicture}[baseline={([yshift=-.5ex]current bounding box.center)}, scale=.4]
        \coordinate (O)  at (0,0);
        \coordinate (Ou) at (0,5.6);
        \coordinate (OZ)  at ($(O) + (145:2.5 and .8)$);
        \coordinate (OX)  at ($(O) + (90:2.5 and .8)$);
        \coordinate (OY)  at ($(O) + (35:2.5 and .8)$);
        \coordinate (OZu) at ($(Ou) + (-145:2.5 and .8)$);
        \coordinate (OXu) at ($(Ou) + (-90:2.5 and .8)$);
        \coordinate (OYu) at ($(Ou) + (-35:2.5 and .8)$);
        \coordinate (hU) at (0,3.6);
        \coordinate (hL) at (0,2.0);
        \coordinate (OZZ1) at (OZ |- hU);
        \coordinate (OXX1) at (OX |- hU);
        \coordinate (OXX2) at (OX |- hL);
        \coordinate (OYY1) at (OY |- hL);
        \draw[thick, pattern=north east lines] (O) ellipse (2.5 and .8);
        \draw[thick, pattern=north east lines] (Ou) ellipse (2.5 and .8);
        \draw[thick] (OZ)   -- (OZZ1) node[midway, left]  {\scriptsize $Z$};
        \draw[thick] (OZZ1) -- (OZu)  node[midway, left]  {\scriptsize $Z$};
        \draw[thick] (OX)   -- (OXX2) node[midway, right] {\scriptsize $X$};
        \draw[thick] (OXX2) -- (OXX1) node[pos=.75, right] {\scriptsize $X$};
        \draw[thick] (OXX1) -- (OXu)  node[midway, right] {\scriptsize $X$};
        \draw[thick] (OY)   -- (OYY1) node[midway, right] {\scriptsize $Y$};
        \draw[thick] (OYY1) -- (OYu)  node[midway, right] {\scriptsize $Y$};
        \draw[thick] (OZZ1) -- (OXX1) node[midway, above] {\scriptsize $1$};
        \draw[thick] (OXX2) -- (OYY1) node[midway, above] {\scriptsize $1$};
    \end{tikzpicture} 
    -
    \frac{1}{2}
    \begin{tikzpicture}[baseline={([yshift=-.5ex]current bounding box.center)}, scale=.4]
        \coordinate (O)  at (0,0);
        \coordinate (Ou) at (0,5.6);
        \coordinate (OZ)  at ($(O) + (145:2.5 and .8)$);
        \coordinate (OX)  at ($(O) + (90:2.5 and .8)$);
        \coordinate (OY)  at ($(O) + (35:2.5 and .8)$);
        \coordinate (OZu) at ($(Ou) + (-145:2.5 and .8)$);
        \coordinate (OXu) at ($(Ou) + (-90:2.5 and .8)$);
        \coordinate (OYu) at ($(Ou) + (-35:2.5 and .8)$);
        \coordinate (hU) at (0,3.6);
        \coordinate (hM) at (0,2.8);
        \coordinate (hL) at (0,2.0);
        \coordinate (OZZ1) at (OZ |- hU);
        \coordinate (OXX1) at (OX |- hU);
        \coordinate (OXX2) at (OX |- hL);
        \coordinate (OYY1) at (OY |- hL);
        \coordinate (OXX3) at (OX |- hM);         
        \coordinate (A) at ($(OZZ1)!.5!(OXX1)$);   
        \coordinate (B) at ($(OXX2)!.5!(OYY1)$);   
        \draw[thick, pattern=north east lines] (O) ellipse (2.5 and .8);
        \draw[thick, pattern=north east lines] (Ou) ellipse (2.5 and .8);
        \draw[thick] (OZ)   -- (OZZ1) node[midway, left]  {\scriptsize $Z$};
        \draw[thick] (OZZ1) -- (OZu)  node[midway, left]  {\scriptsize $Z$};
        \draw[thick] (OX)   -- (OXX2) node[midway, left]  {\scriptsize $X$};
        \draw[thick] (OXX2) -- (OXX1) node[pos=.3, left] {\scriptsize $X$};
        \draw[thick] (OXX1) -- (OXu)  node[midway, right] {\scriptsize $X$};
        \draw[thick] (OY)   -- (OYY1) node[midway, right] {\scriptsize $Y$};
        \draw[thick] (OYY1) -- (OYu)  node[midway, right] {\scriptsize $Y$};
        \draw[thick] (OZZ1) -- (A)    node[midway, above] {\scriptsize $1$};
        \draw[thick] (A)    -- (OXX1) node[midway, above] {\scriptsize $1$};
        \draw[thick] (OXX2) -- (B)    node[midway, below] {\scriptsize $1$};
        \draw[thick] (B)    -- (OYY1) node[midway, below] {\scriptsize $1$};
        \draw[thick, rounded corners=2pt] (A) |- (OXX3) -| (B);
        \node[left] at ($(A |- OXX3) + (0,.15)$) {\scriptsize $1$};
    \end{tikzpicture}\r).
\eea
To continue, we need the following proposition.
\begin{proposition}\label{prop:verscheme 1}
    The following equality holds:
    \be 
        \frac{1}{4}\verscheme{1}{1}{1}{1}{1} = 
        \begin{tikzpicture}[baseline={([yshift=-1.5ex]current bounding box.center)}, scale=1.4]
            \coordinate (Ad) at (0,0);
            \coordinate (Au) at (0,1);
            \coordinate (Bd) at (.5,0);
            \coordinate (Bu) at (.5,1);
            \draw[thick] (Ad) -- (Bu) node [above] {\scriptsize $1$};
            \draw[thick] (Bd) -- (Au) node [above] {\scriptsize $1$};
        \end{tikzpicture}
        -
        \begin{tikzpicture}[baseline={([yshift=-1.5ex]current bounding box.center)}, scale=1.4]
            \coordinate (Ad) at (0,0);
            \coordinate (Au) at (0,1);
            \coordinate (Bd) at (.5,0);
            \coordinate (Bu) at (.5,1);
            \draw[thick] (Ad) -- (Au) node [above] {\scriptsize $1$};
            \draw[thick] (Bd) -- (Bu) node [above] {\scriptsize $1$};
        \end{tikzpicture}.
    \ee
\end{proposition}
\begin{proof}
    This follows from contracting the upper and lower rightmost ends of Proposition~\ref{prop:antisym3} and expanding the antisymmetrisation of the $1$-units.
\end{proof}
Using Proposition~\ref{prop:verscheme 1} and dividing both sides of Eq.~\eqref{eq:temp derivation 1,1/2,1/2 prob} by the left-hand side gives
\bea
    1=\frac{1}{4}\sum_{Y^\prime, Z^\prime} & \l(\; \frac{\Delta_{Y^\prime}}{\Delta_Y}\frac{\Delta_{Z^\prime}}{\Delta_Z} \;+\; 2\;\frac{\Delta_{Y^\prime}}{\Delta_Y} \frac{\Delta_{Z^\prime}}{\Theta(Z^\prime,Z,\frac{1}{2})} \frac{\Delta_{X}}{\Theta(X,X,1)}\kappa_{XZ} \r. \\
    & \;+\; 2\;\frac{\Delta_{Z^\prime}}{\Delta_Z} \frac{\Delta_{Y^\prime}}{\Theta(Y^\prime,Y,\frac{1}{2})} \frac{\Delta_{X}}{\Theta(X,X,1)}\kappa_{XY} \;+\; \frac{\Delta_{Y^\prime}}{\Theta(Y^\prime,Y,\frac{1}{2})} \frac{\Delta_{Z^\prime}}{\Theta(Z^\prime,Z,\frac{1}{2})}\kappa_{ZY} \\
    & \l. \;+\; 2\;\frac{\Delta_{Y^\prime}}{\Theta(Y^\prime,Y,\frac{1}{2})} \frac{\Delta_{Z^\prime}}{\Theta(Z^\prime,Z,\frac{1}{2})} \frac{\Delta_{X}}{\Theta(X,X,1)}\kappa_{XZ}\kappa_{XY}\;\r),
\eea
where $\kappa_{IJ}:=(2I)\,(2J+1)\, c_{IJ}$. The above equation simplifies to 
\bea\label{eq:sum to 1 two qubits proto-prob}
    1=\frac{1}{4} & \sum_{Y',Z'}\l( \; \abs{\frac{\Delta_{Y^\prime}}{\Delta_Y}\frac{\Delta_{Z^\prime}}{\Delta_Z}} \;+\; 2 (-1)^{Z^\prime-Z-\frac{1}{2}}\abs{\frac{\Delta_{Y^\prime}}{\Delta_Y}\frac{1}{\Delta_{X^+}}} c_{XZ} \;+\; 2 \;(-1)^{Y^\prime-Y-\frac{1}{2}}\abs{\frac{\Delta_{Z^\prime}}{\Delta_Z}\frac{1}{\Delta_{X^+}}} c_{XY} \r. \\
    & \l.\q  \;+\; (-1)^{Z^\prime-Z-\frac{1}{2}+Y^\prime-Y-\frac{1}{2}}\l(\abs{\frac{\Delta_{Z^-}}{\Delta_Z}} c_{ZY} \;-\; 2 \abs{\frac{\Delta_{X^-}}{\Delta_{X^+}}} c_{XZ} c_{XY}\r) \r).
\eea
Taking $X,Y,Z\gg1$ and pairwise $\delta$-classical, we can apply Theorem~\ref{theorem: SGT}. Then we can write
\be
    \prob_\omega\l(X\gives{1}Y',Z'\r) := \frac{1}{4} \l(1+(-1)^{Y+Z-Y'-Z'}(-\cos{\theta_{ZY}} + 2\cos{\theta_{XZ}}\cos{\theta_{XY}})\r),
\ee
such that Eq.~\eqref{eq:sum to 1 two qubits proto-prob} can be written as $\sum_{Y',Z'}\prob_\omega\l(X\gives{1}Y',Z'\r)=1$. 

This is exactly the probability given by quantum mechanics.

\end{document}